\documentclass[aps,prx,twocolumn,superscriptaddress,nofootinbib]{revtex4-2}

\usepackage{amsmath}
\usepackage{mathtools}

\usepackage[T1]{fontenc}
\usepackage[utf8]{inputenc}
\usepackage{microtype}
\makeatletter
\@ifclassloaded{revtex4-2}{}{%
  \usepackage[a4paper,margin=1.12in]{geometry}
  \usepackage{newpxtext}
  \linespread{1.04}
}
\makeatother
\newcommand{\paragraf}[1]{\par\medskip\noindent{\bf #1}}

\usepackage{soul}

\usepackage{lmodern}
\usepackage[dvipsnames]{xcolor}
\usepackage{tikz}
\usetikzlibrary{decorations.pathmorphing}

\tikzset{snake it/.style={decorate, decoration=snake}}
\usetikzlibrary{arrows.meta}
\definecolor{mTOink}{HTML}{29465B}
\definecolor{mTOfill}{HTML}{F4F7FA}
\definecolor{mTOborder}{HTML}{BCCAD5}
\renewcommand{\thesection}{\arabic{section}}
\renewcommand{\thesubsection}{\thesection.\arabic{subsection}}

\numberwithin{equation}{section}

\makeatletter
\renewcommand{\p@section}{}
\renewcommand{\p@subsection}{}
\renewcommand{\p@subsubsection}{}
\let\rtx@appendix\appendix
\renewcommand{\appendix}{%
  \renewcommand{\p@subsection}{\thesection\,}%
  \renewcommand{\p@subsubsection}{\thesection\,\thesubsection\,}%
  \rtx@appendix}
\makeatother

\makeatother

\usepackage{booktabs}
\usepackage{makecell}
\usepackage{cancel}

\usepackage{mathtools,amssymb,amsfonts,amsthm,bm}

\usepackage{dsfont}
\newcommand{\mathbbm}{\mathds}
\usepackage{array,graphicx,booktabs,float}
\usepackage{euscript}
\usepackage{tikz-cd}
\usetikzlibrary{arrows.meta,decorations.markings,decorations.pathmorphing,decorations.pathreplacing,calligraphy}
\allowdisplaybreaks
\makeatletter
\@ifclassloaded{revtex4-2}{}{\numberwithin{equation}{subsection}}
\makeatother

\definecolor{oxfordblue}{RGB}{0,33,71}
\definecolor{newblue}{HTML}{3A59D1}
\definecolor{newred}{HTML}{FF3737}
\definecolor{zima}{RGB}{91,194,231}
\definecolor{myblue}{RGB}{29,66,166}
\definecolor{myorange}{RGB}{230,120,20}
\definecolor{darkblue}{RGB}{0,20,80}
\usepackage[
    colorlinks=true,
    linkcolor=oxfordblue,
    citecolor=oxfordblue,
    urlcolor=oxfordblue
]{hyperref}

\usepackage[nameinlink,noabbrev]{cleveref}
\RemoveFromHook{label}[firstaid/cleveref] %

\definecolor{SymTFTColores}{rgb}{0,0.5,1}

\usepackage{makecell}
\newtheorem{theorem}{Theorem}[section]
\newtheorem{proposal}{Proposal}[section]
\newtheorem{proposition}[theorem]{Proposition}
\newtheorem{lemma}[theorem]{Lemma}
\newtheorem{corollary}[theorem]{Corollary}
\theoremstyle{definition}
\newtheorem{definition}[theorem]{Definition}
\newtheorem{example}{Example}[section]

\theoremstyle{remark}

\theoremstyle{claim}

\usepackage{enumitem}
\setlist[itemize]{itemsep=0.35em,topsep=0.35em,parsep=2pt}
\setlist[enumerate]{itemsep=0.35em,topsep=0.35em,parsep=2pt}

\tikzset{
    ->-/.style={
        decoration={
            markings,
            mark=at position .5 with {\arrow{>}}
        },
        postaction={decorate}
    },
    fusion/.style={draw=myblue,line width=1.35pt},
    onstrand/.style={
        postaction={
            decorate,
            decoration={
                markings,
                mark=at position #1 with {\arrow{Latex[length=5pt,width=5pt]}}
            }
        }
    },
    orangepath/.style={
        draw=myorange,
        line width=0.9pt,
        dash pattern=on 1.5pt off 1.8pt,
        postaction={
            decorate,
            decoration={
                markings,
                mark=at position #1 with {\arrow{Latex[length=4pt,width=4pt]}}
            }
        }
    }
}

\DeclareMathOperator{\Hom}{Hom}
\DeclareMathOperator{\End}{End}
\DeclareMathOperator{\Aut}{Aut}

\DeclareMathOperator{\Irr}{Irr}
\DeclareMathOperator{\id}{id}
\DeclareMathOperator{\im}{Im}

\DeclareMathOperator{\Tr}{Tr}

\DeclareMathOperator{\CAlg}{CAlg}

\DeclareMathOperator{\Mat}{Mat}

\renewcommand{\>}{\rangle}
\newcommand{\<}{\langle}
\newcommand{\xto}{\xrightarrow}
\providecommand{\ol}{}
\renewcommand{\ol}{\overline}

\newcommand{\cg}[2]{{\vphantom{#2}}^{#1}#2}

\newcommand{\e}{\EuScript}

\newcommand{\bbm}{\mathbbm}

\newcommand{\cc}[1]{\mathcal{#1}}

\newcommand{\bC}{\mathbb{C}}

\newcommand{\Z}{\mathbb{Z}}

\newcommand{\cZ}{\cc{Z}}
\newcommand{\C}{\cc{C}}
\newcommand{\D}{\cc{D}}
\newcommand{\A}{\mathcal{A}}
\newcommand{\B}{\cc{B}}

\newcommand{\bZ}{\mathbb{Z}}
\newcommand{\Rep}{\mathsf{Rep}}

\newcommand{\Mod}{\mathbf{Mod}}

\newcommand{\Bimod}{\mathbf{Bimod}}
\newcommand{\vc}{\mathsf{Vec}}
\newcommand{\svc}{\mathsf{sVec}}

\newcommand{\TY}{\mathrm{TY}}

\newcommand{\wk}{\text{wk}}
\newcommand{\CFT}{\mathrm{CFT}}

\newcommand{\one}{\mathbbm{1}}
\newcommand{\ut}{\bbm{1}}

\newcommand{\hide}[1]{}

\usepackage{xpatch}
\usepackage{color}
\definecolor{amaranth}{rgb}{0.9, 0.17, 0.31}
\definecolor{forestForestGreen(web)}{rgb}{0.13, 0.55, 0.13}
\definecolor{blue(munsell)}{HTML}{005567}
\definecolor{bblue}{rgb}{0.0, 0.58, 0.71}
\usepackage{pgfplots}
\usepackage{float}
\pgfplotsset{compat=1.18}
\usepackage{amssymb}
\usepackage{amsfonts}
\usepackage{graphicx}
\usepackage{epstopdf}
\usepackage{dcolumn}
\usepackage{amsmath}
\usepackage{latexsym,bm}
\usepackage{amsthm}
\usepackage{slashed}
\usepackage{url}
\usepackage{longtable}
\usepackage{rotating}
\usepackage[normalem]{ulem}
\usepackage{faktor}
\usepackage{tensor}
\usepackage{array}
\usepackage{tabularx}
\usepackage{makecell}
\usepackage{changepage}
\definecolor{ssnblue}{HTML}{006B8F}
\definecolor{fdteal}{RGB}{0, 121, 107}

\usepackage{diagbox}
\usetikzlibrary{positioning}
\usetikzlibrary{calc}
\usetikzlibrary{decorations.pathreplacing,calligraphy}
\usepackage{xstring}
\usetikzlibrary{decorations.pathmorphing} 
\usetikzlibrary{decorations.markings} 
\usetikzlibrary{arrows} 
\usetikzlibrary{shapes} 
\usetikzlibrary{matrix} 

\tikzset{
  hasse/.style={x=1cm, y=1cm, every node/.style={draw, align=center, lines=2},
    every edge/.append style={thick, -{Latex[length=1.55mm]}}},
  lines/.style={minimum height=#1*\baselineskip+0.6667em},
}

\usepackage[english]{babel} 
\usepackage[autostyle]{csquotes}
\usepackage{pifont}
\usetikzlibrary{shapes.multipart}
\tikzset{->-/.style={decoration={
  mark=at position .5 with {\arrow{>}}},postaction={decorate}}}
\newcommand{\bea}{\begin{eqnarray}}
\newcommand{\eea}{\end{eqnarray}}
\newcommand{\be}{\begin{equation}}
\newcommand{\ee}{\end{equation}}
\newcommand{\ba}{\begin{aligned}}
\newcommand{\ea}{\end{aligned}}
\newcommand{\bit}{\begin{itemize}}
\newcommand{\eit}{\end{itemize}}
\newcommand{\ben}{\begin{enumerate}}
\newcommand{\een}{\end{enumerate}}
\newcommand{\nn}{\nonumber}

\newcommand{\RR}{\rangle\!\rangle}
\newcommand{\strong}{\text{strong}}

\newcommand{\Neu}{\text{Neu}}
\newcommand{\Dir}{\text{Dir}}
\newcommand{\diag}{\text{diag}}

\newcommand{\Bsym}{\mathfrak{B}_{\text{sym}}}
\newcommand{\Bphys}{\mathfrak{B}_{\text{phys}}}

\newcommand{\lb}{\left(}
\newcommand{\rb}{\right)}

\newcommand{\bbI}{\mathbb{I}}

\newcommand{\wh}{\widehat}

\newcommand{\Q}{{\mathbb Q}}

\newcommand{\cA}{\mathcal{A}}
\newcommand{\cB}{\mathcal{B}}
\newcommand{\cC}{\mathcal{C}}
\newcommand{\cD}{\mathcal{D}}
\newcommand{\cE}{\mathcal{E}}
\newcommand{\cF}{\mathcal{F}}

\newcommand{\cH}{\mathcal{H}}
\newcommand{\cI}{\mathcal{I}}

\newcommand{\cK}{\mathcal{K}}
\newcommand{\cL}{\mathcal{L}}
\newcommand{\cM}{\mathcal{M}}
\newcommand{\cN}{\mathcal{N}}
\newcommand{\cO}{\mathcal{O}}
\newcommand{\cP}{\mathcal{P}}

\newcommand{\cR}{\mathcal{R}}
\newcommand{\cS}{\mathcal{S}}

\newcommand{\cU}{\mathcal{U}}

\newcommand{\cX}{\mathcal{X}}

\newcommand{\fT}{\mathfrak{T}}
\newcommand{\fB}{\mathfrak{B}}
\newcommand{\fL}{\mathfrak{L}}
\newcommand{\fZ}{\mathfrak{Z}}

\renewcommand{\Vec}{\mathsf{Vec}}
\newcommand{\sVec}{\mathsf{sVec}}

\renewcommand{\dim}{\text{dim}}
\newcommand{\Vect}{\mathsf{Vec}}
\newcommand{\TwoVec}{2\mathsf{Vec}}
\newcommand{\TwoRep}{2\mathsf{Rep}}

\newcommand{\Ising}{\mathsf{Ising}}
\newcommand{\sym}{\text{sym}}
\newcommand{\phys}{\text{phys}}
\usepackage{comment}

\usepackage{physics}

\def\l@subsubsection#1#2{}
\newcommand\xlabel[2][]{\phantomsection\def\@currentlabelname{#1}\label{#2}}
\begin{document}

\title{
Mixed-State and Gapless Topological Phases: \\
\smallskip
a Unified Framework
} 

\author{
Rui Wen$^1$,
Alison Warman$^{1,*}$,
Francisco Divi$^{2,3,*}$,
Dominic V. Else$^2$,
Sakura Sch\"afer-Nameki
}

\affiliation{Mathematical Institute, University of Oxford, 
Oxford, OX2 6GG, United Kingdom\\
$^2$Perimeter Institute for Theoretical Physics, Waterloo, 
Ontario N2L 2Y5, Canada\\
$^3$Department of Physics and Astronomy, University of Waterloo, Waterloo, Ontario N2L 3G1, Canada
}

\begin{abstract}
\noindent
Topological phases of gapped and gapless quantum many-body systems at zero temperature have been explored extensively, leading to numerous classification results. 
For mixed states, such as those produced by decoherence and open-system dynamics, a systematic analysis has so far been lacking.
In this paper, we propose a general framework from the Symmetry Topological Field Theory (SymTFT) to classify mixed-state topological phases in any spatial dimension, enriched by general, including non-invertible, microscopic symmetries. The crucial feature is that despite their different physical interpretations, both gapless topological phases and topological mixed-state phases are characterized by the same data, namely a condensable algebra in the SymTFT for the microscopic symmetry $\mathcal{C}$. 
Consequently, there is a one-to-one correspondence between gapless and mixed-state topological phases. We evidence this proposal concretely in 1+1d, 
where it agrees with known classifications of mixed topological phases, and 2+1d, where we recover the classification of mixed topological orders in terms of pre-modular categories, and extend it to mixed symmetry-enriched topological orders. 
Our general results, including the gapless-mixed one-to-one correspondence, are based on enforcing the microscopic symmetry as a strong symmetry of the channels that are used to relate different mixed states. However, in the case of group symmetries, we show that the classification based on weakly symmetric channels can also be derived as a consequence. We furthermore propose that connectivity of mixed phases under strongly symmetric local quantum channels is captured by maps between condensable algebras. 
\end{abstract}

{\renewcommand{\thefootnote}{$*$}\footnotetext{These authors contributed equally.}\addtocounter{footnote}{-1}}
\maketitle

\tableofcontents

\section{Introduction and Summary of Results}

\subsection{Introduction}

Mixed states arise whenever a quantum many-body system is coupled to an environment, 
subjected to noise, or measured with the {outcome} discarded. 
Extending the notion of quantum phases from pure ground states to mixed states has led to several new phenomena, among them topological quantum memories and their breakdown under decoherence \cite{Dennis:2001nw, Bao:2023zry, Fan:2023rvp, Chen:2023vxo}, 
intrinsically mixed topological orders, which have no pure-state counterpart \cite{Wang:2023uoj, Sohal:2024qvq, Ellison:2024svg, Kobayashi:2026lgd}, symmetry-protected topological (SPT) phases with average symmetries \cite{deGroot:2021vdi, ma2023average, lee2025, Ma:2023rji, Ma:2024kma, Xue:2024bkt, Hsin:2023jqa}, decohered critical states \cite{Zou:2023rmw}, and strong-to-weak spontaneous symmetry breaking (SWSSB) \cite{Lessa:2024gcw, sala2024, Gu:2024wgc, Weinstein:2024fug, Liu:2024mme, Song:2025gly, Divi:2026zrd, Liu:2026lhj, Wang:2026ndj}. In addition to these mixed phases with group-symmetries, the notion was extended to non-invertible symmetries in \cite{Schafer-Nameki:2025fiy}. 

Two features of mixed phases distinguish them from pure phases:
Firstly, a symmetry $U_g$ of a mixed state $\rho$ can be strong, 
\be 
U_g \rho = e^{i\theta_g}\rho
\ee
or weak 
\be 
U_g\rho = \rho U_g 
\ee 
and a strong symmetry can be spontaneously broken to a weak one. 
Secondly, and perhaps a bigger concern, is the fact that there is no agreed-upon equivalence relation on mixed states. 
Two-way connectivity by local quantum channels \cite{Coser:2019ecy, sang:2023mixedstatequantumphasesrenormalization} identifies the $e$-decohered toric code, which stores topologically protected classical information, with the trivial state. 
Local reversibility \cite{Sang:2025ssd, Yi:2025nit} avoids this, and a finite Markov length along the evolution is a sufficient condition for it \cite{Sang:2024vkl}. {However, as recently observed,} the latter is not stable even under infinitesimal Lindbladian evolution \cite{Newsom:2026kvj, Negari:2026vri}. 

Therefore, a systematic classification has been obtained only in specific settings: 
mixed topological orders in 2+1d were proposed to be classified by pre-modular categories \cite{Ellison:2024svg}, and mixed SPT and SWSSB phases in 1+1d, including those with non-invertible symmetries \cite{Schafer-Nameki:2025fiy, Qi:2025tal, Luo:2025phx} using the SymTFT. 
The latter works focus on the SymTFT for Choi states or canonical purifications. In this paper, our main tool will also be the SymTFT, but we take a different approach, which does not rely on a pure state description.

\paragraf{SymTFT for Pure States.}
Let us first recap the SymTFT approach for pure states, gapped and gapless (for a review see \cite{Pace:2026kgh}).
For pure states, the Symmetry Topological Field Theory (SymTFT) \cite{Ji:2019jhk, Gaiotto:2020iye, Kong:2020cie, Apruzzi:2021nmk, Chatterjee:2022kxb, Freed:2022qnc, Kaidi:2022cpf, Bhardwaj:2023ayw} provides a systematic framework for generalized, in particular non-invertible, symmetries (for reviews, see \cite{Schafer-Nameki:2023jdn, Shao:2023gho, Bhardwaj:2023kri, Brennan:2023mmt, Luo:2023ive}). A finite symmetry of a $(d+1)$-dimensional system is described by a fusion $d$-category $\cC$, which is realized on a topological boundary $\cL_\cC$ of the $(d+2)$-dimensional topological order $\cZ(\cC)$, the Drinfeld center of $\cC$. Phases are characterized by condensable algebras $\cA$ of $\cZ(\cC)$, i.e. consistent collections of topological defects that can be condensed \cite{Kong:2013aya, Kong:2024ykr, Decoppet:2023rlx}. Maximal, or Lagrangian, algebras correspond to gapped boundary conditions and classify gapped phases 
\cite{Thorngren:2019iar, Kong:2020jne, Inamura:2021wuo, Huang:2021zvu, Moradi:2022lqp, Bhardwaj:2023fca, Bhardwaj:2023idu, Bhardwaj:2024qiv, Bhardwaj:2025piv}. 

Non-maximal condensable algebras characterize gapless phases through the club sandwich \cite{Chatterjee:2022tyg, Bhardwaj:2023bbf, Wen:2023otf, 
Huang:2023pyk, Bhardwaj:2024qrf, Wen:2024qsg, Antinucci:2024ltv, Bhardwaj:2025jtf, Wen:2025thg, Gai:2026hjk, Warman:2026gfz}: 
condensing $\cA$ results in the reduced topological order $\cZ(\cC)/\cA$, 
whose physical boundary carries the gapless degrees of freedom. We refer to this configuration as the {\bf topological skeleton} of the gapless phase. It determines how the microscopic symmetry $\cC$ acts on the gapless degrees of freedom.

\paragraf{SymTFT for Mixed States.}
The goal of this paper is to {propose and substantiate} that in fact, condensable algebras 
$\cA$ of the SymTFT classify {\bf gapped mixed-state phases} for any finite symmetry $\cC$ in any dimension. 
By a ``gapped'' mixed state we mean one with finite correlation length and finite Markov length. This condition {in particular ensures that} its canonical purification is short-range correlated \cite{Li:2026qhc}. 
This classification in turn coincides with that of the topological skeletons of gapless phases. 
In short, condensable algebras $\cA$ provide a direct link between the mixed topological phases and pure gapless phases. This is not merely a mathematical coincidence, but we will argue this has fundamentally a physical origin. We can think of the mixed gapped phase associated to $\cA$ as  arising by thermal activation of the gapless pure phase with the associated topological skeleton defined by $\cA$.

\begin{figure}
$$
\begin{tikzpicture}
\begin{scope}[shift={(0,0)}]
\draw [SymTFTColores, fill= SymTFTColores, opacity = 0.2]
(0,0) -- (0,2) -- (2,2) -- (2,0) -- (0,0) ;
\draw [very thick] (0,0) -- (0,2) ;
\draw [very thick] (2,0) -- (2,2) ;
\node at  (1,1)  {$\cZ(\cC)$} ;
\node[above] at (0,2) {$\cL_{\cC}$};
\node[above] at (2,2) {$\cA$};
\end{scope}
\begin{scope}[shift={(2,0)}]
\draw [SymTFTColores, fill= SymTFTColores, opacity = 0.1]
(0,0) -- (0,2) -- (2,2) -- (2,0) -- (0,0) ;
\draw [very thick, snake it]  (2,0) -- (2,2) ;
\node at  (1,1)  {$\cZ(\cC)/\cA$} ;
\node[above] at (2,2) {$\fL_{\text{md}}$};
\end{scope}
\end{tikzpicture}
$$
\caption{The mixed club sandwich setup that classifies the mixed phases with symmetry $\cC$ (which can be either weak or strong), and the condensable algebra $\cA$. $\mathfrak{L}_{\text{md}}$ is the maximally decohered physical boundary. 
\label{fig:MCS}}
\end{figure}
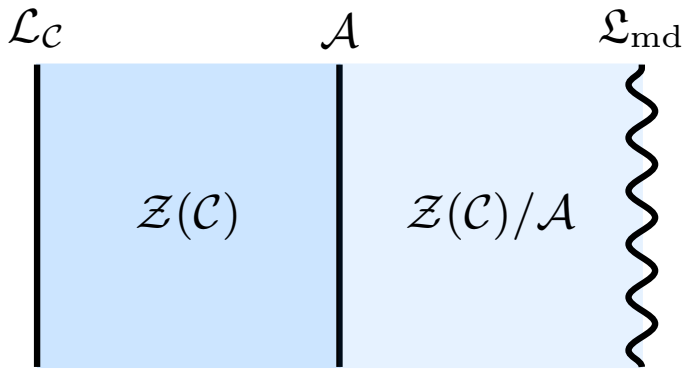

The mixed phase SymTFT has the following structure: the symmetry boundary encodes the input symmetry $\cC$. 
Condensing an algebra $\cA$ results in a reduced topological order (TO), and the configuration is as shown in \Cref{fig:MCS}. This so-called club sandwich specifies the topological skeleton of a gapless phase. For the mixed phase, we replace on the physical boundary of the club sandwich the {\bf maximally decohered boundary condition} $\fL_{\text{md}}$, given by 
the incoherent sum
\be
\label{LmdIntro}
\fL_{\text{md}} = \frac{1}{\mathcal{N}} \sum_{F} |F\rangle \langle F|  \,,
\ee
which is taken over all configurations $F$ of topological defects, including their internal states, inserted on a gapped boundary. 
On the lattice, $\fL_{\text{md}}$ is the maximally mixed state on the boundary Hilbert space. 
The resulting SymTFT setup is the {\bf mixed club sandwich}, which is schematically shown in \Cref{fig:MCS}.

The interval compactification is a $(d+1)$-dimensional mixed state $\rho_\cA$. Our central proposal is the correspondence
\be
\label{ProposalIntro}
\begin{array}{c}
\boxed{$Mixed $\cC$-symmetric phases$} \\[3pt]
\big\updownarrow \\[3pt]
\boxed{$Condensable algebras $\cA\in\cZ(\cC)$ $} \\[3pt]
\big\updownarrow \\[3pt]
\boxed{\ba 
&\text{Topological skeletons of gapless} \cr 
&\qquad\qquad  \text{$\cC$-symmetric phases} 
\ea }
\end{array}
\ee

 Superficially, the relation between gapless phases and gapped mixed phases is purely mathematical. However, we will argue that it in fact has a physical meaning: 
a mixed state $\rho_\cA$ is obtained from a gapless state with topological skeleton $\cA$ putting the physical boundary at finite temperature, while the gapped modes that realize $\cA$ remain in their ground state. 

Each mixed club sandwich admits two interpretations: 
$\cC$ is either a strong or a weak symmetry of the mixed phase. 
In the thermodynamic limit the two are locally indistinguishable \cite{Divi:2026zrd, Liu:2026lhj, zhang:2026localdiagnosticsstrongtoweakspontaneous}, and we will use the two perspectives interchangeably. 
Throughout the paper, the local quantum channels between mixed phases are strongly $\cC$-symmetric, except in \Cref{sec_wk_channel}.

Due to the immense versatility of the SymTFT, our approach applies in any dimension, to invertible and non-invertible (higher categorical) symmetries alike. 
In the bulk of the paper we will focus on 1+1d and then 2+1d, but expect that any dimension will allow this treatment. 

\subsection{Overview of Results}

\paragraf{Channel Graph.} We organize mixed phases into a graphical representation, where vertices are mixed phases, and connecting, oriented edges are strongly symmetric quantum channels. These {\bf channel graphs} are determined directly from the condensable algebras of the SymTFT: 
a morphism of condensable algebras gives rise to a 
local quantum channel in the {\bf opposite} direction 
\be
\label{ChannelIntro}
\cA_1 \to \cA_2 \qquad \Longrightarrow \qquad \rho_{\cA_2} \to \rho_{\cA_1} \,.
\ee
We furthermore propose that the converse is true as well: any strongly-symmetric quantum channel gives rise to an algebra morphism.
In 1+1d the graph of condensable algebras is acyclic, and two-way connectivity by local quantum channels is equivalent to being in the same mixed phase. 
In higher dimensions the graph can have cycles, so that the two-way connectivity is a strictly coarser equivalence relation. 

The channel graphs also have an interpretation in terms of the gapless phases: 
the reversed arrows in the channel graph are necessary conditions for renormalization group flows between gapless phases. {This was already observed in the context of gapped phases with generalized symmetries in \cite{Chatterjee:2022tyg, Bhardwaj:2023bbf, Wen:2023otf, Huang:2023pyk, Bhardwaj:2024qrf, Wen:2024qsg, Antinucci:2024ltv, Bhardwaj:2025jtf, Wen:2025thg, Gai:2026hjk, Warman:2026gfz}.}

\paragraf{Unbroken Strong and Weak Symmetries.} 
We can read off the symmetry properties of the phases from the SymTFT: 
collapsing the symmetry boundary onto the $\cA$ condensation interface, defines a  tensor functor 
\be 
F_\cA: \cC \to \cD
\ee
to the symmetry $\cD$ of the reduced topological order $\cZ (\cC)/\cA$. 
In a phase with a unique vacuum, $a\in\cC$ is an unbroken strong symmetry if and only if $F_\cA(a)$ lies in the trivial Schur component $\cD_0$ of $\cD$, i.e. is a condensation descendant. 
This can be made more concrete in 1+1d, where the unbroken strong symmetry is the kernel of the surjective tensor functor $F_\cA$ \footnote{The issue in higher dimensions is that neither surjectivity nor kernel are currently mathematically well-defined.}. Weak symmetry breaking is determined by the decomposition of $\cD$ as a multi-fusion category.  
For a group symmetry $G$, the algebras are labeled by normal subgroups $N$ of subgroups $H$ of $G$ (up to conjugation), 
\be
N \trianglelefteq H \le G  \,.
\ee
This classification reproduces the standard description with unbroken weak symmetry $H$ and the unbroken strong symmetry $N$ of a mixed phase.

\paragraf{Purification.} 
In 1+1d the classification using SymTFT was thus far carried out via the purification or Choi state description. Our approach connects to this as follows: 
folding the mixed club sandwich shows that the canonical purification $|\sqrt{\rho_\cA}\rangle\rangle$ is a pure gapped phase with the doubled symmetry, 
$\cZ (\cC_L\times \cC_R)$. In 1+1d we first prove that the SymTFT for Choi states \cite{Schafer-Nameki:2025fiy} (v2) and the SymTaco \cite{Qi:2025tal} are equivalent, 
and that both are classified by condensable algebras. 
This approach is however problematic in higher dimensions. 

\paragraf{Intrinsically Mixed Phases.} Intrinsically gapless phases cannot be gapped without additional symmetry breaking \cite{Thorngren:2020wet, Wen:2022tkg, Li:2023knf, Bhardwaj:2024qrf}. Under \Cref{ProposalIntro} they map to {\bf intrinsically mixed phases}, which no strongly symmetric local quantum channel prepares from a pure gapped state without additional symmetry breaking. This applies to any categorical symmetry and contains the intrinsically average SPTs of \cite{Ma:2023rji, Qi:2025tal}. An example is an intrinsically mixed SPT with weak non-invertible $\Rep(D_4)$ and strong $\Rep(\Z_2\times\Z_2)$ symmetry, the counterpart of the $\Rep(D_4)$ intrinsically gapless SPT \cite{Bhardwaj:2024qrf, Warman:2024lir}.

\paragraf{Mixed Topological Orders in 2+1d.} 
We apply the general classification to 2+1d. 
The most general finite symmetry, (bosonic, although we also discuss the fermionic case) fusion 2-category symmetries, are known to be gauge related to $\cC = \TwoVec_G^\omega$ (with anomaly) \cite{Decoppet:2024htz}, where there is again a full classification of condensable algebras. 

We first consider the specific case of no microscopic symmetry, i.e. $G$ trivial and $\cC = \TwoVec$.  Here the SymTFT is the trivial 3+1d topological order, whose condensable algebras are braided fusion categories $\cB$ \cite{Decoppet:2023rlx}. This recovers the classification of mixed topological orders by pre-modular categories \cite{Ellison:2024svg}, and we show that
\be
\label{mTOChannelIntro}
\rho_{\cB_2} \to \rho_{\cB_1} \qquad \Longleftrightarrow \qquad \cB_1 \xrightarrow{\ \text{braided}\ } \cB_2 \,,
\ee
where the arrow on the right is a braided tensor functor. This holds for any Müger center, which may be non-abelian or contain transparent fermions. In particular, every mixed topological order $\cB$ is obtained by decohering $\cZ(\cB)$. The core of $\cB$ is a complete invariant of two-way connectivity, and we work out the channel graphs of examples including Kitaev's sixteenfold way \cite{Kitaev:2005hzj, Zhang:2026utx} and the decohered double Ising order. On the gapless side, the topological skeleton of a gapless phase without microscopic symmetry is a pre-modular category, its emergent 1-form symmetry. If it is not of the form $\Rep(G)$, the phase cannot be deformed to the trivially gapped phase, as for Kitaev's gapless spin liquid \cite{Kitaev:2005hzj} with skeleton $\sVec$.

\paragraf{Mixed Topological Orders in Higher Dimensions.}
{Our proposal also yields classification of mixed topological orders in higher dimensions. In 3+1d, these correspond to condensable algebras in $3\vc$, which  are braided fusion 2-categories. This agrees with the proposal in \cite{Kobayashi:2026lgd} that mixed topological orders in 3+1d are classified by braided fusion 2-categories \cite{Decoppet:2025eic}. In general, we expect mixed topological orders in $d$ spacetime dimension to be classified by braided fusion $(d-2)$-categories, although such notions have not been fully developed for $d>4$.
}

\paragraf{Mixed Symmetry-Enriched Topological Orders in 2+1d.} 
Our general framework enables us to generalize from 2+1d mixed TO to mixed Symmetry-Enriched Topological Orders (SETs). 
For a finite non-anomalous group symmetry $\cC = \TwoVec_G$, the  classification of condensable algebras is known and takes the following form \cite{Decoppet:2024htz, Bhardwaj:2024qiv, Bullimore:2024khm, Bhardwaj:2025jtf, Wen:2025thg}
\be
\label{SETIntro}
A(H, N, \cB) \,,\qquad N \trianglelefteq H \le G \,,
\ee
and $\cB$ an $H$-crossed braided fusion category supported on $N$, whose trivially graded component $\cB_1$ is the underlying mixed topological order. For $N = H$ and $\cB_1$ modular this reduces to the classification of pure $H$-symmetry-enriched topological orders \cite{Barkeshli:2014cna}. After gauging $G$, a phase is equivalently a mixed topological order $\cD$ with a braided tensor functor $\Rep(G)\to\cD$, 
and channels are braided tensor functors compatible with it. We describe symmetry fractionalization in mixed states and determine the channel graph of all mixed phases with unbroken weak $\Z_2$ symmetry whose underlying mixed topological order is trivial, the toric code, or a decohered toric code. 
The enrichment choices of the $f$-decohered toric code by an unbroken strong symmetry $G$ are classified by the extended supercohomology $\mathrm{SH}^3(G)$ 
\cite{Decoppet:2024moc}, with $\mathrm{SH}^3(\Z_2) = \Z_8$. We also construct intrinsically mixed symmetry-enriched phases, with group symmetries and with the non-invertible symmetry $\TwoRep(\mathbb{G})$, where $\mathbb{G}$ is a non-abelian finite 2-group. These have been studied from a gapless perspective in \cite{Bhardwaj:2025jtf}, where they correspond to phase transitions between mixed phases, with partial SSB phases, where the ground states have different TOs (trivial and non-trivial).

\paragraf{Weakly Symmetric Channels.} For channels that are strongly symmetric under a normal subgroup $S\trianglelefteq G$ and weakly symmetric under $G$, we show that the channel graph is isomorphic to the full subgraph of the strongly symmetric one on the phases with $N \le S$, via stacking with an idempotent of the commutative monoid of condensable algebras. For instance, mixed $G$-symmetry-enriched topological orders in 2+1d up to weakly symmetric locally reversible channels are classified by braided fusion categories with a braided $G$-action, and the SPT data in $H^3(G, U(1))$ is lost.

\paragraf{Plan of the Paper.} 
This paper is organized as follows. In \Cref{sec:SymMixed} we review strong and weak symmetries of channels and mixed states and the proposed equivalence relations on mixed states, leading to the channel graph. In \Cref{sec:SymTFT-mixed} we formulate the mixed club sandwich, establish the correspondence with gapless phases, and derive the channel graph, the unbroken symmetries and the purification. In \Cref{sec:2d} we prove the equivalence of the SymTFT for Choi states and the SymTaco in 1+1d and define intrinsically mixed phases. \Cref{sec_mTO,sec:TwoVecG} treat mixed topological orders and mixed symmetry-enriched topological orders in 2+1d, with the $\Z_2$-enriched phases in \Cref{sec:Z2SET}. \Cref{sec_wk_channel} gives the classification under weakly symmetric channels. The appendices contain: the anyon-chain realization of the maximally decohered boundary \Cref{app_anyon_chain}, a comparison with the notions of topological skeleton used in the literature \Cref{app: skeleton}, the relation between the Lagrangian algebras for the purification and the mathematical full center of a condensable algebra \Cref{app:fullcenter}, and a general characterization of two-way connectivity for mixed phases \Cref{app:TwoWay}.

\paragraf{General Conventions.}
Throughout, we consider mixed states with finite Markov length and finite correlation length, which we regard as the mixed state counterpart of gapped phases. These conditions imply that the purification of the mixed state is short-range correlated \cite{Li:2026qhc}.

\section{Symmetries of Mixed Phases}
\label{sec:SymMixed}

\subsection{Symmetries of Quantum Channels}

We review how local quantum channels relate density matrices in the context of mixed-state phases.
A \textbf{quantum channel} is a completely positive, trace-preserving (CPTP) map between operators $\cE:\cc{O}\mapsto\cE[\cc{O}]$. It can be realized by coupling the system to a bath in a reference state, applying a joint unitary, and tracing out the bath:
\be\label{eq:quantum_channel_Stinespring_comb}
    \cE[\cc{O}] = \Tr_e\big( \cU\, (\cc{O} \otimes |0\rangle\langle 0|_e)\, \cU^\dagger \big)\,,
\ee
Here $|0\rangle_e$ is the bath reference state and $\Tr_e$ traces out the bath. Expanding in a basis of states of the bath
gives the Kraus decomposition of the quantum channel acting on any local operator $\cc{O}\in\End(\cH)$,
\be \label{eq:quantum_channel_Kraus_comb}
    \cE[\cc{O}]=\sum_a K_a \cc{O} K_a^\dagger\,,\quad \sum_a K_a^\dagger K_a=\mathbbm{1}\,,
\ee
where $K_a$ are called the Kraus operators of the quantum channel and the second equation ensures that traces are preserved. 

\paragraf{Strongly and Weakly Symmetric Quantum Channels.} Let $G$ be a finite group represented on the system by $U_g$. Strong and weak symmetry impose different conditions on a channel \cite{Ma:2023rji,Lessa:2024gcw}.

The channel is \textbf{strongly $G$-symmetric} if it has a Kraus representation in which every $K_a$ commutes with every $U_g$ \cite{Ma:2023rji,Lessa:2024gcw}:
\be \label{eq:Kraus_comm_g_comb}
    U_g K_a = K_a U_g\,.
\ee
In the system and bath realization of \Cref{eq:quantum_channel_Stinespring_comb}, this condition  is equivalent to the condition that the system-bath coupling can be described by a unitary $\cU$ that conserves the system's charge %(not just the \textbf{total} charge of system and bath) 
under the symmetry $U_g$:
\be
    [\,\cU, U_g\otimes\mathbbm{1}_e] = 0\,.
\ee
It follows that $U_g$ can pass through either side of the channel:
\be
    U_g \cE[\cO]=\cE[U_g\cO]\,,\quad \cc{E}[\cc{O}] U_g=\cc{E}[\cc{O}U_g]\,.
\ee
The Kraus condition also gives $U_gK_aU_g^\dagger=K_a$. Therefore, states supported in a definite one-dimensional $G$-charge sector remain in that sector under a strongly symmetric channel.

A channel is \textbf{weakly $G$-symmetric} when it is covariant under conjugation by $G$ \cite{Ma:2023rji,Lessa:2024gcw}:
\be\label{eq_G_wk_channel}
    \cE[U_g \cO U_g^\dagger] = U_g \cE[\cO]U_g^\dagger \,.
\ee
One can show that weak symmetry is equivalent to the statement that one may choose a representation $V_g$ acting on the bath degrees of freedom with $V_g|0\rangle_e=|0\rangle_e$ and
\be\label{BubbleBath}
    [\,\cU, U_g\otimes V_g] = 0 \,.
\ee
In other words, the physical interpretation of a weakly symmetric channel is that the system and bath can exchange charge, but the \textbf{total} charge of the system and bath is conserved. For this interpretation, it is also necessary that the initial state of the bath is symmetric.

\begin{example} For $G=\Z_2$, on a chain of qubits, we denote the symmetry generator by $U=\prod_{k=1}^LX_k$. The channel with Kraus operator $K=Z_iZ_j$, for $i\neq j$, is strongly symmetric, while the channel with $K=Z_i$ is weakly symmetric. 
%Conjugation by $Z_i$ is nevertheless weakly symmetric because the sign cancels between $Z_i$ and $Z_i^\dagger$: it is a weakly but not strongly symmetric channel, known as the local dephasing map $\cE_i[O]=(O+Z_iOZ_i)/2$.   
\end{example}

\paragraf{Non-Invertible Symmetries.} We now extend the above conditions to non-invertible symmetries. Let $\cS$ be a fusion category symmetry, and write $D_s$ for the symmetry operator associated with the object $s\in \cS$. The symmetry operators induce an action on operators by unital completely positive maps (UCPs), which we denote by $D_s[\cc{O}]$ (see \cite{Inamura:2026hif} for a definition in the context of matrix product operators). 
For invertible symmetry, the UCP map is simply conjugation by symmetry operator: $U_g[\cc{O}]=U_g \cc{O} U_g^\dagger$, but for non-invertible symmetry this is not the case. Extending the group condition above, we call a channel \textbf{strongly $\cS$-symmetric} when its Kraus operators commute with all $D_s$:
\be \label{eq:Kraus_comm_s_comb}
    D_sK_a = K_a D_s \,,
\ee
for every $s$ and $a$ {(or equivalently, $D_s[K_a] = K_a$)}. Similar to invertible symmetries, this condition is equivalent to the condition that the system-bath coupling unitary $\cc{U}$ is symmetric under the symmetry action on the system: 
\begin{equation}
    [~\cU, D_s\otimes \mathds{1}_e]=0\,.
\end{equation}

\paragraf{Discussion of weakly-symmetric non-invertible symmetries.} 
One  could also define a {weakly $\cS$-symmetric} channel to be one that intertwines the action of $D_s$ on local operators:
\be 
\cc{E}[D_s[\cc{O}]]=D_s[\cc{E}[\cc{O}]],\quad \forall s\in \cc{S}\,.
\ee 
This agrees with definition \Cref{eq_G_wk_channel} for invertible symmetries. However {the physical interpretation is less clear; in particular, the} interpretation that the system and bath coupling preserves the total charge ceases to apply for non-invertible symmetries. This is because such an interpretation relies on extending the symmetry action to the system-bath in a diagonal way, as in \Cref{BubbleBath}, which  for non-invertible symmetries fails to close under fusion.  In any case, in this paper we will not consider weakly symmetric channels for non-invertible symmetries.

\subsection{Symmetries of Mixed States}

For a mixed state, invariance under conjugation does not require a definite global charge. This leads to distinct strong and weak symmetry conditions \cite{Ma:2023rji,Ellison:2024svg,Schafer-Nameki:2025fiy}. A finite-volume density matrix $\rho$ is \textbf{strongly $G$-symmetric} when all its states carry the same one-dimensional representation of $G$:
\be\label{eq:strong_symmetry_state_comb}
    U_g\rho=e^{i\theta_{g}}\rho\,,\qquad \rho U_g^\dagger=e^{-i\theta_{g}}\rho \,,
\ee
Here $e^{i\theta_g}$ is a 1d representation of $G$. The state is \textbf{weakly $G$-symmetric} when it is invariant under conjugation:
\be
    U_g\rho U_g^\dagger = \rho\,.
\ee
Since $U_g$ is unitary, the weak condition is equivalent to $[U_g,\rho]=0$. A weakly symmetric density matrix generally contains states in different charge sectors. 
Strong symmetry implies weak symmetry, and the two conditions agree for a pure density matrix.

The strong and weak symmetry actions can also be described in terms of the \textbf{canonical purification} $|\sqrt{\rho}\RR \in \cH\otimes\cH^*$, obtained by vectorizing $\sqrt\rho$ \cite{Ma:2024kma,Weinstein:2024fug}. The doubled space carries $G_L\times G_R$, acting as $U_{g_L}\otimes\overline{U_{g_R}}$. Strong symmetry fixes a charge for each factor separately, while weak symmetry requires invariance under the diagonal subgroup $G_{\rm diag}$. Tracing out the second factor of the doubled Hilbert space recovers $\rho$. 
%The state $|\rho\RR$ used in the R\'enyi-2 correlator has norm $\sqrt{\Tr(\rho^2)}$, which depends on the purity of the finite-volume state \cite{Weinstein:2024fug}.

For a non-invertible symmetry $\cS$, the finite-volume strong symmetry condition similarly fixes the left and right actions of each $D_s$ \cite{Schafer-Nameki:2025fiy}:
\be
    D_s \rho = \lambda_s \rho\,,\qquad \rho D_s^\dagger=\ol{\lambda}_s\rho\,,
\ee
We say the state is weakly symmetric under $\cc{S}$ if it commutes with the symmetry operators: 
\begin{equation}
    D_s \rho=\rho D_s,\quad \forall s\in \cS.\label{eq_state_wk}
\end{equation}
 We note that an alternative definition of weak symmetry is that the mixed state is invariant under conjugation action: $D_s\rho D_s^\dagger=\rho$ \cite{Schafer-Nameki:2025fiy}. For non-invertible symmetries these are genuinely different conditions. In particular, under the invariance under conjugation condition the maximally mixed state can not be weakly symmetric under a non-invertible symmetry. For the purpose of this work, we will only consider the above definition \Cref{eq_state_wk}. In particular, we will always view the maximally mixed state as weakly symmetric with respect to any invertible or non-invertible symmetry. Our proposed classification of mixed phases is compatible with this definition. 
 
\subsection{Local Quantum Channels}
\label{sec:LQC}

So far we have given the definitions of channels that are relevant to few-body quantum systems. However, in this paper we intend to study mixed-state phases of matter in many-body systems. For this purpose, the concept of {\bf locality} will play an essential role. Moreover, as we do not want our definition of phases of matter to be tied to a particular local site structure, we need to allow adding and removing local ancillas.

First, we introduce the concept of a {\bf finite-depth channel circuit}. The composition 
\be\label{eq:channel_circuit_comb}
    \cC=\cC_T\cdots\cC_2\,\cC_1\,,\qquad \cC_t=\prod_x\cE_{t,x}\,,
\ee
is a finite-depth channel circuit if each layer $\cC_t$ consists of non-overlapping channel gates $\cE_{t,x}$ of bounded range and the depth $T$ is bounded independently of the system size $L$ \cite{Sang:2025ssd}. A quantum channel that can be represented by a finite-depth channel circuit is referred to as a {\bf local quantum channel}.\footnote{We remark that in general, as in the definition of gapped zero-temperature phases of matter, it would be preferable to adopt a more relaxed notion of ``quasi-locality'', in which either the gates are allowed to have exponentially decaying tails in space, or else we consider a sequence of approximations via finite-depth channel circuits with depths scaling poly-logarithmically in the system size. As we are not attempting to give mathematically rigorous proofs in this paper, we will not give a precise definition of quasi-locality.}

Moreover, we define a {\bf weakly (strongly) symmetric local channel} to be one in which all the gates can be chosen to be weakly (strongly) symmetric.

Next we can define {\bf ancilla equivalence}. 
We say that two states on different spin systems are ancilla equivalent if they differ in the following way. First, we bring in  additional spin degrees of freedom, transforming under on-site representations of the symmetry group $G$ (in the invertible case; in the non-invertible case this is not well-defined so we just demand that the additional degrees of freedom transform trivially under the symmetry). Second, we require that the state of the ancillas must be a product state between the ancillas and with the remaining degrees of freedom. Finally, in a setting where we are restricting ourselves to considering strongly/weakly symmetric channels, we require that the state of the ancillas be correspondingly strongly/weakly symmetric.

Note the above definition of local quantum channel might seem a bit difficult to interpret physically. A more physical condition would be to require that the channel can be obtained in the system-bath representation by coupling the system via a finite-depth unitary circuit to a bath that can itself be represented by a spin system, and is initially in a product state. However, observe that this is actually equivalent to the above definition of a local quantum channel via finite-depth channels, up to ancilla equivalence.

Finally, we note that requiring the bath to be a spin system, and initially in a product state, may itself be a somewhat unphysical limitation, since baths that one encounters in the real world are unlikely to have these properties. However, to our knowledge a more general definition of local quantum channel has not been given in the literature. Therefore, we will content ourselves with the above definition in this paper.

\subsection{Strong and Weak Symmetries in the Thermodynamic Limit}\label{sec_SWSSB}
\label{sec:SymProps}

In quantum many-body systems, with locality built in, the concept of strong and weak symmetries of \textbf{states} also take on new dimensions, leading to the concept of ``strong-to-weak symmetry breaking'' (SWSSB)~\cite{Lessa:2024gcw, Wang:2026ndj}. 

\paragraf{SWSSB.}
The basic physics of a SWSSB can be described as follows. 
Consider a system with some group symmetry $G$. Suppose it is initially in a strongly symmetric product state, and act on it with a strongly symmetric channel. 
When the channel is sufficiently close to the identity, the resulting state can be caricatured as a dilute gas of ``charge clusters'' in which some charges have been created locally, and the total charge of each cluster is trivial. In this case, we can say that the charge fluctuations of the state are ``coherent''. 
However, if the channel gets further away from the identity, these clusters can get larger and proliferate, leading to a phase transition into a different mixed state phase in which charge fluctuations become incoherent. The latter phase has been referred to as the SWSSB phase.

\paragraf{SWSSB versus Weak Symmetry.}
An important point, which will play a key role in our treatment of mixed state phases, is that in the quantum many-body setting, the distinction between a state having a strong symmetry that is SWSSB, and one with merely a weak symmetry, is very subtle. 
For example, consider the case of a $\mathbb{Z}_2$ symmetry, acting via $U=\prod_{i=1}^L X_i$ on a chain of $L$ qubits. 
An example of a state that one can obtain in the SWSSB phase is one that is proportional to the projector onto a single charge sector of the entire Hilbert space:
\be
    \rho_{\mathrm{SWSSB}}=\frac{1}{2^{L-1}}\left(\frac{\bbI+U}{2}\right)\,.
\ee
A closely related state is the maximally mixed state,
\be
    \rho_{\mathrm{weak}}=\frac{\bbI}{2^L}\,.
\ee
Because we are restricting to strongly symmetric channels, it is clear that if we start from a strongly symmetric state, we can only reach the first state $\rho_{\mathrm{SWSSB}}$, not the second one $\rho_{\mathrm{weak}}$, since strongly symmetric channels preserve strong symmetries in finite systems, and $\rho_{\mathrm{weak}}$ is not strongly symmetric. Nevertheless, the two states are locally indistinguishable in the sense that they give the same expectation value for \textbf{local} operators (i.e. operators whose support has size at most $rL$, where $L$ is the system size and $r < 1$ is held fixed as the system size is varied). Therefore, one interpretation of SWSSB is that \textbf{locally}, the system no longer remembers that it had strong symmetry~\cite{Divi:2026zrd, Liu:2026lhj, zhang:2026localdiagnosticsstrongtoweakspontaneous}.

For these reasons, in this paper we will treat {\bf weakly symmetric and SWSSB phases of matter as essentially interchangeable}, since the local physics is the same. In particular, in the infinite-volume formulation of mixed states, states are {defined} by the expectation values of local operators, so from this point of view there is no distinction at all between weak symmetry and SWSSB. In this context, the concept of SWSSB ceases to have any meaning, and instead we say that in infinite-volume setting, as opposed to finite systems, strongly symmetric channels can take strongly symmetric states to weakly symmetric states \cite{Liu:2026lhj}.

These considerations also interplay with conventional SSB, as the following example demonstrates. Consider the strongly symmetric GHZ projector,
\be\ba
    \rho_{\mathrm{SSB}}&=|\mathrm{GHZ}_+\rangle\langle\mathrm{GHZ}_+|\,, \cr
    |\mathrm{GHZ}_+\rangle&=\frac{|\uparrow\cdots\uparrow\rangle+|\downarrow\cdots\downarrow\rangle}{\sqrt2}\,,
\ea\ee
whose weakly symmetric counterpart is the mixed state
\be \label{eq:Z2-WSSB_comb}
    \rho_{\mathrm{WSSB}}=\frac{|\uparrow\cdots\uparrow\rangle\langle\uparrow\cdots\uparrow|+|\downarrow\cdots\downarrow\rangle\langle\downarrow\cdots\downarrow|}{2}\,.
\ee
These states also agree on every local region,  $(\rho_{\mathrm{SSB}})_A=(\rho_{\mathrm{WSSB}})_A$, since their difference consists of off-diagonal terms between the two product configurations \cite{Lessa:2024gcw}. Local $Z$ dephasing maps the first to the second. Both have $\langle \sigma_i^z \sigma_j^z \rangle =1$ at any separation and hence spontaneously break $\Z_2$ symmetry. At finite size, the GHZ projector has definite charge $U\rho_{\mathrm{SSB}}=\rho_{\mathrm{SSB}}$, whereas \Cref{eq:Z2-WSSB_comb} does not. This example demonstrates that strong-to-nothing SSB and weak-to-nothing SSB are locally indistinguishable and can be viewed as interchangeable for the purposes of this paper.

\paragraf{General Classification of Symmetry/SSB}. Given the above considerations, a general classification of symmetry patterns of many-body mixed state phases (for invertible symmetries) is as follows. A special case of this is discussed in \cite{Liu:2026lhj}, here we consider the general group-theoretic setting. 

Let $G$ be the weak symmetry of a state $\rho$. First of all, this can be spontaneously broken to a subgroup $H$ (as measured by the usual off-diagonal long-range order, for instance). Ignoring locally unobservable coherences, this means the state can be written as a sum
\begin{equation}
    \rho = \frac{1}{|\Lambda|} \sum_{\lambda \in \Lambda} \rho_\lambda,
\end{equation}
where $\Lambda = G/H$, and the symmetry permutes the $\rho_\lambda$ states according to 
\be 
\rho_\lambda \xrightarrow{g} \rho_{g\lambda}\,.
\ee 
Each of the states $\rho_\lambda$ should have no long-range order.
Then one can consider a single symmetry-breaking state $\rho_{\lambda_*}$ (which is still $H$-symmetric by definition), and a normal subgroup $N \triangleleft H$ could be a strong symmetry of this state (in the local operator/ infinite-volume sense). One can show that if $g \in G$ is a weak symmetry of a state and $n \in G$ is a strong symmetry, then $gng^{-1}$ is also a strong symmetry, hence why $N$ must be a normal subgroup.

The corresponding symmetry-breaking data can be written as
\be\label{eq:general_symmetry_breaking_pattern}
    N\trianglelefteq H\leq G\,,\qquad N\longrightarrow H\longrightarrow H/N\,.
\ee
Note that when there is SSB and $G$ is non-Abelian, the definitions of $H$ and $N$ depend on an arbitrary choice of SSB state, and hence we must identify $(H,N) \sim (gHg^{-1}, gNg^{-1})$ for any $g \in G$.

As we discussed above, there are two ways to associate a finite-system state to the data $(H,N)$. 
However, all such representations will be locally indistinguishable, and therefore viewed as interchangeable in this paper. Let us nevertheless spell out the two interpretations for clarity.
In the case where {\bf $G$ is the weak symmetry} the data  $H,N$ correspond to the following symmetries of the phase 
\begin{itemize}
\item $H$ is the unbroken weak symmetry
\item $N$ is the strong symmetry 
\end{itemize}
Note that the property of having an $N$ strong symmetry is viewed as an emergent property of the specific phase, not something we impose \emph{a priori}. 
The total unbroken weak symmetry shared by all the vacua is the intersection $\cap_{g}gHg^{-1}$, and the total unbroken strong symmetry shared by all the vacua is $\cap_g gNg^{-1}\lhd \cap_{g}gHg^{-1}$.

In the alternative interpretation, where $G$ is strong these correspond to the following data: 
\begin{itemize}
\item $G$ is the strong symmetry 
\item $H$ is the unbroken weak symmetry  
\item $N$ is the unbroken strong symmetry. 
\end{itemize}

\begin{example}[$G=\Z_2$]
\label{ex:Z2}
For example, consider the case of $G = \mathbb{Z}_2$. Then we have the following phases:
\begin{itemize}
    \item $(H,N)=(\Z_2,\Z_2)$ gives in the strong $\Z_2$ setup the strongly symmetric trivial phase, realized by the product state $\rho_{\mathrm{ST}}=|+\rangle\langle+|^{\otimes L}$, where $X|+\rangle=|+\rangle$. For the weak symmetry interpretation, there is an emergent strong symmetry $N=\Z_2$, which is unbroken in this phase. 
    \item $(H,N)=(\Z_2,1)$ gives $\rho_{\mathrm{SWSSB}}$ when global strong symmetry is imposed, and in the alternative picture,  $\rho_{\mathrm{weak}}$ when only weak symmetry is imposed. 
    \item $(H,N)=(1,1)$ gives the strong to nothing SSB phase $\rho_{\mathrm{SSB}}$ when strong symmetry is imposed,  and weak to nothing SSB $\rho_{\mathrm{WSSB}}$, otherwise.
\end{itemize}
For each pair above, a global operator distinguishes the finite-size charge sectors, while local observables agree \cite{Liu:2026lhj,Divi:2026zrd, zhang:2026localdiagnosticsstrongtoweakspontaneous}. 
\end{example}

We emphasize that, despite all the above discussions, it is still important, and physically meaningful, to specify whether the \textbf{channels} that we admit are required to be strongly or weakly symmetric. For example, a weakly symmetric local channel can easily send a state in the SWSSB/weakly symmetric phase back to a state in the strongly symmetric phase (e.g. just measure the charge at each site and then apply an outcome dependent unitary to get rid of the measured charges), while for a strongly symmetric local channel this can be shown to be impossible.
  
\subsection{What is a Mixed State Topological Phase, anyway?}\label{sec_what_is_mixed_phase}

% \dominic{I would state local reversibility as the basic definition. While finite Markov length implies local reversibility, the converse may not hold.}

Given a symmetry $\cS$, we consider quantum channel circuits acting on mixed states in which all channels are strongly $\cS$-symmetric as in \Cref{eq:Kraus_comm_s_comb} \cite{deGroot:2021vdi,Ma:2023rji,Lessa:2024gcw}. 
So far we have not yet given a precise definition of when two mixed states are ``in the same phase''. The reason for this reticence is that it is in fact a surprisingly subtle issue. 
In the literature several proposals for equivalence relations on mixed states have been put forward, which we now review, and summarize their shortcomings. 
In this paper we will not put forward a microscopic definition, but propose a classification of mixed state phases, which is facilitated by the SymTFT.

\paragraf{Two-way connectivity.}
The first definition that was widely considered said that two states $\rho_1$ and $\rho_2$ are viewed as ``in the same phase'' if there are local channels  $\mathcal{E}_1$, and $\mathcal{E}_2$ (see \Cref{sec:LQC} for a definition), such that 
\be 
\cE_1 (\rho_1) = \rho_2, \qquad \cE_2(\rho_2)=\rho_1 \,.
\ee 
This defines an equivalence relation on mixed states of a quantum many-body system, which we will refer to as \textbf{two-way connectivity}~\cite{Coser:2019ecy, sang:2023mixedstatequantumphasesrenormalization}.

The problem that quickly became apparent with this definition is that it leads one to identify states with clearly different topological properties as being ``in the same phase''. For example, the $e$-decohered toric code (which can also be viewed as a ``classical loop gas'') is identified with the trivial phase, despite the fact that on non-trivial manifolds such as torus, it encodes several bits of topologically protected classical information.

\paragraf{Local Reversibility.} 
Another definition that was proposed to address this was based on the concept of ``local reversibility'' of a path 
respect to the state on which it acts.
A strongly $\cS$-symmetric circuit \Cref{eq:channel_circuit_comb} is locally reversible on $\rho_1$ if every gate $\cE_{t,x}$ is reversible with respect to the state on which it acts \cite{Sang:2025ssd, Yi:2025nit}.

Note that local reversibility implies the coarser two-way connectivity  \cite{Hastings:2011iig,Coser:2019ecy,Ma:2023rji}, which only requires strongly $\cS$-symmetric channels $\cE$ and $\cR$ with $\cE[\rho_1]=\rho_2$ and $\cR[\rho_2]=\rho_1$, without requiring local reversibility. E.g. the $e$-decohered toric code in 2+1d, also known as the classical loop gas, is a classical topological memory that is two-way connected to the trivial state, but not by any locally reversible channel circuit \cite{Sang:2025ssd}: according to the locally reversible equivalence relation, they are then in distinct phases.

We note that a sufficient condition for local reversibility of a path described by a continuous evolution via a local Lindbladian is that  the Markov length, defined in terms of the conditional mutual information (CMI), remains finite~\cite{Sang:2024vkl}. 
However, it appears that the finite Markov length condition may be \textbf{too} strong, since this condition is not generally stable even to infinitesimal Lindbladian evolutions~\cite{Newsom:2026kvj, Negari:2026vri}. Thus, local reversability could still be a good notion, but this remains to be shown.

\paragraf{Our Proposal.}
For all these reasons, in this paper we will remain somewhat agnostic about precisely how one should define mixed state topological phase. 
Instead, we will argue that there is a natural proposal for the classification of mixed state topological phases based on the SymTFT and condensable algebras,  with many physical interpretations of the classification data. 
Moreover, it has the property that it can encode two-way connectivity as a coarser equivalence relation on the phases, as well as the existence of one-way local quantum channels between phases. 
Therefore, reproducing our proposed classification can be viewed as a criterion by which a good definition of mixed state phase should eventually be judged.

\paragraf{Channel Pre-Order of Mixed Phases.}
Once one has defined mixed state phases of matter, one can also ask whether a mixed state phase $A$ can be reached from a mixed phase $B$ by a local channel (without imposing any reversibility condition). Assuming that we have defined mixed state phase in such a way that all states within the phase are two-way connected by local channels, this is a property purely of the phase, rather than the individual states within the phase. We will write 
\be 
A \preceq B
\ee 
if $B$ can be reached from $A$ by a local quantum channel. This defines a {\bf pre-order} on the set of mixed phases, since $A \preceq A$ and $A \preceq B \preceq C$ implies $A \preceq C$. 
Importantly, it is \textbf{not} a partial order in general, since $A \preceq B$ and $B \preceq A$ means that $A$ and $B$ are two-way connected, which does not necessarily imply that $A$ and $B$ are the same phase. We view specifying the pre-order as an important part of classifying the mixed state phases.

\paragraf{Channel Graph of Mixed Phases.}
We will often specify the pre-order graphically by constructing a directed graph whose nodes are in one-to-one correspondence with the mixed state phases under consideration, and such that $A \preceq B$ if and only if there is a directed path in the graph between the corresponding nodes. In other words, $A \preceq B$ if and only if there is a sequence $A = A_1 \rightarrow A_2 \rightarrow \cdots \rightarrow A_n = B$ of arrows (directed edges) in the graph. We will refer to this as the \textbf{channel graph}. %\dominic{Would ``reachability graph'' be better?} 
Note that strictly speaking, this graph is not uniquely determined, since different directed graphs can encode the same pre-order, corresponding to different choices of which arrows to draw explicitly, and which ones are left implicit as compositions of drawn arrows. Nevertheless, in an abuse of terminology we will generally refer to  ``the'' channel graph.

\begin{example}[Decohered toric code]\label{ex:decohered_toric_code_introduction}
Consider the toric code in (2+1)d. Dephasing every edge in the $Z$-basis produces the $e$-decohered toric code, which is two-way connected to the trivial state. Dephasing instead with an $f$-string as Kraus operator proliferates the fermion and produces the $f$-decohered toric code, an \textbf{intrinsically mixed topological order} that cannot be prepared from the trivial state~\cite{Wang:2023uoj}. The resulting channel graph is
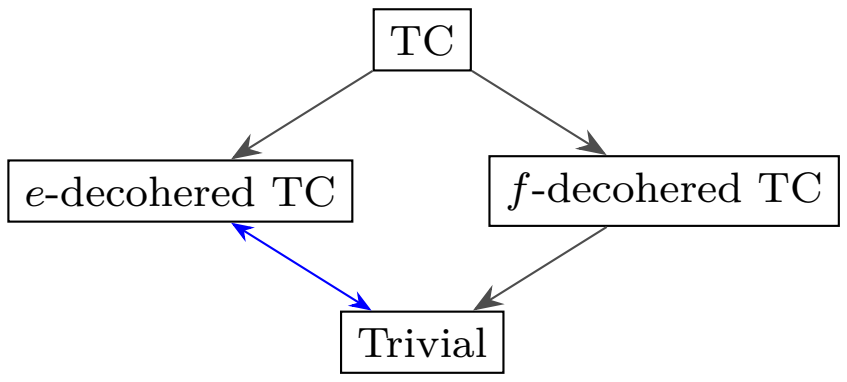
\begin{equation}\label{eq:ChannelGraphTC}
\begin{tikzpicture}[
  every node/.style={font=\small},
  sbox/.style={draw,rounded corners=0pt,inner sep=3pt,fill=white,font=\footnotesize},
  sedge/.style={-{Stealth[length=2mm]},thin,black!70},
  rev/.style={{Stealth[length=1.5mm]}-{Stealth[length=1.5mm]},thin,blue},
  x=1cm,y=1cm]
\node[sbox] (TC)   at (2,2) {TC};
\node[sbox] (TCem) at (0.4,1) {$e$-decohered TC};
\node[sbox] (TCf)  at (3.6,1) {$f$-decohered TC};
\node[sbox] (one)  at (2,0)   {Trivial};
\draw[sedge] (TC)--(TCem); \draw[sedge] (TC)--(TCf);
\draw[sedge] (TCf)--(one);
\draw[rev]   (TCem)--(one);
\end{tikzpicture}
\end{equation}
where the blue double arrow denotes two-way connectivity. We will revisit this example within our formalism in \Cref{ex:dTC}.
\end{example}

\section{SymTFT Formulation of Mixed Phases}
\label{sec:SymTFT-mixed}

The SymTFT is a very versatile and useful tool to classify phases in the presence of symmetries $\cC$, in particular categorical or non-invertible symmetries. In particular this has been carried out for pure phases in various dimensions. The main utility is that it is fairly easy to set up and it provides a comprehensive exploration of all gapped phases. Furthermore it constrains gapless phases.

We will propose a characterization of $\cC$-symmetric mixed phases, in any dimension, in terms of condensable algebras in the Drinfeld center of $\cC$. These in turn have a connection with gapless phases with $\cC$ symmetry.

For mixed phases there are two approaches for utilizing the SymTFT to classify gapped phases: the first is to consider a mixed phase SymTFT, using the doubled Choi state description. In this case, the description becomes a pure state classification, subject to constraints that ensure that the operator represented by the doubled vector is positive semi-definite. In this picture the mixed phases are classified by so-called mixed phase Lagrangian (i.e. maximal) algebras of the doubled SymTFT.  
The other is to use the SymTaco, where one remains within one copy of the SymTFT, and mixed phases are classified by condensable, not necessarily maximal, algebras.

\subsection{Proposal: Mixed Phases from Algebras} 
\label{sec:Proposal}

We will start with presenting the general conjecture, that connects mixed phases with symmetries $\cC$ to condensable algebras of its SymTFT $\cZ (\cC)$. This initial formulation will then be substantiated in the following subsections, making some of the inputs precise. 

\paragraf{Setup.} 
Let $\cC$ be a fusion $d$-category symmetry and $\fZ (\cC)$ its $d+2$ dimensional SymTFT with Drinfeld center $\cZ (\cC)$. Consider the canonical gapped boundary condition $\cL_{\cC}$ which realizes $\cC$. Let $\cA$ be a condensable algebra 
%(i.e. \'etale algebra)
of $\cZ (\cC)$\footnote{A condensable algebra is a connected, separable, commutative algebra. See \cite{Kong:2024ykr} for a full definition. This is called a $E_2$-condensable algebra in \cite{Kong:2024ykr}.}. 
Condensing the topological defects, or equivalently taking local modules, results in a reduced topological order $\cZ (\cC)/\cA$. The setup is then a SymTFT club sandwich:
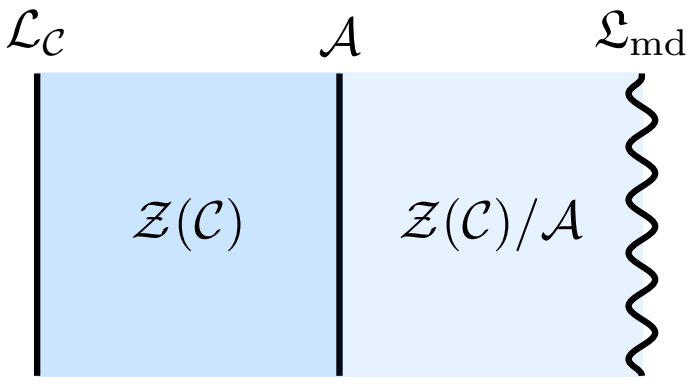
\be\label{MixedClubQuiche}
\begin{split}
\begin{tikzpicture}
\begin{scope}[shift={(0,0)}]
\draw [SymTFTColores, fill= SymTFTColores, opacity = 0.2] 
(0,0) -- (0,2) -- (2,2) -- (2,0) -- (0,0) ; 
\draw [very thick] (0,0) -- (0,2) ;
\draw [very thick] (2,0) -- (2,2) ;
\node at  (1,1)  {$\cZ(\cC)$} ;
\node[above] at (0,2) {$\cL_{\cC}$}; 
\node[above] at (2,2) {$\cA$}; 
\end{scope}
\begin{scope}[shift={(2,0)}]
\draw [SymTFTColores, fill= SymTFTColores, opacity = 0.1] 
(0,0) -- (0,2) -- (2,2) -- (2,0) -- (0,0) ; 
\draw [very thick, snake it]  (2,0) -- (2,2) ;
\node at  (1,1)  {$\cZ(\cC)/\cA$} ;
\node[above] at (2,2) {$\fL_{\text{md}}$}; 
\end{scope}
\end{tikzpicture}
\end{split}
\ee 
On the far right boundary we would normally put a physical boundary condition. The key difference here is that we will put 
\be 
\fL_{\text{md}} = \text{maximally decohered boundary condition}\,.
\ee
In the continuum, one can think of the maximally decohered boundary as the one where all boundary topological defects have incoherently proliferated. 
This can be realized on the lattice in terms of a maximally mixed boundary state. We will make this precise in \Cref{sec_mixed_boundary}. 
We will refer to this configuration in \Cref{MixedClubQuiche} as the {\bf mixed club sandwich}.

Collapsing the $\cZ(\cC)/\cA$ interval results in a mixed boundary condition for $\cZ(\cC)$ 
\be
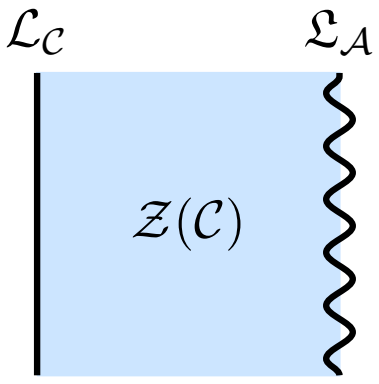
\label{MixedSando}
\begin{split}
\begin{tikzpicture}
\begin{scope}[shift={(0,0)}]
\draw [SymTFTColores, fill= SymTFTColores, opacity = 0.2] 
(0,0) -- (0,2) -- (2,2) -- (2,0) -- (0,0) ; 
\draw [very thick] (0,0) -- (0,2) ;
\draw [very thick, snake it] (2,0) -- (2,2) ;
\node at  (1,1)  {$\cZ(\cC)$} ;
\node[above] at (0,2) {$\cL_{\cC}$}; 
\node[above] at (2,2) {$\fL_{\cA}$}; 
\end{scope}
\end{tikzpicture}
\end{split}
\ee 
The mixed boundary condition is 
\be
\fL_{\cA} = \cA \boxtimes_{\cZ(\cC)/\cA} \fL_{\text{md}}  \,.
\ee
The interval compactification is then a $d+1$ dimensional mixed phase, labeled by the symmetry and the algebra $\cA$. Our conjecture is that this setup classifies all $\cC$-symmetric mixed phases. 

Before we state the proposal, we need to discuss the precise symmetry structure. As discussed in section \ref{sec_SWSSB}, there are two interpretations for each mixed club sandwich when considered in a finite-size system, in terms of either a strong or a weak symmetry: 
\begin{enumerate}
\item Strong symmetry interpretation: here $\cC$ is the strong symmetry of the mixed phase, and each mixed club sandwich characterizes a strong symmetry breaking or SPT pattern, including SWSSB, and mixed SPTs. 
\item Weak symmetry interpretation: in this case $\cC$ is the weak symmetry and the mixed club sandwich describes weakly-symmetric phases. These can in particular also have strong symmetries, that can be viewed as an emergent property of the specific phase.
\end{enumerate}
In the infinite system these two notions become indistinguishable, and we will focus throughout the paper on the weak symmetry perspective. 

We will refer to these phases as $\cC$-symmetric (and in specific applications make it clear which interpretation we are taking).  

\paragraf{Proposal.}
%Our conjecture is that 
Mixed $\cC$-symmetric phases are classified by condensable algebras $\cA$ in $\cZ(\cC)$. The correspondence is made through the  mixed club sandwich. 

Concretely for the strong symmetry interpretation this means: mixed $\cC$-strong symmetric phases are in 1-1 correspondence with condensable algebras. We will substantiate this by connecting the mixed club sandwich to constructions of strong $\cC$-symmetric phases from a Choi state SymTFT \cite{Schafer-Nameki:2025fiy} and the SymTaco \cite{Qi:2025tal} description in 1+1d.

\paragraf{Lattice Realization.} Every mixed phase in our classification admits a lattice model realization. Although we do not provide the lattice model explicitly in this work, we briefly outline the construction here. The idea is to realize the mixed club sandwich \Cref{MixedClubQuiche} as a lattice model piece by piece. Firstly the SymTFT $\cZ(\C)$, being a topological order admitting a gapped boundary, can be realized as a commuting projector model \cite{Gaiotto:2019xmp}. For example, in 2+1d this is the Levin-Wen model; in 3+1d this is the Walker-Wang model. Similarly the reduced topological order $\cZ(\C)/\A$ is another commuting projector model. The condensation interface $\A$ can also be realized in a lattice model: we can view it as a topological boundary of the folded theory $\cZ(\C)\boxtimes \overline{\cZ(\C)/\A}$, then a topological boundary of a Drinfeld center can be realized as a commuting projector model \cite{Kitaev:2005hzj, Gaiotto:2019xmp}. Lastly we need to realize the maximally decohered boundary $\fL_{\mathrm{md}}$ in a lattice model, this will be explained in the next subsection \Cref{sec_mixed_boundary}.

\subsection{Mixed Boundary Conditions of Topological Orders}\label{sec_mixed_boundary}
We now discuss the general structure of mixed boundaries of topological orders, a concept that plays a crucial role in our central proposal.

We introduce the notion of a maximally decohered boundary condition $\fL_{\text{md}}$ for a general non-chiral topological order, which is the fundamental building block for more complex mixed boundary conditions. Physically this is a boundary of a non-chiral topological order~\footnote{Non-chiral here means admitting a gapped boundary.}, where all topological defects are decohered. We first provide an intuitive definition in the continuum, via the picture of a defect ensemble. We then  discuss more concretely how to implement the maximally decohered boundary in lattice models.

\paragraf{The Maximally Decohered Boundary Condition.}
Given a non-chiral topological order $\cZ(\C)$ in general dimensions with a gapped boundary $\C$, by which we mean the topological defects on the boundary form the fusion higher category $\C$, we may consider a state 
\begin{equation}
    |F_\C\>
\end{equation}
 defined as inserting a configuration $F_\C$ of $\C$-defects on top of the vacuum of the $\C$-boundary. Here, a defect configuration $F_\C$ specifies not just the type and geometry of the defects, but also the internal state of the defects if they are non-abelian. 
 We will call the state $|F_\C\>$ defined by a defect configuration a boundary state, and the Hilbert space spanned by all such boundary states the boundary Hilbert space.  

We then define the maximally decohered boundary condition as the following incoherent superposition of defect states 
\begin{equation}\label{eq_defect_ensumble}
    \fL_{\text{md}}:=\frac{1}{\cc{N}}\sum_{F_\C}|F_\C\>\<F_\C|.
\end{equation}
Here $\cc{N}$ is a normalization factor.
Physically this boundary is obtained from starting with a pure state gapped boundary and randomly inserting defects. 

We note that although presented as a continuum construction, the above construction can be easily turned into a lattice model by choosing a UV cut-off at the boundary of $\cZ(\C)$. A UV cut-off will set the minimal distance between two defects to be a non-zero number $l$, and we can view the boundary as a lattice with lattice spacing $l$. For instance, in 1+1d one can show that by choosing a UV cutoff the maximally decohered boundary state above is precisely the maximally mixed state on an anyon chain Hilbert space with a faithful $\C$-action. The details of this lattice construction can be found in \Cref{app_anyon_chain}. Later we will provide a more direct and systematic lattice model construction of the maximally decohered boundary in general dimensions. 

In the above definition of the maximally decohered boundary, we started with the canonical $\C$-boundary of the topological order $\cZ(\C)$. One may wonder whether the resulting mixed state boundary depends on the choice of the initial pure state boundary. In fact we can start with an arbitrary gapped boundary condition of $\cZ(\C)$ with fusion higher category $\C'$ and randomly insert defects valued in $\C'$ on this boundary. We believe the final fully decohered boundary does not depend on the gapped boundary we start with. Let us look at an example.
\begin{example}
    [$e$-decohered toric code] Let us consider the 3+1d toric code, denoted as $\mathrm{TC}_4$. The fundamental topological defects in this theory are the gauge charge $e$ and the flux loop $M$ (we use capital $M$ to distinguish from the particle $m$ in a 2+1d toric code). Consider the sandwich configuration:
       
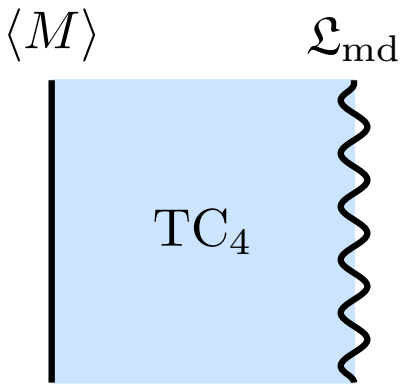
\be\label{MixedSando}
\begin{split}
\begin{tikzpicture}
\begin{scope}[shift={(0,0)}]
\draw [SymTFTColores, fill= SymTFTColores, opacity = 0.2] 
(0,0) -- (0,2) -- (2,2) -- (2,0) -- (0,0) ; 
\draw [very thick] (0,0) -- (0,2) ;
\draw [very thick, snake it] (2,0) -- (2,2) ;
\node at  (1,1)  {$\mathrm{TC}_4$} ;
\node[above] at (0,2) {$\<M\>$}; 
\node[above] at (2,2) {$\fL_{\text{md}}$}; 
\end{scope}
\end{tikzpicture}
\end{split}
\ee 

On the left boundary we choose to condense the flux $M$\footnote{Technically, there are two gapped boundaries that condense the $M$, distinguished by a twist in $H^3(\bZ_2, U(1))=\bZ_2$. Here we consider a trivial twist.},  the $e$ particle stays nontrivial on this boundary and generates a $\bZ_2$ 1-form symmetry. We claim that this sandwich compactifies to the $e$-decohered toric code. We apply the defect ensemble construction above. First let us start with a right $M$-condensed boundary. Then the sandwich compactifies to the 2+1d toric code: 
\be\label{MixedSando}
\begin{split}
\begin{tikzpicture}
\begin{scope}[shift={(0,0)}]
\draw [SymTFTColores, fill= SymTFTColores, opacity = 0.2] 
(0,0) -- (0,2) -- (2,2) -- (2,0) -- (0,0) ; 
\draw [very thick] (0,0) -- (0,2) ;
\draw [very thick] (2,0) -- (2,2) ;
\node at  (1,1)  {$\mathrm{TC}_4$} ;
\node[above] at (0,2) {$\<M\>$}; 
\node[above] at (2,2) {$\<M\>$}; 
\node[below] at (0.5,0.5){$M$};
\draw[very thick, blue!65!black] (0,0.5)--(2,0.5); 
\node[red!65!black] at (1.5,1.5){$\bullet$};
\node[above] at (1.5,1.55){$e$};
\end{scope}
\end{tikzpicture}
\end{split}
\ee 
Here we have shown defects in the sandwich that reduce to the anyons of the 2+1d toric code after compactification. The $e$ particle in the bulk stays nontrivial and reduces to the $e$ particle of the 2+1d toric code, while a string of $M$ ending on both boundaries reduces to an $m$ particle of the 2+1d toric code.  Next we randomly insert defects on the right boundary, which are $e$-particles. Therefore the maximally decohered boundary gives rise to a 2+1d mixed state 
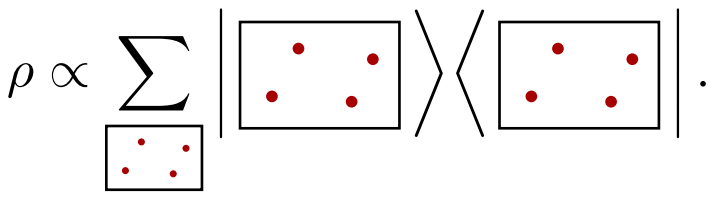
\newcommand{\econfig}[1][1]{%
  \begin{tikzpicture}[
    x=1em, y=1em, scale=#1,
    baseline={([yshift=-0.5ex]current bounding box.center)}
  ]
    \draw[line width=0.5pt] (0,0) rectangle (3,2);
    \foreach \x/\y in {0.6/0.6, 1.1/1.5, 2.1/0.5, 2.5/1.3}
      \fill[red!65!black]  (\x,\y) circle[radius=0.11];
  \end{tikzpicture}%
}

\begin{equation}
    \rho \propto
    \sum_{\econfig[0.6]}
    \left|\,\econfig\,\right\rangle
    \!\left\langle\,\econfig\,\right|.
\end{equation}
Here the rectangle with dots represents the toric code ground state with $e$-particle inserted, and we sum over all such insertions. This is precisely the mixed state of the $e$-decohered toric code. 

To show that the maximally decohered boundary  does not depend on the gapped boundary we start with, let us now consider starting with a right $e$-condensed boundary:
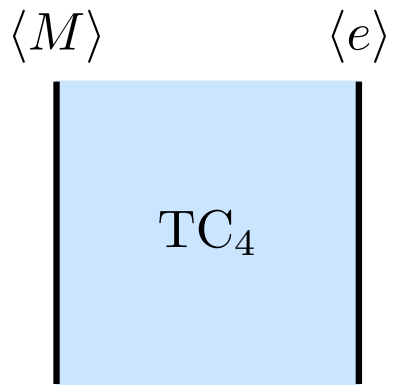
\be\label{MixedSando}
\begin{split}
\begin{tikzpicture}
\begin{scope}[shift={(0,0)}]
\draw [SymTFTColores, fill= SymTFTColores, opacity = 0.2] 
(0,0) -- (0,2) -- (2,2) -- (2,0) -- (0,0) ; 
\draw [very thick] (0,0) -- (0,2) ;
\draw [very thick] (2,0) -- (2,2) ;
\node at  (1,1)  {$\mathrm{TC}_4$} ;
\node[above] at (0,2) {$\<M\>$}; 
\node[above] at (2,2) {$\<e\>$}; 
\end{scope}
\end{tikzpicture}
\end{split}
\ee 
This now compactifies to a trivial 2+1d gapped phase. The topological defects on the right boundary are now loops of $M$. Randomly insert such loops we obtain a mixed state:
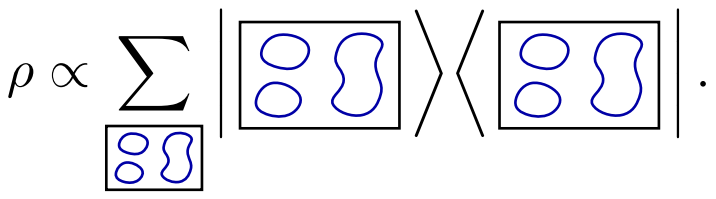
\newcommand{\loopconfig}[1][1]{%
  \begin{tikzpicture}[
    x=1em, y=1em, scale=#1,
    baseline={([yshift=-0.5ex]current bounding box.center)},
    line width=0.5pt
  ]
    \draw (0,0) rectangle (3,2);

    \draw[blue!65!black] plot[smooth cycle,tension=0.8] coordinates {
      (0.3,0.5) (0.6,0.85) (1.1,0.65)
      (1.0,0.3) (0.55,0.25)
    };
    \draw[blue!65!black] plot[smooth cycle, tension=0.8] coordinates {
      (0.4,1.4) (0.7,1.75) (1.25,1.6)
      (1.15,1.2) (0.7,1.15)
    };
    \draw[blue!65!black] plot[smooth cycle, tension=0.8] coordinates {
      (1.75,0.45) (2.3,0.25) (2.65,0.65)
      (2.55,1.2) (2.65,1.65) (2.1,1.75)
      (1.8,1.35) (1.95,0.9)
    };
  \end{tikzpicture}%
}

\begin{equation}
    \rho \propto
    \sum_{\loopconfig[0.6]}
    \left|\,\loopconfig\,\right\rangle
    \!\left\langle\,\loopconfig\,\right|.
\end{equation}
Now each rectangle with loops represents the trivial product state with closed loops inserted.  This is precisely the loop gas description of the $e$-decohered toric code \cite{Sohal:2024qvq}. The two descriptions simply differ by basis change and are the same mixed state.  
\end{example}

\paragraf{Lattice construction.} 
We now discuss how the maximally decohered boundary is realized microscopically. Since the SymTFT is always given by a Drinfeld center $\cZ(\C)$, by~\cite{Gaiotto:2019xmp} we may assume it is realized on a lattice by a commuting projector model $H^{\cZ(\C)}$. For instance, in 2+1d, this is given by the Levin-Wen model \cite{Levin:2004mi}; in 3+1d, this is given by the Walker-Wang model \cite{walker20123+} or more generally the Douglas-Reutter model \cite{DouglasReutter}. First place the lattice model on an open quiche with a gapped boundary: 

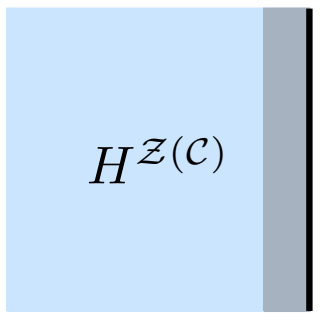
\be\label{LatticeMD}
\begin{split}
\begin{tikzpicture}
\begin{scope}[shift={(0,0)}]
\draw [SymTFTColores, fill= SymTFTColores, opacity = 0.2] 
(0,0) -- (0,2) -- (2,2) -- (2,0) -- (0,0) ; 
\draw [gray, fill= gray, opacity = 0.5] 
(1.7,0) -- (1.7,2) -- (2,2) -- (2,0) -- (1.7,0) ; 
\draw [very thick, ] (2,0) -- (2,2) ;
\node at  (1,1)  {$H^{\cZ(\C)}$} ;
\end{scope}
\end{tikzpicture}
\end{split}
\ee 

Now consider a strip neighborhood of the boundary, indicated by the gray region above. Removing all local projectors supported in this region yields a reduced bulk Hamiltonian $H_{\text{red}}$. The removal of the projectors near the original boundary leaves an extensive set of ground-state degrees of freedom. The idea now is to take the maximally mixed state over these degenerate ground states.

To make the construction precise, consider a sandwich geometry with a gapped boundary (say the canonical $\C$-boundary) on the left:
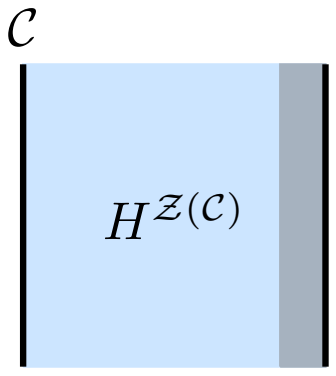
\be\label{LatticeMD}
\begin{split}
\begin{tikzpicture}
\begin{scope}[shift={(0,0)}]
\draw [SymTFTColores, fill= SymTFTColores, opacity = 0.2] 
(0,0) -- (0,2) -- (2,2) -- (2,0) -- (0,0) ; 
\draw [gray, fill= gray, opacity = 0.5] 
(1.7,0) -- (1.7,2) -- (2,2) -- (2,0) -- (1.7,0) ; 
\draw [very thick ] (2,0) -- (2,2) ;
\draw [very thick, ] (0,0) -- (0,2) ;
\node at  (1,1)  {$H^{\cZ(\C)}$} ;
\node [above] at (0,2) {$\C$};
\end{scope}
\end{tikzpicture}
\end{split}
\ee 
The sandwich with projectors in the gray region removed can be regarded as a $(d-1)$ dimensional system $\cc{H}^{d-1}$. The maximally decohered boundary condition $\fL_{\text{md}}$ is the one satisfying the relation: 
\begin{equation}
\C\boxtimes_{\cZ(\C)} \fL_{\text{md}}\simeq \ut_{\cc{H}^{d-1}}
\end{equation}
In other words, it is the one such that the sandwich (with a topological left boundary) always compactifies to the maximally mixed state of the $d-1$ dimensional system. 

%If we generalize the quiche construction and consider the maximally mixed state in this effective $d-1$ dimensional system, we obtain a weakly $\C$-symmetric state $\ut$ (the maximally mixed state in the unconstrained $d-1$ dimensional Hilbert space).

This corresponds to our weak symmetry interpretation of the sandwich construction. 
Alternatively, one can consider the charge-neutral sector $\cc{H}_0^{d-1}\subset \cc{H}^{d-1}$, which satisfies
\begin{equation}
    D_X\propto \ut,\label{eq_symmetric_condition}
\end{equation}
for every symmetry operator $D_X$ on the left topological boundary. Then the   maximally mixed state of the charge-neutral sector, $\ut_0$, will be a strongly $\C$-symmetric mixed state which undergoes $\C$-SWSSB. However, since \Cref{eq_symmetric_condition} is a global condition, the two states $\ut, \ut_0$ are locally indistinguishable and give rise to the same phase in the thermodynamic limit.

\paragraf{Purification.}
Another perspective on the maximally decohered boundary is provided by its canonical purification. We identify $\cc{H}\otimes\overline{\cc{H}}\cong\End(\cc{H})$ via $|\psi\>\otimes|\overline{\phi}\>\mapsto|\psi\>\<\phi|$, so that the canonical purification of $\rho$ is the vector $|\sqrt{\rho}\RR$ corresponding to $\sqrt{\rho}$. An operator $\cc{O}$ on $\cc{H}$ then acts on the physical and on the mirror copy as
\begin{equation}
    \cc{O}_L|X\RR:=|\cc{O}X\RR\,,\qquad \cc{O}_R|X\RR:=|X\cc{O}^\dagger\RR\,,
\end{equation}
i.e.\ $\cc{O}_L=\cc{O}\otimes\ut$ and $\cc{O}_R=\ut\otimes\overline{\cc{O}}$. The maximally mixed state on $\cc{H}^{d-1}$, with $\cc{N}=\dim\cc{H}^{d-1}$, purifies to
\begin{equation}\label{eq_purification_md}
  |\ut\RR=\frac{1}{\sqrt{\cc{N}}}\sum_{F_\C} |F_\C\> \otimes |\overline{F_\C}\>\in \cc{H}^{d-1}\otimes \overline{\cc{H}^{d-1}},
\end{equation}
where we used the basis of defect configurations of \Cref{eq_defect_ensumble}. In other words, each defect configuration of the physical copy is coherently paired with the same configuration of the mirror copy. Up to normalization, $|\ut\RR$ is the unique vector satisfying
\begin{equation}\label{eq_transfer_property}
    \cc{O}_L|\ut\RR=(\cc{O}^\dagger)_R|\ut\RR\,,\qquad \forall\,\cc{O}\in\End(\cc{H}^{d-1})\,,
\end{equation}
since for $|X\RR$ this condition reads $\cc{O}X=X\cc{O}$ for all $\cc{O}$, which forces $X\propto\ut$. Hence any operator, and in particular any process that creates, moves or fuses defects on the right boundary, can be transferred from the physical copy to the mirror copy.

In the SymTFT, folding the sandwich describes the purified state by the doubled bulk $\cZ(\C)\boxtimes\overline{\cZ(\C)}$, with symmetry boundary $\cL_\C\boxtimes\overline{\cL_\C}$ on the left and some gapped boundary on the right. By \Cref{eq_transfer_property}, every topological defect that reaches the right boundary in the $\cZ(\C)$ layer can be continued into the $\overline{\cZ(\C)}$ layer. This is precisely the fold, that is, the gapped boundary of $\cZ(\C)\boxtimes\overline{\cZ(\C)}$ obtained by folding $\cZ(\C)$ along the trivial interface:

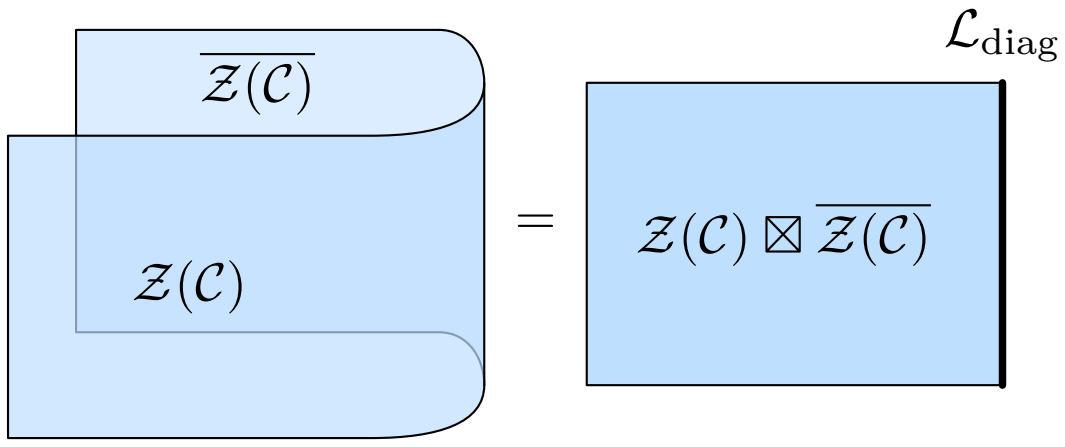
\begin{equation}
\begin{tikzpicture}[line cap=round, line join=round, edge/.style={thin},
                    baseline={(0,1.35)}]
  % Rear sheet, shifted up and right so its label is visible.
  \fill[SymTFTColores!14]
    (0.45,0.70) -- (2.85,0.70)
    .. controls (3.05,0.70) and (3.15,0.52) .. (3.15,0.35)
    -- (3.15,2.35)
    .. controls (3.15,2.52) and (3.05,2.70) .. (2.85,2.70)
    -- (0.45,2.70) -- cycle;
  % Full outline of the rear sheet; the lower part shows through the front.
  \draw[edge] (2.85,2.70) -- (0.45,2.70) -- (0.45,0.70) -- (2.85,0.70)
    .. controls (3.05,0.70) and (3.15,0.52) .. (3.15,0.35);
  \node at (1.65,2.35) {$\overline{\cZ(\C)}$};

  % Front sheet, drawn face-on and semi-transparent so the rear sheet shows.
  \fill[SymTFTColores!25, fill opacity=0.7]
    (0,0) -- (2.40,0)
    .. controls (2.85,0) and (3.15,0.10) .. (3.15,0.35)
    -- (3.15,2.35)
    .. controls (3.15,2.10) and (2.85,2) .. (2.40,2)
    -- (0,2) -- cycle;
  \node at (1.20,1) {$\cZ(\C)$};

  % Front sheet edges, continuing over the top of the fold to the rear.
  \draw[edge]
    (2.85,2.70)
    .. controls (3.05,2.70) and (3.15,2.52) .. (3.15,2.35)
    .. controls (3.15,2.10) and (2.85,2) .. (2.40,2)
    -- (0,2) -- (0,0) -- (2.40,0)
    .. controls (2.85,0) and (3.15,0.10) .. (3.15,0.35);

  % Outline of the fold.
  \draw[edge] (3.15,0.35) -- (3.15,2.35);
\end{tikzpicture}
\;=\;
\begin{tikzpicture}[line cap=round, line join=round, edge/.style={thin},
                    baseline={(0,1.35)}]
  % Single sheet carrying the doubled theory, same height as the fold.
  \fill[SymTFTColores!25] (0,0.35) rectangle (2.75,2.35);
  \draw[edge] (2.75,0.35) -- (0,0.35) -- (0,2.35) -- (2.75,2.35);
  \node at (1.30,1.35) {$\cZ(\C)\boxtimes\overline{\cZ(\C)}$};

  % Gapped boundary from diagonal condensation.
  \draw[line width=1.4pt] (2.75,0.35) -- (2.75,2.35)
    node[above] {$\cc{L}_{\text{diag}}$};
\end{tikzpicture}
\end{equation}

Here $\cc{L}_{\text{diag}}$ is the diagonal Lagrangian algebra, on which every pair consisting of a defect and its mirror image condenses. For a fusion 1-category $\C$, it is $\cc{L}_{\text{diag}}=\bigoplus_{\mu\in\Irr(\cZ(\C))}\mu\boxtimes\overline{\mu}$, with $\overline{\mu}$ the image of $\mu$ under folding. The coherent pairing of defect configurations in \Cref{eq_purification_md} is the state-level counterpart of this condensation. Unfolding, the purification is simply $\cZ(\C)$ on the doubled interval, with the physical boundary removed altogether.

This gives an alternative characterization of the maximally decohered boundary: it is the mixed boundary whose canonical purification is the fold $\cc{L}_{\text{diag}}$ of the doubled bulk. %It is also the simplest instance of the general purification result of \Cref{sec:Pure}. The maximally decohered boundary alone corresponds to the trivial condensable algebra $\A=\ut$, whose full center is the canonical Lagrangian algebra $Z_{\text{full}}(\ut)=\cc{L}_{\text{diag}}$ in $\cZ(\cZ(\C))\simeq\cZ(\C)\boxtimes\overline{\cZ(\C)}$, in agreement with \Cref{eq_folding_full_center}.
\paragraf{General Mixed Boundary Conditions.}
More general mixed boundaries of topological orders can be obtained by composing with an interface. Physically, such a mixed boundary corresponds to partially decohere defects on a (pure, gapped) boundary. Consider an interface $I_\A$ between the theory $\cZ(\C)$ and another theory $\cZ(\C)/\A$ created by a condensable algebra $\A$ in $\cZ(\C)$:
\be
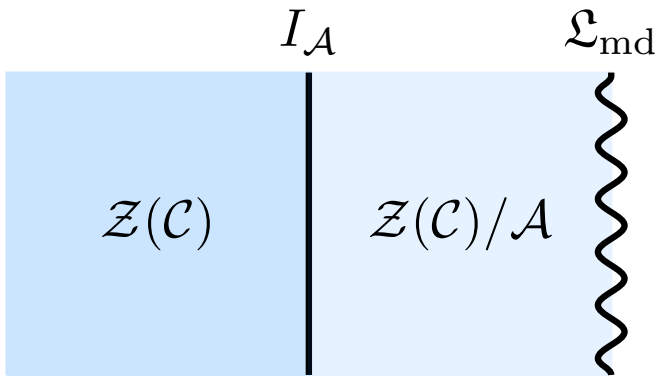
\begin{split}
\begin{tikzpicture}
\begin{scope}[shift={(0,0)}]
\draw [SymTFTColores, fill= SymTFTColores, opacity = 0.2] 
(0,0) -- (0,2) -- (2,2) -- (2,0) -- (0,0) ; 
\draw [very thick] (2,0) -- (2,2) ;
\node at  (1,1)  {$\cZ(\cC)$} ;
\node[above] at (2,2) {$I_\cA$}; 
\end{scope}
\begin{scope}[shift={(2,0)}]
\draw [SymTFTColores, fill= SymTFTColores, opacity = 0.1] 
(0,0) -- (0,2) -- (2,2) -- (2,0) -- (0,0) ; 
\draw [very thick, snake it]  (2,0) -- (2,2) ;
\node at  (1,1)  {$\cZ(\cC)/\cA$} ;
\node[above] at (2,2) {$\fL_{\text{md}}$}; 
\end{scope}
\end{tikzpicture}
\end{split}
\ee 

By composition the interface with the maximally decohered boundary for $\cZ(\C)/\A$ we obtain a partially decohered boundary denoted as $\fL_\A$.

%\paragraf{Maximally mixed BC from the Pre-Order.}

%\dominic{I think a more abstract, but still instructive (and maybe easier to understand than the defect decoherence story), definition of the maximally decohered boundary condition is that it corresponds to the ``maximal element'' of the reachability pre-order. That is, in terms of the classification of $\cC$-symmetric phases under strongly symmetric channels, it describes the phase which can be reached from every other state, but which cannot reach any other phase. On the lattice, this is just the phase represented by the maximally mixed state.}

\subsection{Gapless Topological Phases} 
\label{sec: GTP}

Non-maximal condensable algebras in the SymTFT can also be used to describe the symmetry properties of gapless pure-state phases, using the {\bf club sandwich} \cite{Chatterjee:2022tyg,Bhardwaj:2023bbf,Wen:2023otf, Bhardwaj:2024qrf, Wen:2024qsg,Wen:2025thg,Bhardwaj:2025jtf,Gai:2026hjk,Warman:2026gfz}. 
This may a priori seem like a disconnected topic. As we will see in the next subsection, it provides a link between mixed topological order and gapless pure state phases. Let us first review the relation between the SymTFT and gapless phases.

\paragraf{Gapless Pure-State Phases from the SymTFT.} Starting with the SymTFT with topological defects $\cZ(\cC)$ and condensing a non-maximal condensable algebra $\cA$ results in a reduced TO $\cZ(\cC)/\cA=\cZ(\cC')$ and a functor 
\be\label{eq_UV_IR}
\cF:\cC\to\cC'\,.
\ee
This can be realized in the SymTFT in terms of a gapped interface:
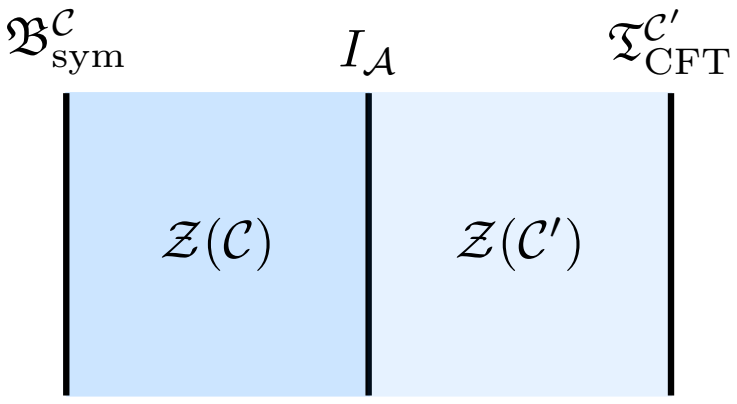
\be
\label{eqfig:ClubSandwich}
\begin{split}
\begin{tikzpicture}
\begin{scope}[shift={(0,0)}]
\draw [SymTFTColores, fill= SymTFTColores, opacity = 0.2] 
(0,0) -- (0,2) -- (2,2) -- (2,0) -- (0,0) ; 
\draw [very thick] (0,0) -- (0,2) ;
\draw [very thick] (2,0) -- (2,2) ;
\node at  (1,1)  {$\cZ(\cC)$} ;
\node[above] at (0,2) {$\Bsym^\cC$}; 
\node[above] at (2,2) {$I_\cA$}; 
\end{scope}
\begin{scope}[shift={(2,0)}]
\draw [SymTFTColores, fill= SymTFTColores, opacity = 0.1] 
(0,0) -- (0,2) -- (2,2) -- (2,0) -- (0,0) ; 
\draw [very thick] (2,0) -- (2,2) ;
\node at  (1,1)  {$\cZ(\cC')$} ;
\node[above] at (2,2) {$\fT_{\CFT}^{\cC'}$}; 
\end{scope}
\end{tikzpicture}
\end{split}
\ee
The interface gives a systematic method to construct new phase transitions for the categorical symmetry $\cC$ from known, simpler ones for $\cC'$: begin with a critical theory $\fT^{\cC'}_{\CFT}$ , then map across the SymTFT interface to construct $\fT^{\cC}_{\CFT}$. For example, if $\cC'=\Z_2$, this can be used to input an Ising transition, and map this to a $\cC$-symmetric phase transition \cite{Chatterjee:2022tyg,Bhardwaj:2023bbf,Wen:2023otf, Bhardwaj:2024qrf, Wen:2024qsg,Wen:2025thg,Bhardwaj:2025jtf,Gai:2026hjk,Warman:2026gfz}.
%\dominic{The important thing here is that $\fT^{\cC}_{\CFT}$ needs to have trivial condensable algebra (all the condensation needs goes into $\cA$). This is the analogue of the ``maximally decohered'' condition for mixed states.}
We note that for this construction, it is important that the $\cC'$ symmetry on $\fT^{\cC'}_{\CFT}$ corresponds to the trivial condensable algebra $\cA'=1$ in $\cZ(\cC')$, which implies that $\cC'$ is realized faithfully on the gapless degrees of freedom. 
This is the analogue of the maximally decohered condition for mixed states, as we show below.

The tensor functor $\cc{F}$ in \Cref{eq_UV_IR} can then be regarded as a functor from the UV symmetry $\C$ to the IR symmetry $\C'$ of the CFT $\fT_{\CFT}^{\cC'}$.

The SymTFT club-sandwich construction can be realized as a lattice model: the condensable algebra $\A$ corresponds to a set of $\cC$-symmetric, local commuting projectors $p_i^\A$, such that the ground space of the Hamiltonian
\begin{equation}
    H^\A:=- J \sum_i p_i^\A
\end{equation}
has an effective reduced symmetry $\cC'$. In the SymTFT picture, this ground space is the boundary Hilbert space at the physical boundary of $\cZ(\cC')$. To fully specify a $\cC$-symmetric Hamiltonian, we then introduce a gapless $\cC'$-symmetric Hamiltonian $H^{\cC'}$ acting on the ground space of $H^\A$, corresponding to the trivial condensable algebra $\cA'=1$ in $\cZ(\cC')$. The full Hamiltonian is
\begin{equation} \label{eq_full_Hamiltonian}
    H^\cC=H^\A+H^{\cC'} \,.
\end{equation}
Notice here we need to extend $H^{\cC'}$ to the full Hilbert space, which can be done by dressing each local term in $H^{\cC'}$ (for the theory $\fT_{\CFT}^{\cC'}$) with nearby projectors $p^\A_i$. This completes the construction of a gapless state from a SymTFT club-sandwich.

\paragraf{Gapless Topological Phases.}
 Clearly there are many gapless phases, that can be inserted at the $\cC'$ physical boundary. The SymTFT club-sandwich constrains certain symmetry or topological aspects of the gapless phases. We will refer to this data, i.e. the club-sandwich with $\cZ(\cC)$, the algebra $\cA$ and the reduced TO $\cZ (\cC')$, as the {\bf topological skeleton} of the gapless phase. To our knowledge this is a different use from the term topological skeleton in \cite{Kong:2020iek, Kong:2021ups,Kong:2022hjj}. We compare the two notions in \Cref{app: skeleton}. The tensor functor perspective on topological skeleton is also discussed in \cite{Wen:2025thg}.

\begin{definition}
A {\bf gapless topological phase} (GTP) is an equivalence class of gapless states (with a given UV symmetry): two gapless states are in the same gapless topological phase, if their topological skeletons agree. In other words, if they are described by the same club-sandwich construction.  
\end{definition}

A topological skeleton of a gapless phase with symmetry $\cC$ is thus given in terms of the following two equivalent data: 
\begin{enumerate}
\item Condensable algebra $\cA$ in $\cZ (\cC)$
\item Surjective\footnote{The notion of a surjective functor is well-defined for fusion 1-categories, which is sometimes called a dominant functor. However, for fusion higher categories we expect a similar notion of surjectiveness of tensor functors can be defined, which captures tensor functors coming from condensable algebras in the Drinfeld center.  A proposal based on the SymTFT for higher dimensions was given in \cite{Antinucci:2025fjp}.} tensor functor $\cF_\cA: \ \cC \to \cC'$. 
\end{enumerate}
The two descriptions are equivalent, however the tensor functor has a simple physical meaning: it describes the UV-to-IR map of symmetries: The symmetry $\C$ at the symmetry boundary is a UV or microscopic symmetry, while the symmetry $\C’$ of the reduced TO is the faithful or IR symmetry of the gapless phase. Then the topological skeleton of a gapless phase simply encodes how the UV symmetry acts on the IR gapless theory. 

The requirement for the surjectivity of the functor $\cF_\cA$ can be interpreted physically as saying that $\C’$ contains only the {\bf emanant} symmetries of the IR QFT. An emanant symmetry \cite{Cheng:2022sgb} is required to commute with all local operators of the IR QFT that also commute with the action of the UV symmetry in the IR. For example, in 2+1d where the UV symmetry is trivial, $\C = 2\Vec$, one can argue (see the discussion in Section \ref{sec:strong symmetry def}) that this is equivalent to the statement that $\C’ = \Sigma \B$, where $\B$ is a pre-modular tensor category. 
This indeed corresponds to the classification of condensable algebras in $2\Vec$, see Section \ref{sec_mTO}.

\subsection{Gapless Topological Phase and Mixed-State Gapped Correspondence}
\label{sec:GaplessRelation}

We will now use the condensable algebra classification to formulate a correspondence between gapless topological phases (i.e. topological skeleton of gapless phases) and topological mixed states. This relates their global symmetry properties and explains how a mixed state can be obtained from a gapless zero-temperature pure state by raising the temperature on the physical boundary of the SymTFT. 

\paragraf{From Gapless Pure-States to Topological Mixed-States.} We have argued that the symmetry properties of both gapless pure-states phases and topological mixed-state phases are described by condensable algebras $\cA\in\cZ(\cC)$. Here we illustrate how the states are physically related.

To obtain the mixed phase corresponding to the gapless state whose Hamiltonian is \Cref{eq_full_Hamiltonian}, we simply put {the physical boundary of $\cZ(\cC')$} at non-zero temperature. 
{What we are postulating here is that {if} we chose the original CFT  or critical theory to have trivial condensable algebra, then by turning on a non-zero temperature one will obtain a maximally decohered boundary in the sense described in the previous subsections. This seems reasonable, though we will not give a rigorous proof. Note that the scale invariance of the CFT ensures that if a specific finite temperature is sufficient, then so is any non-zero temperature.}

Notice this is different from putting a non-zero temperature for the combined system $H^\cC$. The system $H^\cC$ contains both gapless modes given by the $\cC'$-symmetric gapless Hamiltonian $H^{\cC'}$, and gapped modes given by the projector Hamiltonian $H^\A$. In the SymTFT club sandwich \Cref{eqfig:ClubSandwich} the gapless modes live on the right most physical boundary, while the gapped modes live on the interface $I_\A$. 
The bulk TQFT $\cZ(\cC')$ has an infinite gap, hence the temperature on the physical boundary will not propagate to the interface $I_\A$, where the gapped modes of $H^\cC$ live.

Equivalently, first set $J\to+\infty$. With $P^\A:=\prod_i p_i^\A$ and the boundary Hamiltonian $H^{\cC'}$ restricted to the retained subspace, the finite-volume Gibbs state is
\begin{equation}
    \rho_\beta^{\cC}=\frac{P^\A e^{-\beta H^{\cC'}}P^\A}{\Tr(P^\A e^{-\beta H^{\cC'}}P^\A)}\,. \label{eq_finite_T}
\end{equation}
This is the mixed state corresponding to the pure state \Cref{eq_full_Hamiltonian}. The temperature is arbitrary and will not change the mixed phase because as described above, even an infinitesimal temperature is expected to already give a maximally decohered boundary. 
Its infinite-temperature endpoint is
\begin{equation} \label{eq_fixed_point}
    \rho^{\cC}_{\beta=0}=\frac{P^\A}{\Tr P^\A}\,.
\end{equation}
This can be viewed as a fixed point model of the mixed phase corresponding to the condensable algebra $\A$, and agrees with the construction described in \Cref{sec_mixed_boundary}.

In summary, going from a gapless phase to a mixed phase simply corresponds to putting a temperature on the physical boundary. Since the value of the temperature should not affect the mixed phase, we can consider the infinite temperature limit, which corresponds to a maximally mixed state on the physical boundary. On the lattice, the infinite temperature limit corresponds to the fixed point model \Cref{eq_fixed_point}.

\paragraf{Intrinsically Mixed Phases.} 
A gapless phase is referred to as ``intrinsically gapless'' if it cannot be gapped without explicit or spontaneous symmetry breaking . In particular, intrinsically gapless SPT phases, cannot be deformed to gapped SPT phases \cite{Thorngren:2020wet}, while intrinsically gapless SSB (igSSB) phases \cite{Bhardwaj:2024qrf} already present some symmetry breaking, which must however increase when we gap the theory with symmetry-preserving deformations.  We can use the correspondence between gapless pure-state phases and mixed topological phases to define \textbf{intrinsically mixed phases} as being described by a condensable algebra, whose corresponding gapless phase is intrinsically gapless. This implies the definition of intrinsically mixed topological order presented in \cite{Wang:2023uoj}. We will discuss this for 1+1d in \Cref{sec:im1+1d} and in 2+1d in \Cref{sec:imSET2Rep}.

\subsection{Channel Graphs from the SymTFT}\label{sec_channel_graph_from_SymTFT}

The SymTFT framework we proposed in \Cref{sec:Proposal} not only provides a classification of mixed phases with generalized symmetries, but also provides a concrete, algebraic characterization of the channel graph introduced in \Cref{sec_what_is_mixed_phase}. We will show that there is a natural graph of condensable algebras in the SymTFT(which generalizes the Hasse diagram in 1+1d), and argue that this graph of condensable algebras precisely matches with the channel graph of mixed phases. 

Consider two mixed states $\rho_1, \rho_2$ with fusion $d$-categorical symmetry $\C$, described by condensable algebras $\A_1, \A_2$ in the SymTFT $\cZ(\C)$. Now assume there is a morphism of condensable algebras: 
\begin{equation}
    \alpha: \A_1\to \A_2.
\end{equation}
The precise definition of a morphism of condensable algebra is a bit involved, see \cite{Kong:2024ykr, Decoppet:2023rlx, xu2026centers}. Here we will only need the following consequence: The morphism allows us  to condense $\A_2$ in two steps: We can view $\A_2$ as a condensable algebra in the $\A_1$-reduced theory, denoted by $\widetilde{\cA_2}$: 
\begin{equation}
    \widetilde{\A_2}\in \cZ(\C)/\A_1.
\end{equation}
In fact, a condensable algebra $\widetilde{\A_2}$ in the reduced theory $\cZ(\C)/\A_1$ carries the same information as a condensable algebra $\A_2$ in $\cZ(\C)$ together with a morphism of condensable algebra from $\A_1$: $\alpha: \A_1\to \A_2$: 
\begin{equation}\label{eq_equivalence_sequential_condensation}
    (\A_2,\alpha) \Leftrightarrow  \widetilde{\A_2}.
\end{equation}
Then the two steps of the condensation can be written as 
\begin{equation}
    (\cZ(\C)/\A_1)/\widetilde{\A_2}\simeq \cZ(\C)/\A_2.\label{eq_sequential_condensation}
\end{equation}

Now let us begin with the SymTFT construction for the mixed phase given by $\A_2$: 
\be
\begin{split}
\begin{tikzpicture}
\begin{scope}[shift={(0,0)}]
\draw [SymTFTColores, fill= SymTFTColores, opacity = 0.2] 
(0,0) -- (0,2) -- (2,2) -- (2,0) -- (0,0) ; 
\draw [very thick] (0,0) -- (0,2) ;
\draw [very thick] (2,0) -- (2,2) ;
\node at  (1,1)  {$\cZ(\cC)$} ;
\node[above] at (0,2) {$\cL_{\cC}$}; 
\node[above] at (2,2) {$I_{\cA_2}$}; 
\end{scope}
\begin{scope}[shift={(2,0)}]
\draw [SymTFTColores, fill= SymTFTColores, opacity = 0.1] 
(0,0) -- (0,2) -- (2,2) -- (2,0) -- (0,0) ; 
\draw [very thick, snake it]  (2,0) -- (2,2) ;
\node at  (1,1)  {$\cZ(\cC)/\A_2$} ;
\node[above] at (2,2) {$\fL_{\text{md}}$}; 
\end{scope}
\end{tikzpicture}
\end{split}
\ee 
We first apply \Cref{eq_sequential_condensation} to rewrite the condensation interface $I_{\cA_2}$ as a composition of two: 
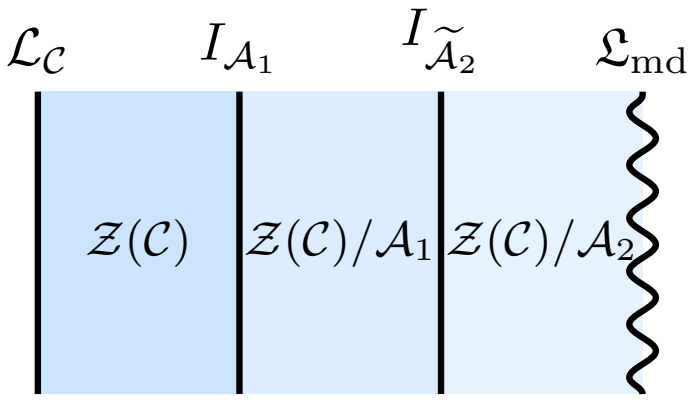
\be\label{MixedClubQuicheSequential}
\begin{split}
\begin{tikzpicture}
% Three bulk regions
\path[fill=SymTFTColores, fill opacity=0.2]
    (0,0) rectangle ({4/3},2);
\path[fill=SymTFTColores, fill opacity=0.14]
    ({4/3},0) rectangle ({8/3},2);
\path[fill=SymTFTColores, fill opacity=0.1]
    ({8/3},0) rectangle (4,2);
% Symmetry boundary and condensation interfaces
\draw[very thick] (0,0) -- (0,2);
\draw[very thick] ({4/3},0) -- ({4/3},2);
\draw[very thick] ({8/3},0) -- ({8/3},2);
% Maximally decohering boundary
\draw[very thick, snake it] (4,0) -- (4,2);
% Bulk labels
\node[font=\small, inner sep=0pt] at ({2/3},1)
    {$\cZ(\cC)$};
\node[font=\small, inner sep=0pt] at (2,1)
    {$\cZ(\cC)/\cA_1$};
\node[font=\small, inner sep=0pt] at ({10/3},1)
    {$\cZ(\cC)/\cA_2$};
% Boundary and interface labels
\node[above] at (0,2)
    {$\cL_{\cC}$};
\node[above] at ({4/3},2)
    {$I_{\cA_1}$};
\node[above] at ({8/3},2)
    {$I_{\widetilde{\cA}_2}$};
\node[above] at (4,2)
    {$\fL_{\text{md}}$};
\end{tikzpicture}
\end{split}
\ee
So far we have just rewritten the sandwich in a different way, it still represents the same mixed phase given by $\A_2$. 
Now we apply a local quantum channel that maximally decoheres the entire $\cZ(\C)/\A_2$ region, this leaves us with the sandwich:
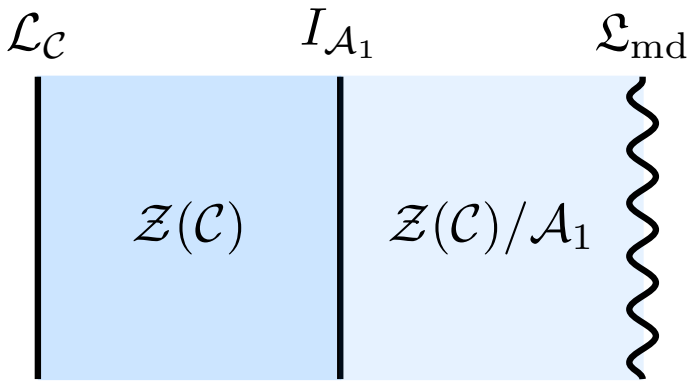
\be\label{MixedClubQuiche_2}
\begin{split}
\begin{tikzpicture}
\begin{scope}[shift={(0,0)}]
\draw [SymTFTColores, fill= SymTFTColores, opacity = 0.2] 
(0,0) -- (0,2) -- (2,2) -- (2,0) -- (0,0) ; 
\draw [very thick] (0,0) -- (0,2) ;
\draw [very thick] (2,0) -- (2,2) ;
\node at  (1,1)  {$\cZ(\cC)$} ;
\node[above] at (0,2) {$\cL_{\cC}$}; 
\node[above] at (2,2) {$I_{\cA_1}$}; 
\end{scope}
\begin{scope}[shift={(2,0)}]
\draw [SymTFTColores, fill= SymTFTColores, opacity = 0.1] 
(0,0) -- (0,2) -- (2,2) -- (2,0) -- (0,0) ; 
\draw [very thick, snake it]  (2,0) -- (2,2) ;
\node at  (1,1)  {$\cZ(\cC)/\A_1$} ;
\node[above] at (2,2) {$\fL_{\text{md}}$}; 
\end{scope}
\end{tikzpicture}
\end{split}
\ee 
On the lattice, this corresponds to removing further the local projectors in the $\cZ(\C)/\A_2$ region. 
This is precisely the SymTFT construction for the mixed phase $\rho_1$. Since the local quantum channel is applied to a region far away from the symmetry boundary $\cL_\C$, the quantum channel is strongly $\C$-symmetric. We conclude with the following:
\begin{theorem}\label{thm:channelalgebra}
    If $\rho_1, \rho_2$ are mixed phases with symmetry $\C$ described by condensable algebras $\A_1, \A_2$ in $\cZ(\C)$, respectively, and there is a morphism of algebras $\A_1\to \A_2$, then there is a local quantum channel that maps 
    \begin{equation}
        \cc{E}: \rho_2\to \rho_1\,.
    \end{equation}\qed
\end{theorem}
In fact, we believe the converse is also true: If there is a local quantum channel that maps $\rho_2$ to $\rho_1$, then this induces a morphism of condensable algebras $\A_1\to \A_2$. We do not have a proof for this in general, but we will provide arguments for the cases where there is no microscopic symmetry in 2+1d  $\C=2\vc$, and when the microscopic symmetry is a group $\C=2\vc_G$. The no microscopic symmetry case was also argued for in \cite{Ellison:2024svg}.  We will discuss this also in 1+1d in Section \ref{sec:2d}. We will also test this in concrete examples later and find no counterexample. Therefore we propose the following.

\paragraf{Proposal: Channel Graph.} The channel graph of mixed state phases with symmetry $\C$ is isomorphic to the opposite of the directed graph with vertices given by condensable algebras in $\cZ(\C)$, and edges given by algebra morphisms.
%They form a directed graph. \\

When the UV symmetry category is specified we will be able to provide a more structured description of the channel graph in terms of tensor functors. 
E.g. in 2+1d where the symmetry can be  $\C=2\vc$ or more generally $\C=2\vc_G$,  the edges are functors between  ($G$-crossed) braided fusion categories. 

Let us also comment on the case of 1+1d mixed phases, where $\cC$ is a fusion category. 
The graph of condensable algebras in the SymTFT for a fusion category $\cZ (\cC)$ is a directed, acyclic graph, called the Hasse diagram (in this case there is a partial order on the condensable algebras) \cite{Bhardwaj:2024qrf}. 
 This means if two condensable algebras in a braided fusion 1-category are two-way connected by morphisms of  algebras, then they must be isomorphic. Physically, this implies the following. 
\begin{corollary}
    Two 1+1d mixed state phases (with arbitrary fusion 1-category symmetry) are two-way connected by (strongly symmetric) local quantum channels if and only if they are the same mixed state phase.
\end{corollary}
This means two-way connectivity is already a good notion of equivalence between mixed state phases in 1+1d.

On the other hand, the graphs of condensable algebras in braided fusion $d$-categories for $d\ge 2$ are never acyclic. Physically, this means two-way connectivity fails to be the correct equivalence relation for mixed state phases in spacetime dimension $d\ge 3$. 
This is of course well-known for mixed state topological orders in 2+1d, which we will reproduce in \Cref{sec_channel_graph_mTO} by specializing the above proposal to $\C=2\vc$.

\paragraf{Channel Graphs as RG-flows for Gapless Phases.}
For 1+1d mixed phases, the channel graph is simply the Hasse diagram of condensable algebras, which is an acyclic, directed graph. Indeed, the connections have an interpretation in terms of relevant deformations that trigger RG-flows between CFTS, and can be discussed in the club sandwich approach to gapless phases \cite{Bhardwaj:2023bbf}.

For higher dimensions,  in particular 2+1d, the channel graph is not acyclic, therefore the interpretation of the edges in the graph as RG-flows is more subtle. We should interpret the graph as imposing conditions on possible RG-flows between gapless phases. This akin to the UV-IR matching of anomalies/symmetries, that was explored in terms of tensor functors in \cite{Antinucci:2025fjp}.  
Consider two CFTs, 
CFT$_1$, CFT$_2$, with symmetry $\cC$, and their topological skeletons specified by the associated algebras $\cA_i$. The skeleton can also be regarded as  a tensor functor 
\be
\cF_\cA :\qquad \cC \to \cD_\cA \,,
\ee
with the target defined in (\ref{eq_UV_IR}).
A necessary condition for an RG-flow to exist from CFT$_1$ to CFT$_2$ is that in the algebra pre-order 
\be 
\cA_1 \preceq \cA_2 \,,
\ee
i.e. there is an algebra morphism $\cA_1 \to \cA_2$. 
A word of caution should be made here: this is not a pre-order  on CFTs, but only on the topological skeletons. This does not mean that any CFT$_1$ associated to $\cA_1$ will flow to any CFT$_2$ associated to $\cA_2$. I.e. we do not know of course whether given an algebra morphism, there is an RG-flow.  
Note that the pre-order on algebras
gives a pre-order on the topological skeletons, but not on the gapless phases. 

\paragraf{Example.} 
Let us consider an instructive example: Consider $\cC= \TwoVec$, and the algebras 
\be 
\cA_1 = \Rep( \Z_2)\,,\qquad \cA_2 = \Vec \,.
\ee
Then there are two tensor functors 
\be
\Rep(\Z_2) \to  \Vec \qquad \Vec \to \Rep (\Z_2).
\ee
The first one can be realized by gapping out an Ising* CFT. The second functor has as input a CFT with trivial topological skeleton, and after an RG-flow has to give rise to one with a 1-form symmetry. An example is the TC/trivial phase diagram, see e.g. \cite{Ji:2026yfj}. The CFT at the multicritical point is conjectured to be a CS-matter theory $SO(4)_{2,-2}$ with vector matter. This has no 1-form symmetry, hence its topological skeleton is trivial $\vc$. After relevant deformation, this maps to a Ising* CFT with 1-form symmetry. 

\subsection{Unbroken Strong and Weak Symmetries}
\label{sec:strong symmetry def}

Given a mixed state phase determined by a condensable algebra $\A$, we wish to extract from the algebra $\A$ the symmetry properties of the phase, namely the unbroken strong and weak symmetries. For a finite group symmetry $G$, the symmetry properties are specified by the subgroup data $(H,N)$ as we discussed in \Cref{sec:SymProps}. In this case the condensable algebra automatically contains $(H,N)$ as part of its data (See \Cref{sec:TwoVecG} for details), making it straightforward to identify the symmetry properties from the condensable algebra.  Here we address the unbroken strong and weak symmetry for mixed phases with general fusion higher categorical symmetries. 

We will find it convenient to first define the corresponding concept for gapless phases in terms of condensable algebras, and then we will argue that this also gives the right definition of ``unbroken strong symmetry'' for mixed state phases.

Given a QFT in $d$ space-time dimensions with an action of a fusion $(d-1)$-category symmetry $\cC$, we say that a symmetry operator $X \in \cC$ is \textbf{locally trivial} if it acts trivially on local operators (note that, in particular, this implies higher-form symmetries are always locally trivial). We argue below that this property can be captured purely by the condensable algebra $\cA \in \cZ(\cC)$. We emphasize that the symmetry does \emph{not} need to act trivially on non-local operators. For example, a TQFT has no local operators, so  all of its symmetries (e.g. 0-form symmetries that permute anyons) are locally trivial.

We now argue that a symmetry should be viewed as an unbroken strong symmetry for a mixed state phase if and only if the corresponding symmetry operator would be locally trivial in the corresponding gapless phase.
To see why this is the right concept of ``unbroken strong symmetry'' for mixed states, recall that we can obtain a mixed state by raising the QFT to nonzero temperature. The action of the symmetry on the local operators of the QFT should be describable by a UCP map. It was proven in  \cite{Liu:2026lhj} that for nonzero temperature states (more precisely, KMS states), an invertible symmetry described by a non-trivial automorphism of the algebra of local operators cannot be strong (this is in the context of the thermodynamic limit where ``strong'' means ``unbroken strong''). This can easily be generalized to non-invertible symmetries described by non-trivial UCP maps on the algebra of local operators \cite{ElseUnpublished}.

A more intuitive picture can be obtained in the case of invertible symmetries. If an invertible 0-form symmetry $G$ acts faithfully on local operators in a QFT, it means that all representations of $G$ can be achieved by local operators of $G$, i.e. the QFT contains all possible local charges of $G$. Then, once we switch on nonzero temperature, these charges will be thermally activated and incoherently proliferate, which is the physical picture of a weakly symmetric/SWSSB phase. By contrast, if $G$ acts trivially on local operators, it means that no local $G$ charges are present in the QFT. Therefore, switching on nonzero temperature will not lead to any proliferation of $G$ charges, and the $G$ symmetry remains strong.

Next we identify the locally trivial symmetries for a gapless phase described by a club-sandwich. Let us start with the club sandwich with the trivial condensable algebra on the right, describing a gapless phase with faithful $\C$-symmetry: 

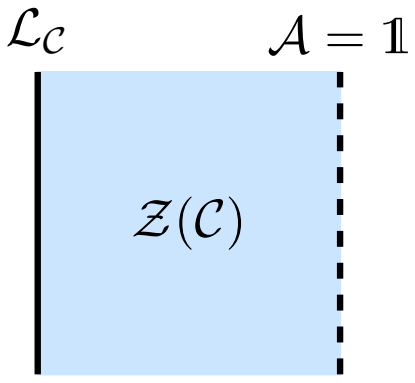
\be\label{faithful_gapless}
\begin{split}
\begin{tikzpicture}
\begin{scope}[shift={(0,0)}]
\draw [SymTFTColores, fill= SymTFTColores, opacity = 0.2] 
(0,0) -- (0,2) -- (2,2) -- (2,0) -- (0,0) ; 
\draw [very thick] (0,0) -- (0,2) ;
\draw [very thick, dashed] (2,0) -- (2,2) ;
\node at  (1,1)  {$\cZ(\cC)$} ;
\node[above] at (0,2) {$\cL_{\cC}$}; 
\node[above] at (2,2) {$\A=\ut$}; 
\end{scope}
\end{tikzpicture}
\end{split}
\ee 

When is a zero-form symmetry in $\C$ locally trivial in this gapless phase? The answer is if and only if it is a condensation descendant of higher-form symmetries. This is due to a principle called \textbf{remote-detectability} of topological orders. This principle says that any topological defect in a topological order can be detected by braiding with other topological defects, \textbf{up to condensation descendants}. This principle also applies to anomalous topological orders (topological boundaries of a topological order in one dimension higher). Then up to condensation descendants, any topological defect on a topological boundary can be detected by braiding with other topological defects (that are possibly attached with bulk defects). A 0-form symmetry is detected by ``braiding'' with local operators, hence a non-condensation 0-form symmetry always acts nontrivially on some local operators. 

Since $\C$ acts faithfully ($\A=\ut$), we assume that all charges appear in the IR QFT of this gapless phase. In the sandwich above, this means every condensed particle in  $a\in \cc{L}_\C$ can end on the physical boundary at a non-topological operator: 

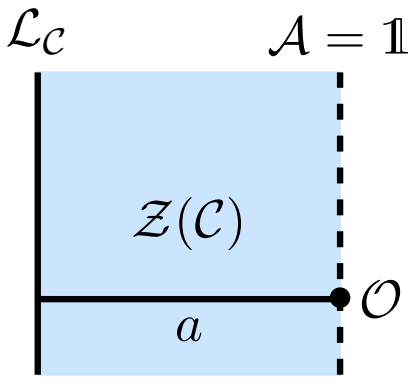
\be\label{faithful_gapless_2}
\begin{split}
\begin{tikzpicture}
\begin{scope}[shift={(0,0)}]
\draw [SymTFTColores, fill= SymTFTColores, opacity = 0.2] 
(0,0) -- (0,2) -- (2,2) -- (2,0) -- (0,0) ; 
\draw [very thick] (0,0) -- (0,2) ;
\draw [very thick, dashed] (2,0) -- (2,2) ;
\node at  (1,1)  {$\cZ(\cC)$} ;
\node[above] at (0,2) {$\cL_{\cC}$}; 
\node[above] at (2,2) {$\A=\ut$}; 
\node at (2,0.5){$\bullet$};
\draw[very thick] (0,0.5) -- (2,0.5);
\node[below] at (1,0.5){$a$};
\node[right] at (2,0.5){$\cc{O}$};
\end{scope}
\end{tikzpicture}
\end{split}
\ee 
Therefore, by the remote-detectability principle, a 0-form symmetry on the symmetry boundary acts trivially on all these local operators if and only if  it is a condensation descendant.  

For example, in 1+1d with a 2+1d SymTFT, the 0-form symmetries on the boundary $\cc{L}_\C$ always act nontrivially on the anyons that condense on $\cc{L}_\C$. Hence all the symmetries are locally non-trivial. On the other hand, consider a 2+1d symmetry $\C=\Sigma \B$, where $\B$ is a (unitary) non-degenerate braided fusion category and $\Sigma(-)$ is condensation completed delooping. Since this is itself a 2+1d topological order, the SymTFT as well as the right boundary with $\A=\ut$ are trivial ($2\vc$) :
   \be
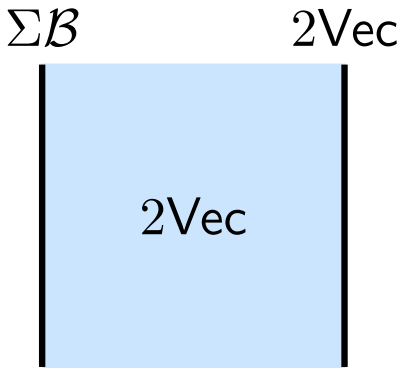
\label{TO_example}
\begin{split}
\begin{tikzpicture}
\begin{scope}[shift={(0,0)}]
\draw [SymTFTColores, fill= SymTFTColores, opacity = 0.2] 
(0,0) -- (0,2) -- (2,2) -- (2,0) -- (0,0) ; 
\draw [very thick] (0,0) -- (0,2) ;
\draw [very thick] (2,0) -- (2,2) ;
\node at  (1,1)  {$2\vc$} ;
\node[above] at (0,2) {$\Sigma \B$}; 
\node[above] at (2,2) {$2\vc$}; 
\end{scope}
\end{tikzpicture}
\end{split}
\ee 
Since there are no local operators at all in this example, all 0-form symmetries on the left boundary are locally trivial. Indeed all the 0-form symmetries of a topological order are condensation descendants of 1-form symmetries. 

For a general fusion $d$-category $\C$, viewed as a symmetry on a topological boundary of a topological order $\cZ(\C)$, its condensation descendants live in the trivial Schur component 
\begin{equation}
    \C_0:=\Sigma \Omega \C.
\end{equation}
Here $\Omega(-)$ means taking the endomorphisms of the identity, and $\Sigma(-)$ is condensation completion.  For a fusion 1-category $\C$, we have $\C_0=\vc=\<\ut\>$ is the trivial fusion category generated by the identity object. On the other hand for the fusion 2-category $\Sigma\B$ above, we have $(\Sigma \B)_0=\Sigma \B$. Combining with the gapless-mixed correspondence, we conclude the following:
\begin{lemma}
    Let $\rho_{\mathrm{md}}^\C$ be the mixed state phase with fusion $d$-category symmetry $\C$ defined by compactifying the sandwich:
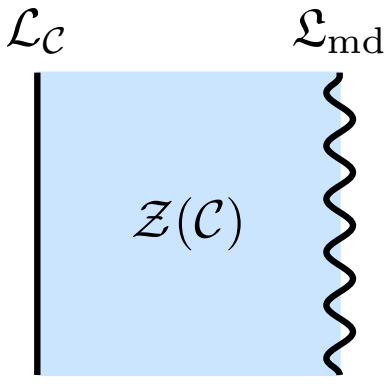
\be\label{MixedSando_strong}
\begin{split}
\begin{tikzpicture}
\begin{scope}[shift={(0,0)}]
\draw [SymTFTColores, fill= SymTFTColores, opacity = 0.2] 
(0,0) -- (0,2) -- (2,2) -- (2,0) -- (0,0) ; 
\draw [very thick] (0,0) -- (0,2) ;
\draw [very thick, snake it] (2,0) -- (2,2) ;
\node at  (1,1)  {$\cZ(\cC)$} ;
\node[above] at (0,2) {$\cL_{\cC}$}; 
\node[above] at (2,2) {$\fL_{\mathrm{md}}$}; 
\end{scope}
\end{tikzpicture}
\end{split}
\ee
A 0-form symmetry $X\in \C$ is an unbroken strong symmetry if and only if $X\in \C_0$. \qed
\end{lemma}

Now more generally consider a mixed state phase defined by a condensable algebra $\A$ through the mixed club-sandwich:
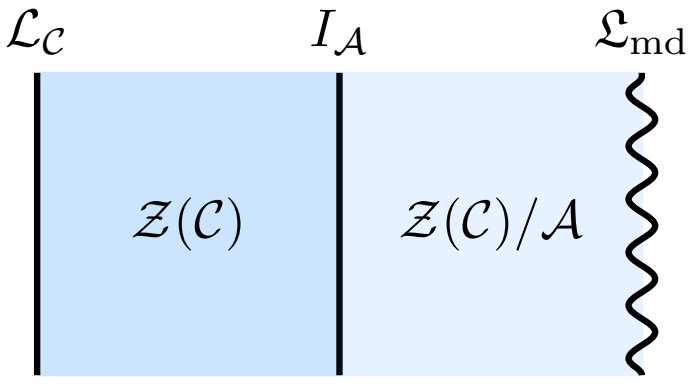
\be\label{MixedClubQuiche_2}
\begin{split}
\begin{tikzpicture}
\begin{scope}[shift={(0,0)}]
\draw [SymTFTColores, fill= SymTFTColores, opacity = 0.2] 
(0,0) -- (0,2) -- (2,2) -- (2,0) -- (0,0) ; 
\draw [very thick] (0,0) -- (0,2) ;
\draw [very thick] (2,0) -- (2,2) ;
\node at  (1,1)  {$\cZ(\cC)$} ;
\node[above] at (0,2) {$\cL_{\cC}$}; 
\node[above] at (2,2) {$I_\cA$}; 
\end{scope}
\begin{scope}[shift={(2,0)}]
\draw [SymTFTColores, fill= SymTFTColores, opacity = 0.1] 
(0,0) -- (0,2) -- (2,2) -- (2,0) -- (0,0) ; 
\draw [very thick, snake it]  (2,0) -- (2,2) ;
\node at  (1,1)  {$\cZ(\cC)/\cA$} ;
\node[above] at (2,2) {$\fL_{\text{md}}$}; 
\end{scope}
\end{tikzpicture}
\end{split}
\ee 
By collapsing the left half of the club-sandwich we obtain a tensor functor 
\begin{equation}\label{FAdef}
    \cc{F}_\A: \C\to \D:=\C\boxtimes_{\cZ(\C)} \cc{I}_\A
\end{equation}

To determine whether a (0-form) symmetry generator $X\in \C$ is a strong symmetry of the mixed phase, we simply need to determine whether its image under $\cc{F}_\A$ in $\cc{D}$ is a strong symmetry, since its action on the mixed state factors through the functor $\cc{F}_\A$.  For now let us assume there is no weak symmetry breaking, i.e., the left half of the sandwich contains no local operators. Then $\cD$ above is a fusion higher category (we will consider the multi-fusion case later).  We then have the following. 
\begin{proposition}
    Let $\rho_\A^\C$ be a mixed phase with symmetry $\C$ and condensable algebra $\A$ that is weakly $\C$-symmetric. A 0-form symmetry generator $X\in \C$ is an unbroken strong symmetry if and only if $\cc{F}_\A(X)\in \cD_0$. \qed
\end{proposition}

\begin{example}
\label{eg_fusion_cat_strong}
    Let $\C$ be a fusion 1-category, and $\cD$ defined by the condensable algebra $\A$ also be a fusion 1-category. Then $\cD_0=\vc$, and $X\in \C$ is an unbroken strong symmetry if and only if $\cc{F}_\A(X)\propto \ut$. In other words, unbroken strong symmetries live in the fusion sub-category $\ker(\cc{F}_\A)$.  We will verify later in \Cref{sec:2d} that for a finite group symmetry this recovers the data $N$ in the $(H,N)$ characterization of symmetry properties. 
\end{example}
\begin{example}

 For a simple object $Y$ of a fusion 2-category $\cD$, being  in the trivial Schur component is equivalent to $\Hom_\cD(Y,\ut)\neq0$ \cite{DouglasReutter, Johnson-Freyd:2021chu}. Writing $\cc F_\A(X)=\bigoplus_i Y_i$ as a sum of simple objects, the unbroken strong symmetry criterion in 2+1d is therefore
    \begin{equation}
        \Hom_{\cD}(Y_i,\ut)\neq0\qquad\text{for every summand }Y_i\,.
    \end{equation}
    % For a fusion 2-category $\cD$, $X\in \cD$ is in the trivial Schur component if and only if $\Hom_\cD(X, \ut)\neq 0$. Therefore in 2+1d with a 3+1d SymTFT, $X\in \C$ is an unbroken strong symmetry if and only if 
    % \begin{equation}
    %     \Hom_{\cD}(\cc{F}_\A(X), \ut)\neq 0.
    % \end{equation}
    We will verify in \Cref{sec:TwoVecG} that this also reproduces the $N$ data for finite group symmetries in 2+1d.
\end{example}

More generally, there can also be weak-to-nothing symmetry breaking, in which case the left half of the sandwich in \Cref{MixedClubQuiche_2} collapses to a \textbf{multi-fusion} $d$-category $\cc{D}$. Assume the unit $\ut_\cc{D}$ of this multi-fusion $d$-category decomposes into simple objects as 
\begin{equation}
    \ut_{\cc{D}}=\bigoplus_{i=1}^M
    \ut_i.
\end{equation}
Then $M$ is the number of vacua of the club-sandwich \Cref{MixedClubQuiche_2}\footnote{Vacua may not be the best term here since the club-sandwich now describes a mixed state. In any case $M$ is the dimension of the space of topological local operators.}. The multi-fusion $d$-category also decomposes into a matrix form 
\begin{equation}
    \cc{D}=\bigoplus_{i,j=1}^M \cc{D}_{i,j},\quad X\in \cc{D}_{i,j} \Leftrightarrow X=\ut_i X\ut_j.
\end{equation}
The diagonal blocks $\cc{D}_{ii}$ are fusion $d$-categories, and the off-diagonal block $\cc{D}_{ij}$ is an invertible $\cc{D}_{ii}-\cc{D}_{jj}$ bimodule $d$-category. Given a 0-form symmetry generator $X\in \C$, we may write its image in $\cc{D}$ under the tensor functor $\cc{F}_\A$ as a matrix 
\begin{equation}
    \cc{F}_\A(X)=\bigoplus_{i,j=1}^M \cc{F}_\A(X)_{i,j},\quad \cc{F}(X)_{i,j}:=\ut_i \cc{F}_\A(X) \ut_j.
\end{equation}

The complete characterization of unbroken strong and weak symmetries of a mixed phase is then as follows. 
\begin{proposition}[Unbroken Strong and Weak Symmetries]\label{def:UnbrokenStrong}
For a mixed state phase with fusion higher categorical symmetry $\C$ given by the condensable algebra $\A$ and associated tensor functor $\cc{F}_\A$, 
\begin{itemize}
    \item $X\in \C$ is an unbroken weak symmetry of the $i$th vacuum if $\cc{F}_\A(X)$ takes a block-diagonal form:
\begin{equation}\cc{F}_\A(X)_{ij}=\cc{F}_\A(X)_{ji}=0,\quad \forall j\neq i.
\end{equation}
\item $X\in \C$ is an unbroken strong symmetry of the $i$th vacuum if it is an unbroken weak symmetry of the $i$th vacuum and furthermore 
    \begin{equation}
        \cc{F}_\A(X)_{ii}\in (\cc{D}_{ii})_0.
    \end{equation}
\end{itemize}
\end{proposition}
As we will verify later in \Cref{sec:2d} and \Cref{sec:TwoVecG}, this definition reproduces precisely the $(H,N)$ data of unbroken symmetries for group symmetries. We will also verify with explicit 1+1d lattice models in \Cref{sec:2d} that the above characterization of unbroken symmetries is also correct for general fusion category symmetries.
\subsection{Relation and Limitations of the Purification}
\label{sec:Pure}

Purification is a useful tool for diagnosing properties of mixed phases, since it allows us to use familiar tools in the study of pure state phases such as (generalized) order parameters. 
In 1+1d we will show in section \ref{sec:2d} that there is an equivalence between the classification  of mixed phases using condensable algebras and canonical purification. In fact it is useful to establish the equivalence for gapped phases of the SymTFT description of the purification \cite{Schafer-Nameki:2025fiy} and the SymTaco 
construction in \cite{Qi:2025tal}. 

In higher dimensions, the pure state SymTFT description is very subtle. However, taking our classification by condensable algebras as a starting point, we can derive -- by folding -- the SymTFT for the pure state. As long as we retain the information of the $\cA$ and the reduced TO $\cZ (\cC)/\cA$, these two descriptions are equivalent.

% We then show that in higher dimensions the purified gapped phase generally loses information about the input mixed phase.  We also provide a mathematical description in terms of the full center of condensable algebras. In the latter description, the loss of information when passing to the purification can be formulated as the problem that taking full center is no longer an injective operation beyond 1+1d. We illustrate this phenomenon with various examples.

\paragraf{Purification from Folding the SymTFT.}
We now discuss how to determine the gapped phase of the purification from folding the SymTFT club-sandwich specified by a condensable algebra $\cA$. 
As discussed in \Cref{sec_mixed_boundary}, purification turns it into a ``gluing boundary condition'' for two copies of the bulk: 
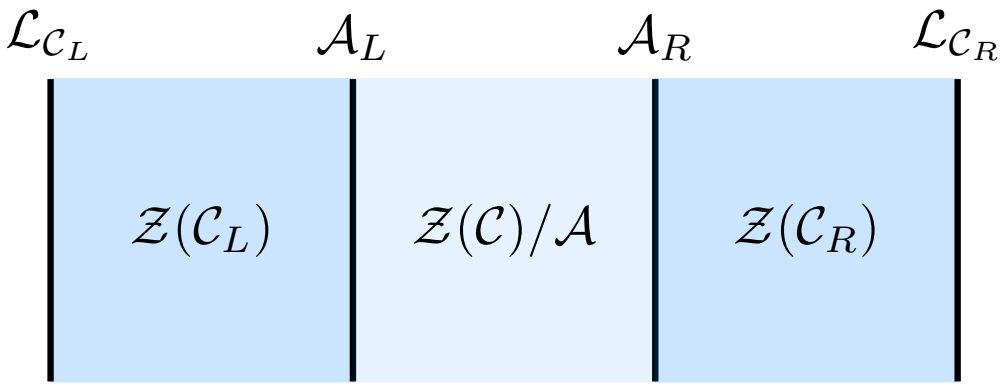
\be\label{DoubledMixedSymTFT}
% \cZ (\cC) \  {\Large|}_\cA \ \cZ (\cC)/\cA \ {\Large|}_{\overline{\cA}}  \  \cZ (\cC)  \,.
\begin{split}
\begin{tikzpicture}
\begin{scope}[shift={(0,0)}]
\draw [SymTFTColores, fill= SymTFTColores, opacity = 0.2] 
(0,0) -- (0,2) -- (2,2) -- (2,0) -- (0,0) ; 
\draw [very thick] (0,0) -- (0,2) ;
\draw [very thick] (2,0) -- (2,2) ;
\node at  (1,1)  {$\cZ(\cC_L)$} ;
\node[above] at (0,2) {$\cL_{\cC_L}$}; 
\node[above] at (2,2) {$\cA_L$}; 
\end{scope}
\begin{scope}[shift={(2,0)}]
\draw [SymTFTColores, fill= SymTFTColores, opacity = 0.1] 
(0,0) -- (0,2) -- (2,2) -- (2,0) -- (0,0) ; 
\draw [very thick] (2,0) -- (2,2) ;
\node at  (1,1)  {$\cZ(\cC)/\cA$} ;
\node[above] at (2,2) {$\cA_R$}; 
% \draw [thick, snake it] (1,0) -- (1,2);
\end{scope}
\begin{scope}[shift={(4,0)}]
\draw [SymTFTColores, fill= SymTFTColores, opacity = 0.2] 
(0,0) -- (0,2) -- (2,2) -- (2,0) -- (0,0) ; 
\draw [very thick] (2,0) -- (2,2) ;
\node at  (1,1)  {$\cZ(\cC_R)$} ;
\node[above] at (2,2) {$\cL_{\cC_R}$}; 
\end{scope}
\end{tikzpicture}
\end{split}
\ee 
We can fold this to get a SymTFT for the doubled system $\cZ (\cC_L \times \cC_R)$ and algebra $\cA_L \otimes \overline{\cA_R}$. The maximally decohered interface is now a gapped boundary of the doubled reduced TO $\cZ (\cC_L \times \cC_R)/(\cA_L \otimes \overline{\cA_R})$
\be
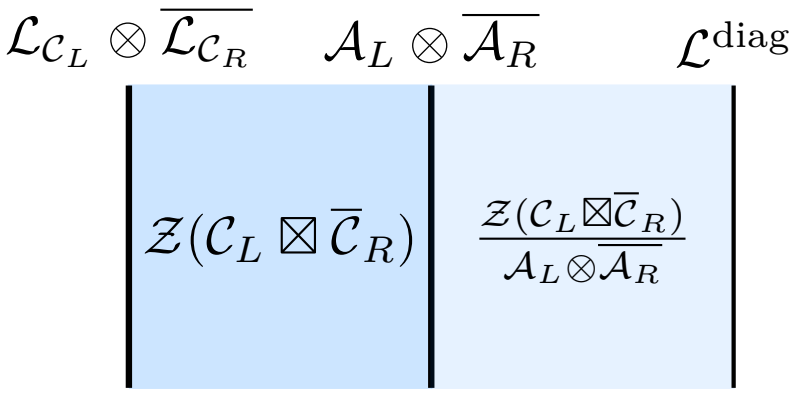
\label{FoldedPure}
\begin{split}
\begin{tikzpicture}
\begin{scope}[shift={(0,0)}]
\draw [SymTFTColores, fill= SymTFTColores, opacity = 0.2] 
(0,0) -- (0,2) -- (2,2) -- (2,0) -- (0,0) ; 
\draw [very thick] (0,0) -- (0,2) ;
\draw [very thick] (2,0) -- (2,2) ;
\node at  (1,1)  {$\cZ(\cC_L\boxtimes \ol{\cC}_R)$} ;
\node[above] at (0,2) {$\cL_{\cC_L} \otimes \overline{\cL_{\cC_R}}$}; 
\node[above] at (2,2) {$\cA_L\otimes \overline{\cA_R}$}; 
\end{scope}
\begin{scope}[shift={(2,0)}]
\draw [SymTFTColores, fill= SymTFTColores, opacity = 0.1] 
(0,0) -- (0,2) -- (2,2) -- (2,0) -- (0,0) ; 
\draw [thick] (2,0) -- (2,2) ;
\node at  (1,1)  {${\cZ(\cC_L\boxtimes \ol{\cC}_R)\over {\cA_L\otimes \overline{\cA_R}}}$} ;
\node[above] at (2,2) {$\cL^{\diag}$}; 
\end{scope}
\end{tikzpicture}
\end{split}
\ee
We collapse the right half of the picture and obtain a single gapped boundary for the doubled SymTFT $\cZ(\cC\boxtimes \cC^{\text{op}})$, which is now determined by a Lagrangian algebra $\cL_\cA\in \cZ(\C_L\boxtimes \overline{\C_R})$. The Lagrangian algebra $\cc{L}_\A$ is related to the input condensable algebra $\A$ by the so-called "full center" construction, which we review in \Cref{app:fullcenter}.  We prove in \Cref{app:fullcenter} that $\cL_\cA$ is given by the full center of the input condensable algebra $\cA$:
\begin{equation}
    \cL_\cA=Z_{\text{full}}(\cA).\label{eq_folding_full_center}
\end{equation}

Physically this provides  a complete determination of the (gapped) pure state topological phase obtained by canonically purifying a mixed topological phase:
\begin{proposal}[Purification]
    Let $\C$ be a fusion $d$-category, $\rho$ be a $\C$-symmetric mixed state phase with condensable algebra $\A\in \cZ(\C)$. The canonical purification $|\sqrt{\rho}\rangle\rangle$ is a $\C\boxtimes \overline{\C}$-symmetric, pure state, gapped, topological phase given by the Lagrangian algebra $Z_{\text{full}}(\A)$. \qed
\end{proposal}

Let us look at some examples. In 1+1d, it is known that taking full center is an injective operation. In other words, different mixed state phases always purify to different pure state phases in 1+1d. Hence a complete characterization of mixed state phases in terms of the folded Lagrangian algebra is possible in 1+1d, 
which we discuss in Section \ref{sec:2d}.

The situation in higher-dimensions is more subtle. E.g. in 2+1d the following situation arises:
\begin{example}\label{ex:2Vec}
      Consider $\C=2\vc$, then condensable algebras in the SymTFT $\cZ(2\vc)=2\vc$ are braided fusion categories. In this case it was proved in \cite{xu2026centers} that the full center is given by 
    \begin{equation}
        Z_{\text{full}}(\B)=\cZ(\B) \,,
    \end{equation}
    where the RHS is now the usual Drinfeld center of a fusion category. 
    
    \begin{corollary}
        Let $\B$ be the pre-modular tensor category of a mixed state topological order, then its canonical purification is a pure state topological order with modular tensor category $\cZ(\B)$.\qed 
    \end{corollary}
    
    However, taking Drinfeld center is not injective. For example, $\Rep(\bZ_2)$ represents the $e$-decohered toric code, and $\svc$ represents the $f$-decohered toric code. However they purify to the same topological order: 
    \begin{equation}
        \cZ(\Rep(\bZ_2))\simeq \cZ(\svc)
    \end{equation}
    are both the toric code. This can be easily verified in a lattice model.
\end{example}
The example shows that only considering the SymTFT for the purification, does not give the correct classification of mixed phases in higher dimensions. However, if we retain the information about the algebra $\cA$ -- in the example, the information about the braided fusion category $\cB$ --  then this correctly reproduces the classification. 
This confirms that the description in terms of the mixed club sandwich SymTFT, i.e. characterization of mixed phases in terms of condensable algebras, is the most succinct characterization.

\section{Classification of 1+1d Mixed Topological Phases }
\label{sec:2d}

In this section we apply our general proposal to 1+1d mixed phases with fusion category symmetry $\cC$, which are characterized by condensable algebras $\cA$ in the SymTFT $\cZ(\cC)$ through the mixed club sandwich. In 1+1d the relevant mathematics, namely condensable algebras in Drinfeld centers of fusion categories and tensor functors out of $\cC$, is well developed. This allows us to make the proposal completely explicit, and to extract new physical consequences from it.

In \Cref{sec:2dClassification} we use the known classification of condensable algebras to read off the symmetry properties of a mixed phase: its unbroken weak and strong symmetries, and the SPT of the unbroken strong symmetry. In 1+1d the unbroken strong symmetry is the kernel of the tensor functor $\cF_\cA$ of \Cref{FAdef}. We verify that for finite group symmetries this reproduces the $(H,N)$ characterization of \Cref{sec_SWSSB}, and we discuss examples with non-invertible symmetries.

In \Cref{sec:strong_weak_anomaly} we use this characterization to introduce \textbf{strong-weak anomalies}. A fusion subcategory $\cC'\subset\cC$ has a strong-weak anomaly if there is no weakly $\cC$-symmetric mixed phase in which $\cC'$ is an unbroken strong symmetry. This notion interpolates between two extremes: for $\cC'=\cC$ it reduces to the ordinary anomaly of $\cC$, while a purely weak symmetry, $\cC'=\vc$, is never anomalous. In between, a sub-symmetry that is non-anomalous by itself can be obstructed from being strong by the ambient symmetry. Examples include the $\bZ_2$ subcategory of $\Ising$, the invertible part $\vc_A$ of a Tambara-Yamagami category $\TY(A)$ with $|A|$ not a perfect square, and non-anomalous subgroups of anomalous group symmetries.

In \Cref{sec:Choi_SymTaco} and \Cref{app:fullcenter} we relate our classification to the existing SymTFT-based classifications that use a pure state description, namely the SymTFT for Choi states \cite{Schafer-Nameki:2025fiy} and the SymTaco \cite{Qi:2025tal}, and show that they are equivalent and classified by condensable algebras.
Finally, in \Cref{sec:im1+1d} we make precise the notion of intrinsically mixed phases in 1+1d, using the identification of mixed phases with gapless phases, and provide examples with non-invertible symmetries.
\subsection{Condensable Algebra Classification of Mixed Phases}
\label{sec:2dClassification}
We now apply our general proposal to 1+1d mixed topological phases with general fusion category symmetries $\cC$. 
The SymTFT associated to $\cC$ has Drinfeld center $\cZ (\cC)$, and a vast literature on the classification of condensable algebra exists.

\paragraf{Group-theoretical Symmetries.}
In particular when $\cZ(\cC) = \cZ (\Vec_G^\omega)$, i.e. up to gauging, is a group-symmetry with anomaly $\omega \in H^3(G, U(1))$, a complete classification of condensable algebras is known \cite{davydov2009modular, davydov2017lagrangian, Gai:2026hjk} and can be computed explicitly using \cite{Warman:2026eml}.  The data characterizing  condensable algebras is 
\be 
\cA (H, N, \gamma, \epsilon)\,,
\ee
where $H<G$, $N$ normal subgroup of $H$ and $\gamma$ is a cocycle on $N$ and $\epsilon$ specifies the action of $H$ on $N$. 
Let us consider a group symmetry $\cC= \Vec_G$ for example, and such an algebra. We can identify the properties of the mixed phase as follows:
$H$ and $N$ precisely correspond to the data specifying the symmetry properties of the mixed phase as in Section \ref{sec:SymProps}. I.e. if $G$ is a weak symmetry then $H$ is the unbroken weak symmetry, and $N$ is a strong symmetry  regarded as an emergent property of the phase. Alternatively, taking the interpretation that $G$ is the strong symmetry, then $H$ is the unbroken weak symmetry, and $N$ is the unbroken strong symmetry. The cocycle $\gamma$ is the SPT of the unbroken strong symmetry $N$  
encoding the multiplication of operators in twisted sector for the strong symmetry. If we denote by $U_n^I$ a truncation of the symmetry operator $U_n$ to an interval $I$, where $n\in N$ is an unbroken strong symmetry, then we have relation
\begin{equation}
    U_n^I\rho=(\cc{O}_n^L\otimes \cc{O}_n^R)\rho
\end{equation}
The SPT class $\gamma$ then encodes the projective representation of $N$ given by the endpoint operators $\cc{O}^L_n$:
\be
\cO^L_{n_1}\cO^L_{n_2}=\gamma(n_1,n_2)\, \cO^L_{n_1n_2}\,
\ee
while $\epsilon$ describes how a weak symmetry $h\in H$ acts on them by linking (conjugation)
\be
    U_h\,\cO_n U_{h^{-1}}=\epsilon(h,n)\, \cO_{hnh^{-1}}\,.
\ee

We can consider other symmetries with the same SymTFT $\cZ (\Vec_G^\omega)$ and ask, what the associated unbroken symmetries of the phase are. For this we need to invoke  \Cref{def:UnbrokenStrong} and \Cref{eg_fusion_cat_strong}: 
the unbroken strong symmetry is the kernel of the tensor functor $\cF_\cA: \cC \to \cD_\cA$, see  \Cref{FAdef}. 

\paragraf{Example: $\Z_2$.} To start with let us discuss the $G=\Z_2$ case 
in the SymTFT language. 
There are three condensable algebras:  
\be\ba 
\cA_1 &= 1 = A (\Z_2, 1) \cr 
\cA_e &= 1\oplus e  = A (1, 1) \cr 
\cA_m &= 1\oplus m  = A(\Z_2, \Z_2) \,.
\ea\ee
The reduced TOs $\cZ_i= \cZ(\Vec_{\Z_2})/\cA_i$ are 
\be
\cZ_1 = \cZ(\Vec_{\Z_2}) \,,\qquad 
\cZ_e = \cZ(\Vec) \,,\qquad 
\cZ_m =  \cZ(\Vec) \,.
\ee
This is consistent with the classification of mixed phases in Example \ref{ex:Z2}. The weak and strong interpretations of the classification are as follows, where $\wk$ is weak and st is strong. The symmetry boundary is $\cA_e$.

\paragraf{$\Z_2$ Weak Mixed Phases.} Viewed as phases with weak $\bZ_2$ symmetry, the interpretation of the algebras is as follows:
\begin{itemize}
\item $A_m$: $\Z_2^\wk$ trivial, emergent $\Z_2$ strong
\item $A_1$: $\Z_2^\wk$ trivial 
\item $A_e$: $\Z_2^\wk$ SSB  
\end{itemize}

\paragraf{$\Z_2$ Strong Mixed Phases.} In turn the same algebras correspond to the following strong symmetric phases: 
\begin{itemize}
\item $A_m$: $\Z_2^{\text{st}}$ strong trivial 
\item $A_1$:  SWSSB
\item $A_e$: $\Z_2^{\text{st}}$ SSB (strong to nothing)  
\end{itemize}

\paragraf{Unbroken Strong Symmetry in 1+1d.}
The definition of unbroken strong symmetry in general dimensions has been given in \Cref{sec:strong symmetry def}. We now specialize to 1+1d. According to \Cref{eg_fusion_cat_strong}, for a mixed phase with fusion category symmetry $\C$ and associated tensor functor $\cc{F}_\A: \C\to \D$, the unbroken strong symmetry lies in the kernel of the functor $\ker(\cc{F}_\A)$. In the presence of SSB, the unbroken strong symmetry of each vacuum needs to be calculated separately as explained in \Cref{def:UnbrokenStrong}.

We now show that for invertible finite group symmetries this definition is consistent with the classification of symmetry breaking in terms of the triple $(G,H,N)$ given in \Cref{sec_SWSSB}.

\begin{example}[Finite group symmetry]
A non-anomalous finite group $G$ symmetry is described by the fusion category $\vc_G$. The condensable algebras in the SymTFT $\cZ(\vc_G)$ are completely classified \cite{davydov2009modular, davydov2017lagrangian, Gai:2026hjk}. They can be parameterized as $\A(H,N,\eta,\epsilon)$, where $H<G$, $N\lhd H$ and $\eta,\epsilon$ are cohomological data. We now show that \Cref{def:UnbrokenStrong} recovers $(H,N)$ as the unbroken weak and strong symmetries of \Cref{sec_SWSSB}.

The reduced topological order is $\cZ(\vc_G)/\A\cong\cZ(\vc^\omega_{H/N})$ for a 3-cocycle $\omega\in Z^3(H/N,U(1))$ determined by $(\eta,\epsilon)$ \cite{Gai:2026hjk, Warman:2026eml}. It is convenient to repackage $(\eta,\epsilon)$ as the pair $(\omega,\beta)$, where $\beta\in C^2(H,U(1))$ trivializes the pullback of $\omega$ along the projection $\pi: H\to H/N$, i.e.\ $d\beta=\pi^*\omega$; in particular $\eta=\beta|_N$. This is precisely the data of a tensor functor $F_\beta:\vc_H\to\vc^\omega_{H/N}$, $h\mapsto\pi(h)$, with tensor structure $\beta$. The interface $\cc{I}_\A$ is then labeled by the $\vc_G$-$\vc^\omega_{H/N}$ bimodule category
\be
    \cM=\vc_G\boxtimes_{\vc_H}\vc^\omega_{H/N}\simeq\vc_{G/N}\,,
\ee
where $\vc^\omega_{H/N}$ is a left $\vc_H$-module via $F_\beta$. Its simple objects are the cosets $xN$, with $G$ acting by left multiplication and $H/N$ by right multiplication, $xN\cdot hN=xhN$.

Collapsing the left half of the club-sandwich, the symmetry boundary $\cL_\C=\vc_G$ fuses with the interface into the $\cZ(\vc^\omega_{H/N})$ boundary $\vc_G\boxtimes_{\vc_G}\cM\simeq\cM$, so that $\cD=\End_{\vc^\omega_{H/N}}(\cM)$. Choose representatives $g_1=e,g_2,\dots,g_{|G/H|}$ of the cosets $G/H$. As a right $\vc^\omega_{H/N}$-module, $\cM=\bigoplus_i\cM_i$ with $\cM_i\simeq\vc^\omega_{H/N}$ spanned by the cosets $g_ihN$. A direct calculation then shows that
\be
    \cD\simeq\Mat_{|G/H|}\big(\vc^\omega_{H/N}\big)\,,\quad \ut_\cD=\textstyle\bigoplus_{i}\ut_i\,,
\ee
so there are $|G/H|$ vacua labeled by the cosets $g_iH$, with $\cD_{ii}\simeq\vc^\omega_{H/N}$. The tensor functor $\cc{F}_\A$ is the left $G$-action on $\cM$:
\be
    \cc{F}_\A(g)_{ij}=\begin{cases}\pi\big(g_i^{-1}gg_j\big)\,, & gg_jH=g_iH\,,\\ 0\,, & \text{otherwise}\,,\end{cases}
\ee
with monoidal structure built from $\beta$ and $\omega$, which we will not need.

Applying \Cref{def:UnbrokenStrong} to the $i$th vacuum:
\begin{itemize}
    \item $g$ is an unbroken weak symmetry iff $\cc{F}_\A(g)$ does not mix the $i$th block with the others, i.e.\ $gg_iH=g_iH$, or equivalently $g\in g_iHg_i^{-1}$.
    \item For such $g$, $\cc{F}_\A(g)_{ii}=\pi(g_i^{-1}gg_i)$ is an invertible object of the fusion 1-category $\cD_{ii}$, for which $(\cD_{ii})_0=\vc$. Hence $g$ is an unbroken strong symmetry iff $\pi(g_i^{-1}gg_i)=1$, i.e.\ $g\in g_iNg_i^{-1}$.
\end{itemize}
The unbroken weak and strong symmetries of the vacuum $g_iH$ are therefore $g_iHg_i^{-1}$ and $g_iNg_i^{-1}$, and those shared by all vacua are $\cap_{i}g_iHg_i^{-1}$ and $\cap_{i}g_iNg_i^{-1}$. This matches the description in \Cref{sec_SWSSB}. 
\end{example}

\begin{example}\label{eg_RepS3}[Non-Invertible $\Rep(S_3)$ Symmetry] 
Let $\cC= \Rep(S_3)$, which is a non-invertible symmetry generated by the trivial, sign and 2d irreps $1, P, E$ with $E^2 = 1\oplus P \oplus E$. 
We consider two of its tensor functors (see \cite{Antinucci:2025fjp}), obtained from the algebras
\be \ba
\cA_P=& \cA(\Z_3,1) = 1\oplus P \cr
\cA_E=& \cA(\Z_2,1) = 1\oplus E 
\ea\ee 
that map 
\be \label{eq:FP}
\ba
\cF_{1\oplus P}:\quad  \Rep (S_3) &\to \Rep (\Z_3) \cr 
P &\to 1 \cr 
E & \to \omega \oplus \omega^2
\ea
\ee
and
\be \label{eq:FE}
\ba
\cF_{1\oplus E}:\quad  \Rep (S_3) &\to \Rep (\Z_2) \cr 
P &\to \eta \cr 
E & \to 1\oplus \eta 
\ea
\ee
where $\omega$ and $\eta$ respectively generate $\Rep(\Z_3)$ and $\Rep(\Z_2)$.
In the case of $\cA_P$ the kernel is generated by $P$ and there is a strong $\Rep (\Z_2)$ symmetry.

\paragraf{Lattice Realization.}
This can be explicitly seen by considering the corresponding density matrices. Denote
\be
    S_3=\langle a, b \;|\; a^3=b^2=\id\,,\quad bab=a^2\rangle
\ee
with the following representation matrices:
\be\ba
    \cD_P(a)&=1\,, & \cD_P(b)&=-1\,,\cr
    \cD_E(a)&=\begin{pmatrix}
        \omega & 0 \\ 
        0 & \omega^2
    \end{pmatrix}\,, &
    \cD_E(b)&=\begin{pmatrix}
        0 & 1 \\
        1 & 0
    \end{pmatrix}
\ea\ee
We consider a periodic lattice model on $L$ sites, with local Hilbert space spanned by $\{\ket{g}\;:\;g\in S_3\}$ and the lattice operators $Z_\Gamma$ for $\Gamma\in \Rep(S_3)$ acting as:
\be
    Z_\Gamma \ket{g}=\cD_\Gamma(g)\ket{g}\,.
\ee
The $\Rep(S_3)$ symmetry operators are defined to be
\be \label{eq:SGammaRepS3}
    \cS_\Gamma \ket{g_1,\cdots,g_L}=\chi_\Gamma(g_1\cdots g_L)\ket{g_1,\cdots,g_L} \,,
\ee
with $\chi_\Gamma=\Tr\,\cD_\Gamma$ the character of $\Gamma$ \cite{Schafer-Nameki:2025fiy}.
The density matrices can be derived as we explained in \Cref{sec:GaplessRelation}. 

For $\cA_P$, the Hamiltonian $H^\cA=-J\sum_j p^\cA_j$ in \Cref{eq_full_Hamiltonian} is minus the sum of the projectors onto $\langle a\rangle\cong\Z_3$ (see e.g. \cite{Bhardwaj:2024kvy,Schafer-Nameki:2025fiy}):
\be
    p^{(\Z_3)}_{j}=\frac{1}{2}\lb \bbI+Z_P\rb_j
\ee
hence the fixed-point density matrix for the mixed phase is:
\be\ba \label{eq:rhoAP}
    \rho_{\cA_P}^{\Rep(S_3)} &= \prod_j p^{(\Z_3)}_{j} = \prod_j \frac{1}{2}\lb \bbI+Z_P\rb_j \cr
    &\propto \!\!\! \sum_{I_n\in\{0,1,2\}} \!\!
    |a^{I_1}, \cdots, a^{I_L} \rangle \langle a^{I_1}, \cdots, a^{I_L} |\,.
\ea\ee
In agreement with \Cref{eq:FP}, the $\cS_P$ symmetry is strong since all states in \Cref{eq:rhoAP} have holonomy in $\Z_3$ on which $P$ acts trivially:
\be
\cS_P \rho_{\cA_P}^{\Rep(S_3)}=\rho_{\cA_P}^{\Rep(S_3)}
\ee
while, from \Cref{eq:SGammaRepS3},
\be
\cS_E |a^{I_1}, \!\cdots\!, a^{I_L} \rangle\!=\!
\begin{cases}
    +2|a^{I_1}, \!\cdots\!, a^{I_L}\rangle \;\text{if}\;\prod_n a^{I_n}=\id\,,\\
    -1|a^{I_1}, \!\cdots\!, a^{I_L}\rangle \;\text{if}\;\prod_n a^{I_n}\in\{a,a^2\}\,.
\end{cases}
%\chi_E(a^{I_1} \cdots a^{I_L})|a^{I_1} \cdots a^{I_L} \rangle
\ee
so $\cS_E$ is only weak
\be
   \cS_E \rho_{\cA_P}^{\Rep(S_3)} = \rho_{\cA_P}^{\Rep(S_3)} \cS_E\,.
\ee

For $\cA_E$, the Hamiltonian $H^\cA=-J\sum_j p^\cA_j$ in \Cref{eq_full_Hamiltonian} is minus the sum of the projectors onto $\langle b\rangle\cong\Z_2$ (see e.g. \cite{Bhardwaj:2024kvy,Schafer-Nameki:2025fiy}):
\be
    p^{(\Z_2)}_{j}=\frac{1}{3}\left[\mathbb I_{j}+\sum_{IJ} \left(Z_{E,j}\right)_{IJ} \right]
\ee
hence the density matrix is:
\be\ba \label{eq:rhoAE}
    \rho_{\cA_E}^{\Rep(S_3)} &= \prod_j p^{(\Z_2)}_{j} \propto \!\!\! \sum_{I_n\in\{0,1\}} \!\!
    |b^{I_1}, \cdots, b^{I_L} \rangle \langle b^{I_1}, \cdots, b^{I_L} |
\ea\ee
In this case, in agreement with \Cref{eq:FE}, neither $\cS_P$, nor $\cS_E$ are strong, but only weak
\be
\cS_P \rho_{\cA_E}^{\Rep(S_3)} = \rho_{\cA_E}^{\Rep(S_3)} \cS_P\,,\quad 
\cS_E \rho_{\cA_E}^{\Rep(S_3)} = \rho_{\cA_E}^{\Rep(S_3)} \cS_E
\ee
since \Cref{eq:rhoAE} contains states with holonomy in $\{\id,b\}$ with 
\be
\chi_P(\id)=1,\quad \chi_P(b)=-1\,,\quad
\chi_E(\id)=2,\quad \chi_E(b)=0\,,
\ee
hence
\be
    \cS_\Gamma\rho_{\cA_E}^{\Rep(S_3)} = \rho_{\cA_E}^{\Rep(S_3)} \cS_\Gamma\,,\quad \Gamma=P,E\,.
\ee
% From \Cref{eq:FE}, we see however, that there is one ``component'' of $\cS_E$ which is strong. This is the trivial irrep in the decomposition $E|_{\Z_2}=1\oplus\eta$. Denoting
% \be
% \cS_\Gamma^{IJ} \ket{g_1,\cdots,g_L}=\cD_\Gamma^{IJ}(g_1\cdots g_L)\ket{g_1,\cdots,g_L}\,,
% \ee
% and with the basis choices above, the ``emergent'' strong symmetry in this phase is 
% \be
% \cS_E^{(1)}:=\frac{1}{2}(\cS_E^{11}+\cS_E^{12}+\cS_E^{21}+\cS_E^{22})\,,
% \ee
% which is $+1$ on states with holonomy in $\{\id,b\}$, and hence acts trivially on $\rho_{\cA_E}^{\Rep(S_3)}$
% \be
% \cS_E^{(1)} \rho_{\cA_E}^{\Rep(S_3)} = \rho_{\cA_E}^{\Rep(S_3)} \,.
% \ee
In summary, we have shown explicit examples of condensable algebras with their associated tensor functors and mixed-state density matrices with non-invertible weak and strong symmetries. Examples with $\Rep(S_3)$ strong symmetry, computed from the doubled SymTFT can be found in \cite{Schafer-Nameki:2025fiy}.
\end{example}

\subsection{Strong-Weak Anomalies}\label{sec:strong_weak_anomaly}

Here we develop a general theory of \textbf{strong-weak anomalies} for mixed phases, motivated by a phenomenon observed in the following Ising symmetry example.

\begin{example}[Non-Invertible $\Ising$ Symmetry]\label{eg:Ising}
Consider the $\Ising=\{1,\eta,D\}$ fusion category, with fusion rules
\be\ba \label{eq:Ising_fusions}
    \eta\otimes\eta&=1\,,\quad \eta\otimes D = D \otimes \eta = D\,,\cr
    D\otimes D &= 1 \oplus \eta\,.
\ea\ee
The SymTFT is $\cZ(\Ising)=\Ising\boxtimes\ol{\Ising}$, whose objects we take to be generated by $\{1,\psi,\sigma\}\boxtimes\ol{\{1,\psi,\sigma\}}$ with fusions as in \Cref{eq:Ising_fusions} with $\eta,D$ replaced by $\psi,\sigma$ or $\ol{\psi},\ol{\sigma}$ respectively.

We list below the three condensable algebras in $\cZ(\Ising)$ \cite{Bhardwaj:2023idu,Bhardwaj:2023bbf,Antinucci:2025fjp} and the corresponding functors:

The first is the trivial condensable algebra
\be
    \cA_1=1
\ee
with functor
\be
    \cF = \id : \Ising \to \Ising\,,
\ee
and the phase is the $\Ising$ weak trivial phase (locally indistinguishable from the $\Ising$ SWSSB of \cite{Schafer-Nameki:2025fiy}).

The second is
\be
    \cA_{\psi\ol{\psi}} = 1 \oplus \psi\ol{\psi}\,,
\ee
with reduced symmetry a multi-fusion category. The gapless phase has two universes, which we label by $e,m$ and the multi-fusion category is
\be\ba
    \cD& = \cD_{ee} \oplus \cD_{mm} \oplus \cD_{em} \oplus \cD_{me} \,,    \cr
    \cD& = \Rep(\Z_2) \oplus \Vec_{\Z_2} \oplus \Vec \oplus \Vec\,.
\ea\ee
We denote by $\eta_{e}$ the $\Rep(\Z_2)$ generator, by $\eta_{m}$ the $\Vec_{\Z_2}$ generator and by $D_{em},D_{me}$ universe changing operators, that obey the $\Ising$ fusion rules 
\be
D_{em}\otimes D_{me}=1\oplus \eta_{e} \,,\quad 
D_{me}\otimes D_{em}=1\oplus \eta_{m}\,.
\ee
The functor maps the $\Ising$ generators to
\be
    \cF(\eta)=
    \begin{pmatrix}
    \eta_e & 0 \\
    0 & \eta_m
    \end{pmatrix}\,,\quad
    \cF(D)=
    \begin{pmatrix}
        0 & D_{em} \\
        D_{me} & 0
    \end{pmatrix}
\ee
The resulting phase therefore is an SSB for the duality $D$ and has preserved weak $\Z_2$.

Finally, we have the $\Ising$ symmetry Lagrangian algebra
\be
    \cA_{\Ising}=1\oplus \psi\ol{\psi} \oplus \sigma \ol{\sigma}\,.
\ee
Closing the SymTFT sandwich gives a pure-state phase with three vacua, whose topological defects form the multi-fusion category $\cD=\Mat_3(\Vec)$ of $3\times 3$ matrices valued in $\Vec$. Since every object of $\Vec$ is a direct sum of copies of its unique simple object $\mathbb{C}$, an object of $\cD$ is fixed up to isomorphism by the dimensions of its entries, so we write it as a $3\times 3$ matrix with entries in $\Z_{\geq 0}$. 
The functor maps the $\Ising$ generators to
\be
    \cF(\eta)=
    \begin{pmatrix}
    1 & 0 & 0 \\
    0 & 0 & 1 \\
    0 & 1 & 0
    \end{pmatrix}\,,\quad
    \cF(D)=
    \begin{pmatrix}
        0 & 1 & 1 \\
        1 & 0 & 0 \\
        1 & 0 & 0
    \end{pmatrix}\,.
\ee
This describes the pure-state $\Ising$ SSB phase.

We remark that $\Ising$ is anomalous as a strong symmetry, while it is non-anomalous as a weak symmetry. 
Furthermore, it is not possible to preserve weak duality and strong $\Z_2$, in agreement with the property that $\Z_2$ is not a normal subcategory of $\Ising$ \cite{Antinucci:2025fjp} and the weak-duality strong $\Z_2$ analysis from the SymTFT for Choi states of \cite{Schafer-Nameki:2025fiy}.
\end{example}

\paragraf{Strong-Weak Anomalies.} Now we provide the general theory. Recall for a fusion category symmetry $\C$, we say it is non-anomalous if it admits a fiber functor: 
\begin{equation}
    \C\to \vc.
\end{equation}
Otherwise we say it is anomalous.  An anomalous symmetry, such as an anomalous group symmetry $\vc_G^\omega$, is incompatible with any gapped phase with unique vacuum. However, it is always compatible with a mixed phase with unique vacuum. Namely we can consider the identity functor:
\begin{equation}
    \id_\C: \C\to \C
\end{equation}
which corresponds to the trivial condensable algebra $\A_1=\ut\in \cZ(\C)$. By the definition unbroken symmetry \Cref{def:UnbrokenStrong}, we have $\C^{\mathrm{st}}=\ker(\id_\C)=\vc$. Hence this trivial condensable algebra describes a mixed phase with a full weak $\C$-symmetry, or equivalently a fully $\C$-SWSSB phase. Therefore any fusion category symmetry is compatible with a mixed phase with unique vacuum. A more interesting question can be asked as follows: If we specify a sub-symmetry $\C'\subset \C$ and demand $\C'$ to be an unbroken strong symmetry, is this compatible with a mixed phase with unique vacuum (with no weak symmetry breaking)?
\begin{definition}
    Let $\C$ be a fusion category and $\C'\subset \C$ be a fusion sub-category, then we say the pair $(\C,\C')$ has \textbf{strong-weak anomaly} if there is no weakly $\C$-symmetric phase with unbroken weak $\cC$ and unbroken strong $\C'$ symmetry. Otherwise we say the pair $(\C, \C')$ has no strong-weak anomaly. 
\end{definition}

According to the classification of mixed phases and the general definition of unbroken strong symmetry given in \Cref{def:UnbrokenStrong}, the pair $(\C, \C')$ is non-anomalous if and only if $\C'$ can be a fusion sub-category of a kernel, i.e., if and only if there exists a tensor functor $\cc{F}: \C\to \cD$ such that $\C'\subset \ker(\cc{F})$.  

\begin{example}
    [Strong Symmetry Anomalies are Ordinary Anomalies] Take the pair $(\C, \C)$, then this pair is non-anomalous if there is a dominant tensor functor 
    \begin{equation}
        \cc{F}: \C\to \cD
    \end{equation}
    such that $\ker(\cc{F})\supset \C$. However this is possible if and only if $\cD=\vc$. Therefore strong-weak anomaly of $(\C, \C)$ is the same as the usual notion of anomaly of the symmetry $\C$. 
\end{example}
\begin{example}
    [Weak Symmetries are Non-anomalous] The pair $(\C, \vc)$ is always non-anomalous since $\vc$ is the kernel of the identity functor  $\id_\C: \C\to \C$. In this sense we say \textbf{ a weak $\C$-symmetry is always non-anomalous.}
\end{example}
\begin{example}
Consider $\C=\vc_G^\omega$ and $\C'=\vc_K^{\omega|_K}$ for a subgroup
$K\leq G$. Let $\cc{N}(K)=\langle gKg^{-1}\mid g\in G\rangle$ be its
normal closure and let $q:G\to G/\cc{N}(K)$ be the quotient map. The pair
$(\C,\C')$ is non-anomalous if and only if $[\omega]$ descends to
$G/\cc{N}(K)$, i.e., if and only if $[\omega]=q^*[\bar\omega]$ for some
$[\bar\omega]\in H^3(G/\cc{N}(K),U(1))$. Indeed, a tensor functor out of
$\vc_G^\omega$ sends invertible objects to invertible objects, and identifies $[\omega]$ with the pullback of the associator class
of its image. If the functor trivializes $K$, the induced group homomorphism
factors through $q$. Conversely, any such descent equips $q$ with a tensor
functor $\vc_G^\omega\to\vc_{G/\cc{N}(K)}^{\bar\omega}$ whose kernel
contains $\C'$. 

For example, take $G=\bZ_2^a\times\bZ_2^b$ with generators $a,b$ and
dual characters $x,y\in H^1(G,\bZ_2)$. Let $[\omega]=(-1)^{x^2y}$,
where the exponent denotes the cup product. This class restricts trivially
to both $\langle a\rangle$ and $\langle b\rangle$, but restricts to the
nontrivial class on $\langle ab\rangle$: there both $x$ and $y$ restrict
to the generator $t$, and $(-1)^{t^3}$ generates $H^3(\bZ_2,U(1))$.
Since $b$ and $ab$ have the same image in $G/\langle a\rangle$, a class
descending to this quotient would have identical restrictions along these
two generators. Hence $(\vc_G^\omega,\vc_{\langle a\rangle})$ has a
strong-weak anomaly. Physically, although $\langle a\rangle$ is itself
non-anomalous, no mixed phase with a unique vacuum and full weak
$\vc_G^\omega$ symmetry can preserve $\langle a\rangle$ as an unbroken
strong symmetry.
\end{example}
\begin{example}
    Take the pair $(\Ising, \vc_{\bZ_2})$, where the $\vc_{\bZ_2}$ contains the invertible symmetries in $\Ising$. Then this pair has strong-weak anomaly according to \Cref{eg:Ising}. Although the $\vc_{\bZ_2}$ sub-category of $\Ising$ is itself non-anomalous, it can not be a strong symmetry of any $\Ising$-symmetric mixed phase. 
\end{example}
\begin{example}[Duality-enforced Strong-Weak Anomaly]
More generally, consider a Tambara--Yamagami category $\TY(A)$ and its
subcategory of invertible objects $\vc_A$. We claim that if $|A|$ is
not a perfect square, then $(\TY(A),\vc_A)$ has a strong-weak anomaly.
Indeed, the duality object $m$ satisfies
\[
    m\otimes m^*\simeq\bigoplus_{a\in A}a.
\]
If $\vc_A\subseteq\ker(\cc{F})$ for some tensor functor $\cc{F}$, then
$X=\cc{F}(m)$ satisfies $X\otimes X^*\simeq\ut^{\oplus |A|}$.
For any simple summands $Y,Z$ of $X$, the nonzero object $Y\otimes Z^*$
is therefore a sum of copies of $\ut$. By rigidity, the multiplicity of
$\ut$ is $\dim\operatorname{Hom}(Z,Y)$. Hence $Y\simeq Z$ and
$Y\otimes Y^*\simeq\ut$. It follows that $X\simeq Y^{\oplus n}$ for
some invertible $Y$, so $|A|=n^2$. Thus, when $|A|$ is not a square,
no mixed phase with a unique vacuum and full weak $\TY(A)$ symmetry can
preserve $A$ as an unbroken strong symmetry, even though $\vc_A$ itself
admits a fiber functor.

The square-order case can behave differently. For example, take
$\TY(A)=\operatorname{Rep}(D_8)$, where $D_8$ is the dihedral group of
order eight and $A=\bZ_2\times\bZ_2$. Restriction to the center has
kernel $\operatorname{Rep}(D_8/Z(D_8))=\vc_A$, since the representations
trivial on the center are precisely the sums of the four one-dimensional
representations. Hence this pair has no strong-weak anomaly.
\end{example}

\subsection{Relation to SymTFT for Choi States and SymTaco} \label{sec:Choi_SymTaco}

We now connect the general proposal of Section \ref{sec:Proposal}, which we discussed in 1+1d in Section \ref{sec:2dClassification}, to existing, SymTFT-related classifications that are based on the pure state description:
\begin{itemize}
\item SymTFT for Choi states \cite{Schafer-Nameki:2025fiy}
\item SymTaco \cite{Qi:2025tal}
\end{itemize}
The SymTFT for Choi states \cite{Schafer-Nameki:2025fiy} provides (under reasonable conditions) a necessary and sufficient set of conditions for gapped phases with strong symmetry, whereas the SymTaco \cite{Qi:2025tal} thus far has not been shown to provide a complete classification. We prove in \Cref{app:fullcenter} that the two descriptions are equivalent. 
Furthermore, they both have a direct connection to the mixed club sandwich, i.e. are classified by condensable algebras. This is fairly obvious in the SymTaco, but requires some work for the SymTFT for Choi states.  

We assume throughout in this section that the algebras are uniquely determined in terms of their objects (i.e. we do not consider twin algebras). 

\paragraf{SymTFT for Choi States.} \cite{Schafer-Nameki:2025fiy}  Consider $\cZ (\cC_L \times \cC_R) = \cZ (\cC) \boxtimes \overline{\cZ (\cC)}$. Then the symmetry boundary for strong $\cC$ symmetry is given by
\be
\cL_{\text{strong}} = \cL_L^{\sym,\cC}\otimes \cL_{R}^{\sym,\cC}\,.
\ee

Gapped boundary conditions in the SymTFT sandwich 
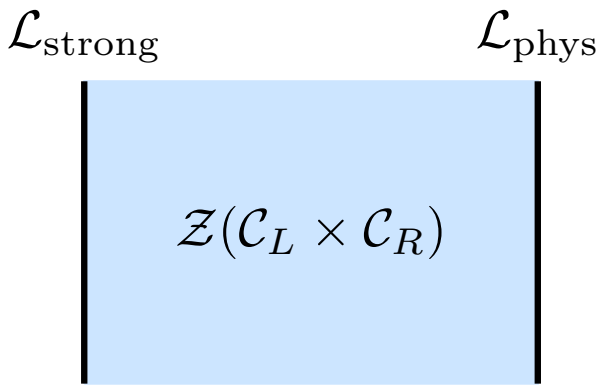
\be \label{SymTFTMixed}
\begin{split}
\begin{tikzpicture}
\begin{scope}[shift={(0,0)}]
\draw [SymTFTColores, fill= SymTFTColores, opacity = 0.2] 
(0,0) -- (0,2) -- (3,2) -- (3,0) -- (0,0) ; 
\draw [very thick] (0,0) -- (0,2) ;
\draw [very thick] (3,0) -- (3,2) ;
\node at  (1.5,1)  {$\cZ(\cC_L\times \cC_R)$} ;
\node[above] at (0,2) {$\cL_{\text{strong}}$}; 
\node[above] at (3,2) {$\cL_\phys$}; 
\end{scope}
\end{tikzpicture}
\end{split}
\ee 
are described by Lagrangian algebras of $\cZ (\cC) \boxtimes \overline{\cZ (\cC)}$
\be
\mathcal{L}=\bigoplus_{a_L,b_R} n_{a_L,b_R}\, a_L b_R\,.
\ee
The necessary requirements for this boundary condition to give rise to a positive semidefinite density matrix are:
\begin{enumerate}
    \item SWAP$^*$ invariance 
    \be \label{eq:swap-star}
    n_{a_L,b_R} = n_{\ol{b}_L,\ol{a}_R}\,,
    \ee
    \item Positive semidefiniteness of the matrix of coefficients
    \be \label{eq:positivity}
    M= (n_{a_L, \ol{b}_R}) \geq 0\,,
    \ee
    i.e. all principal minors have non-negative determinants, in particular
    \be
    n_{a_L,b_R}^{\,2}\leq n_{a_L,\ol{a}_R}n_{\ol{b}_L,b_R}\,.
    \ee
\end{enumerate}
If $\cL$ contains a condensable algebra $\cA_L\boxtimes\cA_R$, we require these conditions both for $\cL$ as a Lagrangian algebra of $\cZ (\cC) \boxtimes \overline{\cZ (\cC)}$ and for $\cL$ as a Lagrangian algebra of the reduced SymTFT obtained by condensing $\cA_L\boxtimes\cA_R$.
The conditions which (under reasonable assumptions) are also sufficient to ensure the density matrix is positive semidefinite will be provided in \cite[v2]{Schafer-Nameki:2025fiy}.

\paragraf{SymTaco.} \cite{Qi:2025tal}
In contrast, the SymTaco starts with the strong symmetry SymTFT $\cZ (\cC)$ and considers not necessarily maximal, condensable (i.e. connected \'etale) algebras $\cA$ and an interface similar to Section \ref{sec:Pure}, 
\be
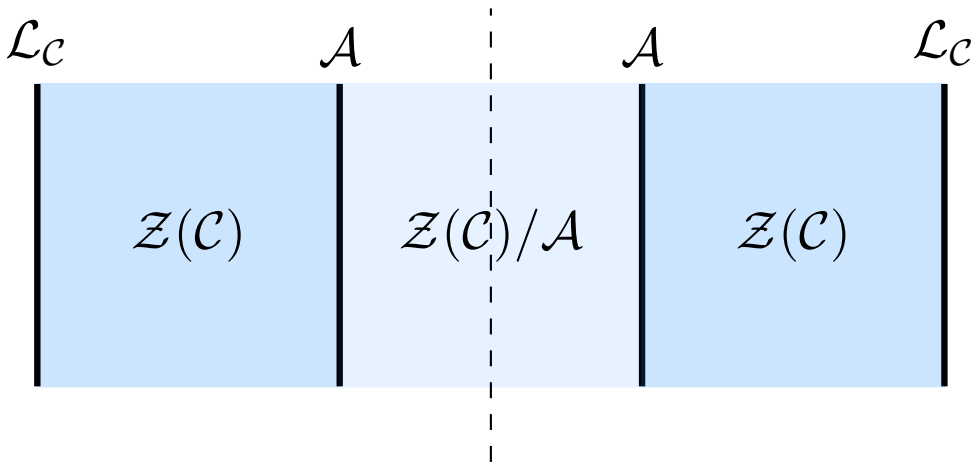
\label{OpenTaco}
% \cZ (\cC) \  {\Large|}_\cA \ \cZ (\cC)/\cA \ {\Large|}_{\overline{\cA}}  \  \cZ (\cC)  \,.
\begin{split}
\begin{tikzpicture}
\begin{scope}[shift={(0,0)}]
\draw [SymTFTColores, fill= SymTFTColores, opacity = 0.2] 
(0,0) -- (0,2) -- (2,2) -- (2,0) -- (0,0) ; 
\draw [very thick] (0,0) -- (0,2) ;
\draw [very thick] (2,0) -- (2,2) ;
\node at  (1,1)  {$\cZ(\cC)$} ;
\node[above] at (0,2) {$\cL_{\cC}$}; 
\node[above] at (2,2) {$\cA$}; 
\end{scope}
\begin{scope}[shift={(2,0)}]
\draw [SymTFTColores, fill= SymTFTColores, opacity = 0.1] 
(0,0) -- (0,2) -- (2,2) -- (2,0) -- (0,0) ; 
\draw [very thick] (2,0) -- (2,2) ;
\node at  (1,1)  {$\cZ(\cC)/\cA$} ;
\node[above] at (2,2) {$\cA$}; 
\draw [dashed] (1,-0.5) -- (1,2.5);
\end{scope}
\begin{scope}[shift={(4,0)}]
\draw [SymTFTColores, fill= SymTFTColores, opacity = 0.2] 
(0,0) -- (0,2) -- (2,2) -- (2,0) -- (0,0) ; 
\draw [very thick] (2,0) -- (2,2) ;
\node at  (1,1)  {$\cZ(\cC)$} ;
\node[above] at (2,2) {$\cL_\cC$}; 
\end{scope}
\end{tikzpicture}
\end{split}
\ee 
% Folding this in the middle TO gives rise to 
% \be
% \label{ClosedTaco}
% \begin{split}
% \begin{tikzpicture}
% \begin{scope}[shift={(0,0)}]
% \draw [SymTFTColores, fill= SymTFTColores, opacity = 0.2] 
% (0,0) -- (0,2) -- (2,2) -- (2,0) -- (0,0) ; 
% \draw [very thick] (0,0) -- (0,2) ;
% \draw [very thick] (2,0) -- (2,2) ;
% \node at  (1,1)  {$\cZ(\cC_L\times \ol{\cC}_R)$} ;
% \node[above] at (0,2) {$\cL_{\cC} \otimes \cL_\cC$}; 
% \node[above] at (2,2) {$\cA\otimes \overline{\cA}$}; 
% \end{scope}
% \begin{scope}[shift={(2,0)}]
% \draw [SymTFTColores, fill= SymTFTColores, opacity = 0.1] 
% (0,0) -- (0,2) -- (2,2) -- (2,0) -- (0,0) ; 
% \draw [very thick] (2,0) -- (2,2) ;
% \node at  (1,1)  {${\cZ(\cC_L\times \ol{\cC}_R)\over {\cA\otimes \overline{\cA}}}$} ;
% \node[above] at (2,2) {$\cL_\diag$}; 
% \end{scope}
% \end{tikzpicture}
% \end{split}
% \ee
Folding this into a taco then gives a left boundary that is the Lagrangian algebra $\cL_\strong$ of the doubled SymTFT. 
The description by condensable algebras, the SymTFT for Choi states \cite{Schafer-Nameki:2025fiy} and the SymTaco \cite{Qi:2025tal} are all equivalent in 1+1d. 
Indeed, in \Cref{app:fullcenter}, we prove that the mixed-state Lagrangian algebras of the SymTFT for Choi states \cite{Schafer-Nameki:2025fiy} are in one-to-one correspondence to the condensable algebra based classification of the Symmetry Taco \cite{Qi:2025tal} and the current paper. Hence our proposal in \Cref{sec:Proposal} of classifying mixed phases by condensable algebras $\cA$ of $\cZ(\cC)$, agrees with the known previous works in 1+1d.
However there are crucial limitations in higher dimensions, as we discussed in Section \ref{sec:Pure}, where instead the description of this paper in terms of condensable algebras provides a complete characterization.

\begin{table*}
\centering
\renewcommand{\arraystretch}{1.3}
\begin{tabular}{|c|c|c|}
\hline
Topological defect $a\in\cZ(\cC)$ & Gapless phase correlator & Mixed phase correlator\\
\hline
\makecell{condensed on $\fB^\phys$ and $\fB^\sym$ \\ $a\subseteq\cA$, $a\subseteq\cL_\cC$} & \makecell{$V_a\sim O(1)$ \\ symmetry spontaneously broken} & \makecell{$C^a\sim O(1)$\,,\quad $R_1^a\sim O(1)$ \\ weak symmetry spontaneously broken} \\
\hline
\makecell{condensed on $\fB^\phys$ and not on $\fB^\sym$ \\ $a\subseteq\cA$, $a\not\subseteq\cL_\cC$} & \makecell{$V_a\sim O(1)$ \\ string order parameter} & \makecell{$C^a\sim O(1)$\,,\quad $R_1^a\sim O(1)$ \\ string order parameter} \\
\hline
\makecell{deconfined, not condensed \\ 
$a\subseteq\cZ(\cC')$, $a\not\subseteq\cA$, $a\subseteq\cL_\cC$} & \makecell{$V_a\sim|x-y|^{-2\Delta_b}$ \\ symmetry acts on the gapless \\ degrees of freedom} & \makecell{$C^a=0$\,,\quad $R_1^a\sim O(1)$ \\  weak symmetry preserved \\ strong symmetry broken \\} \\
\hline
\end{tabular}
\caption{Given a condensable algebra $\cA$, we summarize the correspondence between the symmetry properties of a gapless phase and the mixed phase $\rho_\cA$ in 1+1d. Here, $a\in\cZ(\cC)$ is a topological defect with patch operator $\cP_a$. String order parameters can be used to distinguish different SPT phases or average SPT (ASPT) phases, while SWSSB and SSB patterns are detected by local order parameters,  whose topological defects also end on $\Bsym^\cC$, that have non-trivial linear or Renyi-1 correlators.}
\label{tab:GaplessMixedDictionary}
\end{table*}

\subsection{Intrinsically Mixed Phases}
\label{sec:im1+1d}

We discussed in \Cref{sec:GaplessRelation} the concept of intrinsically mixed phases in relation to intrinsically gapless phases. We will now make this precise in 1+1d. 

Using the identification of mixed phases and gapless phases, we 
 will now explain how intrinsically gapless phases, which cannot be deformed to a gapped phase without additional explicit or spontaneous symmetry breaking, give rise to intrinsically mixed states, which cannot be obtained by a strongly symmetric quantum channel from a pure state with the same symmetry properties. 
 Intrinsically mixed (or average) SPTs for group symmetries were defined in \cite{Ma:2023rji}, and we extend this notion to non-invertible symmetries and to intrinsically mixed SSB phases. 
 
\paragraf{Order and Disorder Parameters.} 
The correlators in \Cref{tab:GaplessMixedDictionary} are generalized order and disorder parameters, which are expectation values of patch operators \cite{Inamura:2023ldn, Ji:2019jhk, Chatterjee:2022kxb}. 
A patch operator $\cP_a(x,y)$ arises by taking a finite topological defect $a\in\cZ(\cC)$ with both ends on the physical side of the sandwich. If $a\subseteq\cL_\cC$, then \be 
\cP_a(x,y)=\cO_a(x)\,\cO_a(y)^\dagger
\ee 
is a patch operator with the trivial symmetry defect, while for $a\not\subseteq\cL_\cC$ it gives rise to a disorder parameter, including non-trivial string order parameters. 
The topological defect $a$ is condensed if $a\subseteq\cA$, and deconfined if it passes through $\cI_\cA$. 
In the gapless phase, with ground state $|\Psi\rangle$, we consider the vacuum expectation value 
\be 
V_a=\langle\Psi|\cP_a(x,y)|\Psi\rangle
\ee 
and in the mixed phase the linear correlator and the R\'enyi-1 correlator \cite{Lessa:2024gcw,Weinstein:2024fug}
\be \ba
C^a &=\Tr\lb\rho\,\cP_a(x,y)\rb \cr 
R^a_1&=\Tr\lb\sqrt\rho\,\cP_a(x,y)\sqrt\rho\,\cP_a(x,y)^\dagger\rb \,.
\ea
\ee
A non-zero $C^a$ is the order-parameter test for spontaneous breaking of weak symmetry, while long-range order in $R^a_1$ with vanishing $C^a$ diagnoses strong symmetry breaking in a weak symmetry preserving phase \cite{Lessa:2024gcw,Weinstein:2024fug}.

In 1+1d, from the SymTFT symmetry Lagrangian algebra $\cL^\sym_\cC=\bigoplus_{a} n_a^\sym\, a$ and a condensable algebra $\cA=\bigoplus_{a} n_a^\cA\, a$ on the physical boundary, we denote by \cite{Chatterjee:2022jll,Bhardwaj:2024qrf,Bhardwaj:2023fca}
\be \label{eq:na_sym}
    n:=\sum_a n^\sym_a \, n^{\cA}_{\bar a}\, ,
\ee
for anyons $a$ ending on both the symmetry boundary and the physical. 
As summarized in \Cref{tab:GaplessMixedDictionary}, $n$ equals the number of topological local operators in the pure-state gapless theory, i.e. its number of universes, and, equivalently, the number of local operators with long-range linear correlators in the m   ixed phase $\rho^\cC_\cA$, which detect the spontaneous breaking of weak symmetries.

\begin{figure*}
\centering
\begin{tikzpicture}[hasse, nodes={lines=1}]
% gapped phases, drawn in both diagrams
\def\gapped{
  \node (2) at (1.2,-1.6) {SSB $n>1$};
  \node (3) at (4.3,-1.6) {SPT $n=1$};
}
% left: gapless phases
\node (1) at (4.3,0) {gSPT $n=1$};
\node (4) at (1.2,0) {igSPT $n=1$};
\gapped
\draw (1) edge (2) edge (3) (4) edge (2);
% right: mixed phases
\begin{scope}[xshift=7.4cm]
\node (1) at (4.3,0) {ASPT $n=1$};
\node (4) at (1.2,0) {iASPT $n=1$};
\gapped
\draw (2) edge (1) edge (4) (3) edge (1);
\end{scope}
\end{tikzpicture}
\caption{Left: Hasse diagram of gapless phases (above), with arrows pointing to the gapped phases (bottom) to which they can be deformed by an RG flow. 
Right: the corresponding mixed phases (top), with arrows now representing strongly symmetric quantum channels, from the pure-states (bottom) to the mixed-states (top). 
Here $n$ is the number of universes in the gapless phases, and equivalently the number of local operators with long-range linear correlators \Cref{eq:na_sym} in the mixed phase. An igSPT can only be deformed to SSB phases, and correspondingly an iASPT can only be obtained from SSB phases.}
\label{fig:HasseIntrinsic}
\end{figure*}
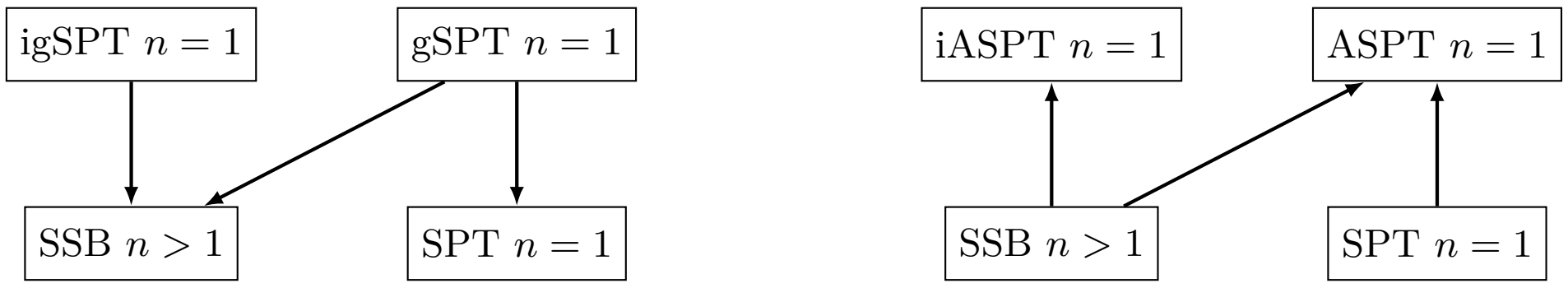

\paragraf{Intrinsically Gapless Phases.} 
Let $\cA$ define a condensable algebra and associate it to a gapless phase. The gapped phases, that can be reached by adding relevant deformations, are characterized by Lagrangian algebras $\cL\supseteq\cA$, i.e. they lie below $\cA$ in the Hasse diagram of condensable algebras \cite{Bhardwaj:2024qrf}. 

From this perspective, an intrinsically gapless SPT (igSPT)  
is a gapless SPT phase, i.e. $\cA\cap\cL_\cC=1$, that cannot be deformed to a gapped SPT phase \cite{Wen:2022tkg,Thorngren:2020wet,Bhardwaj:2024qrf}. 
An intrinsically gapless SSB (igSSB) is a gapless SSB phase with $n$ universes that cannot be deformed to a gapped SSB phase with $n$ vacua, but only to gapped SSB phases with a greater number of vacua \cite{Bhardwaj:2024qrf}. 

In summary, $\cA$ is intrinsically gapless if and only if every Lagrangian algebra $\cL\supseteq\cA$ has a larger $n$ than $\cA$. 
For igSPT phases, this is equivalent to an anomaly of the reduced symmetry $\cC'$ acting on the gapless degrees of freedom \cite{Thorngren:2020wet,Wen:2022tkg,Bhardwaj:2024qrf,Gai:2026hjk}. However, for igSSB phases  the anomaly is not necessary \cite{Bhardwaj:2024qrf}.

\paragraf{Intrinsically Mixed Phases.} 
 We can now interpret these intrinsically gapless phases in terms of intrinsically mixed phases.
% Let $\rho_1\succeq\rho_2$ if a state in the phase of $\rho_2$ can be obtained from $\rho_1$ by a strongly symmetric local channel circuit. 
We call a mixed phase in 1+1d $\rho$ \textbf{intrinsically mixed} if every pure gapped state {$\rho_{\rm pure}\preceq\rho$}  has more symmetry breaking than $\rho$, i.e. a greater number of local operators with long-range linear correlators. 

A strongly symmetric channel can map a pure gapped state $\rho^\cC_\cL$ to $\rho^\cC_\cA$ only if $\cA\subseteq\cL$, and the number of local operators with long-range linear correlators in $\rho^\cC_\cA$ is $n$ \Cref{eq:na_sym}. Therefore $\rho^\cC_\cA$ is intrinsically mixed if every Lagrangian algebra $\cL\supseteq\cA$ has a larger $n$, which is the same condition for intrinsic gaplessness. 

In particular: 
\begin{itemize}
\item igSPT will give rise to intrinsically mixed SPTs or average SPTs (ASPTs) 
\item igSSB phases will give rise to mixed phases, that we called intrinsically mixed SSB phases. 
\end{itemize}
This is depicted in \Cref{fig:HasseIntrinsic}. 
The special case of intrinsically average SPT (iASPT) phases, which cannot be obtained from a pure SPT by decoherence or disorder, was previously discussed for group symmetries in \cite{Ma:2023rji,Qi:2025tal}. Our definition is general, for any categorical symmetry, and also applies to SSB phases.

\paragraf{Examples.} 
We briefly review the $\Z_4$ example of \cite{Ma:2023rji,Qi:2025tal}, and provide detailed examples of intrinsically mixed phases with the non-invertible symmetry $\Rep(D_4)$, corresponding to the intrinsically gapless SPT and SSB phases of \cite{Bhardwaj:2024qrf,Warman:2024lir}. We then extend this to 2+1d in \Cref{sec:imSPT2VecG}-\ref{sec:imSET2Rep}.

\begin{example}[$\Z_4$ iASPT]
The simplest igSPT has $\cC=\Vec_{\Z_4}$, with 
$\cL^\sym_{\Vec_{\Z_4}}=1\oplus e\oplus e^2\oplus e^3$, and corresponds to the condensable algebra 
\be
\cA_{e^2m^2}=1\oplus e^2m^2\,,
\ee
which has $n=1$ and reduced symmetry $\Vec_{\Z_2}^\omega$ \cite{Thorngren:2020wet, Bhardwaj:2024qrf, Wen:2022tkg, Wen:2023otf}. 
On the lattice, with the $\Z_4$ generalized Pauli operators such that $\cZ_i\cX_i=i\,\cX_i\cZ_i$, and $U=\prod_i\cX_i$, the fixed-point density matrix \Cref{eq_fixed_point} is the $\Z_4$ iASPT of \cite{Ma:2023rji,Qi:2025tal}
\be
    \rho_{\cA_{e^2m^2}}=\frac{1}{2^L}\prod_i\frac{1}{2}\!\lb\bbI+\cZ^2_i\cX^2_i\cZ^2_{i+1}\rb \,,
\ee
with weak $\Z_4$ and strong $\Z_2$ symmetry, since 
\be
U^2=\prod_i \cZ^2_i\cX^2_i\cZ^2_{i+1}\,,
\ee
acts trivially. The only Lagrangian algebra containing $\cA_{e^2m^2}$ is that of the $\Z_2$ SSB phase, 
\be
\cL_{\Z_2\text{ SSB}}=1\oplus e^2\oplus m^2\oplus e^2m^2\,,
\ee
with $n=2$, so $\rho_{\cA_{e^2m^2}}$ is intrinsically mixed, as shown in the Hasse diagram \Cref{fig:HasseIntrinsic}.
\end{example}

\begin{example}[$\Rep(D_4)$ iASPT]
We consider the non-invertible symmetry $\cC=\Rep(D_4)$, with\footnote{This group was called $D_8$ in \cite{Bhardwaj:2024qrf,Warman:2024lir}.}
\be
    D_4=(\Z_2^a\times\Z_2^b)\rtimes \Z_2^c\,,\quad cac=b\,,
\ee
as in \cite{Warman:2024lir}. Its simple objects are the irreps $1$, $1_a$, $1_c$, $1_{ca}$ and $E$, where $1_k$ is $+1$ on $\{\id,k,ab\}$ and the two-dimensional irrep is written in terms of the Pauli matrices as $E(a)=Y$, $E(b)=-Y$, $E(c)=X$, and obeys the non-invertible fusion rules
\be\ba
    E\otimes 1_k &= E \,,\quad k\in\{a,c,ca\}\,, \cr
    E \otimes E &= 1 \oplus 1_a \oplus 1_c \oplus 1_{ca} \,.
\ea\ee
The $\Rep(D_4)$ igSPT is determined by the condensable algebra \cite{Bhardwaj:2024qrf}
\be\ba
    \cA_8&=1\oplus e_{RG}\oplus e_{GB}\oplus e_{RB} \cr
    &=([1],1)\oplus([1],1_{ca})\oplus([ab],1_c)\oplus([ab],1_a) \,,
\ea\ee
with $n=1$ and reduced symmetry $\cC'=\Vec_{\Z_2}^\omega$, the $\Z_2$ symmetry with the non-trivial anomaly $\omega\in H^3(\Z_2,U(1))$, with corresponding tensor functor \cite{Bhardwaj:2024qrf}
\be \label{eq:FA8}
\ba
\cF_{\cA_8}:\quad  \Rep (D_4) &\to \Vec^\omega_{\Z_2} \cr
1_k &\to 1\,,\quad k\in\{a,c,ca\}\,, \cr
E & \to P'\oplus P' \,,
\ea
\ee
where $P'$ generates $\Vec^\omega_{\Z_2}$. Its kernel is $\Rep(\Z_2\times\Z_2)$, generated by the one-dimensional irreps. 

Let us consider also the concrete lattice model realization. 
We consider a periodic lattice model on $L$ sites, with local Hilbert space spanned by $\{\ket{g}\;:\;g\in D_4\}$ and the operators
\be\ba
    L^h\ket{g}&=\ket{hg}\,,\qquad R^h\ket{g}=\ket{gh}\,, \cr
    Z^\Gamma_{mn}\ket{g}&=\Gamma(g)_{mn}\ket{g}\,,
\ea\ee
for $h,g\in D_4$ and $\Gamma\in\Irr(D_4)$. The $\Rep(D_4)$ symmetry operators act on a basis state by the character of its holonomy \cite{Warman:2024lir}
\be
    \cS_\Gamma\ket{g_1,\dots,g_L}=\Tr\,\cD_\Gamma(g_1g_2\cdots g_L)\,\ket{g_1,\dots,g_L} \,.
\ee

The algebra data is $\cA_8=\cA(\Z_4^{ca},\Z_2^{ab},1,\epsilon)$ with
\be
\epsilon(h,ab)=
\begin{cases}
    \;+1 \;\text{if}\;h\in\Z_2^{ab}\,,\\
    \;-1 \;\text{if}\;h\in\{ca,cb\}\,,
\end{cases}
\ee
i.e. $\epsilon(\cdot,ab)$ is the character of $\Z_4^{ca}$ of order two, which is the restriction of $1_a$ to $\Z_4^{ca}$. 

The Hamiltonian $H^\cA=-J\sum_j p^\cA_j$ in \Cref{eq_full_Hamiltonian} is minus the sum of the projectors
\be
    p^{(\Z_4^{ca})}_j=\frac{1}{2}\lb\bbI+Z^{1_{ca}}_j\rb\,,\quad p^{(\Z_2^{ab})}_j=\frac{1}{2}\lb\bbI+R^{ab}_jZ^{1_a}_jL^{ab}_{j+1}\rb\,,
\ee
where the first projects site $j$ onto $\Z_4^{ca}=\{1,ca,ab,cb\}$ and the second is the disordering operator over $\Z_2^{ab}=\{1,ab\}$ twisted by $\epsilon$. 
The density matrix is therefore
\be \label{eq:rhoA8main}
    \rho_{\cA_8}^{\Rep(D_4)}=\frac{1}{2^L}\prod_j p^{(\Z_4^{ca})}_j\,p^{(\Z_2^{ab})}_j \,.
\ee
In agreement with \Cref{eq:FA8}, the symmetries of the one-dimensional irreps are strong. Indeed, 
\be\ba
\cS_{1_{ca}}&=\prod_j Z^{1_{ca}}_j\,,\cr
\cS_{1_a}&=\prod_j R^{ab}_jZ^{1_a}_jL^{ab}_{j+1}=\prod_j Z^{1_a}_j\,,
\ea\ee
are products of operators that act as the identity on the projectors $p^{(\Z_4^{ca})}_j$ and $p^{(\Z_2^{ab})}_j$, respectively, and $\cS_{1_c}=\cS_{1_a}\cS_{1_{ca}}$, so that
\be
    \cS_{1_k}\rho_{\cA_8}^{\Rep(D_4)}=\rho_{\cA_8}^{\Rep(D_4)}\,,\quad k\in\{a,c,ca\}\,.
\ee
All the states in \Cref{eq:rhoA8main} have holonomy in $\Z_4^{ca}$ and with $\cS_{1_a}=1$, i.e. holonomy $\id$ or $ab$, on which
\be
\cS_E\ket{g_1,\dots,g_L}=
\begin{cases}
    +2\ket{g_1,\dots,g_L} \;\text{if}\;\prod_j g_j=\id\,,\\
    -2\ket{g_1,\dots,g_L} \;\text{if}\;\prod_j g_j=ab\,,
\end{cases}
\ee
so $\cS_E$ is only weak
\be
    \cS_E\rho_{\cA_8}^{\Rep(D_4)}=\rho_{\cA_8}^{\Rep(D_4)}\cS_E\,.
\ee
The mixed state $\rho_{\cA_8}^{\Rep(D_4)}$ has three non-trivial string order parameters, one for each of the non-trivial anyons $([1],1_{ca})$, $([ab],1_a)$ and $([ab],1_c)$ of $\cA_8$:
\be\ba \label{eq:string_igSPT}
    \Tr\Big(\rho_{\cA_8}^{\Rep(D_4)} \prod_{k=0}^{N-1} Z^{1_{ca}}_{j+k}\Big) &= 1 \,, \cr
    \Tr\Big(\rho_{\cA_8}^{\Rep(D_4)} R^{ab}_j \prod_{k=0}^{N-1} Z^{1_a}_{j+k}\, L^{ab}_{j+N} \Big) &= 1 \,, \cr
    \Tr\Big(\rho_{\cA_8}^{\Rep(D_4)} R^{ab}_j \prod_{k=0}^{N-1} Z^{1_c}_{j+k}\, L^{ab}_{j+N}\Big) &= 1 \,.
\ea\ee
There are no pure-state SPT phases with all the string order parameters \Cref{eq:string_igSPT} since $\cA_8$ is not a subalgebra of any $\Rep(D_4)$ SPT algebra \cite{Bhardwaj:2024qrf,Warman:2024lir}. The only pure gapped state from which it can be obtained by a strongly symmetric channel is the $\Rep(D_4)/(\Z_2\times\Z_2)$ SSB phase $\cA_{37}$, with $n=2$ vacua, which has more symmetry breaking. Hence $\rho_{\cA_8}^{\Rep(D_4)}$ is intrinsically mixed. 

In summary, the $\Rep(D_4)$ igSPT, corresponding to the algebra $\cA_8$, gives rise to the mixed state $\rho_{\cA_8}^{\Rep(D_4)}$ an iASPT with strong $\Rep(\Z_2\times\Z_2)$ symmetry and weak $\Rep(D_4)$ symmetry. 
\end{example}

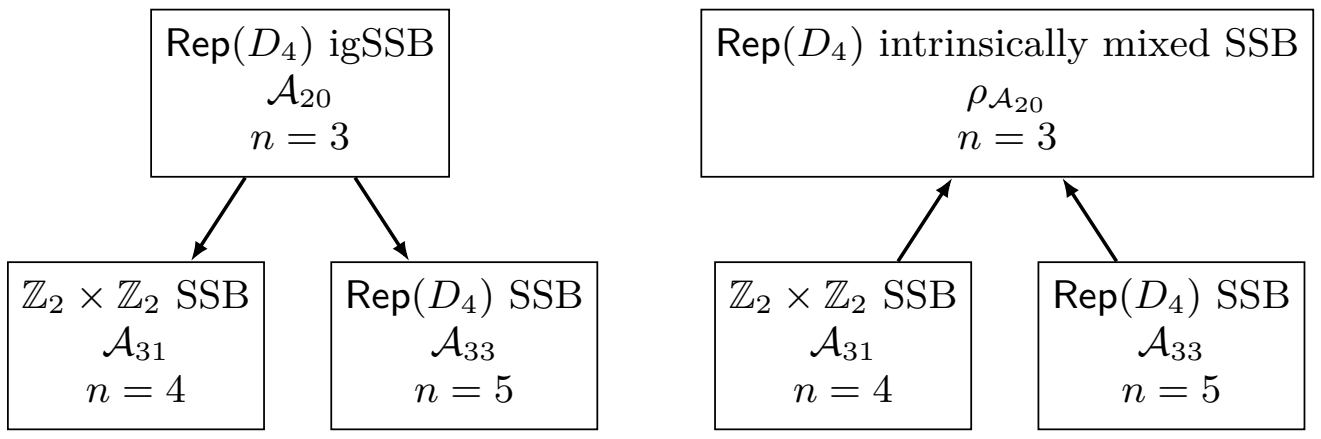
\begin{figure}[t]
{
\centering
\resizebox{\ifdim\width>\columnwidth \columnwidth\else\width\fi}{!}{%
\begin{tikzpicture}[vertex/.style={draw}, x=1cm, y=1cm]
\begin{scope}[shift={(0,0)}]
\node[vertex] (c1) at (1.3,0) {\begin{tabular}{@{}c@{}}$\Rep(D_4)$ igSSB \\ $\cA_{20}$ \\ $n=3$\end{tabular}\vphantom{\begin{tabular}{@{}c@{}}$\Rep(D_4)$ igSSB \\ $\cA_{20}$ \\ $n=3$\end{tabular}}};
\node[vertex] (c2) at (0,-2) {\begin{tabular}{@{}c@{}}$\Z_2\times\Z_2$ SSB \\ $\cA_{31}$ \\ $n=4$\end{tabular}\vphantom{\begin{tabular}{@{}c@{}}$\Z_2\times\Z_2$ SSB \\ $\cA_{31}$ \\ $n=4$\end{tabular}\begin{tabular}{@{}c@{}}$\Rep(D_4)$ SSB \\ $\cA_{33}$ \\ $n=5$\end{tabular}}};
\node[vertex] (c3) at (2.6,-2) {\begin{tabular}{@{}c@{}}$\Rep(D_4)$ SSB \\ $\cA_{33}$ \\ $n=5$\end{tabular}\vphantom{\begin{tabular}{@{}c@{}}$\Z_2\times\Z_2$ SSB \\ $\cA_{31}$ \\ $n=4$\end{tabular}\begin{tabular}{@{}c@{}}$\Rep(D_4)$ SSB \\ $\cA_{33}$ \\ $n=5$\end{tabular}}};
\draw[-{Latex[length=1.55mm]}] (c1) edge [thick] (c2);
\draw[-{Latex[length=1.55mm]}] (c1) edge [thick] (c3);
\end{scope}
\begin{scope}[shift={(5.6,0)}]
\node[vertex] (c1) at (1.3,0) {\begin{tabular}{@{}c@{}}$\Rep(D_4)$ intrinsically mixed SSB \\ $\rho_{\cA_{20}}$ \\ $n=3$\end{tabular}\vphantom{\begin{tabular}{@{}c@{}}$\Rep(D_4)$ intrinsically mixed SSB \\ $\rho_{\cA_{20}}$ \\ $n=3$\end{tabular}}};
\node[vertex] (c2) at (0,-2) {\begin{tabular}{@{}c@{}}$\Z_2\times\Z_2$ SSB \\ $\cA_{31}$ \\ $n=4$\end{tabular}\vphantom{\begin{tabular}{@{}c@{}}$\Z_2\times\Z_2$ SSB \\ $\cA_{31}$ \\ $n=4$\end{tabular}\begin{tabular}{@{}c@{}}$\Rep(D_4)$ SSB \\ $\cA_{33}$ \\ $n=5$\end{tabular}}};
\node[vertex] (c3) at (2.6,-2) {\begin{tabular}{@{}c@{}}$\Rep(D_4)$ SSB \\ $\cA_{33}$ \\ $n=5$\end{tabular}\vphantom{\begin{tabular}{@{}c@{}}$\Z_2\times\Z_2$ SSB \\ $\cA_{31}$ \\ $n=4$\end{tabular}\begin{tabular}{@{}c@{}}$\Rep(D_4)$ SSB \\ $\cA_{33}$ \\ $n=5$\end{tabular}}};
\draw[-{Latex[length=1.55mm]}] (c2) edge [thick] (c1);
\draw[-{Latex[length=1.55mm]}] (c3) edge [thick] (c1);
\end{scope}
\end{tikzpicture}}
\caption{Left: the $\Rep(D_4)$ igSSB $\cA_{20}$, with arrows pointing to the gapped phases to which it can be deformed. Right: the corresponding intrinsically mixed SSB phase $\rho_{\cA_{20}}$, with arrows representing strongly symmetric channels, with $n$ as in \Cref{eq:na_sym}. The algebras are numbered as in \cite{Bhardwaj:2024qrf}.}
\label{fig:HasseimSSB}}
\end{figure}

\begin{example}[$\Rep(D_4)$ Intrinsically Mixed SSB]
The $\Rep(D_4)$ symmetry also admits three $\Ising$ igSSB phases, $\cA_{18}$, $\cA_{19}$ and $\cA_{20}$ \cite{Bhardwaj:2024qrf}. We consider
\be\ba
    \cA_{20}&=1\oplus e_{RGB}\oplus m_{RB} \cr
    &=([1],1)\oplus([ab],1)\oplus([a],1) \,,
\ea\ee
with reduced symmetry $\cC'=\Vec_{\Z_2}$ and $n=3$, describing three $\Ising$ universes related by the spontaneously broken $\Rep(D_4)$ symmetry \cite{Bhardwaj:2024qrf,Warman:2024lir}
\be
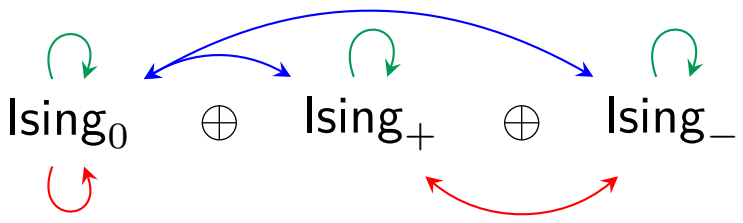
\begin{tikzpicture}[baseline]
\begin{scope}[shift={(-1,2.8)}]
\node (5) at (2.5,-3) {$\Ising_0$};
\node at (3.5,-3) {$\oplus$};
\node (3) at (4.5,-3) {$\Ising_+$};
\node (3b) at (4.55,-3.2) {};
\node at (5.5,-3) {$\oplus$};
\node (4) at (6.5,-3) {$\Ising_-$};
\node (4b) at (6.55,-3.2) {};
\draw[blue,stealth-stealth] (3) [bend right=30] to (5);
\draw[blue,stealth-stealth] (4) [bend right=30] to (5);
\draw[ForestGreen,-stealth] (3) edge [in=70, out=110,looseness=5] (3);
\draw[ForestGreen,-stealth] (4) edge [in=70, out=110,looseness=5] (4);
\draw[ForestGreen,-stealth] (5) edge [in=70, out=110,looseness=5] (5);
\draw[red,-stealth] (5) edge [in=-70, out=-110,looseness=5] (5);
\draw[red,stealth-stealth,transform canvas={xshift=0mm,yshift=-0.5mm}] (3) [bend right=40] to (4);
\end{scope}
\end{tikzpicture}
\ee
where blue is the non-invertible $E$ and red and green are the invertible $\Z_2\times\Z_2$ symmetries. The phases it can be deformed to have 4 or 5 vacua, as summarized in \Cref{fig:HasseimSSB}, hence this is an igSSB \cite{Bhardwaj:2024qrf,Warman:2024lir}. 

A fixed-point density matrix for the mixed phase corresponding to $\cA_{20}=\cA(D_4,\Z_2^a\times\Z_2^b,1,1)$ is:
\be\ba
    \rho_{\cA_{20}}^{\Rep(D_4)}&\propto \prod_j\frac{1}{2}\!\lb\bbI+R^a_jL^a_{j+1}\rb\!\frac{1}{2}\!\lb\bbI+R^b_jL^b_{j+1}\rb \,.
\ea\ee
It commutes with every $\cS_\Gamma$, but none of the $\cS_\Gamma$ with $\Gamma\neq1$ acts on it as a multiple of the identity.
The only Lagrangian algebras containing $\cA_{20}$ are \cite{Bhardwaj:2024qrf,Warman:2024lir}
\be\ba
    \cA_{31}&=([1],1)\oplus([1],1_a)\oplus([ab],1)\oplus([ab],1_a)\oplus2([a],1) \,, \cr
    \cA_{33}&=([1],1)\oplus([ab],1)\oplus([c],1)\oplus([a],1)\oplus([ca],1) \,,
\ea\ee
which describe the $\Z_2\times\Z_2$ SSB phase with $n=4$ and the $\Rep(D_4)$ SSB phase with $n=5$, respectively, so $\rho_{\cA_{20}}^{\Rep(D_4)}$ is an intrinsically mixed SSB phase.
\end{example}

\section{Classification of 2+1d Mixed Topological Orders} 
\label{sec_mTO}

We now specialize to 2+1d mixed topological orders (mTOs), which are mixed phases without any microscopic symmetry. It has been proposed that mTOs are classified by unitary braided fusion categories (or equivalently, pre-modular categories)~\cite{Ellison:2024svg}\footnote{In the rest of this work we will simply consider braided fusion categories and $G$-crossed braided fusion categories. We always assume a unitary structure exists and is chosen. For instance, pre-modular category is interchangeable with braided fusion category in this work.}. 
We will discuss how this classification naturally follows from our general proposal. Furthermore, our SymTFT framework provides a simple characterization of the effect of a local quantum channel on an mTO. If $\rho_1, \rho_2$ are two mTOs with braided fusion categories $\B_1, \B_2$, we will argue that a local quantum channel 
\begin{equation}
    \cc{E}[\rho_1]=\rho_2
\end{equation}
corresponds to a \textbf{braided tensor functor}
\begin{equation}
    \B_2\to \B_1.
\end{equation}
These braided tensor functors also give the links in the channel graph, whose vertices are braided fusion categories. 

This description in terms of condensable algebras can be mapped to a purified picture, as we explain in Example \ref{ex:2Vec}.

\subsection{SymTFT Setup and Algebras}

A mixed topological order has no microscopic symmetry. 
Hence our input symmetry for the SymTFT is 
\begin{equation}
    \C=\TwoVec\,.
\end{equation}
The SymTFT bulk is the trivial 3+1d topological order
\begin{equation}
    \cZ(2\vc)=2\vc. 
\end{equation}
According to \cite{Decoppet:2023rlx}, a condensable algebra in the trivial 3+1d topological order $2\vc$ is precisely a braided fusion category $\B$. 
We denote these by 
\be 
\cA_\cB
\ee 
or sometimes simply $\cB$.
The topological order after the condensation is given by the braided fusion 2-category $\cZ(\Sigma\B)$, which can be microscopically realized as the Walker-Wang model with input $\B$.  
The full symmetry at the interface is not only $\cB$, but the condensation completion $\Sigma\B$. This is a 2-category that describes both the 0-form and 1-form symmetries generated by $\B$. 

Furthermore, the ``interface'' between the original theory $2\vc$ and the new theory $\cZ(\Sigma\B)$ is the canonical $\Sigma\B$ boundary of the Walker-Wang (WW) model. Summarizing the above, we obtain the following SymTFT setup for a general mTO given by the algebra $\cA_\cB$: 
\be
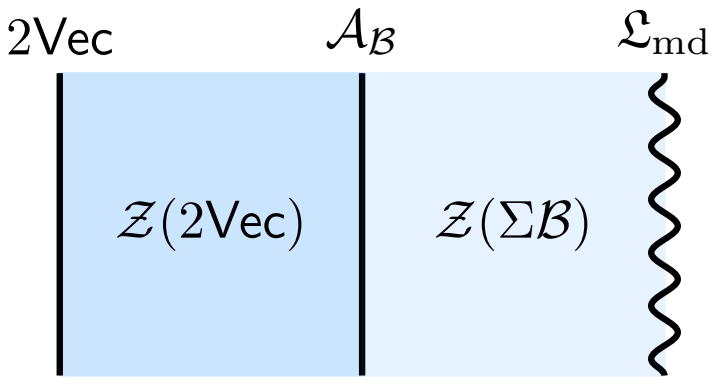
\label{Open2Taco}
\begin{split}
\begin{tikzpicture}
\begin{scope}[shift={(0,0)}]
\draw [SymTFTColores, fill= SymTFTColores, opacity = 0.2] 
(0,0) -- (0,2) -- (2,2) -- (2,0) -- (0,0) ; 
\draw [very thick] (0,0) -- (0,2) ;
\draw [very thick] (2,0) -- (2,2) ;
\node at  (1,1)  {$\cZ(\TwoVec)$} ;
\node[above] at (0,2) {$\TwoVec$}; 
\node[above] at (2,2) {$\cA_\B$}; 
\end{scope}
\begin{scope}[shift={(2,0)}]
\draw [SymTFTColores, fill= SymTFTColores, opacity = 0.1] 
(0,0) -- (0,2) -- (2,2) -- (2,0) -- (0,0) ; 
\draw [very thick, snake it] (2,0) -- (2,2) ;
\node at  (1,1)  {$\cZ(\Sigma\cB)$} ;
\node[above]  at (2,2) {$\fL_{\text{md}}$};
\end{scope}
\end{tikzpicture}
\end{split}
\ee 

The symmetry boundary as well as the first half of the sandwich are trivial. However it is still important to specify them explicitly, to distinguish the microscopic symmetry from emergent symmetry. The second half of the sandwich can be viewed as the Walker-Wang model with input $\B$. Finally the wiggly line is the maximally decohered boundary condition $\mathfrak{L}_{\text{md}}$ introduced in Section \ref{sec_mixed_boundary}.

Let us comment on the relation to \cite{Ellison:2024svg}. In their analysis, they start with the WW model, and apply a decoherence channel to half of the model. We embed this into a full SymTFT setup, which will subsequently allow us to generalize to e.g. other microscopic fusion 2-categories, such as $\cC= \TwoVec_G$ and non-invertible generalizations thereof.  

Furthermore, we will be able to argue, in the next subsection, that the existence of a local quantum channel, is an if and only if statement for the existence of a braided tensor functor.  The corresponding analysis in \cite{Ellison:2024svg} only covers the "only if" direction and restricts to the case where the transparent lines are abelian. We make no assumption about these M\"uger centers and include also the super-Tannakian case, where there are transparent fermions.

\paragraf{Gapless Interpretation.}
According to the discussion in \Cref{sec:GaplessRelation}, there is a bijection between gapless topological phases and mixed state phases. By applying this correspondence here we immediately obtain a classification of gapless topological phases in 2+1d with no microscopic symmetries. We introduce a terminology for these gapless phases.
\begin{definition}
    A {\bf gapless topological order} (gTO) is a  gapless topological phase with no microscopic symmetry. 
\end{definition}
\begin{corollary}
    2+1d gapless topological orders are classified by pre-modular categories. 
\end{corollary}
Physically, the pre-modular category describes the emergent 1-form symmetries of the gapless phase. We also call the pre-modular category the topological skeleton of the gapless topological order. Standard examples of 2+1d gapless topological order include the $\Z_2$-gauged Ising CFT, i.e. Ising$^*$, with topological skeleton $\Rep(\bZ_2)$, and the Kitaev gapless spin liquid with topological skeleton $\svc$.
\subsection{Channel Graph of Mixed TOs}
\label{sec_channel_graph_mTO}

The notion of a channel graph and its SymTFT description have been discussed in \Cref{sec_what_is_mixed_phase} and \Cref{sec_channel_graph_from_SymTFT} respectively. We now specialize to mixed topological orders, which correspond to the case with no microscopic symmetry, $\C=2\vc$. We will obtain a more concrete description of the channel graph in terms of braided tensor functors. We also provide a proof for the general proposal in \Cref{sec_channel_graph_from_SymTFT} for this case.

 Recall from previous discussion that a condensable algebra in $2\vc$ is the same as a braided fusion category. Then a morphism of condensable algebras 
 \begin{equation}
     \alpha: \B_1\to \B_2
 \end{equation}
is precisely a braided tensor functor between braided fusion categories. Hence \Cref{thm:channelalgebra} immediately implies that if $\rho_1, \rho_2$ are mixed topological orders in 2+1d with braided fusion categories $\B_1, \B_2$, then a braided tensor functor $\B_1\to \B_2$ leads to a local quantum channel that maps $\rho_2\to \rho_1$. We now show the converse. 
\begin{proposition}\label{prop_channel_mTO}
    Let $\B_1, \B_2$ be braided fusion categories characterizing two mixed topological orders $\rho_1$ and $\rho_2$ in 2+1d. Then there is a local quantum channel $\cc{E}$ with $\cc{E}(\rho_2)=\rho_1$ if and only if there is a braided tensor functor $\alpha: \B_1\to \B_2$.
\end{proposition}
\begin{proof}
\emph{``If''.} By \cite{Decoppet:2023rlx}, a braided tensor functor $\alpha:\B_1\to\B_2$ is the same as a morphism of condensable algebras $\cA_{\B_1}\to\cA_{\B_2}$ in $2\vc$. \Cref{thm:channelalgebra} then provides a local quantum channel $\cc{E}:\rho_2\to\rho_1$.

\emph{``Only if''.} We extend the argument of \cite{Ellison:2024svg}. Since $\cc{E}$ is a finite-depth channel circuit, dilating each gate gives a finite-depth unitary circuit $U$ acting on the system together with ancillas in a product state $\omega_a$, such that
\begin{equation}
    \rho_1=\Tr_a\big(\sigma\big)\,,\qquad \sigma:=U(\rho_2\otimes\omega_a)U^\dagger\,.
\end{equation}
The key observation is the following. If an operator $X$ satisfies $X\rho_1=\lambda\rho_1$, then $(X\otimes\ut_a)\sigma=\lambda\sigma$. Indeed, since $\sigma\geq0$ and $\Tr_a\sigma=\rho_1$, the support of $\sigma$ is contained in $\mathrm{supp}(\rho_1)\otimes\cc{H}_a$, on which $X\otimes\ut_a$ acts as $\lambda$. Conjugating with $U$, we obtain
\begin{equation}\label{eq_pullback_strong}
    \widetilde{X}(\rho_2\otimes\omega_a)=\lambda\,(\rho_2\otimes\omega_a)\,,\qquad \widetilde{X}:=U^\dagger(X\otimes\ut_a)U\,.
\end{equation}

Now let $W$ be a strong 1-form symmetry of $\rho_1$, i.e.\ a closed string operator with $W\rho_1=\lambda_W\rho_1$. By \eqref{eq_pullback_strong}, $\widetilde{W}$ is a strong 1-form symmetry of $\rho_2\otimes\omega_a$. Since $U$ has finite depth, $\widetilde{W}$ is again a string operator supported near the same loop, and truncations of $W$ map to truncations of $\widetilde{W}$ with endpoints dressed only within a finite distance. The assignment $W\mapsto\widetilde{W}$ therefore has the following properties:
\begin{itemize}
    \item It is multiplicative, $\widetilde{WW'}=\widetilde{W}\widetilde{W'}$, so it preserves fusion.
    \item It preserves the self- and mutual statistics. These are determined by algebraic relations among truncated string operators acting on the state, e.g.\ the T-junction process \cite{Kawagoe:2019kek}. By \eqref{eq_pullback_strong}, every such relation that holds on $\rho_1$ also holds for the pulled-back operators on $\rho_2\otimes\omega_a$.
    \item It maps breakable strong 1-form symmetries of $\rho_1$ to breakable ones of $\rho_2\otimes\omega_a$, since a truncation with locally removable endpoints is mapped to a truncation with locally removable endpoints.
\end{itemize}
Recall that the braided fusion category of a mixed topological order consists of its strong 1-form symmetries modulo the breakable ones \cite{Ellison:2024svg}. Since the ancillas are in a product state, $\rho_2\otimes\omega_a$ has the same braided fusion category $\B_2$ as $\rho_2$. Hence $W\mapsto\widetilde{W}$ descends to a map $\B_1\to\B_2$ that preserves fusion and braiding, i.e.\ a braided tensor functor
\begin{equation}
    \alpha:\B_1\to\B_2\,. \qedhere
\end{equation}
\end{proof}

\paragraf{\bf Remark: Comparison with the operator-algebraic approach.}
Ogata has developed a version of the ``only if'' direction of \Cref{prop_channel_mTO}  in the operator-algebraic framework \cite{Ogata:2025otz}. To a state of a 2D quantum spin system satisfying a mixed-state version of approximate Haag duality, she associates a braided $C^*$-tensor category of superselection sectors, which corresponds to the strong 1-form symmetries of the state \cite{Ogata:2026gsl}. She shows that if $\rho_1$ is obtained from $\rho_2$ by a finite-depth quantum channel, then there is a \textbf{faithful} braided tensor functor from the category of $\rho_1$ to the category of $\rho_2$. This matches with our result above except for the faithfulness condition. She does not assume the braided tensor categories associated with mixed topological orders are \textbf{fusion} categories. In particular, she does not assume finiteness or rigidity. For braided fusion categories any tensor functor is automatically faithful, hence in our setting her result amounts to the existence of a braided tensor functor $\B_1\to\B_2$.

Crucially, the existence of two-way braided tensor functors
\begin{equation}
 \B_1\,
    \overset{\alpha_1}{
        \underset{\alpha_2}{\rightleftarrows}
    }
    \,\B_2
\end{equation}
\textbf{does not} imply the equivalence of braided fusion categories between $\B_1$ and $\B_2$. This demonstrates that two-way connectivity is not a good notion of equivalence between mixed state phases, as we argued already in Section \ref{sec_what_is_mixed_phase}.

\begin{example}[Decohered toric code]\label{ex:dTC}
    Let us revisit the four mixed topological orders considered in Example~\ref{ex:decohered_toric_code_introduction}
    \begin{equation}
        \vc,\quad \Rep(\bZ_2), \quad \sVec, \quad\cZ(\Rep(\bZ_2))\,.
    \end{equation}
        They describe the trivial mTO, the $e$-decohered toric code (or equivalently $m$-decohered toric code), the $f$-decohered toric code, and the pure state toric code, respectively.
    The SymTFT configurations for the mixed topological orders $\Rep(\bZ_2), \svc$ are 
\be\label{dTCs}
\begin{split}
\begin{tikzpicture}
\begin{scope}[shift={(0,0)}]
\draw [SymTFTColores, fill= SymTFTColores, opacity = 0.2] 
(0,0) -- (0,2) -- (2,2) -- (2,0) -- (0,0) ; 
\draw [very thick] (0,0) -- (0,2) ;
\draw [very thick] (2,0) -- (2,2) ;
\node at  (1,1)  {$\cZ(\TwoVec)$} ;
\node[above] at (0,2) {$\TwoVec$}; 
\node[above] at (2,2) {$\cA_{\Rep(\Z_2)}$}; 
\end{scope}
\begin{scope}[shift={(2,0)}]
\draw [SymTFTColores, fill= SymTFTColores, opacity = 0.1] 
(0,0) -- (0,2) -- (2,2) -- (2,0) -- (0,0) ; 
\draw [very thick, snake it] (2,0) -- (2,2) ;
\node at  (1,1)  {$\cZ(\TwoVec_{\Z_2})$} ;
\node[above]  at (2,2) {$\fL_{\text{md}}$};
\end{scope}
%%%%%%%%
\begin{scope}[shift={(0,-3)}]
\draw [SymTFTColores, fill= SymTFTColores, opacity = 0.2] 
(0,0) -- (0,2) -- (2,2) -- (2,0) -- (0,0) ; 
\draw [very thick] (0,0) -- (0,2) ;
\draw [very thick] (2,0) -- (2,2) ;
\node at  (1,1)  {$\cZ(\TwoVec)$} ;
\node[above] at (0,2) {$\TwoVec$}; 
\node[above] at (2,2) {$\cA_{\sVec}$}; 
\end{scope}
\begin{scope}[shift={(2,-3)}]
\draw [SymTFTColores, fill= SymTFTColores, opacity = 0.1] 
(0,0) -- (0,2) -- (2,2) -- (2,0) -- (0,0) ; 
\draw [very thick, snake it] (2,0) -- (2,2) ;
\node at  (1,1)  {$\cZ(2\sVec)$} ;
\node[above]  at (2,2) {$\fL_{\text{md}}$};
\end{scope}
\end{tikzpicture}
\end{split}
\ee 
For the modular ones $\Vec$ and $\cZ (\Rep(\Z_2))$ the $\cZ(\Sigma\cB)$ is $\cZ (\TwoVec)$. 
In the $\sVec$ case $\cZ(\Sigma\cB)$ is the fermionic toric code. 

 The channel graph with these four as vertices can be easily worked out (note that the braided tensor functors go in the reverse direction):
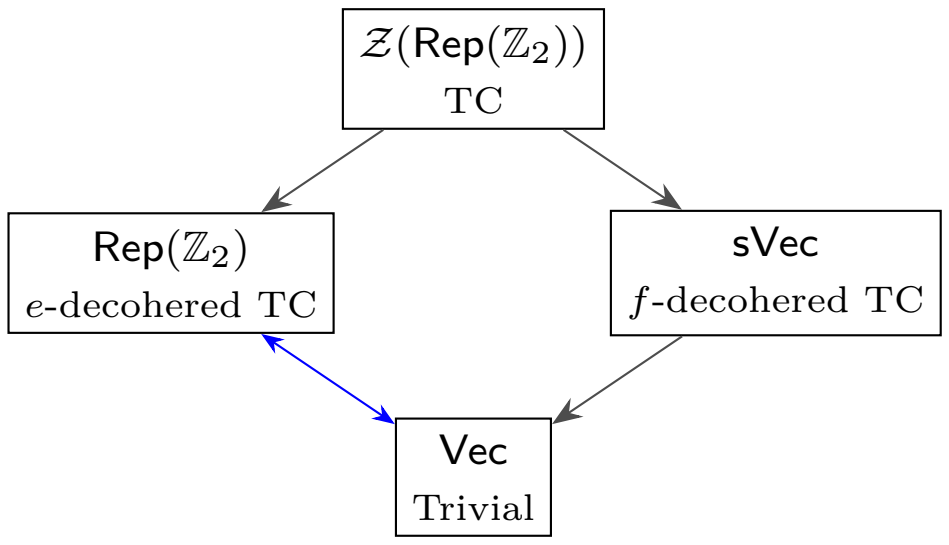
\begin{equation}
\begin{tikzpicture}[
  every node/.style={font=\small},
  sbox/.style={draw,rounded corners=0pt,inner sep=3pt,fill=white,font=\footnotesize,align=center},
  sedge/.style={-{Stealth[length=2mm]},thin,black!70},
  rev/.style={{Stealth[length=1.5mm]}-{Stealth[length=1.5mm]},thin,blue},
  x=1cm,y=1.35cm]
\node[sbox] (TC)   at (2,2)   {{$\cZ(\Rep(\bZ_2))$}\\[1pt] {\scriptsize TC}};
\node[sbox] (TCem) at (0,1)   {{$\Rep(\bZ_2)$}\\[1pt] {\scriptsize $e$-decohered TC}};
\node[sbox] (TCf)  at (4,1)   {{$\svc$}\\[1pt] {\scriptsize $f$-decohered TC}};
\node[sbox] (one)  at (2,0)   {{$\vc$}\\[1pt] {\scriptsize Trivial}};
\draw[sedge] (TC)--(TCem); \draw[sedge] (TC)--(TCf);
\draw[sedge] (TCf)--(one);
\draw[rev]   (TCem)--(one);
\end{tikzpicture}
\end{equation}
Note that, since braided tensor functors preserve the exchange statistics, no braided tensor functor $\sVec\to\vc$ exists, and the $f$-decohered toric code cannot be prepared from the trivial state. Our general arguments imply that each arrow above implies the existence of a local quantum channel that maps one mixed phase to another.
Indeed these local quantum channels are well-known: 
\begin{itemize}
    \item The arrow from the toric code to the $e$-decohered toric code is realized by independently measuring $Z_\ell$ on every edge and discarding the outcomes. 
    \item The arrow from the pure toric code to the $f$-decohered toric code is realized by dephasing the fermion string operator on every edge~\cite{Wang:2023uoj}.
    \item Both arrows ending at the trivial mTO can be realized by resetting every qubit to $\ket{0}$. This is a depth-one local quantum channel: swap each qubit with a fresh $\ket{0}$ ancilla and trace out the original qubit.
    \item Conversely, the arrow from the trivial mTO to the $e$-decohered toric code is realized by starting from $\bigotimes_\ell\ket{0}_\ell$ and randomly applying star operators:
\begin{equation}
    \cc E=\prod_v\cc E_v,
    \qquad
    \cc E_v(\rho)=\frac12\bigl(\rho+A_v\rho A_v\bigr).
\end{equation}
\end{itemize}

On the other hand, the missing of a local quantum channel that prepares the pure-state toric code  from either the $e$-decohered toric code or the trivial mTO is also known \cite{Wang:2023uoj}. As proven in \cite{Wang:2023uoj}, it is impossible for a local quantum channel to create an anomalous 1-form symmetry. Apply this to the toric code, we see that the fermion $f$ is missing in either $\vc$ or $\Rep(\bZ_2)$, hence can not be created by a local quantum channel starting with $\vc$ or $\Rep(\bZ_2)$.

\paragraf{Gapless Interpretation.}
Given our correspondence between the mixed TOs and (topological skeletons of) gapless pure phases, we should now also state what the associated gapless interpretation is. 
\begin{itemize}
\item $e$-decohered TC: Here $\cB= \Rep (\Z_2)$ and a candidate gapless phase with this $\Z_2^{(1)}$ symmetry is the $\Z_2$-gauged Ising CFT, i.e. Ising$^*$. 
\item The trivial case $\cB=\Vec$ can be a trivially gapped phase, or a gapless phase with no emergent 1-form symmetry. 
\item $\cB= \cZ(\Rep (\Z_2))$ is modular and the associated theory can be gapped. 
\item Finally let us discuss the case $\cB= \sVec$. This corresponds to a gapless phase with an emergent anomalous 1-form symmetry $\Z_2^{(1)}$. For instance, a candidate phase is Kitaev's gapless spin liquid \cite{Kitaev:2005hzj}, which can be viewed as a semi-metal with fermion parity gauged. 
\end{itemize}
The arrows in the channel graph can also be interpreted as (inversely directed) RG-flows: e.g. the Ising* is the critical model between $\Vec$ and the TC see e.g. \cite{Ji:2026yfj}.  From the spin liquid to TC is gapping out the fermions, by changing the chemical potential. The connection from $\Vec$ to $\sVec$ or $\Rep(\Z_2)$ are more subtle, as it is not possible to start with a gapped phase, but a gapless one with trivial topological skeleton, that then flows to a theory with emergent 1-form symmetry (anomalous or not). For $\Rep (\Z_2)$ we can start with the multicritical point in \cite{Ji:2026yfj} and deform to Ising*.
\end{example}

Another corollary of the result \Cref{prop_channel_mTO} is that we can obtain any braided fusion sub-category of a pure state topological order by acting with a local quantum channel. Physically this is just decohering a pure state topological order.
\begin{corollary}
    Let $\C$ be a modular tensor category of a pure state 2+1d topological order, and $\B\subset \C$ be a fusion sub-category. Then there is a local quantum channel that maps the pure state topological order to the mixed state topological order $\B$. 
    \proof Simply apply \Cref{prop_channel_mTO} to the inclusion $\B\hookrightarrow \C$ which is a braided tensor functor. \qed 
\end{corollary}

Building on this, we obtain a universal way of preparing a mixed state topological order from a pure state topological order.
\begin{corollary}
    Any mixed state topological order $\B$ can be obtained by decohering its modular extension $\cZ(\B)$. 
    \proof Here by $\cZ(\B)$ we mean the Drinfeld center when $\B$ is just regarded as a fusion category. Although Drinfeld center only requires the fusion structure of $\B$ to define, the fact that $\B$ is braided implies there is an inclusion
    \begin{equation}
        \B\hookrightarrow \cZ(\B).
    \end{equation}
    Then the claim follows from the previous corollary.
\end{corollary}

\subsection{Example: Transparent Fermions}
Consider mixed state topological orders whose anyon contents are all transparent: the braiding $B_{X, Y}=\id$ for every pair of objects $X, Y$ in the braided fusion category. It is well-known in mathematics that such a braided fusion category must be a \textbf{super-Tannakian} category $\Rep(G,z)$ for some finite group $G$ with a central element $z\in G$ of order two. The element $z$ plays the role of fermion parity and determines whether an object in $\Rep(G,z)$ is a fermion or not. We define  $\bZ_2^f:=\<z\>$  and $G_b:=G/\bZ_2^f$.  We now study connectivity of transparent mixed topological orders by local quantum channels.

A braided tensor functor 
\begin{equation}
    \cc{F}:~ \Rep(G_1, z_1)\to \Rep(G_2,z_2)
\end{equation}
is given by pull-back along a group homomorphism preserving the fermion parity:
\begin{equation}
    \phi: G_2\to G_1,\quad \phi(z_2)=z_1.
\end{equation}
This immediately leads to the following.
\begin{corollary}
    Every super-Tannakian mixed topological order $\Rep(G,z)$ can be prepared from the $f$-decohered toric code $\svc$, and it is two-way connected to the $f$-decohered toric code if and only if $G=G_b\times \bZ_2^f$.
    \proof
    A local quantum channel that prepares $\Rep(G,z)$ from $\svc$ amounts to the braided tensor functor $\Rep(G,z)\to \svc$, which then is determined by a group homomorphism $\phi: \bZ_2^f\to G$ preserving fermion parity. There is precisely one such homomorphism: $z\mapsto z$. For the second part,  $\Rep(G,z)$ is two-way connected to $\svc$ precisely when the map $\bZ_2^f\to G$ admits a section, which is the case precisely when the extension $\bZ_2^f\to G\to G_b:=G/\bZ_2^f$ is trivial. \qed 
\end{corollary}

Let us illustrate this with some concrete examples. First, for $G_b = \Z_2$, there are two extension classes, $ H^2(\Z_2, \Z_2) = \Z_2$, corresponding to $G = \Z_2\times \Z_2^f$ and $G = \Z_4$. The former is two-way connected to $\sVec$ but the latter is not. Intuitively, the order-two fermion in $\sVec$ cannot be mapped to a fermion in $\Rep(\Z_4, z)$, all of which have order four.

This idea also works for arbitrary cyclic groups, $ G_b = \Z_n$. For $n$ odd the extension class is always trivial, while for $n$ even there is one non-trivial class, with $G = \Z_{2n}$. Furthermore, writing $2n = 2^k m$ with $m$ odd, we have 
\begin{equation}
    \Rep(\Z_{2n} , z) \simeq  \Rep(\Z_{2^k}, z) \boxtimes \Rep(\Z_m) ,
\end{equation}
with the fermion having order $2^k$. Therefore, we have the infinite strictly descending tower (i.e.\ not two-way connected) of channels: 
$ \sVec \rightarrow \Rep(\Z_4, z) \rightarrow \Rep(\Z_8, z)  \rightarrow \cdots \rightarrow \Vec$, 
where the braided tensor functors run in the opposite direction, as pullbacks along the embeddings, $\Z_2 \subset \Z_4 \subset \Z_8 \subset \cdots$. 

Similarly, for $G_b = \Z_2 \times \Z_2$, we have $H^2(\Z_2\times \Z_2, \Z_2) = \Z_2^3$, with non-trivial $D_4$ and $Q_8$ extensions, in which the fermion is a single non-abelian line of dimension two.

These are summarized in the channel graph
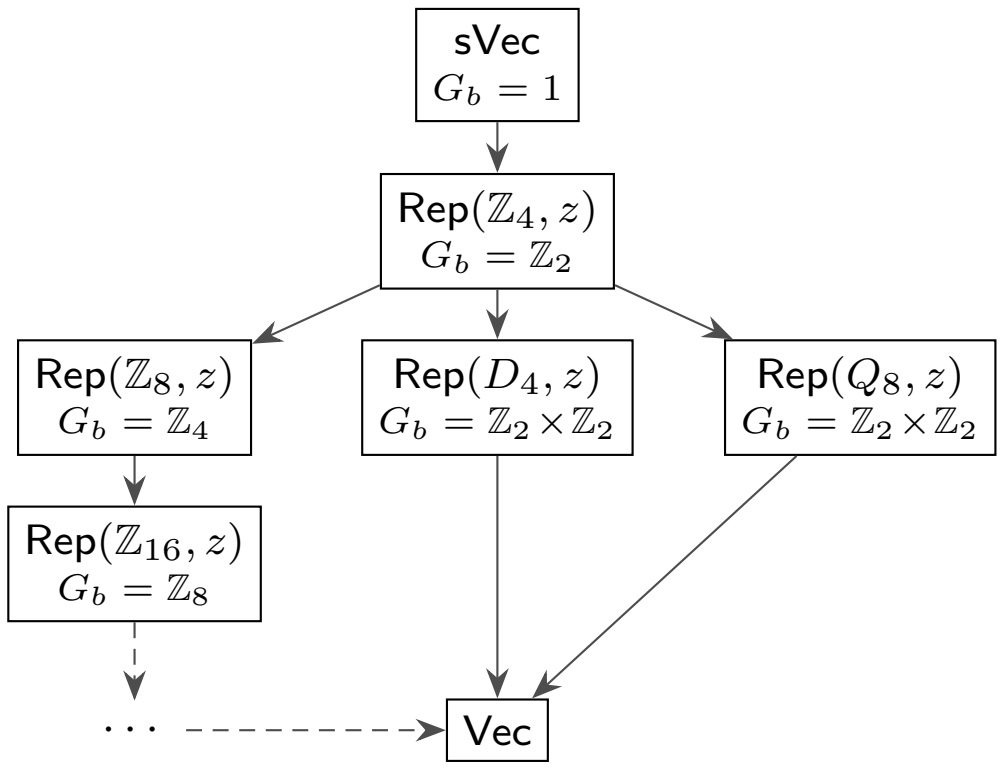
\begin{equation}\label{eq:channel_transparent_fermions}
\begin{tikzpicture}[
  every node/.style={font=\small},
  sbox/.style={draw,rounded corners=0pt,inner sep=3pt,fill=white,font=\footnotesize,align=center},
  sedge/.style={-{Stealth[length=2mm]},thin,black!70},
  dedge/.style={-{Stealth[length=2mm]},thin,black!70,densely dashed},
  x=1cm,y=1.1cm]
\node[sbox] (s)   at (0,4)      {$\sVec$\\[-1pt]{\scriptsize$G_b=1$}};
\node[sbox] (Z4)  at (0,3)      {$\Rep(\Z_4,z)$\\[-1pt]{\scriptsize$G_b=\Z_2$}};
\node[sbox] (Z8)  at (-2.4,2)   {$\Rep(\Z_8,z)$\\[-1pt]{\scriptsize$G_b=\Z_4$}};
\node[sbox] (D4)  at (0,2)      {$\Rep(D_4,z)$\\[-1pt]{\scriptsize$G_b=\Z_2\!\times\!\Z_2$}};
\node[sbox] (Q8)  at (2.4,2)    {$\Rep(Q_8,z)$\\[-1pt]{\scriptsize$G_b=\Z_2\!\times\!\Z_2$}};
\node[sbox] (Z16) at (-2.4,1)   {$\Rep(\Z_{16},z)$\\[-1pt]{\scriptsize$G_b=\Z_8$}};
\node       (dots) at (-2.4,0)  {$\cdots$};
\node[sbox] (one) at (0,0)      {$\Vec$};
\draw[sedge] (s)--(Z4);
\draw[sedge] (Z4)--(Z8); \draw[sedge] (Z4)--(D4); \draw[sedge] (Z4)--(Q8);
\draw[sedge] (Z8)--(Z16);
\draw[dedge] (Z16)--(dots);
\draw[dedge] (dots)--(one);
\draw[sedge] (D4)--(one); \draw[sedge] (Q8)--(one);
\end{tikzpicture}
\end{equation}

\paragraf{Gapless Interpretation.}
As topological skeleton of a gapless phase, $\Rep(G,z)$ describe mutually transparent gapless quasi-particles. The simplest example is $G=\bZ_2^f$, then $\Rep(\bZ_2^f, z)=\svc$ is the topological skeleton of Kitaev's gapless spin liquid $\cc{S}_{\text{Kit}}$. 

More generally, to construct a gapless spin liquid with topological skeleton $\Rep(G,z)$, we start with Kitaev's gapless spin liquid $\cc{S}_{\text{Kit}}$ discussed in Example~\ref{ex:dTC}. We then consider a $G_b$-enriched version of $\cc{S}_{\text{Kit}}$,  specified by the symmetry fractionalization of the gapless fermion $\omega\in H^2( G_b, \bZ_2^f)$ (in the context of spin liquids, this corresponds to the Projective Symmetry Group (PSG) class~\cite{XGWen:2002PSG}). The  symmetry fractionalization  $\omega$ is chosen to be precisely the extension class of the group extension 
\begin{equation}
    1\to \bZ_2^f\to G\to G_b\to 1.
\end{equation}
Let $\cc{S}_{G_b}^{GL}$ be the Ginzburg–Landau theory for the $G_b$-SSB transition(E.g. for $G_b=\bZ_2$ this is the  2+1d Ising CFT).  Then a gapless theory with topological skeleton $\Rep(G,z)$ is 
\begin{equation}
    \cc{S}_{\Rep(G,z)}:=\frac{\cc{S}_{\text{Kit}}\boxtimes \cc{S}_{G_b}^{GL}}{G_b}
\end{equation}
Here the quotient by $G_b$ stands for gauging the diagonal $G_b$ symmetry of the stacked theory. At the critical point of the Ginzburg-Landau theory, both the fermionic charges in $\cc{S}_\text{Kit}$ and the $G_b$-charges in $\cc{S}_{G_b}^{GL}$ become gapless quasi-particles in $\cc{S}_{\Rep(G,z)}$ that can only be created by open string operators.

\subsection{Example: Kitaev's Sixteenfold Way} \label{sec:sixteenfold}

We now consider Kitaev's sixteenfold way and their various decohered versions. Lattice model constructions for decohered sixteenfold way was discussed in \cite{Zhang:2026utx}. Here we will apply our general proposal in \Cref{sec_channel_graph_from_SymTFT} to obtain the channel graph relating the pure state  sixteenfold way and their decohered versions.

Let $\cC_k$ denote the bosonic topological order obtained by gauging fermion parity in a topological superconductor of Chern number $k$. Its anyon theory depends on $k$ modulo $16$, with chiral central charge $c_-=k/2\pmod 8$ \cite{Kitaev:2005hzj}. We consider $k=1,2,4,8$ and restrict  to $\cC_k$ and its fusion subcategories, which can be regarded as decohered versions of $\cC_k$.  Every arrow below points in the direction of the \emph{local quantum channel}, so an arrow $\cB\to\cD$ corresponds to a braided tensor functor $\cD\to\cB$. Identity arrows and arrows obtained by composition are left implicit.

\begin{example}[$k=1$: Ising]\label{ex:sixteenfold_k1}
The category $\cC_1=\Ising$ has simple objects $1,f,\sigma$, with
\begin{equation}
 f^2=1,\qquad f\sigma=\sigma,\qquad \sigma^2=1\oplus f,
\end{equation}
and spins $\theta_f=-1$, $\theta_\sigma=e^{\pi i/8}$. Any fusion subcategory containing $\sigma$ contains $f$ and hence all of $\Ising$. The only proper fusion subcategories are therefore $\langle f\rangle\simeq\sVec$ and $\vc$. The channel graph is
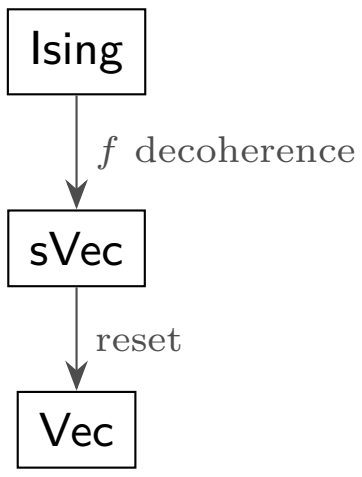
\begin{equation}\label{eq:channel_sixteenfold_k1}
\begin{tikzpicture}[
  sbox/.style={draw,rounded corners=0pt,  inner sep=4pt,fill=white,font=\small},
  sedge/.style={-{Stealth[length=2mm]},black!70},
  every node/.style={font=\scriptsize},x=1cm,y=1cm]
\node[sbox] (top) at (0,2.5) {$\Ising$};
\node[sbox] (ferm) at (0,1.2) {$\sVec$};
\node[sbox] (triv) at (0,0) {$\vc$};
\draw[sedge] (top)--node[right] {$f$ decoherence} (ferm);
\draw[sedge] (ferm)--node[right] {reset} (triv);
\end{tikzpicture}
\end{equation}
The reverse functors are the inclusions $\vc\hookrightarrow\langle f\rangle=\vc_{\bZ_2}\hookrightarrow\Ising$. Physically, incoherently proliferating fermion pairs removes the $\sigma$ sector from the surviving strong topological lines: its braiding with $f$ is $B_{\sigma,f}=-1$. The resulting $\sVec$ order is the same as the $f$-decohered toric code, and is intrinsically mixed. The second arrow resets all microscopic degrees of freedom to a product state; its composition with the first also gives the direct Ising-to-trivial channel.
\end{example}

\begin{example}[$k=2$: $U(1)_4$]\label{ex:sixteenfold_k2}
Here $\cC_2=U(1)_4$ is an abelian topological order, with fusion group $\Z_4=\langle a\rangle$ and
\begin{equation}
 a^4=1,\qquad f=a^2,\qquad
 \theta_{a^n}=e^{\pi i n^2/4}.
\end{equation}
Fusion subcategories of a pointed category correspond to subgroups. Since the only proper subgroups of $\Z_4$ are $\{1\}$ and $\langle a^2\rangle$, the proper subcategories are again $\vc$ and $\sVec$.  Thus the channel graph of these mixed topological orders is
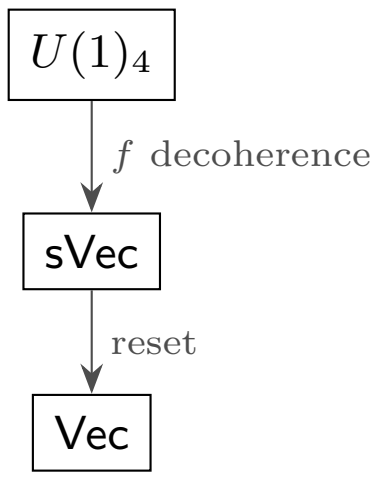
\begin{equation}\label{eq:channel_sixteenfold_k2}
\begin{tikzpicture}[
  sbox/.style={draw,rounded corners=0pt,inner sep=4pt,fill=white,font=\small},
  sedge/.style={-{Stealth[length=2mm]},thin,black!70},
  every node/.style={font=\scriptsize},x=1cm,y=1cm]
\node[sbox] (top) at (0,2.5) {$U(1)_4$};
\node[sbox] (ferm) at (0,1.2) {$\sVec$};
\node[sbox] (triv) at (0,0) {$\vc$};
\draw[sedge] (top)--node[right] {$f$ decoherence} (ferm);
\draw[sedge] (ferm)--node[right] {reset} (triv);
\end{tikzpicture}
\end{equation}
Indeed, $B_{a^n,f}=\theta_{a^{n+2}}/(\theta_{a^n}\theta_f)=(-1)^n$. Fermion decoherence therefore retains exactly $1$ and $a^2=f$, and the reverse functor embeds $\sVec$ by sending its fermion to $a^2$.
\end{example}

\begin{example}[$k=4$: two semion layers]\label{ex:sixteenfold_k4}
Write $\mathsf{Sem}=\{1,s\}$ for the semion category, with $s^2=1$ and $\theta_s=i$. Then $\cC_4\simeq\mathsf{Sem}\boxtimes\mathsf{Sem}$ has anyons $1,s_1,s_2,f=s_1s_2$, with
\begin{equation}
 s_1^2=s_2^2=f^2=1,\qquad
 \theta_{s_1}=\theta_{s_2}=i,\qquad \theta_f=-1.
\end{equation}
 The three order-two subgroups of the fusion group $\Z_2\times\Z_2$ give all nontrivial proper fusion subcategories:
\begin{equation}
 \langle s_1\rangle\simeq\mathsf{Sem},\qquad
 \langle s_2\rangle\simeq\mathsf{Sem},\qquad
 \langle f\rangle\simeq\sVec.
\end{equation}
There are therefore four vertices up to braided equivalence, with channel graph
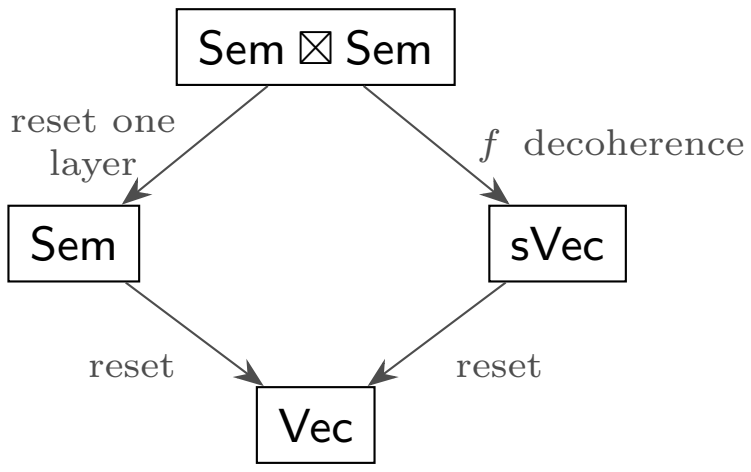
\begin{equation}\label{eq:channel_sixteenfold_k4}
\begin{tikzpicture}[
  sbox/.style={draw,rounded corners=0pt,inner sep=4pt,fill=white,font=\small},
  sedge/.style={-{Stealth[length=2mm]},thin,black!70},
  every node/.style={font=\scriptsize},x=1cm,y=1cm]
\node[sbox] (top) at (0,2.5) {$\mathsf{Sem}\boxtimes\mathsf{Sem}$};
\node[sbox] (sem) at (-1.6,1.2) {$\mathsf{Sem}$};
\node[sbox] (ferm) at (1.6,1.2) {$\sVec$};
\node[sbox] (triv) at (0,0) {$\vc$};
\draw[sedge] (top)--node[left,align=center] {reset one\\layer} (sem);
\draw[sedge] (top)--node[right,align=center] {\, $f\, $ decoherence} (ferm);
\draw[sedge] (sem)--node[below left] {reset} (triv);
\draw[sedge] (ferm)--node[below right] {reset} (triv);
\end{tikzpicture}
\end{equation}
The left upper edge has two embeddings as its reverse functor, selecting either semion layer. For a decoupled bilayer representative, a concrete channel is
\begin{equation}
 \rho_{s_1}\otimes\rho_{s_2}
 \longmapsto \rho_{s_1}\otimes\bigotimes_x\ket{0}_x\bra{0},
\end{equation}
obtained by resetting the second layer site by site. Equivalently at the level of surviving lines, decohering $s_2$ retains its centralizer $\langle s_1\rangle$. The right upper edge instead decoheres the composite fermion $f=s_1s_2$: since $B_{s_1,f}=B_{s_2,f}=-1$, its centralizer is $\langle f\rangle$. This noise correlates the two layers and preserves the composite fermion as a strong line. There is no arrow between $\mathsf{Sem}$ and $\sVec$ in either direction: an embedding would have to identify their nontrivial objects, whose exchange statistics are $i$ and $-1$.
\end{example}

\begin{example}[$k=8$: three-fermion order]\label{ex:sixteenfold_k8}
The category $\cC_8=\mathsf{3F}\simeq SO(8)_1$ has simple objects $1,f_1,f_2,f_3$, with
\begin{equation}
 f_i^2=1,\qquad f_1f_2=f_3,\qquad \theta_{f_i}=-1.
\end{equation}
Distinct fermions have braiding $B_{f_i,f_j}=-1$ for $i\ne j$. Its three nontrivial proper fusion subcategories are $\langle f_i\rangle\simeq\sVec$, $i=1,2,3$; any two distinct fermions generate all of $\mathsf{3F}$. These three embedded subcategories are braided equivalent, leaving three vertices:
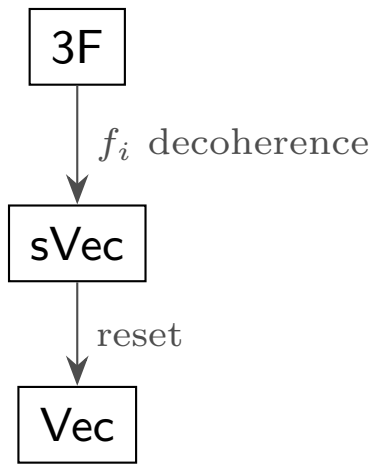
\begin{equation}\label{eq:channel_sixteenfold_k8}
\begin{tikzpicture}[
  sbox/.style={draw,rounded corners=0pt,inner sep=4pt,fill=white,font=\small},
  sedge/.style={-{Stealth[length=2mm]},thin,black!70},
  every node/.style={font=\scriptsize},x=1cm,y=1cm]
\node[sbox] (top) at (0,2.5) {$\mathsf{3F}$};
\node[sbox] (ferm) at (0,1.2) {$\sVec$};
\node[sbox] (triv) at (0,0) {$\vc$};
\draw[sedge] (top)--node[right] {$f_i$ decoherence} (ferm);
\draw[sedge] (ferm)--node[right] {reset} (triv);
\end{tikzpicture}
\end{equation}
The first edge can be realized by decohering any one of the three fermions. Only $1$ and that same $f_i$ have trivial braiding with the proliferated anyon, so the surviving category is $\langle f_i\rangle$. The three choices give three embeddings $\sVec\hookrightarrow\mathsf{3F}$, represented by a single edge in the graph of braided-equivalence classes.
\end{example}

\subsection{Example: Decohered Double Ising}
\label{ex:double_ising}
Consider the pure-state doubled Ising order
\begin{equation}
 \Ising_1\boxtimes\Ising_{15}\simeq\cZ(\Ising),
\end{equation}
where $\Ising_\nu$ has $\theta_\sigma=e^{\pi i\nu/8}$. The nine simple objects are $1,\psi,\bar\psi,\psi\bar\psi,\sigma,\sigma\bar\psi,\bar\sigma,\psi\bar\sigma,\sigma\bar\sigma$. Here $\psi,\bar\psi$ are fermions, $\psi\bar\psi$ is a boson, and
\begin{equation}\label{eq:double_ising_fusion}
\begin{gathered}
 \sigma^2=1\oplus\psi,\qquad \bar\sigma^2=1\oplus\bar\psi.
\end{gathered}
\end{equation}
As in the preceding examples, we restrict the vertices to fusion subcategories of doubled Ising with their inherited braiding, up to braided equivalence. This gives a finite subgraph.

The three maximal proper fusion subcategories are
\begin{equation}\label{eq:double_ising_branches}
\begin{aligned}
 \langle\sigma,\bar\psi\rangle&\simeq\Ising_1\boxtimes\sVec,\\
 \langle\psi,\bar\sigma\rangle&\simeq\sVec\boxtimes\Ising_{15},\\
 \langle\sigma\bar\sigma\rangle&=\{1,\psi,\bar\psi,\psi\bar\psi,\sigma\bar\sigma\}.
\end{aligned}
\end{equation}
They are obtained by decohering $\bar\psi$, $\psi$, and $\psi\bar\psi$, respectively. Their common pointed subcategory is
\begin{equation}\label{eq:double_ising_pointed}
 \langle\psi,\bar\psi\rangle\simeq\sVec\boxtimes\Rep(\Z_2).
\end{equation}
There are four embedded Ising categories:
\begin{equation}\label{eq:double_ising_embeddings}
\begin{aligned}
 \langle\sigma\rangle&\simeq\Ising_1,&
 \langle\sigma\bar\psi\rangle&\simeq\Ising_9,\\
 \langle\bar\sigma\rangle&\simeq\Ising_{15},&
 \langle\psi\bar\sigma\rangle&\simeq\Ising_7.
\end{aligned}
\end{equation}
For example, $(\sigma\bar\psi)^2=1\oplus\psi$ and $\theta_{\sigma\bar\psi}=-\theta_\sigma=e^{9\pi i/8}$; its inherited braiding is that of $\Ising_9$. The four Ising categories are braided inequivalent. Together with $\langle\psi\rangle\simeq\langle\bar\psi\rangle\simeq\sVec$, $\langle\psi\bar\psi\rangle\simeq\Rep(\Z_2)$, and $\vc$, these give thirteen embedded subcategories and twelve vertices.

The channel graph of these mixed TOs is the following. Black arrows are local channels; blue arrows are two-way. 
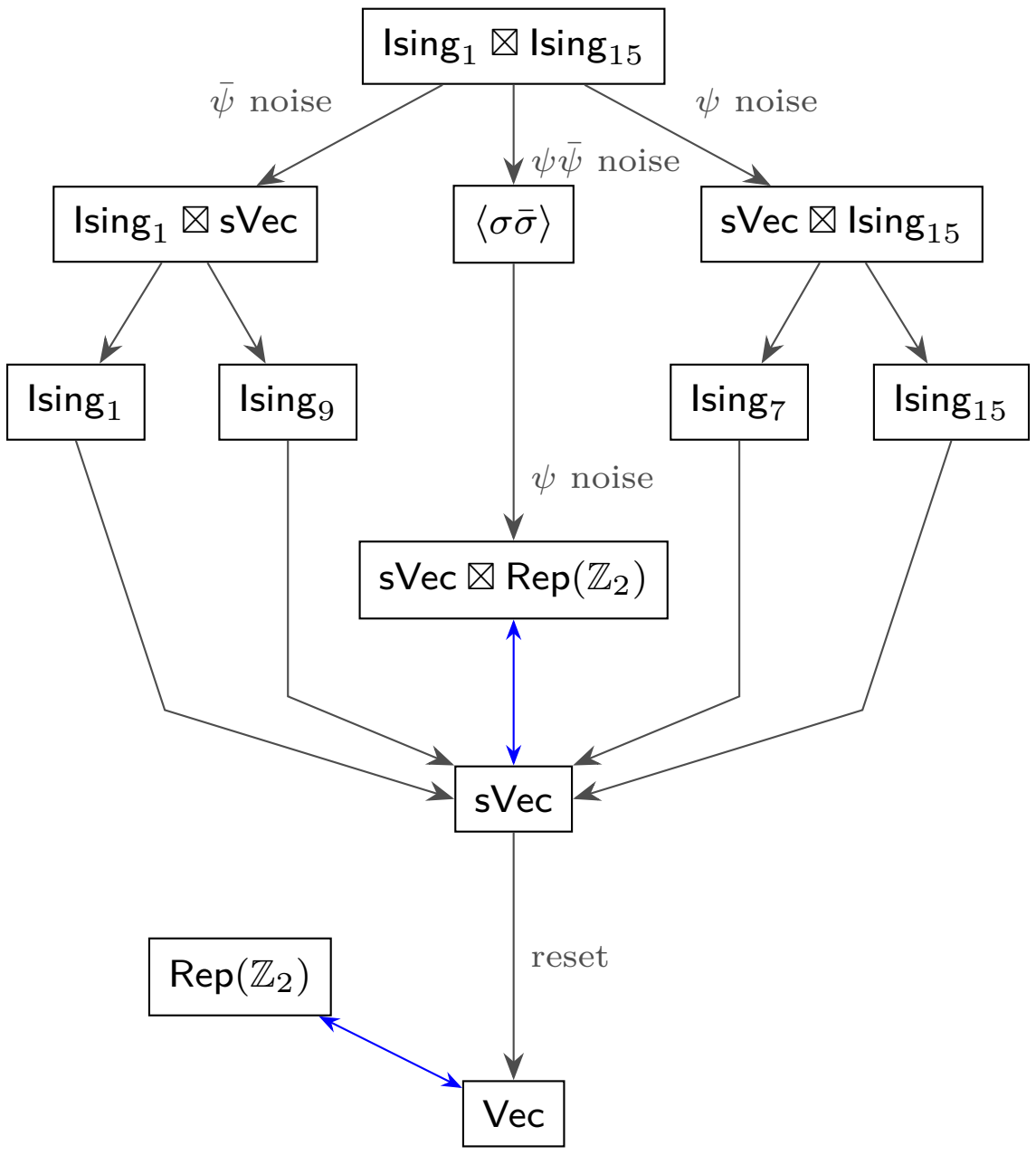
\begin{equation}\label{eq:channel_double_ising}
\begin{tikzpicture}[
  sbox/.style={draw,rounded corners=0pt,inner sep=4pt,fill=white,font=\footnotesize,align=center},
  sedge/.style={-{Stealth[length=2mm]},thin,black!70},
  rev/.style={{Stealth[length=1.5mm]}-{Stealth[length=1.5mm]},thin,blue},
  every node/.style={font=\scriptsize},x=1cm,y=1cm]
\node[sbox] (C) at (0,6.8) {$\Ising_1\boxtimes\Ising_{15}$};
\node[sbox] (L) at (-2.4,5.5) {$\Ising_1\boxtimes\sVec$};
\node[sbox] (D) at (0,5.5) {$\langle\sigma\bar\sigma\rangle$};
\node[sbox] (R) at (2.4,5.5) {$\sVec\boxtimes\Ising_{15}$};
\node[sbox] (I1) at (-3.2,4.2) {$\Ising_1$};
\node[sbox] (I9) at (-1.65,4.2) {$\Ising_9$};
\node[sbox] (I7) at (1.65,4.2) {$\Ising_7$};
\node[sbox] (I15) at (3.2,4.2) {$\Ising_{15}$};
\node[sbox] (P) at (0,2.9) {$\sVec\boxtimes\Rep(\Z_2)$};
\node[sbox] (S) at (0,1.3) {$\sVec$};
\node[sbox] (B) at (-2,0) {$\Rep(\Z_2)$};
\node[sbox] (V) at (0,-1) {$\vc$};
\draw[sedge] (C)--node[above left] {$\bar\psi$ noise} (L);
\draw[sedge] (C)--node[right,pos=0.75] {$\psi\bar\psi$ noise} (D);
\draw[sedge] (C)--node[above right] {$\psi$ noise} (R);
\draw[sedge] (L)--(I1); \draw[sedge] (L)--(I9);
\draw[sedge] (R)--(I7); \draw[sedge] (R)--(I15);
\draw[sedge] (I1.south)--(-2.55,1.95)--(S.west);
\draw[sedge] (I9.south)--(-1.65,2.05)--(S.north west);
\draw[sedge] (I7.south)--(1.65,2.05)--(S.north east);
\draw[sedge] (I15.south)--(2.55,1.95)--(S.east);
\draw[sedge] (D)--node[right,pos=0.78] {$\psi$ noise} (P);
\draw[rev] (P)--(S);
\draw[sedge] (S)--node[right] {reset} (V);
\draw[rev] (B)--(V);
\end{tikzpicture}
\end{equation}

\paragraf{Braided tensor functors.}
The three upper arrows reverse the inclusions of the subcategories in \Cref{eq:double_ising_branches} into doubled Ising. The four arrows to Ising reverse the embeddings in \Cref{eq:double_ising_embeddings}; the subsequent arrows to $\sVec$ reverse its fermion inclusions. The central arrow reverses $\langle\psi,\bar\psi\rangle\hookrightarrow\langle\sigma\bar\sigma\rangle$, and every reset to $\vc$ reverses the tensor-unit inclusion.

The two-way arrows also require functors that are not inclusions. Besides the fermion inclusions $\sVec\hookrightarrow\langle\psi,\bar\psi\rangle$, there is a braided quotient
\begin{equation}\label{eq:double_ising_quotient}
\begin{gathered}
 q:\langle\psi,\bar\psi\rangle\longrightarrow\sVec,\\
 q(1)=q(\psi\bar\psi)=1,\qquad q(\psi)=q(\bar\psi)=\psi.
\end{gathered}
\end{equation}
Here the target fermion is denoted by $\psi$. Under \Cref{eq:double_ising_pointed}, this is $\id_{\sVec}\boxtimes\omega$, where $\omega:\Rep(\Z_2)\to\vc$ forgets the representation. The inclusion and quotient give the channels from $\sVec\boxtimes\Rep(\Z_2)$ to $\sVec$ and back, respectively. Likewise, $\vc\hookrightarrow\Rep(\Z_2)$ and $\omega$ give $\Rep(\Z_2)\rightleftarrows\vc$. The inclusion $\langle\psi\bar\psi\rangle\hookrightarrow\langle\psi,\bar\psi\rangle$ also gives a channel from $\sVec\boxtimes\Rep(\Z_2)$ to $\Rep(\Z_2)$; its reachability is already represented by the path through $\sVec$ and $\vc$.

\paragraf{Local channel interpretation.}
The three initial channels incoherently proliferate pairs of $\bar\psi$, $\psi\bar\psi$, or $\psi$. The surviving strong 1-form symmetries centralize the proliferated anyon, giving precisely \Cref{eq:double_ising_branches}. For $\psi\bar\psi$ decoherence there is an explicit depth-one channel in the Ising string-net model~\cite{Ellison:2024svg}:
\begin{equation}\label{eq:double_ising_b_noise}
\begin{gathered}
 \cc E=\prod_\ell\cc E_\ell,\qquad
 \cc E_\ell(\rho)=\tfrac12(\rho+\mu^z_\ell\rho\mu^z_\ell),\\
 \mu^z_\ell=\ket{1}\bra{1}+\ket{\psi}\bra{\psi}
             -\ket{\sigma}\bra{\sigma}.
\end{gathered}
\end{equation}
Measuring whether each edge carries $\sigma$ and discarding the outcomes implements this channel; equivalently, it randomly inserts elementary $\psi\bar\psi$ strings. The resulting order retains the non-Abelian line $\sigma\bar\sigma$ and has M\"uger center $\langle\psi\bar\psi\rangle\simeq\Rep(\Z_2)$. The boson remains a distinct transparent line after decoherence. Further $\psi$-pair noise removes $\sigma\bar\sigma$, since $B_{\psi,\sigma\bar\sigma}=-1$, and leaves $\langle\psi,\bar\psi\rangle\simeq\sVec\boxtimes\Rep(\Z_2)$; $\bar\psi$-pair noise gives the same result.

For $\Ising_1\boxtimes\sVec\to\Ising_1$, a product representative allows an onsite reset of the $\sVec$ layer. The other Ising branches use the alternative braided factorizations
\begin{equation}\label{eq:double_ising_factorizations}
\begin{aligned}
 \langle\sigma,\bar\psi\rangle&\simeq\Ising_9\boxtimes\langle\bar\psi\rangle,\\
 \langle\psi,\bar\sigma\rangle&\simeq\langle\psi\rangle\boxtimes\Ising_7.
\end{aligned}
\end{equation}
Indeed, $\bar\psi$ centralizes $\langle\sigma\bar\psi\rangle$, and $\psi$ centralizes $\langle\psi\bar\sigma\rangle$; tensoring the two subcategories gives these equivalences. Resetting the spectator $\sVec$ factor in a product representative realizes the corresponding channel. The shifted Ising anyon is the original vortex bound to the spectator fermion. These are resets in the indicated factorizations; the existence of a channel for general representatives follows from \Cref{prop_channel_mTO}. Each $\Ising_\nu\to\sVec$ is fermion-pair decoherence, as in \Cref{ex:sixteenfold_k1}.

Finally, $\sVec\boxtimes\Rep(\Z_2)\rightleftarrows\sVec$ erases or prepares an independent classical $\Z_2$ gauge factor. Its preparation can use the local random-star channel of \Cref{ex:dTC}, acting on fresh product-state ancillas; erasure resets those ancillas. The same operations realize $\Rep(\Z_2)\rightleftarrows\vc$. Resetting the remaining $\sVec$ degrees of freedom gives $\sVec\to\vc$, while the reverse direction is forbidden by fermionic exchange statistics.

\subsection{Intrinsically Mixed TO and Intrinsically Gapless TO} \label{sec_imTO}

\paragraf{Intrinsically Mixed Topological Orders}
A notion of intrinsically mixed topological order (imTO) was introduced in \cite{Wang:2023uoj} . According to the definition there, an mTO is intrinsic if it is not pure (not modular), and can not be prepared by a local quantum channel starting with a trivial phase. Using the characterization of channel graph obtained in \Cref{prop_channel_mTO}, this means a mTO $\B$ is intrinsic if it is non-modular, and there is no braided tensor functor 
 \begin{equation}
     \B \to \vc.
 \end{equation} 
 However, it is known that a braided fusion category admits a braided tensor functor to $\vc$ if and only if it takes the form $\B\simeq\Rep(G)$ for some finite group $G$. This means any pre-modular category not of the form $\Rep(G)$ is an  imTO. For example, the pre-modular category $\svc$, which is generated by a single fermionic anyon, describes an imTO. This example was also discussed in \cite{Wang:2023uoj} and is a prototype of an imTO.  
In the channel graph language, an imTO is a vertex that is not modular and also does not admit an arrow from the trivial category $\vc$.

\paragraf{Gapless Interpretation}
By the mixed-gapless correspondence we immediately obtain the notion of an \textbf{ intrinsically gapless topological order} (igTO).  By the RG interpretation of morphism of condensable algebras, an igTO is a gapless topological order that does not admit a perturbation to a trivially gapped state. Then a gapless topological order is an igTO if its topological skeleton(a pre-modular category) does not take the form $\Rep(G)$. 
\begin{example}
    The $\Rep(\bZ_2)$ topological skeleton can be realized in the Ising$^*$ CFT, which admits a perturbation to the trivially gapped phase. Hence Ising$^*$ is not an igTO.
\end{example}
\begin{example}
    The Kitaev's gapless spin liquid has topological skeleton $\svc$, hence it is an igTO. Indeed, there is no perturbation of this spin liquid that deforms it to the trivially gapped phase. More generally, $\svc$ can arise as the topological skeleton of any metal or semi-metal with fermion parity gauged. Then it is easy to understand the stability of the skeleton $\svc$ from the phase diagram of the metal: if we tune the chemical potential to make it an insulator, the corresponding fermion-parity-gauged phase is not trivial but a nontrivial (gapped) topological order containing a fermionic anyon. For example, gauging fermion parity in a trivial insulator would still result in the toric code. 
\end{example}
\begin{example}
    The stability of a gapped topological order can be understood from the perspective of tensor functor as follows. If $\B$ is a modular tensor category describing a gapped topological order(or a gapless topological order whose topological skeleton happens to be modular), then a perturbation of it defines a braided tensor functor $\cc{F}: \B\to \B'$. However for a modular $\B$ any such functor must be an inclusion of a factor: $\cc{F}: \B\to \B\boxtimes \C$. Hence once there is a modular tensor category in the topological skeleton, it will persist under any perturbation. 
\end{example}

\subsection{Two-way Connectivity}

As stressed throughout the paper, two-way connectivity does not retain all the topological information that characterizes a mixed state phase. We now describe why within our formalism, and identify precisely the information that it does retain. 

Let $\rho_1$, $\rho_2$ be two-way connected, $\cE[\rho_1] = \rho_2$ and $\cR[\rho_2] = \rho_1$, with strong 1-form symmetries $\cB_1$ and $\cB_2$. By Proposition \ref{prop_channel_mTO} the two channels induce braided tensor functors 
\be
f : \cB_2 \to \cB_1 ,\qquad g : \cB_1 \to \cB_2. 
\ee
Two-way connectivity only requires $f$ and $g$ to exist, yet it does not require the round trips $f \circ g$ and $g\circ f$ to be equivalences. Physically, $\cR \circ \cE$ fixes $\rho_1$ globally, but not necessarily \emph{locally}: restricted to a region $D$, the circuit need not fix $\rho_1$, and in general can leave a codimension-one defect along $\partial D$, which acts on the strong lines crossing it precisely as $f \circ g$ acts on $\cB_1$. Therefore, if $f \circ g$ is not an equivalence, some information has been lost in the round trip. 

\paragraf{Complete invariant.} Which information, then, does two-way connectivity retain? Given $\cB$, we can find a complete invariant of its two-way class as follows. We can reduce $\cB$ to a fusion subcategory $\cS \subseteq \cB$ as long as it admits a braided tensor functor $r : \cB \to \cS$ with $r|_\cS \simeq \id_\cS$. Together with the inclusion $\cS \hookrightarrow \cB$, this ensures that $\cS$ and $\cB$ are two-way connected. We can repeat until no proper reduction is possible, obtaining the \emph{core} of $\cB$, ${\rm core}(\cB)$, which is unique up to braided equivalence, and defines a complete invariant under two-way connectivity (see \Cref{app:TwoWay}). 

\begin{proposition}\label{prop:Cores}
Two mixed topological orders with pre-modular categories $\B_1$ and $\B_2$ are two-way connected by local quantum channels if and only if their cores are braided equivalent.
\end{proposition}

The proof, together with an explicit characterization of the core, is given in Appendix~\ref{app:TwoWay}. For instance, we have ${\rm core}(\cB \boxtimes \Rep(G)) = {\rm core}(\cB)$, since stacking a classical gauge theory can be erased and prepared by local quantum channels. 

\begin{example}
Let us discuss an example where $\cB_1$, $\cB_2$ share the same M\"uger center and modularization, but are \emph{not} two-way connected. For $\cB_1$ we consider the $\Z_4$ toric code after incoherently proliferating $m^2$, that is
\be
    \cB_1 = \langle e^2,m\rangle.
\ee
For $\cB_2$ we take a $\Z_2$ toric code stacked with a classical $\Z_2$ gauge theory
\be
    \cB_2=  {\rm TC} \boxtimes\Rep(\Z_2).
\ee
Both theories share the same M\"uger center $\Rep(\Z_2)$ and modularization $\cB_1/ \Rep(\Z_2) = \cB_2 / \Rep(\Z_2) = {\rm TC}$. However, it is not hard to check that these phases are \emph{not} two-way connected. Indeed, there are eight braided tensor functors $\cB_1\to\cB_2$ and none back, because the order-two objects in $\cB_1$, $\langle m^2, e^2 \rangle$, are mutually transparent, whereas $\cB_2$ contains two order-two objects with mutual braiding $-1$. 

According to \Cref{prop:G-core}, we have 
\begin{equation}
    {\rm core}(\cB_1) = \cB_1, \qquad {\rm core}(\cB_2) = {\rm TC}.
\end{equation}
In terms of this characterization, these two phases differ in the fractionalization of the $\Z_2$ action obtained after modularization. Indeed, the fractionalization class of a $\Z_2$-enriched toric code (when the symmetry does not permute the anyons) is a class $\eta \in H^2(\Z_2, \Z_2 \times \Z_2) = \Z_2 \times \Z_2$.  While for $\cB_2$ the class is clearly trivial, we have $\eta \neq 0$ for $\cB_1$ since the flux $m$ carries half classical $\Z_2$ charge $m^2$, that is, $m \otimes m = m^2$. 
\end{example}

\paragraf{Channel graph.} Lastly, we discuss a nice graphical interpretation of two-way connectivity in terms of the channel graph. Recall from \Cref{sec_channel_graph_mTO}, that the channel graph of mixed topological orders has braided fusion categories, up to braided equivalence, as vertices, and braided tensor functors as edges. 

In general, the channel graph has cycles, but we can construct a new directed acyclic graph by contracting every two-way connected component into a single vertex. Equivalently, the pre-order of mixed-states induced by quantum channels becomes a {\bf partial order} upon passing to equivalence classes under two-way connectivity. The resulting nodes of the graph are labeled by the core of the two-way connectivity class and edges labeled by channels. Let us illustrate the procedure in a concrete example. 

\begin{example} Consider two copies of toric code, $\cB = \text{TC}\boxtimes\text{TC} =\cZ(\Vec_{\Z_2\times\Z_2})$, and the phases obtained from it by decohering anyons, that is, those phases whose strong lines form a subcategory of $\cB$. There are ten such phases (up to braided equivalence), and their channel graph is

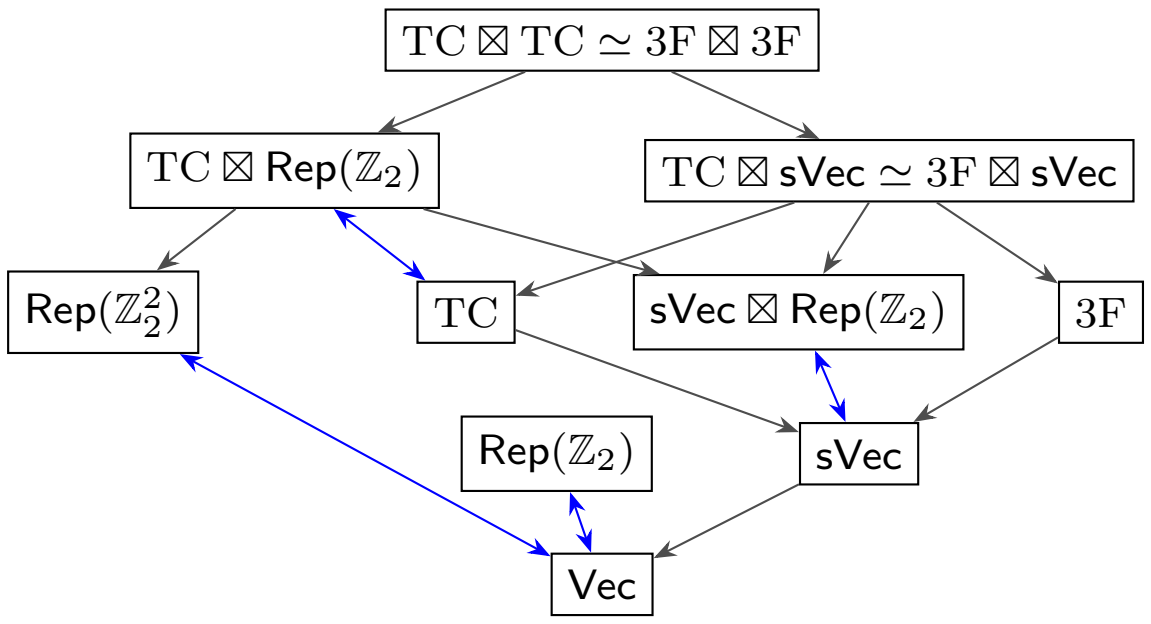
\begin{equation}
\begin{tikzpicture}[
  every node/.style={font=\small},
  box/.style={draw,rounded corners=0pt,inner sep=4pt,fill=white,align=center},
  sbox/.style={draw,rounded corners=0pt,inner sep=3pt,fill=white,font=\footnotesize},
  edge/.style={-{Stealth[length=1.8mm]},semithick},
  sedge/.style={-{Stealth[length=1.5mm]},thin,black!70},
  rev/.style={{Stealth[length=1.5mm]}-{Stealth[length=1.5mm]},thin,blue},
  x=1cm,y=0.72cm]

\begin{scope}[xshift=0cm]
\node[sbox] (top)  at (3.3,4.4)  {$\text{TC}\boxtimes\text{TC}\simeq 3\text{F}\boxtimes 3\text{F}$};
\node[sbox] (TCR)  at (1.2,3.2)  {$\text{TC}\boxtimes\Rep(\Z_2)$};
\node[sbox] (TCs)  at (5.2,3.2)  {$\text{TC}\boxtimes\sVec\simeq 3\text{F}\boxtimes\sVec$};
\node[sbox] (R2)   at (0.0,1.9)  {$\Rep(\Z_2^2)$};
\node[sbox] (TC)   at (2.4,1.9)  {$\text{TC}$};
\node[sbox] (sR)   at (4.6,1.9)  {$\sVec\boxtimes\Rep(\Z_2)$};
\node[sbox] (F)    at (6.6,1.9)  {$3\text{F}$};
\node[sbox] (R)    at (3.,0.6)  {$\Rep(\Z_2)$};
\node[sbox] (s)    at (5.0,0.6)  {$\sVec$};
\node[sbox] (one)  at (3.3,-0.6) {$\Vec$};
\draw[sedge] (top)--(TCR); \draw[sedge] (top)--(TCs);
\draw[sedge] (TCR)--(R2);  \draw[sedge] (TCR)--(sR);
\draw[sedge] (TCs)--(TC);  \draw[sedge] (TCs)--(F);   \draw[sedge] (TCs)--(sR);
\draw[sedge] (TC)--(s);    \draw[sedge] (F)--(s);     \draw[sedge] (s)--(one);
\draw[rev] (TCR)--(TC);    \draw[rev] (sR)--(s);
\draw[rev] (R2)--(one);    \draw[rev] (R)--(one);
\end{scope}
\end{tikzpicture}
\end{equation}
Here $3$F is the three-fermion theory, and it appears because  $\cB =\{1,f_1,e_1f_2,m_1f_2\} \boxtimes \{1,f_2,f_1e_2,f_1m_2\}$, is a product of two copies of $3$F which centralize each other; decohering the second copy leaves the first. Contracting the four cycles yields an acyclic graph with six classes, each labelled by its core:
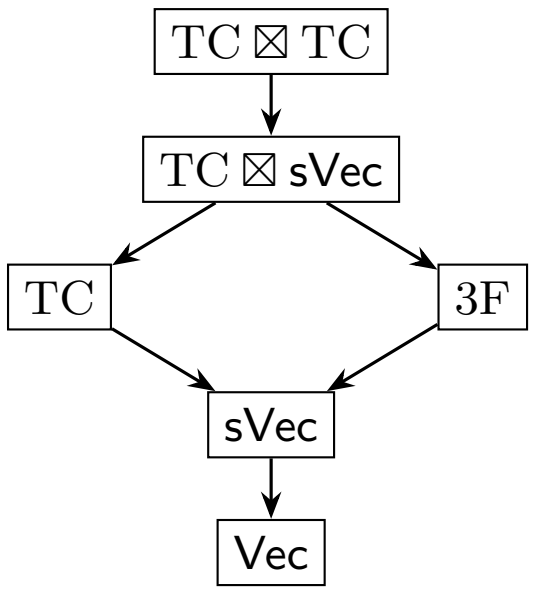
\begin{equation}
\begin{tikzpicture}[
  every node/.style={font=\small},
  box/.style={draw,rounded corners=0pt,inner sep=3pt,fill=white,align=center},
  sbox/.style={draw,rounded corners=0pt,inner sep=3pt,fill=white,font=\footnotesize},
  edge/.style={-{Stealth[length=1.8mm]},semithick},
  sedge/.style={-{Stealth[length=1.5mm]},thin,black!70},
  rev/.style={{Stealth[length=1.5mm]}-{Stealth[length=1.5mm]},thin,blue},
  x=1cm,y=0.65cm]

\begin{scope}[xshift=0cm]
\node[box] (P)   at (3.0,4.6)  {$\text{TC}\boxtimes\text{TC}$};
\node[box] (M)   at (3.0,3.3)  {$\text{TC}\boxtimes\sVec$};
\node[box] (A)   at (1.6,2)  {$\text{TC}$};
\node[box] (B)   at (4.4,2)  {$3\text{F}$};
\node[box] (S)   at (3.0,0.7)  {$\sVec$};
\node[box] (bot) at (3.0,-.6) {$\Vec$};
\draw[edge] (P)--(M);  \draw[edge] (M)--(A); \draw[edge] (M)--(B);
\draw[edge] (A)--(S);  \draw[edge] (B)--(S); \draw[edge] (S)--(bot);
\end{scope}
\end{tikzpicture}
\end{equation}

\end{example}

\section{Classification of 2+1d Mixed Symmetry Enriched TOs} 
\label{sec:TwoVecG}

We now include microscopic 0-form symmetries in 2+1d. For fusion 2-categories, this means that we generally have a symmetry $\TwoVec_G^\omega$, but we will consider the case with trivial anomaly for simplicity.

\subsection{SymTFT Setup for Mixed $G$-SETs}

A mixed $G$-SET has a microscopic, non-anomalous 0-form symmetry $G$. Hence, our input symmetry for the SymTFT is 
\begin{equation}
    \C = 2\Vec_G
\end{equation}
with SymTFT bulk given by the (3+1)-D $G$ gauge theory
\begin{equation}
    \cZ(2\Vec_G) \,.
\end{equation}
For the symmetry boundary, we consider the Dirichlet boundary condition $2\Vec_G$: every Wilson line in $\Rep(G)$ ends on it, so that the flux surfaces yield the $G$-symmetry defects. 

Let us now review the classification of condensable algebras in $\cZ(2\Vec_G)$~\cite{xu2026centers, Bhardwaj:2024qiv, Bullimore:2024khm, Bhardwaj:2025piv, Bhardwaj:2025jtf}. A condensable algebra is specified by 
\begin{equation}\label{eq_condensable_algebra_Z2VecG_H_crossed}
    \cA = A (H, N , \cB )\,,
\end{equation}
where 
\begin{itemize}
    \item $H\leq G$ is a subgroup, defined up to conjugation in $G$. 
    \item $N\trianglelefteq H$ is a normal subgroup of $H$. 
    \item $\cB$ is an $H$-crossed braided fusion category supported on $N$, i.e. the grading is non-trivial only on $N$. 
\end{itemize}
Let us briefly unpack the last item. An $H$-crossed braided fusion category $\cB$ is equipped with an $H$-grading $\cB = \bigoplus_{h \in H} \cB_h$, an $H$-action satisfying $T_h(\cB_n)\subseteq\cB_{hnh^{-1}}$ and a crossed braiding, see \cite{EGNO, Barkeshli:2014cna} for the precise definitions. The grading need not be faithful: saying that $\cB$ is supported on $N$ means that $\cB_h \neq 0$ exactly when $h \in N$.

From the SymTFT, we interpret these data as follows. First, $H$ specifies which gauge charges condense at the $\cA$-interface, so that the gauge theory is ``Higgsed'' from $G \to H$, and the surviving charges are $\Rep(H)$. Second, $N$ specifies which fluxes of the $H$ gauge theory condense at the $\cA$-interface, and the category $\cB$ describes the possible topological terminations of these fluxes: a condensed $n$-flux ends at the interface along a line, and $\cB_n$ is the category of such lines. In particular, $\cB_1$ consists of lines on the interface that are not attached to any flux, namely, the anyons on the interface. When $H = N$ and $\cB_1$ modular, $\cA$ is Lagrangian and this recovers the classification of pure-state $H$-SETs~\cite{Barkeshli:2014cna}.

In terms of mixed-state phases, the data $N \trianglelefteq H \leq G$ corresponds to the symmetry breaking pattern of \Cref{eq:general_symmetry_breaking_pattern}, with $H$ the unbroken weak symmetry and $N$ the unbroken strong symmetry. The braided fusion category $\cB_1$ describes the underlying mixed topological order when the microscopic symmetry is forgotten. Equivalently, one can think of it as describing the (emergent) strong 1-form symmetry of the mixed-state phase, and $\cB_n$ describe the $n$-twisted sectors. 

\paragraf{Unbroken Strong Symmetry.}
We now show that the data $(H,N)$ in the classification of the condensable algebra $A(H,N,\B)$ indeed agrees with the $(H,N)$ characterization of symmetry in \Cref{sec_SWSSB}.
To see this, recall that collapsing the first half of the mixed club sandwich turns a condensable algebra $\cA$ into a tensor functor $\cF_\cA: 2\Vec_G \to \cD_\cA$, \Cref{FAdef}. Consider for simplicity the case $H = G$ (with SSB the discussion applies to each vacuum). According to the general definition \Cref{def:UnbrokenStrong}, the unbroken strong symmetry $N_\cA$ consists of those symmetries whose defects can terminate on the interface, that is, 
\be\label{eq:Homdefinition2d}
    g \in N_\cA \ \text{ if and only if }\ \Hom_{\cD_\cA} (\one, \cF_\cA(g)) \neq 0 .
\ee
 But the category of such terminations is 
\be
    \Hom_{\cD_\cA} (\one, \cF_\cA(g)) \simeq \cB_g, 
\ee
and therefore the strong symmetry $N_\cA$ is precisely the support of $\cB$, namely $N$.

\paragraf{Equivariantized data.} There is a second, equivalent description of condensable algebras in $\cZ(2\Vec_G)$, which will be particularly convenient in subsequent sections. {Physically this description is precisely given in terms of the mixed topological order one gets after gauging the microscopic symmetry $G$}. Instead of the data of ~\Cref{eq_condensable_algebra_Z2VecG_H_crossed}, we may specify a braided fusion category $\cD$ together with a braided tensor functor $\iota: \Rep(G) \to \cD$~\cite{Decoppet:2023rlx}. We denote the corresponding algebra by 
\begin{equation}\label{eq_condensable_algebra_Z2VecG_equiv}
    \cA = A(\cD, \iota). 
\end{equation}
We can understand this second presentation as follows. We may view $\cA$ as a condensable algebra of the reduced order obtained by condensing $\Rep(G)$ in $2\Vec$, that is $2\Vec/\Rep(G) \simeq \cZ(2\Vec_G)$. By \Cref{eq_equivalence_sequential_condensation}, such a two-step condensation is equivalent to a condensable algebra in $2\Vec$, namely a braided fusion category $\cD$, together with a morphism of algebras, namely a braided tensor functor $\iota: \Rep(G)\to \cD$. In particular, by ~\Cref{eq_sequential_condensation} the reduced order is given by 
\begin{equation}
\begin{aligned}
    \cZ(2\Vec_G)/ A(\cD, \iota) &\simeq 2\Vec/\cD \\
    &\simeq \cZ(\Sigma\cD).
\end{aligned}
\end{equation}
Therefore, we obtain 
\be\label{eq:SETClubQuiche}
\begin{split}
\begin{tikzpicture}
\begin{scope}[shift={(0,0)}]
\draw [SymTFTColores, fill= SymTFTColores, opacity = 0.2]
(0,0) -- (0,2) -- (2,2) -- (2,0) -- (0,0) ;
\draw [very thick] (0,0) -- (0,2) ;
\draw [very thick] (2,0) -- (2,2) ;
\node at  (1,1)  {$\cZ(\TwoVec_G)$} ;
\node[above] at (0,2) {$\TwoVec_G$};
\node[above] at (2,2) {$A(\cD, \iota)$};
\end{scope}
\begin{scope}[shift={(2,0)}]
\draw [SymTFTColores, fill= SymTFTColores, opacity = 0.1]
(0,0) -- (0,2) -- (2,2) -- (2,0) -- (0,0) ;
\draw [very thick, snake it] (2,0) -- (2,2) ;
\node at  (1,1)  {$\cZ(\Sigma \cD)$} ;
\end{scope}
\end{tikzpicture}
\end{split}
\ee

The functor $\iota$ encodes the symmetry-breaking pattern $N \trianglelefteq H \leq G$ as follows. First, its image is a Tannakian subcategory of $\cD$, hence of the form
\begin{equation}
    {\rm Im}\,(\iota)\simeq\Rep(H),\qquad H\leq G,
\end{equation}
where $H$ is again defined up to conjugation in $G$. Second, the charges of $H$ that are transparent in $\cD$ form a fusion subcategory of $\Rep(H)$, and every such subcategory is of the form
\begin{equation}
    \Rep(H)\cap\cZ_2(\cD)=  \Rep(H/N), \qquad N\trianglelefteq H,
\end{equation}
where $\cZ_2(\cD)$ denotes the M\"uger center. 

The relation between Equations~\Cref{eq_condensable_algebra_Z2VecG_H_crossed} and~\Cref{eq_condensable_algebra_Z2VecG_equiv} is equivariantization~\cite{Drinfeld:2009nez, EGNO}: $\cD\simeq\cB^H$, and conversely $\cB$ is obtained by de-equivariantizing $\cD$ with respect to $\Rep(H)$. We now describe this correspondence in more details from the perspective of gauging.

\paragraf{Gauging of  Mixed $G$-SET.} 
The equivalence of the two descriptions of condensable algebras in the SymTFT $\cZ(2\vc_G)$ has a natural physical meaning--Gauging of the global $G$ symmetry. The data $\A[H,N,\B]$ describes the $G$-SEmT directly in terms of the symmetry properties and the anyon contents in twist sectors of the unbroken strong symmetry. These are the observables in the $G$-SEmT. On the other hand, the data $\A(\cD,\iota)$ describes the $G$-SEmT in terms of the mixed topological order obtained by gauging $G$. After gauging $G$, we obtain an ordinary mixed topological order $\cD$ together with a specification of the $G$-charge category $\Rep(G)$ in $\cD$(or $\Rep(H)$ more generally). Here we will describe the translation between the two descriptions in more details, and discuss how to implement gauging of a SEmT in SymTFT. 

\begin{proposition}
    Let $\cD$ be a braided fusion category $\iota: \Rep(G)\to \cD$ be a braided tensor functor. Then the de-equivariantized data $(H, N, \cB)$ satisfies the following properties:
    \begin{itemize}
        \item $\Rep(H)\simeq \im (\iota)$. 
        \item $\Rep(H/N)\simeq\im (\iota)\cap \cZ_2(\cD)$.
        \item $\cB_1\simeq \cD/\iota(\mathrm{Fun}(G))$. 
    \end{itemize}
    Here $\mathrm{Fun}(G)$ is the canonical condensable algebra in $\Rep(G)$, $\iota(\mathrm{Fun}(G))$ is its image under $\iota$ in $\cD$, and the quotient in $\cD/\iota(\mathrm{Fun}(G))$ means condensing the algebra $\iota(\mathrm{Fun}(G))$.
\end{proposition}
The physical significance of this result is that we can extract the de-equivariantized data from the equivariantized data: The unbroken weak symmetry $H$ is recovered from the image of the charge category:
\begin{equation}
  \iota:  \Rep(G)\twoheadrightarrow  \Rep(H)\hookrightarrow \cD. 
\end{equation}
The unbroken strong symmetry $N$ is recovered from the intersection of the image of $\iota$ and the M\"uger center of $\cD$. Lastly the underlying mixed topological order is recovered from condensing all $H$-charges in $\cD$. 

%Next we show that gauging can be implemented in the SymTFT by changing the symmetry boundary from Dirichlet($2\vc_G$) to be Neumann($2\Rep(G)$). This perspective on gauging is standard for pure state (gapped or gapless) phases. Here we simply apply the same manipulation to the mixed state SymTFT club-sandwich. 

\subsection{Channel Graph for Mixed $G$-SETs}

As discussed in \Cref{sec_channel_graph_from_SymTFT}, a morphism of condensable algebras $\alpha: \cA_2 \to \cA_1$ defines a strongly symmetric quantum channel $\Phi: \rho_{\cA_1} \to \rho_{\cA_2}$. In this section, we make this correspondence concrete for non-anomalous symmetry $G$. The upshot is that the channel graph of mixed $G$-SETs is the graph of braided fusion categories \emph{under} $\Rep (G)$. 

First, let us unpack what a morphism of condensable algebras means in terms of the equivariantized data of \Cref{eq_condensable_algebra_Z2VecG_equiv}. 

\begin{proposition}\label{prop:G_channel_functor}
    A morphism of condensable algebras in $\cZ(2\Vec_G)$ 
    \begin{equation}
        \alpha: A(\cD_2, \iota_2) \to A(\cD_1, \iota_1)
    \end{equation}
    is equivalent to a braided tensor functor compatible with the symmetry enrichment,
    \begin{equation}\label{eq_channel_functor}
        f: \D_2\to \D_1, \qquad f\circ \iota_2  \simeq \iota_1.
    \end{equation}
\end{proposition}

We are going to call such an $f$ a \textbf{$G$-symmetric channel functor}. For $G = 1$, this reduces to \Cref{prop_channel_mTO}.

\begin{proof}
Since $\cZ(2\Rep(G))$ can be viewed as $2\vc/\Rep(G)$(condensing $\Rep(G)$ in the trivial topological order), a condensable algebra in $\cZ(2\Rep(G))$ is the same as a condensable algebra in $2\vc$ over $\Rep(G)$, i.e., a braided (multi) fusion category $\cD$ over $\Rep(G)$. Similarly, a morphism between two condensable algebras $A(\D_2, \iota_2)\to A(\cD_1, \iota_1)$ in $\cZ(2\Rep(G))$ is the same as a morphism of condensable algebras in $2\vc$: $\cD_2\to \cD_1$ \textbf{over} $\Rep(G)$. This is then the same as a braided tensor functor $\cc{F}:\cD_2\to \cD_1 $ over $\Rep(G)$ (preserving the $\Rep(G)$).

\end{proof}

\paragraf{Alternative Description.} Alternatively, we may describe a $G$-symmetric channel functor in terms of the $H$-crossed data, \Cref{eq_condensable_algebra_Z2VecG_H_crossed}. As the next result shows, this corresponds to an \textbf{$H$-crossed braided tensor functor}, which is a tensor functor that preserves the grading, commutes with the $H$-action, and is compatible with the crossed braidings, see \cite{Drinfeld:2009nez} for the precise definitions. 

\begin{corollary}\label{cor:H_crossed_braided_tensor_functor}
    A morphism of condensable algebras in $\cZ(2\Vec_G)$ 
    \begin{equation}
        \alpha: A(H_2, N_2, \cB_2) \to A(H_1, N_1, \cB_1)
    \end{equation}
    is equivalent, up to conjugation in $G$, to an inclusion $H_1\leq H_2$ together with an $H_1$-crossed braided tensor functor
    \begin{equation}\label{eq_channel_functor_H_crossed_data}
        F: \cB_2|_{H_1}\to \cB_1, 
    \end{equation}
    where $\cB_2|_{H_1}$ denotes $\cB_2$ with the $H_2$ action restricted to $H_1$. In particular, we have $N_2\leq N_1 \trianglelefteq H_1 \leq H_2$. 
\end{corollary}
\begin{proof}
Choose the isomorphism $f\circ \iota_2\simeq\iota_1$ and let 
\be 
A_i=\iota_i(\text{Fun}(G)) \,.
\ee 
All $A_i$-modules form a sum of vacuum blocks indexed by $G/H_i$. The base block is $\cB_i$, and its translate at $tH_i$ has support $tN_it^{-1}$. Applying $f$ to a module and its action gives a $G$-equivariant tensor functor between these sums, that preserves the degree.
This gives rise to a $G$-map $G/H_1\to G/H_2$. After conjugation, $H_1\leq H_2$ and an $H_1$-equivariant tensor functor $F:\cB_2\to\cB_1$ preserving the crossed braiding. 
It is faithful and degree preserving, and thus $N_2\leq N_1\leq H_1$. Thus the full source carries the restricted $H_1$-crossed structure. Conversely, given $F$ in \Cref{eq_channel_functor_H_crossed_data}, form
\be\label{eq:f_phi_factorization}
 f:\cB_2^{H_2}\xrightarrow{\mathrm{Res}^{H_2}_{H_1}}(\cB_2|_{H_1})^{H_1}\xrightarrow{F^{H_1}}\cB_1^{H_1}\,.
\ee
All source degrees lie in $H_1$, so restriction retains the equivariance maps defining the braiding. The composite intertwines the charge functors. 
\end{proof}

\paragraf{Physical interpretation.} Let us now translate the abstract data of a morphism $\A_2 \to \A_1$ into the physical properties of the corresponding quantum channel $\Phi[\rho_1] = \rho_2$, between two mixed states $\rho_1$, $\rho_2$ representing the phases $\cA_1$, $\cA_2$. 

First, consider the symmetry breaking data
\be
    N_2\leq N_1 , \qquad H_1 \leq H_2
\ee
The first condition says that the unbroken strong symmetry can only decrease under strongly $G$-symmetric local channels. This is nothing but the \textbf{stability theorem} for SWSSB~\cite{Lessa:2024gcw}. The second condition says that the unbroken weak symmetry can only increase, that is, a $G$-symmetric local channel cannot induce long-range order. Indeed, the dual channel $\Phi^\dagger$, defined by $ \Tr(\Phi[\rho] \cO) = \Tr(\rho \Phi^\dagger[\cO] )$, ``pulls back'' a local charged operator with long-range order in $\rho_2$ to a local operator with the same charge and long-range order in $\rho_1$. Thus, $\Phi^\dagger$ induces a braided tensor functor between the charges of the unbroken weak symmetries, $\Rep(H_2) \to \Rep(H_1)$, which is precisely the restriction of the corresponding $G$-symmetric channel functor $f$ of~\Cref{prop:G_channel_functor} to the image of $\iota_2$. 

Next, consider the $H_1$-crossed braided tensor functor $F$ of \Cref{cor:H_crossed_braided_tensor_functor}. As above, the dual channel $\Phi^\dagger$ pulls back the strong 1-form symmetries of $\rho_2$ to those of $\rho_1$. More generally, it pulls back the lines on which the membrane of an unbroken strong symmetry $n\in N_2$ terminates. The functor $F: \cB_2|_{H_1} \to \cB_1$ is the induced map on these lines, and each of its defining conditions has a simple physical meaning. First, $F$ must be grade preserving, that is, $F\left((\cB_2)_n\right) \subseteq (\cB_1)_n $. This reflects the fact that, for a strongly symmetric local channel, $\Phi^\dagger$ acts trivially on the interior of the membrane and can at most modify its boundary. Second, $F$ must be $H_1$-equivariant, that is, $T_h^{(1)}\circ F \simeq F\circ T_h^{(2)}$ for $h \in H_1$, where $T_h^{(i)}$ is the action of $h$ on $\cB_i$. This is  the counterpart of the weak symmetry of $\Phi^\dagger$, which follows from the weak symmetry of $\Phi$.

\paragraf{Two-way connectivity.} Similar to mixed topological orders, we can also consider the equivalence relation among mixed $G$-SETs defined by two-way connectivity. This leads to the generalization of the core, the $G$-core, which defines complete invariant of the phase under two-way connectivity. We discuss it in~\Cref{app:TwoWay}, and show how to compute it from the condensable algebra \Cref{eq_condensable_algebra_Z2VecG_equiv}, in~\Cref{prop:G-core}. Roughly speaking, the $G$-core of $A(\cD,\iota)$ is obtained by reducing $\cD$ to a fusion subcategory $\cS \subseteq \cD$ that admits a braided tensor functor $r : \cD \to \cS$ with $r|_\cS \simeq \id_\cS$, until no proper reduction is possible, while retaining the symmetry charges, $\im\iota \subset \cS$.

\subsection{Symmetry Fractionalization}\label{sec:SymFrac}

Here, we will describe a more concrete interpretation of some portion of the general SET data described above, corresponding to the concept of ``symmetry fractionalization''. Symmetry fractionalization is a well-known concept in the context of pure-state topological phases, and physically describes projective representations or fractional charges carried under the UV 0-form symmetry $G$ by the anyons.

\paragraf{Fractionalized objects in Mixed States.} The first point we want to make here, paralleling the observations of~\cite{DiviElse:2026gapless} for gapless topological phases, is that in a (2+1)d mixed state topological phase described by a pre-modular tensor category $\cC$, there are three different kinds of ``fractionalized objects''. In order to mirror the terminology of~\cite{DiviElse:2026gapless}, we will refer to these classes of fractionalized objects as type-I, type-II, and type-III. 

A type-I fractionalized object is the endpoint of a topological line corresponding to an object in the M\"uger center $\cZ_2(\cC)$. For instance, in the $e$-decohered toric code, which corresponds to $\mathcal{C} = \mathrm{Rep}(\mathbb{Z}_2)$, this includes only the ``$e$'' particle. More generally, we can roughly think of the type-I fractionalized objects as the ``incoherent condensate'' (though by virtue of being in the M\"uger center, they are actually all bosons or fermions).

Type-II and type-III fractionalized objects, on the other hand, should be viewed as \textbf{defects}. To be more precise, consider the original state $\rho$ defined on lattice sites in $\mathbb{R}^2$, and then consider a disc $D$ and a ``defect'' state $\rho_\lambda$ defined on the lattice sites in $\mathbb{R}^2 \setminus D$, with the property that it has the same reduced state as $\rho$ on any \textbf{contractible} subregion of $\mathbb{R}^2 \setminus D$. It could still differ from $\rho$ with respect to operators that wrap around $D$.  In particular, for each simple object $a \in \mathcal{C}$, we can consider the loop operator $W_a$ encircling $D$ which defines a strong symmetry of the original state $\rho$. This should still be a strong symmetry of $\rho_\lambda$, but it could have non-trivial eigenvalue. Thus, we write $W_a \rho_\lambda = \lambda_a \rho_\lambda$, which defines $\lambda_a \in \mathbb{C}$. Because of the algebraic properties of the line operators, $\lambda$ must be a \textbf{fusion character}, that is, it satisfies
\begin{equation}
    \lambda_a \lambda_b = \sum_{c} N_{ab}^c \lambda_c, 
\end{equation}
and must be non-zero, since $\lambda_1 = 1$. In the case where $\rho_{\lambda}$ is really just $\rho$ (i.e.\ ``trivial defect''), one finds $\lambda_a = d_a$, the quantum dimension of $a$.

We say that a defect is a ``type-II'' fractionalized object if its fusion character is of the form
\begin{equation}\label{eq:type_II}
    \lambda^{(b)}_a = S_{ab} / d_b,
\end{equation}
for a simple object $b$ of $\cC$ that is \textbf{not} in $\cZ_2(\cC)$, where $S$ is the $S$-matrix of $\cC$. In other words, type-II objects are created at the endpoint of a non-transparent strong symmetry line operator terminating inside $D$. If the fusion character is not of this form for any simple object $b$ of $\cC$, we instead say the defect is ``type-III''. 

If $\cC$ is modular, then all fusion characters are obtained by ~\Cref{eq:type_II}~\cite{DiviElse:2026gapless}, and every non-trivial defect is type-II. If instead $\cC$ is not modular, the transparent lines $b\in \cZ_2(\cC)$, whose endpoints are the type-I objects, all give the trivial fusion character and some fusion characters are then necessarily not of the form~\Cref{eq:type_II}: type-III objects must exist. For example, the $e$-decohered toric code has two fusion characters, $\lambda_e = \pm 1$. Since the braiding is trivial, ~\Cref{eq:type_II} only gives the trivial one, and the defect with $\lambda_e = -1$ is type-III. We can view it as an ``$m$'' particle, the remnant of the $m$ anyon of the undecohered toric code. 

\paragraf{Symmetry Fractionalization.} The crucial point is that these fractionalized objects can potentially carry projective representations/fractional charges under a microscopic 0-form symmetry $G$. Let us now describe how and where this data is encoded in the $H$-crossed braided data $A(H, N, \cB)$, where $\cB = \bigoplus_{n \in N} \cB_n$ is an $H$-crossed braided fusion category with $\cB_1 = \cC$.

Consider first symmetry fractionalization on the endpoints of strong 1-form symmetries (including, in particular, the type-I fractionalized objects described above). We assume that each line of $\cC$ is mapped to itself under the action of $H$. However, $H$ can still act non-trivially on the endpoints, and indeed this action can be \emph{projective}, respecting the group law only up to a phase, $\omega_a(g,h) \in {\rm U}(1)$. These phases must be consistent with the fusion of the topological lines, and therefore they must satisfy $\omega_a \omega_b = \omega_c$ whenever $N_{ab}^c > 0$. In other words, $\lambda_a = d_a \omega_a(g,h)$ must define an \textbf{invertible} fusion character~\cite{DiviElse:2026gapless}. Such characters, for which $|\lambda_a| = d_a$ for every $a$, form an abelian group ${\rm Inv}(\widehat\cC)$ under pointwise multiplication of the phases $\lambda_a/d_a$. Associativity makes $\alpha$ a 2-cocycle, and the phase ambiguity at each endpoint (which must be itself consistent with fusion), changes it by a coboundary. We therefore obtain a class in 
\begin{equation}\label{eq:fractionalization_alpha}
    \alpha \in H^2(H, \mathrm{Inv}(\widehat{\cC})).
\end{equation}
with the projective phase associated with the endpoint of the 1-form symmetry $a$ given by 
\begin{equation}
    \omega_a(g,h) = \alpha(g,h)_a/ d_a,
\end{equation}
where $\alpha(g, h) \in \mathrm{Inv}(\widehat \cC)$ is a cocycle representative. 

Now, let us describe the symmetry fractionalization on the defects (that is, the type-II and type-III fractionalized objects described above). The classification proceeds similarly to above. One subtlety is that, as the derivation from the condensable algebra data will make clear, only the unbroken strong symmetry $N$ has well defined projective representation on defects. Moreover, one can show~\cite{DiviElse:2026gapless} that imposing consistency with the fusion rule for defects gives rise to a class
\begin{equation}\label{eq:fractionalization_beta}
    \beta \in H^2(N , \mathrm{Inv}(\cC) ). 
\end{equation}
with the projective phase associated with a defect carrying fusion character $\lambda$ given by 
\begin{equation}
\omega_\lambda(n,m) = \lambda_{\beta(n,m)},
\end{equation}
where $\beta(n, m) \in \mathrm{Inv}(\cC)$ is a cocycle representative. 

Note that the two classes $\alpha$ and $\beta$ are not completely independent, precisely because type-II defects correspond to endpoints of topological lines. More precisely, ~\Cref{eq:type_II} restricts to a group homomorphism
\begin{equation}\label{eq:varphi}
    \varphi : \mathrm{Inv}(\cC) \to \mathrm{Inv}(\widehat{\cC}), \qquad b \mapsto \lambda^{(b)}.  
\end{equation}
We can use this homomorphism to push forward $\beta$, and compare it with the restriction of $\alpha$ to $N$. The two must agree, 
\begin{equation}\label{eq:compatibility}
    \alpha|_N = \varphi_*\beta \in H^2(N, \mathrm{Inv}(\widehat\cC)).
\end{equation}
Physically, creating a defect at the endpoint of $a$ yields the fractionalization class on the line $\alpha_a$ when viewed as the endpoint of a line, and $\lambda_{\beta}^{(a)}$ when viewed as a defect, and for the strong 1-form symmetry the two must coincide.

The above classification is not completely general. We already mentioned above that we are assuming that $H$ does not have non-trivial permutation action on the 1-form symmetries, but even then there are more subtle effects that can occur (this is already the case in pure state topological phases, corresponding to the ``soft symmetries'' of~\cite{Kobayashi:2026SoftSymmetries}).
The more general result is as follows.
An $H$-crossed braided fusion category has associated two 2-group homomorphisms~\cite{etingof2010fusion},
\begin{equation}\label{eq:T_kappa_preMTC}
    \underline{T} : \underline{H} \to \underline{\Aut}(\cC), \qquad \underline{\kappa} : \underline{N} \to \underline{\mathrm{Pic}}(\cC).
\end{equation}
Here $\underline{H}$ is the 2-group with $\pi_0(\underline{H}) = H$ and $\pi_1(\underline{H}) = 1$ (and similarly for $\underline{N}$), where $\pi_0$ of a 2-group denotes the group of classes of objects, and $\pi_1$ the abelian group of automorphisms of the unit object. $\underline{\Aut}(\cC)$ is the 2-group of braided autoequivalences of $\cC$, while $\underline{\mathrm{Pic}}(\cC)$ is the Picard 2-group, which is the 2-group of invertible module categories over $\cC$~\cite{etingof2010fusion}. Roughly, $\underline{T}$ describes how $H$ acts on the topological lines of $\mathcal{C}$, while $\underline{\kappa}$ describes how symmetry operators of $N$ can end, $\underline \kappa(n) = \cB_n$. 

If one assumes that the group homomorphisms $T : H \to \pi_0(\underline{\Aut}(\cC))$ and $\kappa : N \to \pi_0(\underline{\mathrm{Pic}}(\cC))$ have trivial image, then the remaining 2-group homomorphism data corresponds to the classes $\alpha$ and $\beta$ defined above, using the fact that $\pi_1(\underline{\Aut}(\cC)) \cong \mathrm{Inv}(\widehat{\mathcal{C}})$ and $\pi_1(\underline{\mathrm{Pic}}(\cC)) \cong \mathrm{Inv}(\cC)$~\cite{DiviElse:2026gapless, etingof2010fusion}. (In other words, these assumptions amount to saying that all the elements of $H$ induce trivial braided autoequivalences of $\cC$, while all the elements of $N$ induce trivial module categories over $\cC$, that is, each $\cB_n$ contains an invertible flux).
If these assumptions are not satisfied, then the projective representations of the fractionalized objects are not well-defined. (Though one still obtains torsors over the appropriately twisted versions of the $H^2$ data, assuming an $H^3$ obstruction vanishes.)

\subsection{Example: $\Z_2$-Enriched Mixed SETs}\label{sec:Z2SET}

The simplest mixed $G$-SETs have a 0-form symmetry $G=\Z_2=\{1,g\}$, and the bulk SymTFT is
\be
\label{Z2SymTFT}
\cZ (\TwoVec_{\Z_2}) \,.
\ee
There are infinitely many choices for the braided fusion category $\cB_1$. We limit ourselves to the toric code and its decohered versions of \Cref{ex:dTC},
\be
\label{Z2B1list}
\cB_1\in\left\{\Vec\,,\ {\rm TC}\,,\ \Rep(\Z_2)\,,\ \svc\right\}\,,
\ee
whose corresponding phases are the trivial phase, the toric code, the $e$-decohered toric code and the $f$-decohered toric code. We take the weak symmetry to be unbroken, $H=\Z_2$. Then either the strong symmetry is unbroken, $N=\Z_2$, or it is broken to the weak symmetry, $N=1$, which from the perspective of the strong symmetry is SWSSB (\Cref{sec_SWSSB}).

\begin{figure*}[p]
\centering
\hypersetup{linkcolor=myblue}
\input{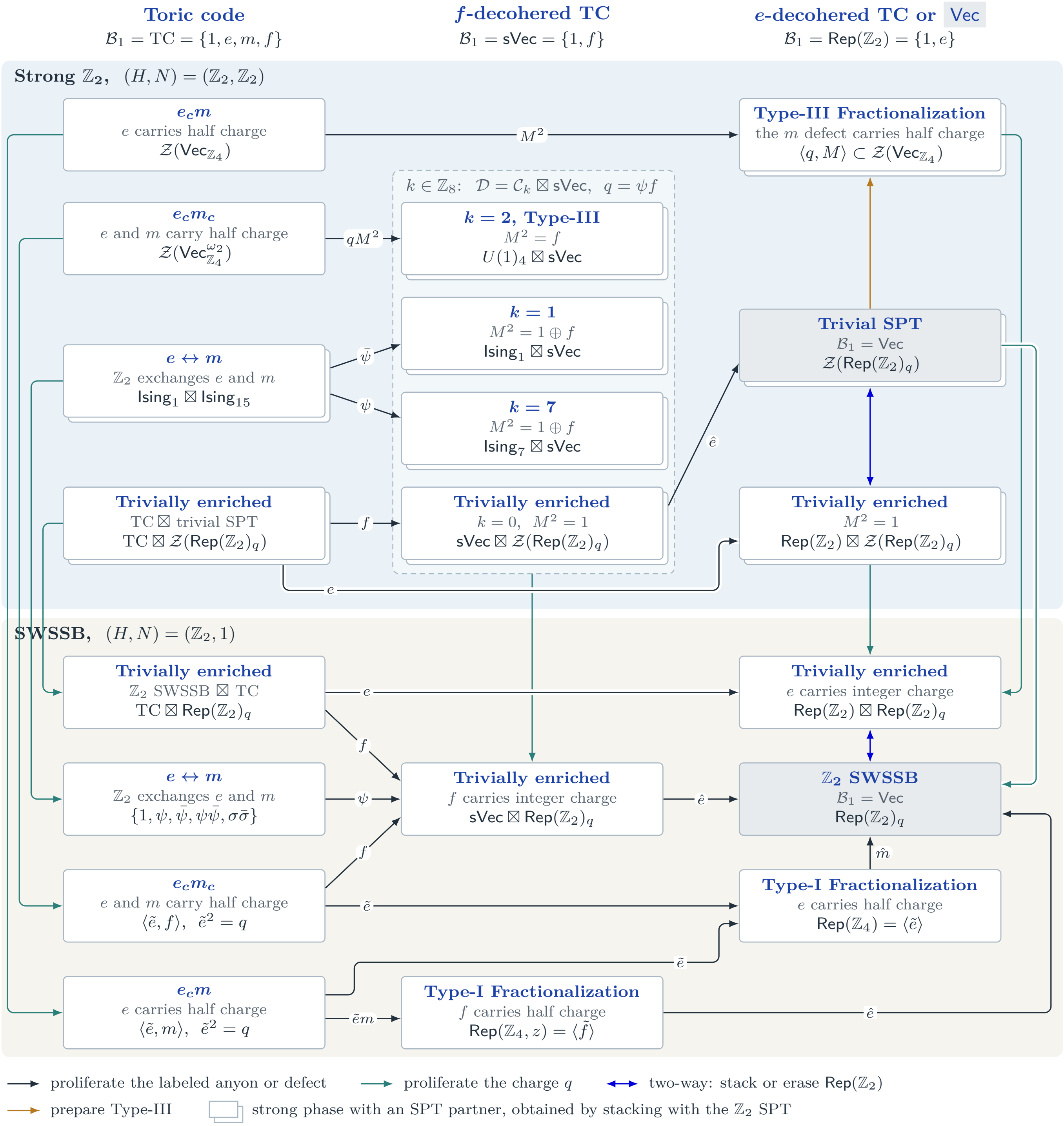}
\caption{Channel graph of the mixed $\Z_2$-SETs of \Cref{tab:Z2SET}. Columns: the underlying mixed topological order $\cB_1$, where gray cards have $\cB_1=\Vec$. Bands: unbroken strong symmetry, $N=\Z_2$, and SWSSB, $N=1$. Each card gives the phase, its fractionalization, and $\cD$, and the name of the phase is a link to the paragraph in which it is discussed. An arrow $A\to B$ is a braided tensor functor $\cD_B\to\cD_A$ that maps $q$ to $q$. It gives a strongly symmetric channel from $A$ to $B$ (\Cref{thm:channelalgebra}), and such a functor exists if and only if there is a directed path from $A$ to $B$. Labels on black arrows name the proliferated anyon of $\cD_A$, or a defect, i.e.\ an anyon of the parent toric code that is confined in $A$. The arrow that starts at the dashed box stands for one arrow from each of the four phases in the box. A shadow marks a strong phase with an SPT partner. Stacking with the $\Z_2$ SPT maps the graph to itself, exchanging each shadowed phase with its partner and fixing all other phases. $\cC_k$ is the theory with label $k$ in the sixteenfold way \Cref{sec:sixteenfold}, with fermion $\psi$, and $\tilde a$ is a lift of $a$ with $\tilde a^2=q$. A hatted letter in the arrow represents proliferation of a type-III defect in $\cD$.}
\label{fig:Z2SET}
\end{figure*}

We fix the data and the conventions in \Cref{sec:Z2conv}. In \Cref{sec:Z2overview} we give an overview of all phases and of the channels between them, which is summarized in \Cref{fig:Z2SET} and \Cref{tab:Z2SET}. Each phase of \Cref{fig:Z2SET} is then discussed in \Cref{sec:Z2Vec,sec:Z2TC,sec:Z2Rep,sec:Z2sVec}, and the name of each phase in the figure and in the table is a link to the paragraph that discusses it.

\begin{table*}
\centering
\renewcommand{\arraystretch}{1.3}
\begin{tabular}{|c|c|c|c|c|c|c|}
\hline
$\cB_1$ & \;\;$N$\;\; & Phase & $\cD$ & $q=\iota(\mathrm{sgn})$ & $M^2$, \ $\theta_M$ & SPT partner \\
\hline
$\Vec$ & $\Z_2$ & \hyperref[ph:Vec-strong]{Trivial SPT} & $\cZ(\Rep(\bZ_2)_q)=\langle q,M\rangle$ & $q$ & $1$, \ $1$ & $\mathrm{DS}$ \\
 & $1$ & \hyperref[ph:Vec-weak]{$\Z_2$ SWSSB} & $\Rep(\Z_2)_q$ & $q$ & & - \\
\hline
TC & $\Z_2$ & \hyperref[ph:TC-triv-strong]{Trivially enriched} & ${\rm TC}\boxtimes\cZ(\Rep(\Z_2)_q)$ & $ q$ & $1$, \ $1$ & ${\rm TC}\boxtimes\mathrm{DS}$ \\
 & & \hyperref[ph:TC-ecm-strong]{$e_cm$} & $\cZ(\Vec_{\Z_4})=\langle\tilde e,M\rangle$ & $\tilde e^2$ & $m$, \ $1$ & - \\
 & & \hyperref[ph:TC-ecmc-strong]{$e_cm_c$} & $\cZ(\Vec_{\Z_4}^{\omega_2})=\langle\tilde e,M\rangle$ & $\tilde e^2$ & $f$, \ $e^{i\pi/4}$ & - \\
 & & \hyperref[ph:TC-em-strong]{$e\leftrightarrow m$, $\nu=1$} & $\Ising_1\boxtimes\Ising_{15}$ & $\psi\bar\psi$ & $1\oplus f$, \ $e^{i\pi/8}$ & $\nu=3$ \\
& $1$ & \hyperref[ph:TC-triv-weak]{Trivially enriched} & ${\rm TC}\boxtimes\Rep(\Z_2)_q$ & $ q$ & & - \\
 & & \hyperref[ph:TC-ecm-weak]{$e_cm$} & $\langle\tilde e,m\rangle$ & $\tilde e^2$ & & - \\
 & & \hyperref[ph:TC-ecmc-weak]{$e_cm_c$} & $\langle\tilde e,f\rangle$ & $\tilde e^2$ & & - \\
 & & \hyperref[ph:TC-em-weak]{$e\leftrightarrow m$} & $\langle\sigma\bar\sigma\rangle=\{1,\psi,\bar\psi,\psi\bar\psi,\sigma\bar\sigma\}$ & $\psi\bar\psi$ & & - \\
\hline
$\Rep(\Z_2)$ & $\Z_2$ & \hyperref[ph:Rep-triv-strong]{Trivially enriched, $(\eta,\omega)=(0,0)$} & $\Rep(\Z_2)_e\boxtimes\cZ(\Rep(\Z_2)_q)$ & $ q$ & $1$, \ $1$ & $(0,1)$ \\
 & & \hyperref[ph:Rep-III]{Type-III, $(\eta,\omega)=(1,0)$} & $\langle q,M\rangle\subset\cZ(\Vec_{\Z_4})$ & $\tilde e^2$ & $e$, \ $1$ & $(1,1)$ \\
 & $1$ & \hyperref[ph:Rep-triv-weak]{Trivially enriched, $\chi_e=+1$} & $\Rep(\Z_2)_e\boxtimes\Rep(\Z_2)_q$ & $ q$ & & - \\
 & & \hyperref[ph:Rep-I]{Type-I, $\chi_e=-1$} & $\Rep(\Z_4)=\langle\tilde e\rangle$ & $\tilde e^2$ & & - \\
\hline
$\svc$ & $\Z_2$ & \hyperref[ph:sVec-k0]{Trivially enriched, $k=0$} & $\cC_0\boxtimes\svc=\svc\boxtimes\cZ(\Vec_{\Z_2})$ & $\psi f$ & $1$, \ $1$ & $k=4$ \\
 & & \hyperref[ph:sVec-k2]{$k=2$} & $\cC_2\boxtimes\svc$ & $\psi f$ & $f$, \ $e^{i\pi/4}$ & $k=6$ \\
 & & \hyperref[ph:sVec-k1]{$k=1$} & $\cC_1\boxtimes\svc$ & $\psi f$ & $1\oplus f$, \ $e^{i\pi/8}$ & $k=5$ \\
 & & \hyperref[ph:sVec-k7]{$k=7$} & $\cC_7\boxtimes\svc$ & $\psi f$ & $1\oplus f$, \ $e^{7i\pi/8}$ & $k=3$ \\
 & $1$ & \hyperref[ph:sVec-triv-weak]{Trivially enriched, $\chi_f=+1$} & $\svc\boxtimes\Rep(\Z_2)_q$ & $ q$ & & - \\
 & & \hyperref[ph:sVec-I]{Type-I, $\chi_f=-1$} & $\Rep(\Z_4,z)=\langle\tilde f\rangle$ & $\tilde f^2$ & & - \\
\hline
\end{tabular}
\caption{Mixed $\Z_2$-SETs with $H=\Z_2$ and $\cB_1$ as in \Cref{Z2B1list}. This accompanies \Cref{fig:Z2SET}. We list the data for both descriptions of the condensable algebras, $A(H=\Z_2,N,\cB)$ and $A(\cD,\iota)$, with the $\Z_2$ charge $q=\iota(\mathrm{sgn})$. For $N=\Z_2$, $M$ is the flux that is specified in the text, $M^2$ is computed in $\cB$, and $\theta_M$ is defined up to a sign, since $\theta_{qM}=-\theta_M$. In $\langle q,M\rangle\subset\cZ(\Vec_{\Z_4})=\langle\tilde e,M\rangle$ and in $\cC_k\boxtimes\svc$, where $\psi$ is the fermion of $\cC_k$ and $f$ generates $\svc$, the charge is not a tensor factor and $\theta_{q,M}=-1$. The SPT partner is obtained by stacking with the $\Z_2$ SPT, and a dash means that stacking gives the same phase. The name of each phase is a link to the paragraph in which it is discussed.}
\label{tab:Z2SET}
\end{table*}

\subsubsection{Conventions}\label{sec:Z2conv}

A mixed phase with 0-form $\bZ_2$ symmetry is specified by the $\Z_2$-crossed data $A(H,N,\cB)$ of \Cref{eq_condensable_algebra_Z2VecG_H_crossed}, or equivalently by the gauged data $A(\cD,\iota)$ of \Cref{eq_condensable_algebra_Z2VecG_equiv}, with $\cD=\cB^H$. The functor $\iota:\Rep(\Z_2)\to\cD$ is determined by one object, the $\Z_2$ charge
\be
\label{Z2charge}
q=\iota(\mathrm{sgn})\in\cD\,,\qquad q^2=1\,,\qquad \theta_q=1\,,
\ee
where $\mathrm{sgn}$ is the sign representation of $\Z_2$ and $\theta_a$ denotes the spin of $a$. A phase is therefore a pair $(\cD,q)$, and by \Cref{eq_channel_functor} a $\Z_2$-symmetric channel functor is a braided tensor functor that maps $q$ to $q$. We denote by $\theta_{a,b}$ the  braiding of $a$ and $b$, which for invertible $a$ is the phase $\theta_{a,b}=\theta_{a\otimes b}/(\theta_a\theta_b)$, by $\langle a,b,\dots\rangle$ the fusion subcategory generated by $a,b,\dots$ with its inherited braiding, by $S^\perp$ the centralizer of a set of objects $S$, and by $\Rep(\Z_2)_a=\langle a\rangle$ the copy of $\Rep(\Z_2)$ that is generated by a boson $a$ of order two.

By the relation between the two descriptions, the data $(H,N,\cB_1)$ are obtained from $(\cD,q)$ as
\be
\label{Z2dictionary}
\ba
H=\Z_2 &\Longleftrightarrow q\not\cong1\,,\\
N=\Z_2 &\Longleftrightarrow q\notin\cZ_2(\cD)\,,\\
\cB_1&=\langle q\rangle^\perp/\langle q\rangle\,,
\ea
\ee
where the quotient denotes the condensation of $q$. An anyon $a$ of $\cB_1$ that is fixed by $g$ has two lifts to $\langle q\rangle^\perp\subseteq\cD$ after equivariantization,denoted $\tilde a$ and $q\tilde a$, which differ by a unit of $\Z_2$ charge. An object $M$ of $\cD$ with $\theta_{M,q}=-1$ is a {\bf flux}. Fluxes exist if and only if $N=\Z_2$. They are lifts of objects in $\cB_g$, i.e.\ the endpoints of the $\Z_2$ symmetry defects. The fluxes $M$ and $qM$ are two lifts of the same object in $\cB_g$.
%and $\theta_{qM}=-\theta_M$, so that the spin of an object of $\cB_g$ is defined up to a sign. Fusion rules of fluxes, such as $M^2$, are up to $q$.

\paragraf{Fractionalization.} In all four cases \Cref{Z2B1list} the anyons of $\cB_1$ are invertible and of order two. If $g$ does not permute them, the class $\alpha$ of \Cref{eq:fractionalization_alpha} is a sign $\chi_a$ for every anyon $a$, which is the action of $g^2$ on the endpoint of the line $a$. The sign $\chi_a$ affects the fusion rule of the lift $\widetilde{a}$ after gauging $\bZ_2$: 
\be
\label{Z2alpha}
\tilde a^2=\begin{cases} 1 & \chi_a=+1\,,\\ q & \chi_a=-1\,,\end{cases}
\ee
and for $\chi_a=-1$ we say that $a$ carries half charge: after gauging $\bZ_2$ it squares to the symmetry charge. In the terminology of \Cref{sec:SymFrac}, $\chi_a=-1$ is Type-I fractionalization if $a$ is transparent in $\cB_1$, and Type-II fractionalization otherwise.

If $N=\Z_2$ and the fluxes are invertible, we will simply represent the class $\beta$ of \Cref{eq:fractionalization_beta} as the anyon
\be
\label{Z2beta}
\beta:=M^2\in\cB_1\,,
\ee
which does not depend on the choice of the flux $M$. In the terminology of \Cref{sec:SymFrac}, there is type-III fractionalization if $\beta$ is a nontrivial transparent anyon. The two classes $\alpha, \beta$ are related by
\be
\label{Z2compat}
\chi_a=\theta_{\tilde a,M}^2=\theta_{a,M^2}=\theta_{a,\beta}\,,
\ee
since $\theta_{\tilde a,M}^2=\theta_{\tilde a^2,M}$ and $\theta_{q,M}=-1$. This is the compatibility condition \Cref{eq:compatibility} for $G=\Z_2$.  In particular, a transparent anyon $a\in \B_1$ can not carry nontrivial symmetry fractionalization when $N=\bZ_2$. 

\paragraf{Stacking with the $\Z_2$ SPT.} The $\Z_2$ SPTs have classification $H^3(\Z_2,U(1))=\Z_2$, and the nontrivial SPT gauges to $\cD=\mathrm{DS}=\{1,s,\bar s,s\bar s\}$, i.e. the double semion theory, where $q=s\bar s$ and fluxes $s$ and $\bar s$ of spin $\pm i$. Stacking a phase with $N=\Z_2$ with the $\Z_2$ SPT multiplies $\theta_M$ by $i$. The result is either a distinct phase, which we call the {\bf SPT partner}, or the same phase. 
For $N=1$ there are no fluxes, and stacking gives the same phase.

\subsubsection{Overview of the Phases}\label{sec:Z2overview}

\paragraf{Classification.} We only have two possibilities for the unbroken strong symmetry: either $N=1$ or $N=\bZ_2$. 
\begin{itemize}
    \item For $N=1$, a $\bZ_2$-crossed braided fusion category reduces to the trivial component $\B_1$ together with a braided $\bZ_2$-action. This is then specified by anyon permutation and, if the permutation is trivial, by the symmetry fractionalization class $\alpha$ (or equivalently the signs $\chi_a$).
    \item For $N=\bZ_2$, the $\bZ_2$-crossed braided fusion category is faithfully supported. In this case the class $\underline{T}$ of \Cref{eq:T_kappa_preMTC} is completely determined by the class $\underline{\kappa}$. Hence the $\bZ_2$-extensions of $\B_1$ are classified by homotopy classes of maps $BN \to B\underline{\mathrm{Pic}}(\B_1)$. For all the $\B_1$ we consider, the Picard 2-group is known and complete classification is achieved.
\end{itemize}

The numbers of phases are
\be
\label{Z2count}
\begin{array}{c|c|c}
\cB_1 & N=1 & N=\Z_2 \\ \hline
\Vec & 1 & 2 \\
{\rm TC} & 4 & 6 \\
\Rep(\Z_2) & 2 & 4 \\
\svc & 2 & 8
\end{array}
\ee
which arise as follows:
\begin{itemize}
    \item $\cB_1=\Vec$: For $N=1$ there is one phase, namely the trivial $\bZ_2$ weakly symmetric phase, or equivalently the trivial $\bZ_2$-SWSSB phase; For $N=\Z_2$ there are two pure phases: the trivial and nontrivial $\bZ_2$ SPTs.
    \item $\cB_1={\rm TC}$: for $N=1$ the phases are determined by the braided $\bZ_2$-action on the toric code. The $\bZ_2$-action can permute $e$ and $m$, in which case no symmetry fractionalization class is well-defined and we have one phase. If the $\bZ_2$ does not permute anyons, the classes $\alpha\in H^2(\Z_2,\Z_2\times\Z_2)$ give, up to the relabeling $e\leftrightarrow m$, the trivially enriched toric code, the phase $e_cm$, in which $e$ carries half charge, and the phase $e_cm_c$, in which $e$ and $m$ carry half charge;  For $N=\Z_2$ the trivially enriched toric code and $e\leftrightarrow m$ each have an SPT partner, whereas $e_cm$ and $e_cm_c$ are mapped to themselves by stacking, which gives six phases. There is no independent symmetry fractionalization class $\beta$ for the fluxes, because $\B_1$ is non-degenerate, in which case $\beta$ is completely determined by $\alpha$ through \Cref{eq:compatibility}. 
    \item $\cB_1=\Rep(\Z_2)$: for $N=1$ the phases are determined by $\bZ_2$ actions on $\Rep(\bZ_2)$. There is no anyon permutation, and the action is determined by the symmetry fractionalization class $\chi_e=\pm1$. For $N=\Z_2$, a direct calculation shows 
    \begin{align} 
    \hfill [B\bZ_2, B\underline{\mathrm{Pic}}(\Rep(\bZ_2)]&=H^2(\bZ_2, \bZ_2)\times H^3(\bZ_2, U(1)) \nn\cr 
    &=\bZ_2\times \bZ_2.
    \end{align}
    Physically this is understood as follows. The class $\eta\in H^2(\bZ_2, \bZ_2)$ determines the type-III symmetry fractionalization of the flux $M$, and the class $\omega \in H^3(\bZ_2, U(1))$ is SPT-stacking. 
    \item $\cB_1=\svc$: for $N=1$ the datum is $\chi_f=\pm1$. For $N=\Z_2$ the classes are the supercohomology group $\mathrm{SH}^3(\Z_2)=\Z_8$ (\Cref{prop:sVecSH3}), which we label by $k$.
\end{itemize}
In total there are 29 phases, whose data are listed in \Cref{tab:Z2SET}.  \Cref{fig:Z2SET} shows 20 of these phases, one for each pair of SPT partners.

\paragraf{Fractionalization and Symmetry Breaking.} If $N=\Z_2$ and the flux $M$ is invertible, then due to  \Cref{Z2compat},
 a transparent anyon $a$ must carry trivial symmetry fractionalization class $\chi_a=1$.
Recall that type-I fractionalization is when a transparent anyon $a\in \B_1$ carries a half charge.
Hence {\bf Type-I fractionalization requires $N=1$, i.e., SWSSB}. 
Physically, a channel that proliferates $\tilde a$ with $\tilde a^2=q$ also proliferates the charge $q$. Conversely, Type-III fractionalization is a property of the fluxes, and occurs only with unbroken strong symmetry. For $\cB_1={\rm TC}$, if $g$ does not permute the anyons, the braiding is non-degenerate, so that by \Cref{Z2compat} the anyon $M^2$ is determined by $\alpha$: the fractionalization is of Type-II, and it is not lost when the strong symmetry is broken.

\paragraf{Channels.} By \Cref{thm:channelalgebra} and \Cref{eq_channel_functor}, a braided tensor functor $\cD_2\to\cD_1$ that maps $q$ to $q$ gives a strongly symmetric local channel $\rho_1\to\rho_2$, and by the proposal of \Cref{sec_channel_graph_from_SymTFT} every such channel arises in this way. An arrow $A\to B$ of \Cref{fig:Z2SET} is such a functor $\cD_B\to\cD_A$. Most of the arrows in \Cref{fig:Z2SET}: belong to the following three types:
\begin{enumerate}
    \item {\bf Incoherent Proliferation of Type-II Defects.} Incoherently proliferating a set $S$ of anyons of $\cD_A$ gives $\cD_B=S^\perp\subseteq\cD_A$, with the inclusion as functor. We require the proliferated phase $\cc{D}_B$ to also contain $q$, which is the case if and only if $S\subseteq\langle q\rangle^\perp$, i.e.\ if $S$ consists of lifts of anyons of $\cB_1$ and contains no flux. A special case of anyon proliferation is \textbf{charge proliferation}, which amounts to choosing $S=\{q\}$. This produces $\cc{D}_B=\<q\>^\perp$ in which $q$ is transparent. This maps each phase with $N=\Z_2$ to the SWSSB phase with the same $\cB_1$ and the same $\alpha$. This process can be regarded as dynamical SWSSB: the strong $\bZ_2$ symmetry reduces to a weak one after applying the local quantum channel. The corresponding arrows in \Cref{fig:Z2SET} are colored in green and go from the strong $\bZ_2$ band to the $\bZ_2$-SWSSB band. 
  
    \item{\bf Incoherent Proliferation of Type-III Defects.} As discussed in \Cref{sec:SymFrac},  the type-III point-like defects in a mixed topological order that do not correspond to the anyons (strong 1-form symmetries). These are labeled by fusion characters $\lambda\in \widehat{\D_A}$ that do not come from braiding with invertible anyons. Given a type-III  defect $\lambda$, we can also proliferate it and this will reduce the  anyon theory to $\D_B=\{a\in \D_A|\lambda_a=1\}$.  For $\D_B$ to contain $q$ we require the defect $\lambda$ to act trivially on $q$: $\lambda_q=1$. It is convenient to choose a modular extension of the theory $\D_A$, and view the defect $\lambda$ as an anyon of the modular extension. When an arrow in the diagram \Cref{fig:Z2SET} is labeled by a defect, the proliferated object is labeled by an anyon of a minimal modular extension of $\D_A$, which can be inferred from the context. 
    \item {\bf Classical Gauge Theory.} The functor $\Rep(\Z_2)_e\boxtimes\cD\to\cD$, $e\mapsto1$, and the inclusion $\cD\hookrightarrow\Rep(\Z_2)_e\boxtimes\cD$ create and erase a classical $\Z_2$ gauge theory that is neutral under the symmetry. They are realized by the random star channel and by the reset of \Cref{ex:dTC}, acting on neutral ancillas, and connect the two phases in both directions.
\end{enumerate}
There is a $\Z_2$-symmetric channel functor between two phases of \Cref{fig:Z2SET} if and only if they are joined by a directed path.

In particular:
\begin{itemize}
    \item Every phase with $N=\bZ_2$ has a channel to the $\Z_2$ SWSSB phase by charge proliferation. No phase with $N=1$ has a channel to a phase with $N=\Z_2$, since a functor preserves $\theta_{M,q}=-1$.
    \item The two-way connected pairs are the trivial SPT and the trivially enriched $e$-decohered toric code with $N=\Z_2$, their SPT partners, and the $\Z_2$ SWSSB phase and the trivially enriched SWSSB $e$-decohered toric code. No other two phases are two-way connected. In particular, no phase with Type-I or Type-III fractionalization is two-way connected to another phase of \Cref{tab:Z2SET}.
    \item The mixed phases that can be prepared from a $\Z_2$ SPT are the $\Z_2$ SWSSB phase and the five phases with $\cB_1=\Rep(\Z_2)$ and $\chi_e=+1$, i.e.\ all phases with $\cB_1=\Rep(\Z_2)$ except the Type-I phase. All other mixed phases of \Cref{tab:Z2SET} are intrinsically mixed SETs in the sense of \Cref{sec:imSET2Rep}. This includes the Type-I $e$-decohered toric code, although $\Rep(\Z_2)$ is not an intrinsically mixed topological order.
\end{itemize}

\subsubsection{Trivial Topological Order, $\cB_1=\Vec$}\label{sec:Z2Vec}

\paragraf{\phantomsection\label{ph:Vec-strong}Trivial SPT.} For $(H,N)=(\Z_2,\Z_2)$ and $\cB=\Vec_{\Z_2}$ the gauged data are
\be
\label{Z2trivSPT}
\ba
\cD&=\cZ(\Vec_{\Z_2})=\langle q,M\rangle\,,\\
\theta_M&=1\,,\qquad \theta_{q,M}=-1\,,
\ea
\ee
the toric code that is obtained by gauging $\Z_2$ in a symmetric product state, such as $\rho_{\mathrm{ST}}$ of \Cref{ex:Z2}, with $q$ the gauge charge and $M$ the gauge flux. The algebra is Lagrangian and the phase is pure. Its SPT partner is the $\Z_2$ SPT, with $\cD=\mathrm{DS}$, $q=s\bar s$ and $\theta_M=\theta_s=i$. Three arrows start at the trivial SPT. Proliferating $q$ gives the \hyperref[ph:Vec-weak]{$\Z_2$ SWSSB phase}. Stacking a classical $\Z_2$ gauge theory gives the \hyperref[ph:Rep-triv-strong]{trivially enriched $e$-decohered toric code}, with which it is two-way connected. Finally, the functor \Cref{Z2TypeIIIfunctor} prepares the \hyperref[ph:Rep-III]{Type-III phase}. The trivial SPT is reached from the \hyperref[ph:sVec-k0]{trivially enriched $f$-decohered toric code} by proliferating the $e$ defect, e.g.\ by resetting the qubits of the $f$-decohered toric code, which are neutral.

\paragraf{\phantomsection\label{ph:Vec-weak}$\Z_2$ SWSSB.} For $(H,N)=(\Z_2,1)$ and $\cB=\Vec$ we have
\be
\label{Z2SWSSB}
\cD=\langle q\rangle=\Rep(\Z_2)\,,
\ee
which is represented by $\rho_{\mathrm{SWSSB}}$ of \Cref{sec_SWSSB}. It is obtained from the trivial SPT by proliferating $q$, with the inclusion $\langle q\rangle\hookrightarrow\langle q,M\rangle$ as functor. For the symmetry $U=\prod_iX_i$ acting on $\rho_{\mathrm{ST}}$, this is the dephasing channel with Kraus operators $Z_iZ_j$ on neighboring sites, which create pairs of charges. Since $\langle q\rangle\subseteq\cD$ for every phase with $H=\Z_2$, every phase of \Cref{fig:Z2SET} has a channel to the SWSSB phase. The only other phase that is reached from it is the \hyperref[ph:Rep-triv-weak]{trivially enriched SWSSB $e$-decohered toric code}, with which it is two-way connected. The $\Z_2$ SSB phase, which has $H=1$, $\cD=\Vec$ and $q=1$, and is not shown in \Cref{fig:Z2SET}, also maps to the SWSSB phase, by the dephasing channel with Kraus operators $X_i$ acting on $\rho_{\mathrm{SSB}}$. The channel functor is the fiber functor $\Rep(\Z_2)\to\Vec$.

\subsubsection{Toric Code, $\cB_1={\rm TC}$}\label{sec:Z2TC}

The phases with $N=\Z_2$ are the pure $\Z_2$-enriched toric codes~\cite{Barkeshli:2014cna}. Since their $\cD$ is modular, every braided tensor functor out of $\cD$ is an embedding, and no other phase of \Cref{tab:Z2SET} has a channel to them. Each of them has an SWSSB version with $\cD_{\rm SWSSB}=\langle q\rangle^\perp$, which is obtained by proliferating $q$.

\paragraf{\phantomsection\label{ph:TC-triv-strong}Trivially Enriched Toric Code.} This is the toric code stacked with the trivial SPT, so that
\be
\label{Z2TCtriv}
\ba
\cD&={\rm TC}\boxtimes\cZ(\Rep(\Z_2)_q)\,,\\
\chi_e&=\chi_m=+1\,,\qquad M^2=1\,.
\ea
\ee
Its SPT partner is ${\rm TC}\boxtimes\mathrm{DS}$. Proliferating $e$, $f$ or $q$ gives the \hyperref[ph:Rep-triv-strong]{trivially enriched $e$-decohered toric code}, the \hyperref[ph:sVec-k0]{trivially enriched $f$-decohered toric code}, and the \hyperref[ph:TC-triv-weak]{trivially enriched SWSSB toric code}, respectively.

\paragraf{\phantomsection\label{ph:TC-ecm-strong}$e_cm$ Toric Code.} The symmetry does not permute the anyons, and $e$ carries half charge,
\be
\label{Z2ecm}
\ba
\cD&=\cZ(\Vec_{\Z_4})=\langle\tilde e,M\rangle\,,\\
\theta_{\tilde e^aM^b}&=i^{ab}\,,\qquad q=\tilde e^2\,.
\ea
\ee
The anyons of $\cB_1=\langle\tilde e,M^2\rangle/\langle q\rangle$ and their lifts are
\be
\label{Z2ecmanyons}
\ba
e&=\tilde e\,,\qquad m=M^2\,,\qquad f=\tilde eM^2\,,\\
\tilde e^2&=(\tilde eM^2)^2=q\,,\qquad (M^2)^2=1\,,
\ea
\ee
so that $\chi_e=\chi_f=-1$ and $\chi_m=+1$. The flux obeys $M^2=m$ and $\theta_M=1$, in agreement with \Cref{Z2compat}. This phase is obtained from a $\Z_4$-symmetric product state by gauging the subgroup $\Z_2\subset\Z_4$: the gauge charge $e$ has $\Z_4$ charge $1$, which is half a unit of charge of the remaining symmetry $\Z_4/\Z_2=\Z_2$, and gauging the latter gives the $\Z_4$ gauge theory \Cref{Z2ecm}. Up to the relabeling $e\leftrightarrow m$ it is the phase $em_c$. Stacking with the $\Z_2$ SPT gives the same phase, since the relabeling $M\to\tilde eM$ multiplies $\theta_M$ by $\theta_{\tilde e,M}=i$ and fixes $q$.

The phases that are obtained from the $e_cm$ toric code by proliferating a set $S$ of anyons are the subcategories $S^\perp$ of $\cZ(\Vec_{\Z_4})$ that contain $q$,
\be
\label{Z2ecmsub}
\begin{array}{c|c|c}
S^\perp & S & \text{Phase} \\ \hline
\langle\tilde e,M\rangle & - & e_cm \\
\langle q,M\rangle & M^2 & \text{\hyperref[ph:Rep-III]{Type-III}, } (\eta,\omega)=(1,0) \\
\langle q,\tilde eM\rangle & qM^2 & \text{Type-III, } (\eta,\omega)=(1,1) \\
\langle\tilde e,M^2\rangle & q & \text{\hyperref[ph:TC-ecm-weak]{SWSSB $e_cm$}} \\
\langle\tilde e\rangle & \tilde e & \text{\hyperref[ph:Rep-I]{Type-I, $e$-decohered}} \\
\langle\tilde eM^2\rangle & \tilde eM^2 & \text{\hyperref[ph:sVec-I]{Type-I, $f$-decohered}} \\
\langle q,M^2\rangle & q\,,\ M^2 & \text{\hyperref[ph:Rep-triv-weak]{trivial SWSSB, $e$-decohered}} \\
\langle q\rangle & \tilde e\,,\ M^2 & \text{\hyperref[ph:Vec-weak]{$\Z_2$ SWSSB}}
\end{array}
\ee
These eight phases form seven two-way connectivity classes, since only the last two are two-way connected. In the Type-III phases and in $\langle q,M^2\rangle$ the transparent boson is $m=M^2$, so that $e$ and $m$ are exchanged relative to \Cref{tab:Z2SET}. The anyon $m$ has integer charge, and proliferating its lifts $M^2$ and $qM^2$ preserves the strong symmetry. This gives the two Type-III phases, which are SPT partners: $\langle q,M\rangle$ and $\langle q,\tilde eM\rangle$ differ only in the spin of the flux, $\theta_M=1$ and $\theta_{\tilde eM}=i$. The lifts of $e$ and of $f$ square to $q$. Proliferating them also proliferates $q$, and gives the Type-I phases with SWSSB. The $e_cm$ toric code has no channel to an $f$-decohered toric code with $N=\Z_2$: the image of the transparent fermion $f$ of \Cref{Z2fdec} would be a fermion of order two, and $\cZ(\Vec_{\Z_4})$ has none.

\paragraf{\phantomsection\label{ph:TC-ecmc-strong}$e_cm_c$ Toric Code.} Now both $e$ and $m$ carry half charge,
\be
\label{Z2ecmc}
\ba
\cD&=\cZ(\Vec_{\Z_4}^{\omega_2})=\langle\tilde e,M\rangle\,,\\
\theta_{\tilde e^aM^b}&=i^{ab}\,e^{i\pi b^2/4}\,,\qquad q=\tilde e^2\,,
\ea
\ee
where $\omega_2$ is the element of order two of $H^3(\Z_4,U(1))=\Z_4$. The anyons of $\cB_1$ and their lifts are
\be
\label{Z2ecmcanyons}
\ba
e&=\tilde e\,,\qquad m=\tilde eM^2\,,\qquad f=M^2\,,\\
\tilde e^2&=(\tilde eM^2)^2=q\,,\qquad (M^2)^2=1\,,
\ea
\ee
so that $\chi_e=\chi_m=-1$ and $\chi_f=+1$, and the flux obeys $M^2=f$ and $\theta_M=e^{i\pi/4}$. The phase is obtained as for $e_cm$, starting from the $\Z_4$ SPT with class $\omega_2$, whose restriction to $\Z_2\subset\Z_4$ is trivial. As for $e_cm$, stacking with the $\Z_2$ SPT gives the same phase. Here $f$ is the anyon with integer charge. Proliferating its lifts $qM^2$ and $M^2$ preserves the strong symmetry and gives the phases \hyperref[ph:sVec-k2]{$k=2$ and $k=6$} of the $f$-decohered toric code. Proliferating $q$ gives the \hyperref[ph:TC-ecmc-weak]{SWSSB $e_cm_c$ toric code}. There is no channel to an $e$-decohered toric code with $N=\Z_2$, since all fluxes of \Cref{Z2ecmc} have spin $e^{i\pi/4}i^n$, whereas the fluxes of those phases have spin $\pm1$ or $\pm i$.

\paragraf{\phantomsection\label{ph:TC-em-strong}$e\leftrightarrow m$ Toric Code.} The symmetry exchanges $e$ and $m$. In the notation of \Cref{ex:double_ising},
\be
\label{Z2em}
\ba
\cD&=\Ising_\nu\boxtimes\Ising_{16-\nu}\,,\qquad \nu\in\{1,3\}\,,\\
q&=\psi\bar\psi\,,
\ea
\ee
which for $\nu=1$ is the doubled Ising order $\cZ(\Ising)$~\cite{Barkeshli:2014cna}. The centralizer of $q$ is $\langle\sigma\bar\sigma\rangle=\{1,\psi,\bar\psi,\psi\bar\psi,\sigma\bar\sigma\}$. After the condensation of $q$, $\sigma\bar\sigma$ splits into $e\oplus m$, and $\psi$ and $\bar\psi=q\psi$ are the two lifts of $f$, which has integer charge. The fluxes are $\sigma$, $\bar\sigma$, $\sigma\bar\psi$ and $\psi\bar\sigma$, with
\be
\label{Z2emflux}
M^2=1\oplus f\,,\qquad \theta_M\in\left\{\pm e^{i\pi\nu/8}\,,\,\pm e^{-i\pi\nu/8}\right\}\,.
\ee
The pair $(\cD,q)$ is unchanged under $\nu\to\nu+8$ and under $\nu\to16-\nu$. Stacking with the $\Z_2$ SPT shifts $\nu\to\nu+4$, so that $\nu=1$ and $\nu=3$ are SPT partners. Proliferating $\bar\psi$ or $\psi$ gives $\langle\sigma,\bar\psi\rangle=\Ising_\nu\boxtimes\svc$ or $\langle\psi,\bar\sigma\rangle=\svc\boxtimes\Ising_{16-\nu}$. These are the phases $k=\nu$ and $k=-\nu$ of the $f$-decohered toric code, i.e.\ \hyperref[ph:sVec-k1]{$k=1$ and $k=7$} for $\nu=1$. Proliferating $q$ gives the \hyperref[ph:TC-em-weak]{SWSSB $e\leftrightarrow m$ toric code}. There is no channel to an $e$-decohered toric code with $N=\Z_2$, since the fluxes of those phases are invertible and \Cref{Z2em} has no invertible flux.

\paragraf{\phantomsection\label{ph:TC-triv-weak}Trivially Enriched SWSSB Toric Code.} This is the toric code stacked with the $\Z_2$ SWSSB phase,
\be
\label{Z2TCtrivweak}
\cD={\rm TC}\boxtimes\Rep(\Z_2)_q\,.
\ee
Proliferating $e$ or $f$ gives the trivially enriched SWSSB \hyperref[ph:Rep-triv-weak]{$e$-decohered} or \hyperref[ph:sVec-triv-weak]{$f$-decohered} toric code.

\paragraf{\phantomsection\label{ph:TC-ecm-weak}SWSSB $e_cm$ Toric Code.} Proliferating $q$ in \Cref{Z2ecm} gives
\be
\label{Z2ecmweak}
\ba
\cD&=\langle\tilde e,m\rangle\subset\cZ(\Vec_{\Z_4})\,,\qquad m=M^2\,,\\
\theta_{\tilde e^am^c}&=(-1)^{ac}\,,\qquad q=\tilde e^2\,,
\ea
\ee
with fusion group $\Z_4\times\Z_2$. The fluxes are removed, and the fractionalization $\chi_e=\chi_f=-1$, $\chi_m=+1$ of the anyons is kept. By \Cref{Z2ecmsub}, proliferating $\tilde e$ gives the \hyperref[ph:Rep-I]{Type-I $e$-decohered toric code}, and proliferating the lift $\tilde em$ of $f$ gives the \hyperref[ph:sVec-I]{Type-I $f$-decohered toric code}. Proliferating $m$ gives the trivially enriched SWSSB $e$-decohered toric code. The functor of this channel maps the boson of $\Rep(\Z_2)_e$ to $m$, and is not drawn in \Cref{fig:Z2SET}, where this phase is reached through the Type-I phase. There is no channel to the trivially enriched SWSSB $f$-decohered toric code, since $\langle\tilde e,m\rangle$ has no fermion of order two.

\paragraf{\phantomsection\label{ph:TC-ecmc-weak}SWSSB $e_cm_c$ Toric Code.} Proliferating $q$ in \Cref{Z2ecmc} gives
\be
\label{Z2ecmcweak}
\ba
\cD&=\langle\tilde e,f\rangle\subset\cZ(\Vec_{\Z_4}^{\omega_2})\,,\qquad f=M^2\,,\\
\theta_{\tilde e^af^c}&=(-1)^{ac+c}\,,\qquad q=\tilde e^2\,,
\ea
\ee
with $\chi_e=\chi_m=-1$ and $\chi_f=+1$. Proliferating $f$ gives the \hyperref[ph:sVec-triv-weak]{trivially enriched SWSSB $f$-decohered toric code}, and proliferating $\tilde e$, or the lift $\tilde ef$ of $m$, gives the \hyperref[ph:Rep-I]{Type-I $e$-decohered toric code}. There is no channel to the Type-I $f$-decohered toric code, since no fermion of $\langle\tilde e,f\rangle$ squares to $q$.

\paragraf{\phantomsection\label{ph:TC-em-weak}SWSSB $e\leftrightarrow m$ Toric Code.} Proliferating $q$ in \Cref{Z2em} gives
\be
\label{Z2emweak}
\cD=\langle\sigma\bar\sigma\rangle=\{1,\psi,\bar\psi,\psi\bar\psi,\sigma\bar\sigma\}\,,\qquad q=\psi\bar\psi\,,
\ee
which is the same pair $(\cD,q)$ for $\nu=1$ and $\nu=3$, in agreement with the uniqueness of the braided $\Z_2$ action that exchanges $e$ and $m$. Proliferating $\psi$ removes $\sigma\bar\sigma$ and gives $\langle\psi,\bar\psi\rangle=\svc\boxtimes\Rep(\Z_2)_q$, the \hyperref[ph:sVec-triv-weak]{trivially enriched SWSSB $f$-decohered toric code}. The only phases with a channel to this phase are the $e\leftrightarrow m$ toric codes with $N=\Z_2$.

\subsubsection{$e$-Decohered Toric Code, $\cB_1=\Rep(\Z_2)$}\label{sec:Z2Rep}

The $e$-decohered toric code $\Rep(\Z_2)=\{1,e\}$ is a classical $\Z_2$ gauge theory. Its defect, with fusion character $\lambda_e=-1$, is the remnant of the $m$ anyon of the toric code and is a type-III object (\Cref{sec:SymFrac}).

\paragraf{\phantomsection\label{ph:Rep-triv-strong}Trivially Enriched $e$-Decohered Toric Code.} For $(\eta,\omega)=(0,0)$ we have
\be
\label{Z2Reptriv}
\ba
\cD&=\Rep(\Z_2)_e\boxtimes\cZ(\Vec_{\Z_2})\,,\\
M^2&=1\,,\qquad \theta_M=1\,,
\ea
\ee
the classical gauge theory stacked with the trivial SPT. Its SPT partner $(\eta,\omega)=(0,1)$ has $\cD=\Rep(\Z_2)_e\boxtimes\mathrm{DS}$. It is two-way connected to the \hyperref[ph:Vec-strong]{trivial SPT}: the functor $e\mapsto1$ onto $\cZ(\Vec_{\Z_2})$ corresponds to the random star channel of \Cref{ex:dTC} acting on neutral ancillas, and the inclusion of $\cZ(\Vec_{\Z_2})$ to their reset. It is obtained from the \hyperref[ph:TC-triv-strong]{trivially enriched toric code} by proliferating $e$, and proliferating $q$ gives the \hyperref[ph:Rep-triv-weak]{trivially enriched SWSSB $e$-decohered toric code}.

\paragraf{\phantomsection\label{ph:Rep-III}Type-III Phase.} For $(\eta,\omega)=(1,0)$ the flux squares to the transparent boson,
\be
\label{Z2TypeIII}
\ba
\cD&=\langle q,M\rangle\subset\cZ(\Vec_{\Z_4})\,,\\
M^2&=e\,,\qquad \theta_{q^aM^b}=(-1)^{ab}\,,
\ea
\ee
where $\cZ(\Vec_{\Z_4})=\langle\tilde e,M\rangle$ and $q=\tilde e^2$ as in \Cref{Z2ecm}. The fusion group is $\Z_2\times\Z_4$ and $\cZ_2(\cD)=\langle e\rangle$. Since $\theta_{q,M}=-1$, the category $\cD$ is not the Deligne product of $\langle M\rangle$ and $\Rep(\Z_2)_q$, in which $q$ would be transparent and $N$ would be trivial. 

As discussed around \Cref{Z2beta}, the fact that $M^2=e$ is a nontrivial transparent anyon means the defect $m$ (whose fusion character has $\lambda_e=-1$) carries a projective representation. Hence this phase has type-III fractionalization. The SPT partner $(\eta,\omega)=(1,1)$ has $\cD=\langle q,\tilde eM\rangle$, with $\theta_{\tilde eM}=i$.

The trivial SPT has a channel functor to the phase $(\eta,\omega)=(1,0)$ and none to $(1,1)$. 
The functor is the quotient by $e=M^2$,
\be
\label{Z2TypeIIIfunctor}
\ba
&\langle q,M\rangle\to\langle q,M\rangle/\langle e\rangle=\cZ(\Vec_{\Z_2})\,,\\
&q\mapsto q\,,\qquad M\mapsto M\,,\qquad e\mapsto1\,,
\ea
\ee
which preserves the spins, since $(-1)^{ab}$ depends on $b$ only modulo 2. There is no channel from the Type-III phase to the trivial SPT: a functor $\cZ(\Vec_{\Z_2})\to\langle q,M\rangle$ that maps $q$ to $q$ requires a flux of order two, whereas all fluxes of \Cref{Z2TypeIII} have order four. The Type-III phase is also obtained from the \hyperref[ph:TC-ecm-strong]{$e_cm$ toric code} by proliferating its anyon $M^2$ of integer charge, see \Cref{Z2ecmsub}. Proliferating $q$ gives $\langle q\rangle^\perp=\langle q,M^2\rangle$, the \hyperref[ph:Rep-triv-weak]{trivially enriched SWSSB $e$-decohered toric code}.

\paragraf{\phantomsection\label{ph:Rep-triv-weak}Trivially Enriched SWSSB $e$-Decohered Toric Code.} For $\chi_e=+1$ we have
\be
\label{Z2Reptrivweak}
\cD=\Rep(\Z_2)_e\boxtimes\Rep(\Z_2)_q=\Rep(\Z_2\times\Z_2)\,,
\ee
the classical gauge theory stacked with the \hyperref[ph:Vec-weak]{$\Z_2$ SWSSB phase}, with which it is two-way connected, as for $N=\Z_2$. It is reached from all four phases with $N=\Z_2$ and $\cB_1=\Rep(\Z_2)$ by proliferating $q$, since $\chi_e=+1$ in all of them, and from the \hyperref[ph:TC-triv-weak]{trivially enriched SWSSB toric code} by proliferating $e$.

\paragraf{\phantomsection\label{ph:Rep-I}Type-I Phase.} For $\chi_e=-1$ the anyon $e$ carries half charge,
\be
\label{Z2TypeI}
\cD=\Rep(\Z_4)=\langle\tilde e\rangle\,,\qquad q=\tilde e^2\,.
\ee
This is the classical gauge theory \Cref{eq:extension_G_gauge_theory} with $K=\Z_4$ and $L=H=\Z_2$, whose extension class is the non-trivial class $\alpha\in H^2(\Z_2,\Z_2)$ of \Cref{eq:symfrac_G_gauge_theory}. It is obtained from the SWSSB \hyperref[ph:TC-ecm-weak]{$e_cm$} and \hyperref[ph:TC-ecmc-weak]{$e_cm_c$} toric codes by proliferating $\tilde e$, and it maps to the $\Z_2$ SWSSB phase by proliferating the $m$ defect, with the inclusion $\langle q\rangle\hookrightarrow\langle\tilde e\rangle$ as functor. There is no channel to the Type-I phase from the $\Z_2$ SWSSB phase or from the trivially enriched SWSSB $e$-decohered toric code: a braided tensor functor from $\Rep(\Z_4)$ to $\Rep(\Z_2)_q$ or to $\Rep(\Z_2)_e\boxtimes\Rep(\Z_2)_q$ maps $\tilde e^2$ to $1$, and does not preserve $q$. The Type-I phase is therefore not two-way connected to these phases, although $\Rep(\Z_4)$ and $\Rep(\Z_2)$ are both Tannakian. For the same reason it cannot be prepared from an SPT.

\subsubsection{$f$-Decohered Toric Code, $\cB_1=\svc$}\label{sec:Z2sVec}

For unbroken strong symmetry the classes are $[B\Z_2,B\mathrm{Pic}(\svc)]$. Since $\mathrm{Pic}(\svc)=(\Sigma\svc)^\times=(2\svc)^\times$, and $B^{d-2}(2\svc)^\times$ represents the supercohomology $\mathrm{SH}^d$~\cite{Decoppet:2024moc}, this set is $\mathrm{SH}^3(\Z_2)=\Z_8$ \cite{Decoppet:2024moc}. Here $\mathrm{SH}$ is the extended supercohomology, whose three layers are the homotopy groups $\pi_0=\Z_2$, $\pi_1=\Z_2$ and $\pi_2=\bC^\times$ of $\mathrm{Pic}(\svc)$. The classes in which the first layer is trivial are the even $k$, which form a subgroup $\Z_4$, and for odd $k$ the first layer is non-trivial. More generally:
\begin{proposition}\label{prop:sVecSH3}
    Let $G$ be a finite group. The $f$-decohered toric code enriched by an unbroken strong $G$ symmetry is classified by $\mathrm{SH}^3(G)$.
\end{proposition}
\begin{proof}
    For unbroken strong $G$, the enrichments of $\svc$ are faithfully graded $G$-crossed braided extensions, which are classified by $[BG, B\mathrm{Pic}(\svc)]$~\cite{etingof2010fusion}. The space $B\mathrm{Pic}(\svc)$ represents $\mathrm{SH}^3$~\cite{Decoppet:2024moc}.
\end{proof}
We label the classes by $k\in\Z_8$. The gauged data are
\be
\label{Z2fdec}
\cD=\cC_k\boxtimes\svc\,,\qquad \svc=\langle f\rangle\,,\qquad q=\psi f\,,
\ee
where $\cC_k$ is the theory with label $k$ in the sixteenfold way, whose fermion we denote by $\psi$ and whose fermion parity flux by $M$,
\be
\label{Z2fdecflux}
\ba
\theta_M&=e^{2\pi ik/16}\,,\qquad \theta_{\psi,M}=-1\,,\\
M^2&=\begin{cases} 1 & k=0,4\,,\\ \psi & k=2,6\,,\\ 1\oplus\psi & k\ \text{odd}\,.\end{cases}
\ea
\ee
The charge $q=\psi f$ is a boson with $\theta_{q,M}=-1$, so that $N=\Z_2$. Its centralizer is $\langle\psi,f\rangle$, and after the condensation of $q$ the fermions $\psi$ and $f=q\psi$ are identified. Hence $\cB_1=\svc$, and its fermion has the lift $f$, which is transparent in $\cD$, and the lift $\psi$. The charge is not a tensor factor: in $\cC_k\boxtimes\Rep(\Z_2)_q$ the object $q$ would be transparent. The fluxes $M$ and $fM$ have spins $\pm e^{2\pi ik/16}$, and $\langle\psi,fM\rangle=\cC_{k+8}$ is again centralized by $f$. The pairs $(\cD,q)$ for $k$ and $k+8$ therefore agree, and only $k$ mod 8 matters. Stacking with the $\Z_2$ SPT shifts $k\to k+4$. The group $\Z_8$ also classifies the fermionic SPT phases with symmetry $\Z_2\times\Z_2^f$~\cite{Gu:2013azn}, and the theories \Cref{Z2fdec} are those that are obtained from these SPT phases by gauging $\Z_2$, with $f$ the local fermion.

\paragraf{\phantomsection\label{ph:sVec-k0}Trivially Enriched $f$-Decohered Toric Code, $k=0$.} Here $\cC_0=\{1,M,\psi M,\psi\}$ is a toric code, and \Cref{Z2fdec} is
\be
\label{Z2k0}
\cD=\svc\boxtimes\cZ(\Vec_{\Z_2})\,,\qquad \cZ(\Vec_{\Z_2})=\langle q,M\rangle\,,
\ee
the $f$-decohered toric code stacked with the trivial SPT. Its SPT partner is $k=4$, with $\cD=\svc\boxtimes\mathrm{DS}$. It is obtained from the \hyperref[ph:TC-triv-strong]{trivially enriched toric code} by proliferating $f$. Proliferating $q$ gives the \hyperref[ph:sVec-triv-weak]{trivially enriched SWSSB $f$-decohered toric code}, and proliferating the $e$ defect gives the \hyperref[ph:Vec-strong]{trivial SPT}. There is no channel from the trivial SPT to this phase: the image of the transparent fermion $f$ would be a fermion of $\cZ(\Vec_{\Z_2})$ that centralizes $q$ and a flux, and there is none.

\paragraf{\phantomsection\label{ph:sVec-k2}The Phase $k=2$.} Here $\cC_2=U(1)_4=\langle M\rangle$ with $\psi=M^2$ and $\theta_{M^n}=e^{i\pi n^2/4}$ (\Cref{ex:sixteenfold_k2}), so that $\cD$ is pointed with fusion group $\Z_4\times\Z_2$, and in $\cB$
\be
\label{Z2k2}
M^2=f\,,\qquad \theta_M=e^{i\pi/4}\,.
\ee
The class $\beta=f$ is non-trivial: the defect of the $f$-decohered toric code, i.e.\ the remnant of $e$ and $m$ with fusion character $\lambda_f=-1$, carries half charge, which is Type-III fractionalization. The phase is obtained from the \hyperref[ph:TC-ecmc-strong]{$e_cm_c$ toric code} by proliferating the lift $qM^2$ of $f$. Its SPT partner $k=6$, with $\theta_M=e^{3i\pi/4}$, is obtained by proliferating the lift $M^2$. Proliferating $q$ gives the \hyperref[ph:sVec-triv-weak]{trivially enriched SWSSB $f$-decohered toric code}.

\paragraf{\phantomsection\label{ph:sVec-k1}\label{ph:sVec-k7}The Phases $k=1$ and $k=7$.} Here $\cC_k=\Ising_k$, and the flux $M=\sigma$ is not invertible. In $\cB$
\be
\label{Z2kodd}
M^2=1\oplus f\,,\qquad fM=M\,,\qquad \theta_M=e^{2\pi ik/16}\,.
\ee
The component $\cB_g$ has a single simple object, and is the non-trivial element of $\pi_0(\mathrm{Pic}(\svc))=\Z_2$. The homomorphism $\kappa$ of \Cref{sec:SymFrac} is therefore non-trivial, and the class $\beta$ is not defined. The phases $k=1$ and $k=7$ are obtained from the \hyperref[ph:TC-em-strong]{$e\leftrightarrow m$ toric code} with $\nu=1$ by proliferating $\bar\psi$ and $\psi$, respectively. In the same way the $e\leftrightarrow m$ toric code with $\nu=3$ gives $k=3$ and $k=5$, which are the SPT partners of $k=7$ and $k=1$. A braided tensor functor out of $\cD=\Ising_k\boxtimes\svc$ that maps $q$ to $q$ is an embedding, since $\Ising_k$ is modular and the fermion $f$ can be mapped neither to $1$ nor to the image of $\psi$. Hence no other phase of \Cref{tab:Z2SET} has a channel to them. Proliferating $q$ gives $\langle q\rangle^\perp=\langle\psi,f\rangle$, the \hyperref[ph:sVec-triv-weak]{trivially enriched SWSSB $f$-decohered toric code}.

\paragraf{\phantomsection\label{ph:sVec-triv-weak}Trivially Enriched SWSSB $f$-Decohered Toric Code.} For $\chi_f=+1$ we have
\be
\label{Z2fdecweak}
\cD=\svc\boxtimes\Rep(\Z_2)_q\,,
\ee
the $f$-decohered toric code stacked with the $\Z_2$ SWSSB phase. It is reached from all eight phases with $N=\Z_2$ by proliferating $q$, and from the SWSSB toric codes in which $f$ has integer charge: from the \hyperref[ph:TC-triv-weak]{trivially enriched} one and from \hyperref[ph:TC-ecmc-weak]{$e_cm_c$} by proliferating $f$, and from \hyperref[ph:TC-em-weak]{$e\leftrightarrow m$} by proliferating $\psi$. It maps to the \hyperref[ph:Vec-weak]{$\Z_2$ SWSSB phase} by proliferating the $e$ defect. There is no channel in the opposite direction, since a braided tensor functor preserves the spin of $f$.

\paragraf{\phantomsection\label{ph:sVec-I}Type-I Phase.} For $\chi_f=-1$ the fermion carries half charge,
\be
\label{Z2TypeIf}
\cD=\Rep(\Z_4,z)=\langle\tilde f\rangle\,,\qquad q=\tilde f^2\,,
\ee
in the notation of \Cref{eq:channel_transparent_fermions}, where $z\in\Z_4$ is the element of order two, so that $\tilde f$ is a fermion of order four. It is obtained from the \hyperref[ph:TC-ecm-weak]{SWSSB $e_cm$ toric code} by proliferating the lift $\tilde em$ of $f$, and it maps to the $\Z_2$ SWSSB phase by proliferating the $e$ defect. There is no channel between this phase and the trivially enriched SWSSB $f$-decohered toric code in either direction: in $\svc\boxtimes\Rep(\Z_2)_q$ no object squares to $q$, and $\Rep(\Z_4,z)$ has no fermion of order two. Without the symmetry, in contrast, $\svc$ has a channel to $\Rep(\Z_4,z)$, see \Cref{eq:channel_transparent_fermions}.

\subsection{Example: $G$-enriched Decohered Gauge Theories}

Consider mixed $G$-SETs described by classical gauge theories enriched by a symmetry $G$, that is $\cD = \Rep(K)$, $\iota: \Rep(G) \to \Rep(K)$. These phases provide a simple setting to illustrate symmetry fractionalization and the channel graph within our framework, since all the data reduces to finite group theory. 

Indeed, instead of working with the pairs $(\Rep(K), \iota)$, we can represent this data in a more convenient way. Using the fact that every braided tensor functor between two Tannakian categories is the pullback along a group homomorphism~\cite{Deligne:2002cat, EGNO}, we may write $\iota = p^*$ for some group homomorphism $p : K \to G$. Therefore, we may specify $G$-enriched classical gauge theories by a group extension
\begin{equation}\label{eq:extension_G_gauge_theory}
    1 \to L \to K \xrightarrow{p} H \to 1,
\end{equation}
where $H = \im p \leq G$ is the unbroken weak symmetry, and $L = \ker p$ is the gauge group, whose Wilson lines generate the strong 1-form symmetry, $\cC = \Rep(L)$. Note that the unbroken strong symmetry is $N = 1$, since every symmetry charge is transparent in $\cD$. 

\paragraf{Symmetry fractionalization.}
Let us first identify the fractionalized excitations of \Cref{sec:SymFrac} in this example. Since $\cC$ is symmetric, every gauge charge defines a type-I fractional excitation. The fusion characters are the conjugacy classes of $L$, $\widehat \cC = {\rm Cl}(L)$, so the gauge fluxes are type-III defects (there are no type-II fractional excitations in this example).  

Let us now discuss the symmetry fractionalization. As $N = 1$, there is no symmetry fractionalization class $\beta$ on the defects, and the only possible symmetry fractionalization is on the endpoints of the strong 1-form symmetries. 

If $L$ is abelian and central in $K$, then $\mathrm{Inv}(\widehat\cC) = L$, and the fractionalization class 
\begin{equation}\label{eq:symfrac_G_gauge_theory}
    \alpha \in H^2(H, L), 
\end{equation}
is precisely the class of the central extension of ~\Cref{eq:extension_G_gauge_theory}. Physically, this corresponds to a mixed anomaly between the weak symmetry $H$ and the strong 1-form symmetry generated by the Wilson lines~\cite{Tachikawa:2017gyf}. Note that in this simple case, the phase is completely specified by the data: $(H, L, \alpha)$. 

For general $L$, the invertible fusion characters are given by the central elements of $L$, $\mathrm{Inv}(\widehat{\cC}) = Z(L)$, and the class $\alpha$ is valued in $H^2(H, Z(L))$. It is well-defined only if the $H$ action induces trivial braided autoequivalences of $\cC$, according to the general discussion of \Cref{sec:SymFrac}. In this example, this has a very concrete meaning: $H$ acts on $\cC$ through conjugation in $K$, which defines a homomorphism $T: H \to \mathrm{Out}(L)$. Therefore, this condition means that $T$ has to be trivial (that is, that $K$ acts on $L$ by inner automorphisms), which is automatic if $L$ is central in $K$.

\paragraf{Channel graph.} Let us now study the connectivity of such phases by strongly symmetric quantum channels. A $G$-symmetric channel functor, 
\begin{equation}
    \cF : \Rep(K_2) \to \Rep(K_1), \qquad \cF\circ \iota_2 \simeq \iota_1,
\end{equation}
is again given by the pullback along a group homomorphism, which preserves the symmetry 
\begin{equation}
    \phi: K_1 \to K_2, \qquad p_2\circ \phi = p_1
\end{equation}
(up to conjugation in $G$, which can be absorbed in $p_1$). In other words, it defines a map of extensions
\begin{equation}\label{eq:map_of_extensions}
    \begin{tikzcd}
        1 \ar[r] & L_1 \ar[r]\ar[d,"\bar\phi"] & K_1 \ar[r,"p_1"]\ar[d,"\phi"] & H_1 \ar[r]\ar[d,hook] & 1\\
        1 \ar[r] & L_2 \ar[r] & K_2 \ar[r,"p_2"] & H_2 \ar[r] & 1
    \end{tikzcd}
\end{equation}
In particular, it defines an inclusion $H_1\leq H_2$, and a homomorphism given by the restriction $\bar\phi: L_1\to L_2$. 

Let us again consider the simple case where $L_1$ and $L_2$ are abelian and central in $K_1$ and $K_2$, respectively. Then, the full data of each phase is $(H_i, L_i, \alpha_i)$ for $i = 1,2$, and a map of extensions exists if and only if $H_1 \leq H_2$ (up to conjugation) and there is a homomorphism $\bar\phi: L_1\to L_2$, compatible with the symmetry fractionalization classes
\begin{equation}
    \bar\phi_* \alpha_1 = \alpha_2|_{H_1} \in H^2(H_1, L_2).
\end{equation}

Let us illustrate this in a minimal example. 
\begin{example}
    Consider $G = \Z_2$, and the following two states: an $e$-decohered toric code in which $e$ carries half $\Z_2$ charge, and an $e$-decohered toric code stacked with a $\Z_2$ SWSSB. In the notation of \Cref{sec:Z2SET}, they are described by $\cD_1 = \Rep(\Z_4) = \langle \widetilde e\rangle$ with $\Z_2$ charge $\widetilde e^2$, and $\cD_2 = \Rep(\Z_2\times\Z_2) = \langle q, e \rangle$ with $\Z_2$ charge $q$.  Both states have $H = L = \Z_2$, and their fractionalization classes are the two elements of $H^2(\Z_2, \Z_2) = \Z_2$, namely $\alpha_1 \neq 0$ and $\alpha_2 = 0$. Therefore, there is a channel from the first state to the second, with $\bar\phi = 0$, but not from the second to the first. Indeed, in terms of braided tensor functors, $\cD_2 \to \cD_1$ with $q \mapsto \widetilde e^2$, $e\mapsto 1$ preserves the $\Z_2$ charge, while every functor $\cD_1 \to \cD_2$ maps $\widetilde e^2 \mapsto 1$, since every simple object of $\cD_2$ squares to $1$.
\end{example}

Lastly, we can use the formalism here to exhibit a pair of phases that differ only in the embedding $\iota$ of the symmetry charges: they share the same $\cD$ and are $G$-symmetric two-way connected, yet are distinct as mixed state $G$-SETs.

\begin{example}
Take $G=\Z_2$ and $K_1 = K_2 = \Z_2 \times S_3$, so that $\cD_1 = \cD_2 = \Rep( \Z_2 \times S_3)$, with $p_1(\epsilon,\sigma) = \epsilon$ and $p_2(\epsilon,\sigma) = \mathrm{sgn}(\sigma)$, where $\mathrm{sgn}(\sigma) \in \{ 0,1\}$ is the parity of $\sigma \in S_3$. The first state, with $L_1 = S_3$, describes a $\Z_2$ SWSSB stacked with a classical $S_3$ gauge theory, while the second state, with $L_2 = \Z_2\times\Z_3$, is a classical $\Z_3$ gauge theory on which $\Z_2$ acts by charge conjugation, stacked with a (neutral) classical $\Z_2$ gauge theory. They are two-way connected by the homomorphisms
\begin{equation}
    \phi(\epsilon,\sigma) = (0, b^\epsilon) , \qquad \psi (\epsilon,\sigma)= (\mathrm{sgn}(\sigma) ,1),
\end{equation}
with $b \in S_3$ a transposition, since $p_2\circ\phi = p_1$ and $p_1\circ\psi = p_2$. However, they are distinct: an isomorphism of extensions would restrict to an isomorphism $L_1 = S_3 \xrightarrow{\sim} L_2 = \Z_2\times\Z_3$, which is clearly impossible since one group is abelian and the other is not.
\end{example}

\subsection{Intrinsically Mixed SETs}

\subsubsection{General Description} \label{sec:SET-OP}
The notion of intrinsically gapless SPT phases (igSPT) was introduced in \cite{Thorngren:2020wet} and studied extensively in e.g. \cite{Wen:2022tkg,Wen:2023otf,Li:2023knf,Bhardwaj:2024qrf,Antinucci:2024ltv,Wen:2024qsg,Bhardwaj:2025jtf,Wen:2025thg}. 
These are gapless symmetric phases that cannot be deformed to an SPT by a relevant perturbation. 
Using the correspondence between RG flows and morphisms of algebras, an igSPT with symmetry $\C$ is determined by a condensable algebra $\A\in \cZ(\C)$ such that there is no morphism of algebras $\A\to \cc{L}_{\text{SPT}}$ for any Lagrangian algebra $\cc{L}_{\text{SPT}}$ describing an SPT. More generally, one can consider gapless phases that break the symmetry partially, such that any relevant deformation to a gapped phase will increase the degree of symmetry breaking. These are called intrinsically gapless SSB (igSSB) phases \cite{Bhardwaj:2024qrf,Bhardwaj:2025jtf}.

By the gapless-mixed correspondence discussed in \Cref{sec:GaplessRelation}, the notion of igSPT/igSSB directly leads to the notions of \textbf{intrinsically mixed SPTs} (imSPT) and \textbf{intrinsically mixed SSB phases} (imSSB). More generally, there are also \textbf{intrinsically mixed SETs} (imSET), when the underlying mixed state topological order is nontrivial. Here we provide a systematic definition of these intrinsically mixed phases for a finite group symmetry $G$ in 2+1d. Examples with non-invertible symmetries will be discussed in \Cref{sec:imSET2Rep}.
\begin{definition}
    Let $\rho^{2\vc_G}_\A$ be a non-pure mixed state with symmetry $2\vc_G$, i.e. with the Dirichlet symmetry boundary $\Bsym=\fB_\Dir$, classified by the condensable algebra $\A=\A(H,N, \cc{B})$. We say $\rho^{2\vc_G}_\A$ is \textbf{non-intrinsic} if there is a morphism of condensable algebras:
    \begin{equation}
        \A(H,N,\cc{B})\to \A(H,H,\vc_H^\omega).
    \end{equation}
    Otherwise we say $\rho^{2\vc_G}_\A$ is
    \begin{itemize}
    \item An \textbf{imSET} if $H=G$.
        \item An \textbf{imSPT} if $H=G, \B_1=\vc$.

        \item An \textbf{imSSB} if $H\neq G$.
    \end{itemize}
\end{definition}
Let us unpack the physical meaning of this definition. According to the correspondence between local quantum channels and morphisms of algebras, an imSET is a mixed phase that cannot be prepared starting from an SPT phase $\A(G,G,\vc_G^\omega)$. An imSPT is an imSET whose underlying mTO is trivial. An imSSB is a mixed state phase that partially breaks the symmetry $G$ to $H$, and cannot be prepared from a $G$-to-$H$ SSB-SPT phase. When the microscopic symmetry is trivial ($G=1$), this also agrees with the notion of intrinsically mixed topological order introduced in \cite{Wang:2023uoj}.

\begin{example}[Intrinsically mixed topological orders]
  This has been discussed in \Cref{sec_imTO}. It can be viewed as a special case of the above definition with $G=1$. A mixed state topological order with pre-modular tensor category $\B$ is intrinsic if $\B$ is not modular and there is no braided tensor functor $\B\to \vc$. Then any pre-modular category that is not modular or of the form $\Rep(G)$ describes an imTO.
\end{example}
\begin{example}
    [$G$-imSET] Using the equivariantized description, we can describe a mixed $G$-SET as a braided fusion category $\cD$ containing $\Rep(G)$. Morphisms between algebras then correspond to braided tensor functors preserving $\Rep(G)$. In the equivariantized picture, an SPT with cocycle $\omega \in H^3(G,U(1))$ is described by the braided fusion category $\cZ(\vc_G^\omega)$ (the gauged SPT). The mixed $G$-SET is then not intrinsic if there is a braided tensor functor \textbf{over $\Rep(G)$}:
    \begin{equation}
        \cc{F}: \cD\to \cZ(\vc_G^\omega),\quad \cc{F}|_{\Rep(G)}=\id.
    \end{equation}
\end{example}

\begin{figure*}[t]

\centering
\begin{tikzpicture}[hasse, every edge/.append style={-}]
\node[lines=3] (t) at (4.2,0) {\begin{tabular}{@{}l@{\ }l@{}}\multicolumn{2}{c}{$A(G,N,\pi)$}\\[3pt] igSPT: & $\fT^\pi_{\Z_2\times\Z_2}$ \\[3pt] imSPT: & weak $G$, strong $N$\end{tabular}};
\node (s0) at (0,-2.5)    {$H'=N$ \\[3pt] $4\,$Triv};
\node (s1) at (2.8,-2.5)  {$H'=\langle(1,0),(0,2)\rangle$ \\[3pt] $2\,$Triv};
\node (s2) at (5.7,-2.5)  {$H'=\langle(0,1)\rangle$ \\[3pt] $2\,$Triv};
\node (s3) at (8.4,-2.5)  {$H'=\langle(1,1)\rangle$ \\[3pt] $2\,$Triv};
\node[dashed, gray] (p)  at (11.0,-2.5) {$G$ SPTs \\[3pt] Triv};
\foreach \v in {s0,s1,s2,s3} \draw (t) edge (\v);
\end{tikzpicture}
\caption{Hasse diagram of the $G=\Z_2\times\Z_4$ igSPT, with $N=\langle(0,2)\rangle$ and gapless theory $\fT^\pi_{\Z_2\times\Z_2}$ with non-trivial anomaly $\pi$, and of the corresponding intrinsically mixed SPT $\rho^{\TwoVec_G}_\cA$, with weak $G$ and strong $N$ symmetry and trivial mixed topological order. Each node is a condensable algebra, and the gapped phases $A(H',H')$ are labeled by $H'$ and their vacua. 
Each line connecting the phases is a deformation of the gapless phase when oriented downwards, or strongly symmetric channel from the pure gapped state to the mixed state when oriented upwards. 
The $G$ SPTs (dashed) are not connected to $A(G,N,\pi)$, so the phases are intrinsically gapless and intrinsically mixed, respectively.}
\label{fig:HasseZ2Z4}
\end{figure*}

\begin{figure*}[t]
\centering
\begin{tikzpicture}[hasse, every edge/.append style={-}]
\node[lines=3] (t) at (4.1,0) {\begin{tabular}{@{}l@{\ }l@{}}\multicolumn{2}{c}{$A(D_4,\Z_2^{r^2},\pi)$}\\[3pt] igSPT: & $\fT^\pi_{\Z_2\times\Z_2}$ \\[3pt] imSPT: & weak $D_4$, strong $\Z_2^{r^2}$\end{tabular}};
\node (s0) at (0,-2.5)    {$H'=\Z_2^{r^2}$ \\[3pt] $4\,$Triv};
\node (s1) at (2.6,-2.5)  {$H'=\Z_4^r$ \\[3pt] $2\,$Triv};
\node (s2) at (5.4,-2.5)  {$H'=\Z_2^{r^2}\times\Z_2^s$ \\[3pt] $2\,$Triv};
\node (s3) at (8.4,-2.5)  {$H'=\Z_2^{r^2}\times\Z_2^{sr}$ \\[3pt] $2\,$Triv};
\node[dashed, gray] (p)  at (11.2,-2.5) {$D_4$ SPTs \\[3pt] Triv};
\foreach \v in {s0,s1,s2,s3} \draw (t) edge (\v);
\end{tikzpicture}
\caption{As in \Cref{fig:HasseZ2Z4}, for the $D_4$ igSPT, with $N=\Z_2^{r^2}$, and the corresponding intrinsically mixed SPT $\rho^{\TwoVec_{D_4}}_\cA$, with weak $D_4$ and strong $\Z_2^{r^2}$ symmetry.}
\label{fig:HasseD4igSPT}
\end{figure*}
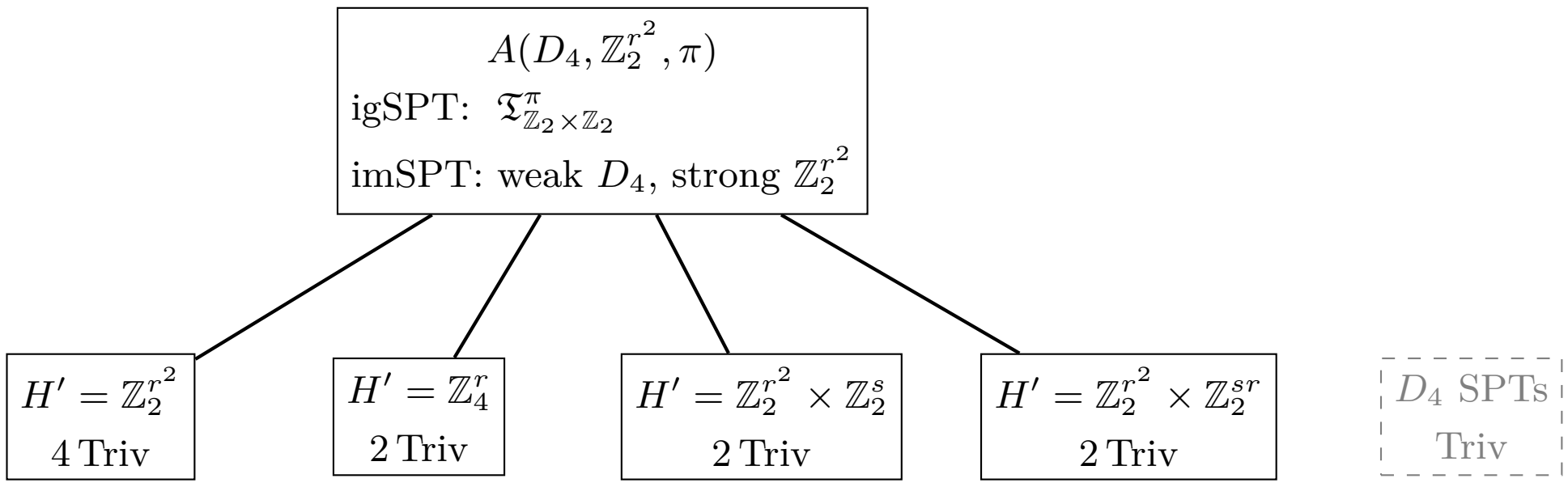

\paragraf{Order Parameters.} In the SymTFT sandwich of a symmetry $\cC$ in 2+1d, local operators are obtained from bulk lines $\Q_1$ ending on both boundaries
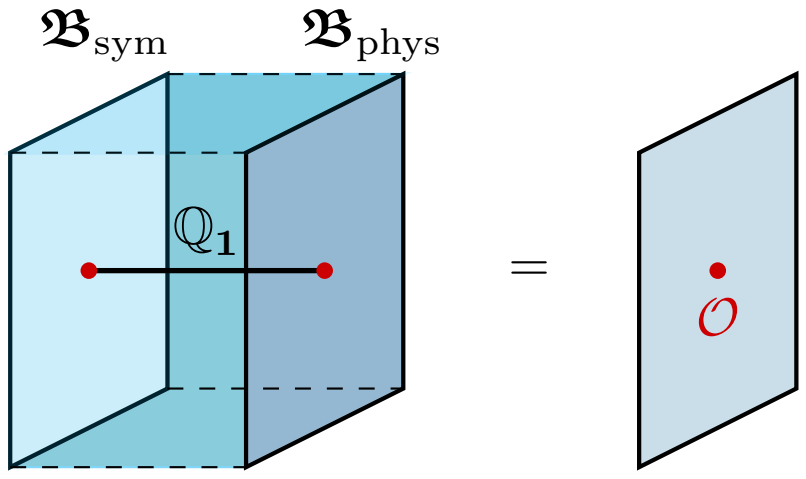
\begin{equation}\label{eq:Q1sandwich}
  \begin{tikzpicture}[baseline=(current bounding box.center)]
  \begin{scope}[scale=0.52]
  \draw[cyan,fill=cyan!80!red,opacity=0.5] (0,0)--(0,4)--(2,5)--(5,5)--(5,1)--(3,0)--cycle;
  \draw[black,thick,fill=white] (0,0)--(0,4)--(2,5)--(2,1)--cycle;
  \draw[cyan,thick,fill=cyan,opacity=0.2] (0,0)--(0,4)--(2,5)--(2,1)--cycle;
  \draw[fill=blue!40!red!60,opacity=0.2] (3,0)--(3,4)--(5,5)--(5,1)--cycle;
  \draw[black,thick] (3,0)--(3,4)--(5,5)--(5,1)--cycle;
  \draw[dashed] (0,0)--(3,0);
  \draw[dashed] (0,4)--(3,4);
  \draw[dashed] (2,5)--(5,5);
  \draw[dashed] (2,1)--(5,1);
  \draw[cyan,thick,fill=cyan,opacity=0.1] (0,4)--(3,4)--(5,5)--(2,5)--cycle;
  \draw[black,line width=1pt] (1,2.5)--(4,2.5);
  \fill[red!80!black] (1,2.5) circle (3pt);
  \fill[red!80!black] (4,2.5) circle (3pt);
  \node at (2.5,3.0) {$\bm{\Q_1}$};
  \node at (1.2,5.5) {$\bm{\Bsym}$};
  \node at (4.6,5.5) {$\bm{\Bphys}$};
  \node at (6.6,2.5) {$=$};
  \draw[fill=blue!60!green!30,opacity=0.7] (8,0)--(8,4)--(10,5)--(10,1)--cycle;
  \draw[black,thick] (8,0)--(8,4)--(10,5)--(10,1)--cycle;
  \fill[red!80!black] (9,2.5) circle (3pt);
  \node[below,red!80!black] at (9,2.38) {$\cO$};
  \end{scope}
  \end{tikzpicture}
\end{equation}
while bulk surfaces $\Q_2$ ending on both boundaries give rise to line operators $\cL$
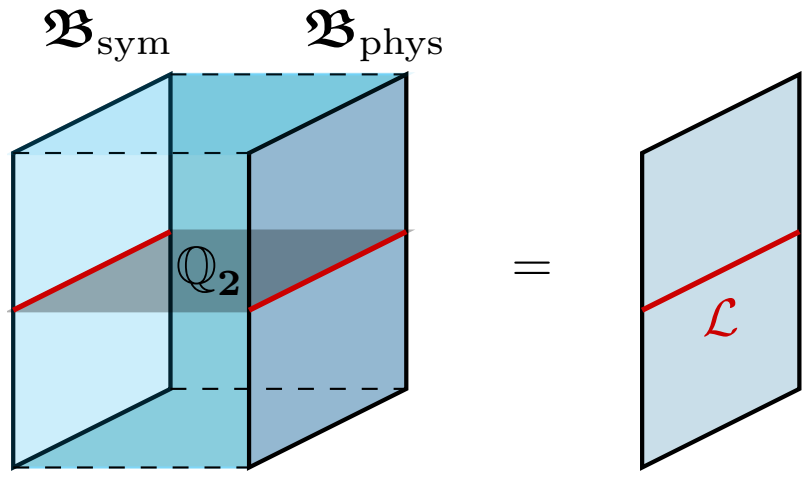
\begin{equation}\label{eq:Q1Q2sandwich}
  \begin{tikzpicture}[baseline=(current bounding box.center)]
  \begin{scope}[scale=0.52]
  \draw[cyan,fill=cyan!80!red,opacity=0.5] (0,0)--(0,4)--(2,5)--(5,5)--(5,1)--(3,0)--cycle;
  \draw[black,thick,fill=white] (0,0)--(0,4)--(2,5)--(2,1)--cycle;
  \draw[cyan,thick,fill=cyan,opacity=0.2] (0,0)--(0,4)--(2,5)--(2,1)--cycle;
  \draw[fill=blue!40!red!60,opacity=0.2] (3,0)--(3,4)--(5,5)--(5,1)--cycle;
  \draw[black,thick] (3,0)--(3,4)--(5,5)--(5,1)--cycle;
  \draw[dashed] (0,0)--(3,0);
  \draw[dashed] (0,4)--(3,4);
  \draw[dashed] (2,5)--(5,5);
  \draw[dashed] (2,1)--(5,1);
  \draw[cyan,thick,fill=cyan,opacity=0.1] (0,4)--(3,4)--(5,5)--(2,5)--cycle;
  \draw[black,thick,fill=black,opacity=0.3] (0,2)--(3,2)--(5,3)--(2,3)--cycle;
  \draw[red!80!black,line width=1pt] (0,2)--(2,3);
  \draw[red!80!black,line width=1pt] (3,2)--(5,3);
  \node at (2.5,2.5) {$\bm{\Q_2}$};
  \node at (1.2,5.5) {$\bm{\Bsym}$};
  \node at (4.6,5.5) {$\bm{\Bphys}$};
  \node at (6.6,2.5) {$=$};
  \draw[fill=blue!60!green!30,opacity=0.7] (8,0)--(8,4)--(10,5)--(10,1)--cycle;
  \draw[black,thick] (8,0)--(8,4)--(10,5)--(10,1)--cycle;
  \draw[red!80!black,line width=1pt] (8,2)--(10,3);
  \node[below,red!80!black] at (9,2.38) {$\cL$};
  %\node[below] at (11,2.38) {$.$};
  \end{scope}
  \end{tikzpicture}
\end{equation}
We denote by $n_0$ the number of vacua or universes, i.e. of topological local operators \Cref{eq:Q1sandwich}. A 1-form symmetry of $\cC$, generated by topological lines $D_1$ on $\Bsym$, is spontaneously broken in a vacuum or universe if a topological line operator $\cL$ \Cref{eq:Q1Q2sandwich} braids non-trivially with $D_1$ there. To keep track of this in each vacuum or universe, we introduce the vector of length $n_0$
\be
\vec n_1=\big(n_1^{(1)},\dots,n_1^{(n_0)}\big)\,,
\ee
whose entry $n_1^{(i)}$ is the number of topological line operators $\cL$, arising from bulk surfaces $\Q_2$ ending on both boundaries as in \Cref{eq:Q1Q2sandwich}, with non-trivial VEV in the $i$-th vacuum or universe, including the identity line. For a mixed state $\rho^\cC_\cA$, from the gapless-mixed correspondence, $n_0$ is the number of local operators with long-range linear correlators, and $n_1^{(i)}$ is the number of line operators with non-vanishing linear expectation value in the part of $\rho^\cC_\cA$ coming from the $i$-th universe. Every vacuum of a gapped phase to which a gapless phase can be deformed lies in one universe of the gapless phase, and its topological line operators include those of that universe. We say that a gapped phase has more symmetry breaking than a gapless phase, or than the corresponding mixed state $\rho^\cC_\cA$, if either $n_0$ increases, or $n_0$ is unchanged and $\vec n_1$ increases, i.e. $n_1^{(i)}$ does not decrease in any vacuum and strictly increases in at least one. This refines the criterion of \cite{Bhardwaj:2025jtf}, where the charged lines are counted in total, by keeping track of the vacuum in which they appear. In 1+1d only $n_0$ enters, and this reduces to the criterion of \Cref{sec:im1+1d}.

\paragraf{Other Symmetry Boundaries.} The above definition is for the symmetry $2\Vec_G$, i.e. the Dirichlet symmetry boundary, where there is no 1-form symmetry and the symmetry breaking of a mixed phase is captured by its unbroken weak and strong symmetries $(H,N)$. Other symmetry boundaries of the same SymTFT $\cZ(\TwoVec_G)$, e.g. obtained by gauging a subgroup of $G$, generally give symmetries with 1-form and non-invertible components, while the condensable algebras and the strongly symmetric channels between the corresponding mixed states are unchanged. However, a morphism to a pure gapped phase $\A(H,H,\vc_H^\omega)$ no longer implies that the pure state has the same symmetry breaking pattern, since it may spontaneously break the 1-form symmetry in more vacua. 

For general $\Bsym$ we therefore call $\rho^\cC_\cA$, with the symmetry $\cC$ on $\Bsym$, intrinsically mixed if every minimal pure gapped state $\rho^\cC_\cL$ with a strongly symmetric channel $\rho^\cC_\cL\to\rho^\cC_\cA$ has more symmetry breaking, that for minimal boundary conditions, i.e. when $\cB=\Vec_H^\omega$, is measured by $[n_0,\vec n_1]$ defined above. For $\Bsym=\fB_\Dir$ there is no 1-form symmetry, all entries of $\vec n_1$ are 1 and $n_0=|G/H|$, so this reduces to the definition above. A phase can be non-intrinsic for one symmetry but intrinsic for a symmetry obtained after partial gauging, as we will illustrate in \Cref{sec:imSET2Rep}.

\subsubsection{Example: Intrinsically Mixed SPTs with Group Symmetry}\label{sec:imSPT2VecG}

For a $G$ 0-form symmetry in 2+1d, a gapless SPT is described by an interface in the 3+1d SymTFT $\cZ(\TwoVec_G)$ to a reduced SymTFT $\cZ(\TwoVec^\pi_{G/N})$, with anomaly $\pi\in H^4(G/N,U(1))$ (with trivial pullback to $G$). The associated gapless phase is an igSPT if and only if $\pi$ is non-trivial \cite{Wen:2022tkg,Wen:2025thg,Bhardwaj:2025jtf}. We denote the minimal algebras, i.e. with $\cB_1=\Vec$, by $A(G,N,\pi)$. 

An igSPT can only be deformed to SSB phases, labelled by $H'<G$ with $N\leq H'$ and $\pi|_{H'/N}=1$ \cite{Bhardwaj:2025jtf}. 
For $G$ symmetry, strongly symmetric channels are given by the morphisms of condensable algebras of \Cref{sec:TwoVecG}. Therefore, for non-trivial $\pi\in H^4(G/N,U(1))$, the mixed state $\rho^{\TwoVec_G}_\cA$, with strong symmetry $N$ and weak symmetry $G$, can only be obtained from pure SSB states: it is an intrinsically mixed SPT. We illustrate this for $G=\Z_2\times\Z_4$ and $G=D_4$ in \Cref{fig:HasseZ2Z4,fig:HasseD4igSPT}.

\begin{figure*}[t]

\centering
\begin{tikzpicture}[hasse, every edge/.append style={-}]
\node[lines=3] (g1) at (0.6,0) {\begin{tabular}{@{}l@{\ }l@{}}\multicolumn{2}{c}{$A(\Z_2^s,1)$}\\[3pt] gapless: & $\Ising\boxplus\Ising\boxplus\Ising\boxplus\Ising$ \\[3pt] mixed: & Triv$\,\oplus\,$Triv$\,\oplus\,$Triv$\,\oplus\,$Triv\end{tabular}};
\node[lines=3] (g2) at (6.6,0) {\begin{tabular}{@{}l@{\ }l@{}}\multicolumn{2}{c}{$A(K,\Z_2^s)$}\\[3pt] gapless: & $\Ising\boxplus\Ising$ \\[3pt] mixed: & Triv$\,\oplus\,$Triv\end{tabular}};
\node (v1) at (-1.4,-2.5) {$A(1,1)$ \\[3pt] $8\,$Triv};
\node (v2) at (3.6,-2.5)  {$A(\Z_2^s,\Z_2^s)$ \\[3pt] $4\,$Triv};
\node (v3) at (8.6,-2.5)  {$A(K,K)$ \\[3pt] $2\,$Triv};
\draw (g1) edge (v1) edge (v2) (g2) edge (v2) edge (v3);
\end{tikzpicture}
\caption{Hasse diagram of the condensable algebras $A(\Z_2^s,1)$ and $A(K,\Z_2^s)$ with $D_4$ 0-form symmetry, with $K=\Z_2^{r^2}\times\Z_2^s$, with conventions as in \Cref{fig:HasseZ2Z4}. 
Each of the top nodes lists the universes of the gapless phase and the sectors of the mixed state $\rho^{\TwoVec_{D_4}}_\cA$, where Triv denotes a sector with trivial mixed topological order $\Vec$. The gapped phases are the $D_4$, $\Z_4^r$ and $\Z_2^r$ SSB phases, with their vacua. Each gapless phase can be gapped without increasing the number of vacua.}
\label{fig:HasseD4frame}
\end{figure*}

\begin{figure*}[t]
\centering
\begin{tikzpicture}[hasse, every edge/.append style={-}]
\node[lines=4] (g1) at (0.9,0) {\begin{tabular}{@{}l@{\ }l@{}}\multicolumn{2}{c}{$A(\Z_2^s,1)$}\\[3pt] igSSB: & $\Ising/\Z_2^{(0)}\boxplus\Ising/\Z_2^{(0)}\boxplus\Ising$ \\[3pt] imSSB: & TC$_{(e)}\,\oplus\,$TC$_{(e)}\,\oplus\,$Triv \\[3pt] \multicolumn{2}{@{}l@{}}{$[n_0,\vec n_1]=[3,(1,1,1)]$}\end{tabular}};
\node[lines=4] (g2) at (8.0,0) {\begin{tabular}{@{}l@{\ }l@{}}\multicolumn{2}{c}{$A(K,\Z_2^s)$}\\[3pt] igSSB: & $(\text{TC}\boxtimes\Ising)\boxplus\Ising/\Z_2^{(0)}$ \\[3pt] imSSB: & TC$\,\oplus\,$TC$_{(e)}$ \\[3pt] \multicolumn{2}{@{}l@{}}{$[n_0,\vec n_1]=[2,(2,1)]$}\end{tabular}};
\node[lines=3] (v1) at (-1.6,-2.9) {$A(1,1)$ \\[3pt] $4\,$Triv \\[3pt] $[n_0,\vec n_1]=[4,(1,1,1,1)]$};
\node[lines=3] (v2) at (4.4,-2.9)  {$A(\Z_2^s,\Z_2^s)$ \\[3pt] TC$\,\oplus\,$TC$\,\oplus\,$Triv \\[3pt] $[n_0,\vec n_1]=[3,(2,2,1)]$};
\node[lines=3] (v3) at (10.4,-2.9) {$A(K,K)$ \\[3pt] TC$\,\oplus\,$TC \\[3pt] $[n_0,\vec n_1]=[2,(2,2)]$};
\draw (g1) edge (v1) edge (v2) (g2) edge (v2) edge (v3);
\end{tikzpicture}
\caption{As in \Cref{fig:HasseD4frame}, with the $\TwoRep(\mathbb{G})$ symmetry obtained by gauging $\Z_2^s$. The gapped phases are the $\TwoRep(\mathbb{G})/\Z_2^{(1)}$, $\TwoRep(\mathbb{G})$ and $\TwoRep(\mathbb{G})/\Z_2^{(0)}$ SSB phases, and the mixed states are $\rho^{\TwoRep(\mathbb{G})}_\cA$, whose sectors are the pure toric code TC, with modular category $\cZ(\Vec_{\Z_2})$, the $e$-decohered toric code TC$_{(e)}$, with mixed topological order $\Rep(\Z_2)$ (\Cref{ex:dTC}), and Triv, with $\Vec$. Every deformation increases $n_0$ or an entry of $\vec n_1$, so both gapless phases are igSSBs and both mixed states are imSSBs.}
\label{fig:Hasse2RepG}
\end{figure*}

\paragraf{Example: $\Z_2\times\Z_4$ igSPT.} A simple example of 2+1d igSPT has $G=\Z_2\times\Z_4$ and $N=\langle(0,2)\rangle\cong\Z_2$, the $\Z_2$ subgroup of $\Z_4$ \cite{Wen:2022tkg,Wen:2024qsg}. 
The gapless degrees of freedom transform under the reduced symmetry \be
G/N\cong\Z_2\times\Z_2
\ee with an anomaly given by the 3+1d $\Z_2\times\Z_2$ SPT 
\be
\frac14\int A_1A_2\,dA_2\,,
\ee
which is trivialized by the extension
\be
1\to N\to G\to G/N\to1 \,.
\ee
Lattice models for this igSPT are constructed in \cite{Wen:2022tkg}.
Since $H^4(\Z_2,U(1))$ is trivial, $\pi$ is trivial on $H'/N$ for every proper subgroup $H'\geq N$, so the igSPT can be deformed to all SSB phases with $N\leq H'<G$ \cite{Bhardwaj:2025jtf}, but not to the $G$ SPTs, see \Cref{fig:HasseZ2Z4}. 
The corresponding mixed state $\rho^{\TwoVec_{\Z_2\times\Z_4}}_\cA$ is therefore an intrinsically mixed SPT.

\paragraf{Example: $D_4$ igSPT.} For the group symmetry 
\be
D_4=\Z_4^r\rtimes\Z_2^s
\ee 
in 2+1d, taking $H=D_4$ and $N=\Z_2^{r^2}$, the reduced TO $\cZ(\TwoVec^\pi_{\Z_2\times\Z_2})$ admits a non-trivial 
\be
\pi=\eta\cup e\in H^4(\Z_2\times\Z_2,U(1))
\ee
with trivial pullback to $D_4$, where $\eta\in H^2(\Z_2\times\Z_2,\wh{\Z}_2^{r^2})$ and $e\in H^2(\Z_2\times\Z_2,\Z_2^{r^2})$ is the extension class for
\be
1\to\Z_2^{r^2}\to D_4\to\Z_2\times\Z_2\to1\,.
\ee
This gives a $D_4$ igSPT \cite{Bhardwaj:2025jtf,Wen:2025thg}. Since $\pi|_{H'/\Z_2^{r^2}}=1$ for all proper subgroups $H'\geq\Z_2^{r^2}$, the igSPT can be deformed to all SSB phases with $\Z_2^{r^2}\leq H'<D_4$, but not to the $D_4$ SPTs \cite{Bhardwaj:2025jtf}, see \Cref{fig:HasseD4igSPT}. Hence the mixed state $\rho^{\TwoVec_{D_4}}_\cA$ is an intrinsically mixed SPT.

In the terminology of \cite{Bhardwaj:2025jtf}, both these examples are minimal: no additional topological lines are stacked on the interface, i.e. $\cB_1=\Vec$, so that the intrinsically mixed SPTs have trivial underlying mixed topological order $\Vec$, with weak $G$ and strong $N$ symmetry. Their intrinsic gapless/mixed property is entirely due to the 0-form symmetry $G$, beyond the intrinsically mixed TOs without 0-form symmetry of \cite{Ellison:2024svg}. Non-minimal interfaces, obtained by stacking a modular or pre-modular category, would add a pure or mixed topological order.

In contrast, the $D_4$ gapless phases with $\pi=1$ discussed below are not intrinsically gapless, but after gauging $\Z_2^s$ they give intrinsically mixed SETs with non-invertible symmetries, which we derive in \Cref{sec:imSET2Rep}.

\subsubsection{Example: Intrinsically Mixed Non-Invertible SETs}\label{sec:imSET2Rep}

We now consider examples in 2+1d of intrinsically gapless phases with non-invertible symmetries and of the corresponding intrinsically mixed SET phases. 
In the gapless setting, igSPTs with 2-group and non-invertible fusion 2-category symmetries were constructed in \cite{Wen:2025thg,Bhardwaj:2025jtf}, whereas the examples we focus on here are igSSB phases, which can be deformed to gapped phases whose ground states carry distinct topological orders \cite{Bhardwaj:2025piv}. 
We start with the dihedral group\footnote{This was denoted by $D_8$ in \cite{Bhardwaj:2025piv,Bhardwaj:2025jtf}.}
\be
    D_4=\Z_4^r\rtimes\Z_2^s=\big\langle r,s\,\big|\,r^4=s^2=1,\ srs=r^3\big\rangle\,,
\ee
with SymTFT $\cZ(\TwoVec_{D_4})$, the (3+1)d $D_4$ gauge theory.

\paragraf{$D_4$ Symmetry.} We first consider $D_4$ 0-form symmetry, i.e. the Dirichlet symmetry boundary. As in \cite{Bhardwaj:2025jtf}, we consider the minimal condensable algebras 
\be
A(H,N):=A(H,N,\Vec_N)
\ee
of \Cref{eq_condensable_algebra_Z2VecG_H_crossed}, with $N\trianglelefteq H\leq D_4$ and trivial 3-cocycles. 
For $H=N$ they describe gapped phases, while for $H/N=\Z_2$ 
they are gapless phases, whose topological skeleton  can be realized by 3d $\Ising$ CFTs.

We focus on the two algebras $A(\Z_2^s,1)$ and $A(K,\Z_2^s)$ of \Cref{fig:HasseD4frame}, where
\be\label{eq:K}
    K=\Z_2^{r^2}\times\Z_2^s \,.
\ee
Their corresponding gapless phases for $D_4$ symmetry describe transitions between the gapped phases $A(1,1)$, $A(\Z_2^s,\Z_2^s)$ and $A(K,K)$ \cite{Bhardwaj:2025jtf}. Each of them can be deformed to a gapped phase with the same number of vacua, i.e. $A(\Z_2^s,\Z_2^s)$ and $A(K,K)$ respectively, so neither is intrinsically gapless for $D_4$ symmetry \cite{Bhardwaj:2025jtf}. 
Correspondingly, $\rho^{\TwoVec_{D_4}}_{A(\Z_2^s,1)}$ and $\rho^{\TwoVec_{D_4}}_{A(K,\Z_2^s)}$ can be obtained by strongly symmetric channels from these pure SSB states, which have the same unbroken weak symmetries (\Cref{sec:TwoVecG}), so they are not intrinsically mixed. All their sectors have trivial mixed topological order, i.e. $\Vec\oplus\Vec\oplus\Vec\oplus\Vec$ and $\Vec\oplus\Vec$, respectively, as shown in \Cref{fig:HasseD4frame}.

\paragraf{Non-Invertible Two-Representations of 2-Group Symmetry. } 
Gauging $\Z_2^s$ corresponds to $\Bsym=\fB_{\Neu(\Z_2^s)}$, obtained from the Dirichlet boundary by gauging the non-normal $\Z_2^s$. The resulting symmetry is \cite{Bhardwaj:2022maz,Bhardwaj:2025piv}
\be
    \cS=\TwoRep(\mathbb{G})\,,\qquad \mathbb{G}=\Z_4^{(1)}\rtimes\Z_2^{(0)}\,,
\ee
i.e. a non-invertible 2-representation of 2-group symmetry. 
It has:
\begin{itemize}
    \item a 1-form symmetry generated by $D_1^{\hat{s}}$ (the dual 1-form symmetry after gauging $\Z_2^s$), 
    \item an invertible 0-form symmetry generated by $D_2^{r^2}$, 
    \item a non-invertible 0-form symmetry generated by $D_2^{[r]}$. 
\end{itemize}
On the Dirichlet boundary, $D_2^{[r]}$ was the composite object $D_2^r\oplus D_2^{r^3}$, which then combined as an orbit under $\Z_2^s$. After gauging it has the fusion \cite{Bhardwaj:2025piv}
\be
    D_2^{[r]}\otimes D_2^{[r]}=\frac{D_2^{\id}}{D_1^1\oplus D_1^{\hat{s}}}\oplus\frac{D_2^{r^2}}{D_1^1\oplus D_1^{\hat{s}}}\,.
\ee

For $\TwoRep(\mathbb{G})$, the 1-form symmetry is generated by $D_1^{\hat{s}}$. 

For this symmetry, we need to keep track of both the local and the line order parameters summarized in \Cref{sec:SET-OP}. 
For example, $\text{TC}\oplus\text{Triv}$ has $n_0=2$ and $\vec n_1=(2,1)$, since the toric code vacuum has the identity and the line $\cL^s$ from $\Q_2^{[s]}$, which braids non-trivially with $D_1^{\hat{s}}$ \cite{Bhardwaj:2025piv}, while the trivial vacuum has only the identity line.

%for $\TwoRep(\mathbb{G})$ Symmetry.
\paragraf{Intrinsically Gapless SSB Phases.} 
A gapless phase is intrinsically gapless if every gapped phase to which it can be deformed has more spontaneous symmetry breaking \cite{Bhardwaj:2024qrf,Bhardwaj:2025jtf}. We measure the symmetry breaking by $[n_0,\vec n_1]$, as defined in \Cref{sec:SET-OP}. We will now argue that from algebras that realize igSSBs we can construct intrinsically mixed SSBs. 

Examples of igSSBs exist for the 
$\TwoRep(\mathbb{G})$, whose phases are obtained by gauging those of $D_4$ \cite{Bhardwaj:2025piv,Bhardwaj:2025jtf}. 

The two igSSBs are obtained from $A(\Z_2^s,1)$, where four $\Ising$ universes with $D_4$ symmetry after gauging become
\be
\Ising/\Z_2^{(0)}\boxplus\Ising/\Z_2^{(0)}\boxplus\Ising\,,
\ee
and  $A(K,\Z_2^s)$ which after gauging is 
\be
(\text{TC}\boxtimes\Ising)\boxplus\Ising/\Z_2^{(0)}\,.
\ee
See  \cite{Bhardwaj:2025jtf} for details. 
The gapped phases, to which these can be deformed are shown in \Cref{fig:Hasse2RepG},
including the numbers of order parameters $[n_0,\vec n_1]$. Each of these deformations increases $n_0$ or an entry of $\vec n_1$, so both gapless phases are igSSBs \cite{Bhardwaj:2025jtf}.

\paragraf{Intrinsically Mixed SSB.} 
The mixed state $\rho^{\TwoRep(\mathbb{G})}_\cA$ is obtained by replacing $\Ising$ with the maximally mixed physical boundary. %so each of its sectors comes from the same boundary of $\cZ(\TwoVec_{\Z_2})$ as the corresponding universe of the gapless phase. 
For $\rho^{\TwoRep(\mathbb{G})}_\cA$, the parameter $n_0$ is the number of local operators with long-range linear correlators, while $n_1^{(i)}$ is the number of line operators with non-vanishing linear expectation value in the ground state $i$. These values of $[n_0,\vec n_1]$ agree with those in the associated gapless phases. 

The $e$-decohered toric code (\Cref{ex:dTC}), which we denote by TC$_{(e)}$, has mixed topological order $\Rep(\Z_2)$. The theories for
\be\ba  
\rho^{\TwoRep(\mathbb{G})}_{A(\Z_2^s,1)} &=\text{TC}_{(e)}\oplus\text{TC}_{(e)}\oplus\text{Triv} \cr 
\rho^{\TwoRep(\mathbb{G})}_{A(K,\Z_2^s)} &= 
\text{TC}\oplus\text{TC}_{(e)}\,,
\ea\ee 
as summarized in \Cref{fig:Hasse2RepG}.

We now show that $\rho^{\TwoRep(\mathbb{G})}_\cA$ cannot be obtained by a strongly symmetric quantum channel from any pure gapped state with the same symmetry breaking pattern $[n_0,\vec n_1]$. The SymTFT $\cZ(\TwoVec_{D_4})$ is the same as for $D_4$ symmetry, and strongly symmetric channels are given by morphisms of condensable algebras (\Cref{sec_channel_graph_from_SymTFT}), which do not depend on $\Bsym$. A strongly symmetric channel $\rho^{\TwoRep(\mathbb{G})}_\cL\to\rho^{\TwoRep(\mathbb{G})}_\cA$ from a pure gapped state therefore corresponds to a morphism $\cA\to\cL$. The minimal pure gapped states with such a morphism are the gapped phases connected to $\cA$ in \Cref{fig:Hasse2RepG}, and each of them has more symmetry breaking than $\rho^{\TwoRep(\mathbb{G})}_\cA$. 
Therefore $\rho^{\TwoRep(\mathbb{G})}_{A(\Z_2^s,1)}$ and $\rho^{\TwoRep(\mathbb{G})}_{A(K,\Z_2^s)}$ are intrinsically mixed SSB phases (imSSB) with non-invertible $\TwoRep(\mathbb{G})$ symmetry.

%%%%%%%%%%%%%%%%%%%%%%%%%%%%%%%%%%%%%%%%%%%%%%%%%%%%%%%%%%%%%%%%%%%%%%%%%%%%%%
\section{Weakly Symmetric Quantum Channels for Group Symmetries}\label{sec_wk_channel}

So far we considered only strongly-symmetric quantum channels between mixed topological states.  The main point of this section is to explain that we can use our classification based on strongly-symmetric channels, and refine it to get a classification of  phases under weakly symmetric channels. However, we require a specialization to finite group $G$ 0-form symmetries.
%in $d+1$ spacetime dimensions.

We focus on the case where the microscopic symmetry is an invertible 0-form symmetry, described by a finite group $G$, possibly with an anomaly described by some anomaly data $\omega \in h^{d}(G)$, where $h^{d}(G)$ is an Abelian group that classifies the possible anomalies of $G$ in $d$ spacetime dimensions.

Now, let $S$ be a normal subgroup of $G$. The idea is to draw a relation between two different concepts of mixed state phases. We define $M_{G,S}$ to be the set of mixed-state phases defined with respect to channels which are only required to be {\bf strongly $S$-symmetric and weakly $G$-symmetric}. 
(We leave the dependence on spatial dimension $d$ and the anomaly class implicit). Thus, $M_{G,G}$ is the set of mixed state phases defined with respect to strongly $G$-symmetric channels (which is what we have been classifying until now). 
Thus, $M_{G,S}$ will be a quotient of $M_{G,G}$. We can also define a directed graph $\mathcal{G}_{G,S}$ whose edges correspond to phases which are connected by some strongly $S$-symmetric and weakly $G$-symmetric channel, and similarly for $\mathcal{G}_{G,G}$. Note that $\mathcal{G}_{G,G}$ is the channel graph we discussed before.

 Now, recall from \Cref{sec_SWSSB} that a mixed state topological phase $\alpha \in M_{G,G}$ is characterized in part by a subgroup $H_\alpha \leq G$ and a normal subgroup $N_\alpha \triangleleft H_\alpha$. $H_\alpha$ represents the residual symmetry after spontaneous symmetry breaking, while $N$ describes which elements of $H$ are strong symmetries. Note that these data are defined only up to conjugacy equivalence, i.e.\ we must identify $(H,N)$ with $(gHg^{-1}, g N g^{-1})$ for any $g \in G$.
 We say that $\alpha$ is {\bf $(G,S)$-activated} if $N_\alpha \leq S$. Since $S$ is a normal subgroup, this criterion does not depend on the choice of conjugacy class representative for $N_\alpha$.

What we will show is that for each $\alpha$, there is a way to construct a ``minimally $(G,S)$-activated'' phase ${\rm Act}_S(\alpha)$, with the following properties:
\begin{enumerate}
    \item ${\rm Act}_S(\alpha)$ is $(G,S)$-activated. \label{Dalpha_activated}
    \item ${\rm Act}_S(\alpha) = \alpha$ if and only if $\alpha$ is $(G,S)$-activated. \label{Dalpha_iff}
    \item There is a $(G,S)$-symmetric local channel from $\alpha$ to $\beta$ if and only if there is a strongly $G$-symmetric channel from ${\rm Act}_S(\alpha)$ to ${\rm Act}_S(\beta)$.
    \label{weakly_symmetric_channel}
    \item There is a  locally reversible $(G,S)$-symmetric channel from $\alpha$ to $\beta$ if and only if ${\rm Act}_S(\alpha) = {\rm Act}_S(\beta)$. \label{weakly_symmetric_lr_channel}
\end{enumerate}

%Using these properties, one can now readily construct the channel graph $\mathcal{G}_{G,S}$ for partially weakly symmetric channels. Specifically, this is the directed graph whose set of nodes $M_{G,S}$ is the set of mixed state topological phases defined with respect to equivalence by locally reversible $(G,S)$-symmetric channels, and whose edges represent connectivity by $(G,S)$-symmetric channels. If $S = G$ then this reduces to the channel graph for strongly symmetric channels which we have been considering in previous sections.

First observe that the properties \ref{Dalpha_activated} and \ref{Dalpha_iff} imply that $M_{G,S}$ is in one-to-one correspondence with the subset $\Gamma_{G,S} \subseteq M_{G,G}$ comprising those phases which are $(G,S)$-activated. To see this, first define the equivalence relation $\sim_{G,S}$ on $M_{G,G}$, according to which $\alpha \sim_{G,S} \beta$ if there is a locally reversible $(G,S)$-symmetric channel from $\alpha$ to $\beta$, which by property \ref{weakly_symmetric_lr_channel} is equivalent to saying that ${\rm Act}_S(\alpha) = {\rm Act}_S(\beta)$. Then by definition, 
\be 
M_{G,S} = M_{G,G} / \sim_{G,S}\,.
\ee 
From this it follows that ${\rm Act}_S$ induces a bijection $f : M_{G,S} \to \Gamma_{G,S}$.

Moreover, property \ref{weakly_symmetric_channel} shows that this bijection preserves the edge structure of the graph. That is, let $a,b \in M_{G,S}$. Then the graph $\mathcal{G}_{G,S}$ has an edge $a \to b$ if and only if $\mathcal{G}_{G,G}$ has an edge $f(a) \to f(b)$. 

In other words, what we have shown is that
\begin{quote}
    The directed graph $\mathcal{G}_{G,S}$ is isomorphic to the full subgraph of $\mathcal{G}_{G,G}$ induced by the subset of nodes $\Gamma_{G,S} \subseteq M_{G,G}$, corresponding to the $(G,S)$-activated phases.
\end{quote}
Therefore, there is no need to compute a whole new classification to describe phases under weakly symmetric channels; one just needs to identify which phases under strongly symmetric channels are $(G,S)$-activated.

\subsection{Minimally-activated Phases}

To construct the minimally $(G,S)$-activated phase and prove that it has the properties described in the previous subsection, we invoke the monoidal structure of mixed state phases. First observe that in the non-anomalous case, one can naturally endow $M_{G,G}$ with the structure of a \textbf{commutative monoid}, where the monoid operation, which we write as $\otimes$, corresponds to stacking. That is, given a state $\rho$ on some system that is strongly/weakly symmetric under a unitary symmetry representation $U(g)$ of $G$, and another state $\rho'$ that is strongly/weakly symmetric under $U'(g)$, one obtains a stacked state $\rho \otimes \rho'$ that is strongly/weakly symmetric under $U(g) \otimes U'(g)$. This induces a monoid structure on $M_{G,G}$. More generally, we can stack systems with $G$ anomalies, and the anomalies add.

Let $S \trianglelefteq G$ be a normal subgroup, and consider a lattice system with a regular  representation of $G/S$ on each lattice site, which we can view as a non-faithful representation of $G$. Then we can consider the maximally mixed state on this lattice system, which will define a weakly $G$-symmetric mixed state phase $e_S \in M_{G,G}$, with $H_{e_S} = G$ and $N_{e_S} = S$. Thus, this phase is $(G,S)$-activated according to the definition in the previous subsection.

Therefore, we define the {\bf minimal $(G,S)$-activation} map ${\rm Act}_S : M_{G,G} \to M_{G,G}$ according to
\be\label{eq:minimal_activation_stacking}
    {\rm Act}_S(\alpha) = \alpha \otimes e_S \,.
\ee
This also works in the anomalous case, since $e_S$ is defined to have trivial anomaly.

To prove that this map indeed has the properties \ref{Dalpha_activated}-
\ref{Dalpha_iff} described in the previous subsection, we assume the correctness of the classification proposed in Section \ref{sec:Proposal}.
In particular, we use the functor formulation of the classification described in  \Cref{sec_mixed_boundary}. Consider first the non-anomalous case. Recall that collapsing the first half of the mixed club sandwich, \Cref{MixedClubQuiche_2} and \Cref{FAdef}, turns a condensable algebra of a phase $\alpha$ into a tensor functor
\be
    \cF_{\alpha} : d\Vec_G \to \cD_\alpha
\label{eq:UVIRfunctor}
\ee
onto a (multi-)fusion $d$-category generated by the images $\cF_{\alpha}(g)$. According to \Cref{def:UnbrokenStrong} the unbroken strong symmetries are given by
\be
    g \in N_\alpha \quad \Longleftrightarrow \quad \Hom(\one, \cF_{\alpha}(g)) \neq 0. 
\ee
If $H_\alpha \neq G$ the unit splits as $\one = \bigoplus_i \one_i$ over the vacua and we must apply this vacuum by vacuum. For simplicity we will assume that $H_\alpha = G$ in what follows, but the arguments can easily be generalized.

Stacking two phases and restricting to the diagonal subgroup of $G\times G$ corresponds to $\cF_{\alpha \otimes \beta}(g) =\cF_{\alpha}(g) \boxtimes \cF_{\beta}(g)$, while the $e_S$ state simply corresponds to the quotient functor $d\Vec_G \to d\Vec_{G/S}$, $g \mapsto gS$. Hence, the minimally activated phase is
\be
    \cF_{{\rm Act}_S(\alpha)}(g) =\cF_{\alpha}(g) \boxtimes gS.
\ee

Property~\ref{Dalpha_activated} is now immediate since 
\be
\ba
    \Hom(\one \boxtimes &\one , \cF_{\alpha}(g) \boxtimes gS) \\
    &= \Hom(\one , \cF_{\alpha}(g)) \boxtimes \Hom(\one , gS) \\
\ea
\ee
which vanishes unless $g \in S$ and $g \in N_\alpha$; hence, $N_{\mathrm{Act}_S(\alpha)} = N_\alpha\cap S$, which in particular implies Property~\ref{Dalpha_activated}. 

Meanwhile, to prove Property \ref{Dalpha_iff}, note that it is sufficient to prove that if $\alpha$ is $(G,S)$-activated, then $\mathrm{Act}_S(\alpha) = \alpha$, since the converse follows from Property~\ref{Dalpha_activated}. That is, we need to show that $\cF_{\mathrm{Act}_S(\alpha)}$ is equivalent to $\cF_\alpha$. Indeed, 
\be
\ba
    \Hom(\cF_\alpha(g) &\boxtimes gS , \cF_\alpha(g') \boxtimes g'S) \\
    =&  \Hom(\cF_\alpha(g), \cF_\alpha(g') ) \boxtimes \Hom(gS, g'S)\\
    =&  \Hom(\cF_\alpha(g), \cF_\alpha(g') )
\ea
\ee
where in the last equality we used that, by invertibility of $\cF_\alpha(g)$, $ \Hom(\cF_\alpha(g), \cF_\alpha(g') ) = \Hom(\one , \cF_\alpha(g'g^{-1}))$ which is non-zero if and only if $g'g^{-1} \in N_\alpha$. Since $\alpha$ is $(G,S)$-activated this means that $gS = g'S$ (in which case $\Hom(gS, g'S)$ is trivial). Therefore, we can define an invertible functor $\cK : \cD_\alpha \to \cD_{\mathrm{Act}_S(\alpha)}$ such that $\cK \circ \cF_\alpha$ is naturally isomorphic to $\cF_{\mathrm{Act}_S(\alpha)}$, and in particular $\cK(\cF_\alpha(g)) \cong \cF_\alpha(g) \boxtimes gS$. This is sufficient to show that $\mathrm{Act}_S(\alpha) = \alpha$.

In the anomalous case, one replaces $d\Vec_G$ in \Cref{eq:UVIRfunctor} with an anomaly-twisted version, and we expect similar arguments to carry over.

Now, to prove Properties \ref{weakly_symmetric_channel} and \ref{weakly_symmetric_lr_channel} of the minimal activation map, we give a physical proof based on finite-depth channel circuits. Our main tool is the following result:

\begin{theorem}
Let $U_g$ be a unitary finite-dimensional representation of a finite group $G$, and let $\mathcal{E}$ be a channel that is weakly symmetric under $U_g$ for all $g$ and strongly symmetric under $U_h$ for all $h \in S$, where $S \triangleleft G$ is a normal subgroup. Let $W$ be the regular representation of $G/S$. Then there exists a channel $\widetilde{\mathcal{E}}$ such that $\widetilde{\mathcal{E}}(\rho \otimes \mathbb{I}) = \mathcal{E}(\rho) \otimes \mathbb{I}$ and $\widetilde{\mathcal{E}}$ is strongly symmetric under $U_g \otimes W_{\pi(g)}$ for all $g \in G$, where $\pi : G \to G/S$ is the projection map.

\begin{proof}
Let $K_a$ be a set of Kraus operators representing $\mathcal{E}$, so that
\begin{equation}
    \mathcal{E}(\rho) = \sum_a K_a \rho K_a^\dagger.
\end{equation}
We define $W_g$ to be the regular representation of $G/S$:
\begin{equation}
    W_g = \sum_{h \in G/S} \ket{gh} \bra{h},
\end{equation}
and we define
\begin{equation}
    \widetilde{\mathcal{E}}(\rho) = \sum_a \widetilde{K}_a \rho \widetilde{K}_a^{\dagger}.
\end{equation}
with
\begin{equation}
\widetilde{K}_a = \sum_{g \in G/S} U_{[g]} K_a U_{[g]}^\dagger \otimes \ket{g} \bra{g}.
\end{equation}
Here $[g]$ is a representative for the pre-image of $g \in G/S$ in $G$. It does not matter which one we choose because the strong symmetry means that $U_n K_a U_n^\dagger = K_a$ for all $n \in S$.
The new channel $\widetilde{\mathcal{E}}$ is strongly symmetric under $G$ because the Kraus operators are individually symmetric, since
\begin{align}
    & (U_g \otimes W_{\pi(g)}) \widetilde{K}_a (U_g \otimes W_{\pi(g)})^\dagger 
    \\ &= \sum_{h \in G/S} U_{g[h]} K_a U_{g[h]}^{\dagger} \ket{\pi(g)h} \bra{\pi(g)h} \\
    &= \sum_{h \in G/S} U_{[\pi(g)h]} K_a U_{[\pi(g)h]}^{\dagger} \ket{\pi(g)h} \bra{\pi(g)h} \\
    &= \widetilde{K}_a.
\end{align}
Moreover, the new channel is still trace-preserving because
\begin{align}
    \sum_a \widetilde{K}_a^\dagger \widetilde{K}_a &= \sum_a \sum_{g \in G/S} (U_{[g]} K_a^\dagger U_{[g]}^\dagger)(U_{[g]} K_a U_{[g]}^\dagger) \otimes \ket{g} \bra{g} \\
    &= \sum_{g \in G/S} U_{[g]} \left(\sum_a K_a^\dagger K_a \right) U_{[g]}^\dagger \otimes \ket{g} \bra{g} \\
    &= \mathbb{I}
\end{align}
using the fact that $\sum_a K_a^\dagger K_a = \mathbb{I}$.

Finally, we have that
\begin{align}
\widetilde{\mathcal{E}}(\rho \otimes \mathbb{I}) &= \sum_{a,g\in G/S} (U_{[g]} K_a U_{[g]}^\dagger \rho U_{[g]} K_a^\dagger U_{[g]}^\dagger) \otimes \ket{g} \bra{g} \\
&= \sum_g U_{[g]} \left(\sum_a K_a (U_{[g]}^\dagger \rho U_{[g]}) K_a^\dagger\right) U_{[g]}^\dagger \otimes \ket{g}\bra{g} \\
&= \sum_g U_{[g]} \mathcal{E}(U_{[g]}^\dagger \rho U_{[g]}) U_{[g]}^\dagger \otimes \ket{g} \bra{g} \\
&= \mathcal{E}(\rho) \otimes \mathbb{I},
\end{align}
since weak symmetry of $\mathcal{E}$ by definition means that $U_g \mathcal{E} (U_g^\dagger \rho U_g) U_g^\dagger = \mathcal{E}(\rho)$.
\end{proof}
\end{theorem}

Properties \ref{weakly_symmetric_channel} and \ref{weakly_symmetric_lr_channel} immediately follow from this theorem, simply by applying it gate by gate to a weakly symmetric finite depth channel circuit to convert it into a strongly symmetric circuit at the cost of introducing maximally mixed ancillas. As long as the action of the symmetry $U_g$ on the lattice is bounded-spread, the resulting gates will only have support larger than their original supports by a bounded amount, so locality and local reversibility will not be affected.

\subsection{The Monoid of Mixed Phases from Condensable Algebras}
Given our general proposal that mixed state phases are classified by condensable algebras in the corresponding SymTFT, one should be able to determine the monoid of $d$ spacetime dimensional mixed phases with symmetry $G$, denoted as $M^d_{G,G}$, directly from the classification of condensable algebras in $\cZ((d-1)\vc_G)$. This is one goal of this subsection. Furthermore, after obtaining the monoid $M^d_{G,G}$ in terms of the condensable algebras, we will be able to identify the algebras corresponding to the phases $e_S$, and calculate the activation map defined in \Cref{eq:minimal_activation_stacking}. From this we will then be able to obtain the sub-monoid $M_{G,S}^d$ of mixed phases under strongly $S$-symmetric and weakly $G$-symmetric (locally reversible) channels.

Since the theory of condensable algebras in topological orders in spacetime dimension $>4$ is still very much under development, we will restrict to 1+1d and 2+1d. The generalization to higher dimensions at the physics level of rigor is straightforward, and we will discuss it at the end.

\paragraf{Stacking and Double Cosets.}
Before turning to condensable algebras, let us determine what stacking does to the symmetry data $(H,N)$ of \Cref{sec_SWSSB}. Let $\alpha$ and $\alpha'$ be two mixed phases with data $(H,N)$ and $(H',N')$. The vacua of $\alpha$ form the $G$-set $G/H$, and those of $\alpha'$ form $G/H'$. The vacua of the stacked phase $\alpha\otimes\alpha'$ are pairs of vacua, i.e.\ the $G$-set $G/H\times G/H'$ with the diagonal $G$-action. This $G$-set is in general not transitive. Its orbits are labeled by the double cosets $[g]\in H\backslash G/H'$: writing $\cg{g}{H'}:=gH'g^{-1}$, the orbit of $(H, gH')$ is
\begin{equation}
    G\cdot(H,gH')\cong G/H_g\,,\qquad H_g:=H\cap \cg{g}{H'}\,.
\end{equation}
In the vacuum $(H,gH')$, a symmetry is an unbroken weak symmetry if it preserves both $H$ and $gH'$, and it is an unbroken strong symmetry if it is strong in both factors, i.e.\ if it lies in $N$ and in $\cg{g}{N'}$. Hence, with $N_g:=N\cap \cg{g}{N'}$,
\begin{equation}\label{eq_stacking_HN}
    \alpha\otimes\alpha'=\bigoplus_{[g]\in H\backslash G/H'} \big(\text{phase with data } (H_g,N_g)\big)\,.
\end{equation}
Note that $N_g$ is indeed normal in $H_g$, and that a different choice of representative of $[g]$ changes the data only by a conjugation in $G$.

In particular, the stacking of two indecomposable phases is in general \textbf{decomposable}, a typical example being the stacking of two SSB phases. On the SymTFT side, indecomposable phases correspond to connected condensable algebras, that is, algebras containing exactly one copy of the trivial object. A decomposable phase corresponds to a direct sum of connected condensable algebras. Since a separable commutative algebra decomposes uniquely into connected ones, we denote by $\CAlg^{\oplus}(\cZ(\C))$ the set of (isomorphism classes of) finite direct sums of condensable algebras in $\cZ(\C)$. A product on connected algebras extends to $\CAlg^{\oplus}(\cZ(\C))$ by distributivity over $\oplus$.

\paragraf{Monoid of $G$-Mixed Phases in 1+1d.}
Recall that a condensable algebra in $\cZ(\vc_G)$ is labeled as $\A(H,N,\eta,\epsilon)$, where $\eta\in Z^2(N,U(1))$ and $\epsilon: H\times N\to U(1)$ satisfy the conditions of \cite{davydov2009modular}. For $g\in G$ we write $\cg{g}{\eta}(n_1,n_2):=\eta(g^{-1}n_1g,g^{-1}n_2g)$ and $\cg{g}{\epsilon}(h,n):=\epsilon(g^{-1}hg,g^{-1}ng)$, which are data on $(\cg{g}{H},\cg{g}{N})$.
\begin{proposition}\label{prop_monoid_1d}
    The set $\CAlg^{\oplus}(\cZ(\vc_G))$ is a commutative monoid with product
    \begin{align}
        \begin{aligned}
             &\A(H,N, \eta, \epsilon)\ast \A(H',N', \eta', \epsilon')\\
             &:=\bigoplus_{[g]\in H\backslash G/H'} \A\big(H_g,\, N_g,\, \eta\cdot \cg{g}{\eta'},\, \epsilon\cdot \cg{g}{\epsilon'}\big)\,,
        \end{aligned}\label{eq_stacking_product}
    \end{align}
    where $H_g=H\cap \cg{g}{H'}$ and $N_g=N\cap \cg{g}{N'}$ as in \Cref{eq_stacking_HN}, $\eta\cdot \cg{g}{\eta'}$ is restricted to $N_g$, and $\epsilon\cdot \cg{g}{\epsilon'}$ is restricted to $H_g\times N_g$. The unit is $\A(G,G,1,1)$, the trivial strongly symmetric phase.
\end{proposition}
\begin{proof}
    The defining conditions on $(\eta,\epsilon)$ are multiplicative and are preserved by restriction to a pair $N''\lhd H''$ with $N''\leq N$, $H''\leq H$, so each summand is a condensable algebra. Changing the representative of $[g]$ changes the corresponding summand by a conjugation in $G$, and changing the representatives of $(H,N,\eta,\epsilon)$ and $(H',N',\eta',\epsilon')$ within their conjugacy classes only permutes the summands up to conjugation, so the product is well defined on isomorphism classes.

    For associativity and commutativity, it is convenient to repackage an element of $\CAlg^{\oplus}(\cZ(\vc_G))$ as a finite $G$-set $X$ together with a $G$-equivariant assignment $x\mapsto (N_x,\eta_x,\epsilon_x)$ with $N_x\lhd \mathrm{Stab}(x)$; a connected algebra $\A(H,N,\eta,\epsilon)$ corresponds to $X=G/H$ with the data $(N,\eta,\epsilon)$ at the point $H$. In these terms \Cref{eq_stacking_product} is the Cartesian product $X\times X'$ with the pointwise product of the data, restricted to $\mathrm{Stab}(x,x')=\mathrm{Stab}(x)\cap\mathrm{Stab}(x')$, and decomposed into $G$-orbits as in \Cref{eq_stacking_HN}. Associativity and commutativity then follow from those of the Cartesian product of $G$-sets and of the pointwise product. The unit is the one-point $G$-set with data $(G,1,1)$.
\end{proof}
In fact, $\CAlg^{\oplus}(\cZ(\vc_G))$ is a commutative semiring under $\oplus$ and $\ast$. The product \Cref{eq_stacking_product} has the expected physical interpretation: the vacua of the stacked phase are pairs of vacua, the unbroken strong symmetries are those that are strong in both factors, and the SPT data $\eta$ as well as the charges $\epsilon$ of the endpoint operators multiply, since the endpoint operators of the stacked phase are $\cO_n\otimes\cO'_n$.

\begin{example}
    [The idempotents $e_S$]
Let $S\lhd G$ be a normal subgroup, and take the condensable algebra
\be
\label{eg_idempotents}
\A(G,S,1,1)\,.
\ee
There is a single double coset $G\backslash G/G$, and $\cg{g}{S}=S$, so the product \Cref{eq_stacking_product} gives $\A(G,S,1,1)\ast \A(G,S,1,1)=\A(G,S,1,1)$. Hence this is an idempotent, and we identify it with the minimally $(G,S)$-activated mixed phase $e_S$. It is a $G$-to-$S$ SWSSB phase. For $S=G$ it is the unit of the monoid, and for $S=1$ it is the trivial algebra $\A(G,1,1,1)=\ut$, describing the maximally mixed state.
\end{example}

Now using the product given in \Cref{eq_stacking_product} and the identification of the idempotent above, we calculate the activation map. Since $G\backslash G/H$ is a single double coset, we find
\begin{align}
    \begin{aligned}
         {\rm Act}_S(\A(H,N,\eta, \epsilon))&:=   e_S\ast \A(H,N, \eta, \epsilon)\\
         &=\A\big(H, N\cap S, \eta|_{N\cap S},\\
         &\qquad\quad \epsilon|_{H\times (N\cap S)}\big)\,.
    \end{aligned}
\end{align}
Notice that the activation map maps indecomposable phases to indecomposable phases. It leaves the unbroken weak symmetry $H$ unchanged and reduces the unbroken strong symmetry to $N\cap S$, and ${\rm Act}_S(\A)=\A$ if and only if $N\leq S$, in agreement with Properties \ref{Dalpha_activated} and \ref{Dalpha_iff}. In particular, for $S=1$, we have ${\rm Act}_1(\A(H,N,\eta,\epsilon))=\A(H,1,1,1)$: under weakly $G$-symmetric locally reversible channels, 1+1d mixed phases are classified by the unbroken weak symmetry $H\leq G$ up to conjugation.

\paragraf{Monoid of $G$-Mixed Phases in 2+1d.}
We now move on to 2+1d. As discussed in \Cref{sec:TwoVecG}, condensable algebras in the SymTFT $\cZ(2\vc_G)$ are labeled as $\A(H,N,\B)$, where $H\leq G$ and $\B$ is an $H$-crossed braided fusion category supported on $N\lhd H$. We need three operations on crossed braided fusion categories:
\begin{itemize}
    \item \emph{Restriction.} For $K\leq H$, the restriction $\B|_K:=\bigoplus_{k\in K}\B_k$, with the $H$-action and crossed braiding restricted to $K$, is a $K$-crossed braided fusion category supported on $N\cap K$.
    \item \emph{Conjugation.} For $g\in G$, $\cg{g}{\B}$ denotes the $\cg{g}{H}$-crossed braided fusion category with $(\cg{g}{\B})_x:=\B_{g^{-1}xg}$, and action and crossed braiding transported along the isomorphism $H\to\cg{g}{H}$, $h\mapsto ghg^{-1}$. It is supported on $\cg{g}{N}$.
    \item \emph{Diagonal product.} For two $K$-crossed braided fusion categories $\B_1,\B_2$, we define
    \begin{equation}
        \B_1\ast \B_2:=(\B_1\boxtimes\B_2)|_{K_\diag}=\bigoplus_{k\in K}(\B_1)_k\boxtimes(\B_2)_k\,,\label{eq_stacking_product_2}
    \end{equation}
    where $\B_1\boxtimes\B_2$ is a $(K\times K)$-crossed braided fusion category and $K_\diag\cong K$ is the diagonal subgroup. Being a restriction, $\B_1\ast\B_2$ is again a $K$-crossed braided fusion category. If $\B_{1/2}$ is supported on $N_{1/2}$, then $\B_1\ast\B_2$ is supported on $N_1\cap N_2$.
\end{itemize}
\begin{proposition}\label{prop_monoid_2d}
    The set $\CAlg^{\oplus}(\cZ(2\vc_G))$ is a commutative monoid with product
    \begin{align}
        \begin{aligned}
            &\A(H,N,\B)\ast \A(H',N', \B')\\
            &:=\bigoplus_{[g]\in H\backslash G/H'} \A\big(H_g,\, N_g,\, \B|_{H_g}\ast \cg{g}{\B'}|_{H_g}\big)\,,
        \end{aligned}\label{eq_stacking_product_2d}
    \end{align}
    where $H_g=H\cap \cg{g}{H'}$ and $N_g=N\cap \cg{g}{N'}$ as in \Cref{eq_stacking_HN}.
    The unit is $\A(G,G,\vc_G)$, where $\vc_G$ carries the conjugation $G$-action and trivial crossed braiding, describing the trivial strongly symmetric phase.
\end{proposition}
\begin{proof}
    By the operations above, each summand is an $H_g$-crossed braided fusion category supported on $N_g$, hence defines a condensable algebra. As in 1+1d, a different choice of representatives only permutes the summands up to conjugation in $G$. Associativity and commutativity follow as in the proof of \Cref{prop_monoid_1d}, by viewing an element of $\CAlg^{\oplus}(\cZ(2\vc_G))$ as a finite $G$-set $X$ with a $G$-equivariant assignment of a $\mathrm{Stab}(x)$-crossed braided fusion category $\B_x$ to each $x\in X$; the product is the Cartesian product with $\B_{(x,x')}=\B_x|_{\mathrm{Stab}(x,x')}\ast\B_{x'}|_{\mathrm{Stab}(x,x')}$. On the level of the categories, commutativity is implemented by the swap $(\B_1)_k\boxtimes (\B_2)_k\to (\B_2)_k\boxtimes (\B_1)_k$, $x\boxtimes y\mapsto y\boxtimes x$, and associativity by the associativity of $\boxtimes$.
\end{proof}
\begin{example}
    [The idempotent $e_S$] Let $S\lhd G$ be a normal subgroup, and regard $\vc_S$ as a $G$-crossed braided fusion category supported on $S$, with $G$ acting by conjugation and trivial crossed braiding. It is clear from \Cref{eq_stacking_product_2d} that
    \begin{equation}
        \A(G,S,\vc_S)\ast \A(G,S,\vc_S)=\A(G,S,\vc_S)\,.
    \end{equation}
    Hence this defines an idempotent in the commutative monoid of condensable algebras, and we identify it with the minimally $(G,S)$-activated phase $e_S$.
\end{example}
\begin{definition}
    Let $\B=\bigoplus_{h\in H}\B_h$ be an $H$-crossed braided fusion category supported on $N\lhd H$, and let $S\lhd G$ be a normal subgroup. The restriction
    \begin{equation}
        r^S(\B):=\B|_{H\cap S}=\bigoplus_{h\in H\cap S} \B_h\,,
    \end{equation}
    with the full $H$-action, is again an $H$-crossed braided fusion category, supported on $N\cap S$.
\end{definition}
\begin{example}
    [Activation map]
    Since $G\backslash G/H$ is a single double coset, stacking with the idempotent $e_S$ gives
    \begin{equation}
    \begin{aligned}
        {\rm Act}_S(\A(H,N,\B))&=e_S\ast \A(H,N,\B)\\
        &=\A\big(H,N\cap S,r^S(\B)\big)\,.
    \end{aligned}
    \end{equation}
    As in 1+1d, the effect of stacking with $e_S$ is to delete all flux sectors outside of $S$, and leave the remaining ones unchanged.
\end{example}
\begin{corollary}
    Let $\A(H_1,N_1,\B_1)$ and $\A(H_2,N_2,\B_2)$ be two mixed phases in 2+1d with $G$ symmetry, and let $S\lhd G$. They are related by a locally reversible quantum channel that is strongly $S$-symmetric and weakly $G$-symmetric if and only if there is $g\in G$ such that
    \begin{equation}
        H_2=\cg{g}{H_1}\,,\qquad r^S(\B_2)\cong \cg{g}{r^S(\B_1)}
    \end{equation}
    as $H_2$-crossed braided fusion categories.

    In particular, they are related by a weakly $G$-symmetric locally reversible quantum channel if and only if, up to conjugation, $H_1=H_2=:H$ and their underlying mixed topological orders agree as braided fusion categories with $H$-action:
    \begin{equation}
        (\B_1)_e\cong (\B_2)_e\,.
    \end{equation}
    \qed
\end{corollary}
\begin{corollary}
   Mixed $G$-SETs in 2+1d under the weakly symmetric locally reversible quantum channel equivalence relation are classified by pairs $(H,\cc{C})$, where $H\leq G$ is a subgroup up to conjugation and $\cc{C}$ is a braided fusion category with a braided $H$-action. \qed
\end{corollary}
Indeed, every such pair is realized by the condensable algebra $\A(H,1,\cc{C})$, where $\cc{C}$ is viewed as an $H$-crossed braided fusion category supported on the trivial subgroup. This agrees with our physical intuition. For example, we know that for a weak $G$-symmetry (that is not strong at all), there is no notion of a $G$-SPT. Indeed for a strong $G$ symmetry, the $G$-SPT data enters the $G$-crossed braided fusion category as the twist of the $G$-graded extension and lives in $H^3(G,U(1))$. But under a weakly $G$-symmetric locally reversible channel, only the trivial component of the $G$-crossed braided fusion category remains invariant, and the twist data in $H^3(G,U(1))$ is lost. On the other hand, the unbroken weak symmetry $H$ cannot be changed by weakly symmetric locally reversible channels.

\paragraf{Higher dimension generalization.}
The discussions above can be generalized to higher dimensions. Although there is not yet a fully rigorous theory of condensable algebras in higher dimensions, physical intuition tells us some expected properties of them. In particular, for the $(d+1)$ spacetime dimensional untwisted discrete $G$ gauge theory $\cZ((d-1)\vc_G)$, which is the SymTFT for $d$ spacetime dimensional phases with $G$ symmetry, we expect condensable algebras to be classified by triples $(H,N,\e{B})$, where $H\leq G$ is a subgroup and $\e{B}=\oplus_{h\in H} \e{B}_h$ is some notion of $H$-crossed braided fusion $(d-2)$-category supported on $N\lhd H$. The restriction $\e{B}|_K$ to a subgroup $K\leq H$ and the conjugation $\cg{g}{\e{B}}$ are defined as in 2+1d, and for two $K$-crossed braided fusion $(d-2)$-categories $\e{B}_1, \e{B}_2$, we expect the diagonal
\begin{equation}
 \e{B}_1\ast \e{B}_2:=   \bigoplus_{k\in K} (\e{B}_1)_k\boxtimes (\e{B}_2)_k
\end{equation}
to be another $K$-crossed braided fusion $(d-2)$-category. We then make the following assertion without a proof.
\begin{proposal}
   Condensable algebras in the $(d+1)$-dimensional topological order $\cZ((d-1)\vc_G)$ are classified by triples $(H,N, \e{B})$, where $H\leq G$ is a subgroup up to conjugation and $\e{B}$ is an $H$-crossed braided fusion $(d-2)$-category supported on $N\lhd H$. The product
   \begin{equation}
   \begin{aligned}
       &\A(H, N, \e{B})\ast \A(H',N', \e{B}')\\
       &:=\bigoplus_{[g]\in H\backslash G/H'}\A\big(H_g,\, N_g,\, \e{B}|_{H_g}\ast \cg{g}{\e{B}'}|_{H_g}\big)\,,
   \end{aligned}
   \end{equation}
   with $H_g=H\cap \cg{g}{H'}$ and $N_g=N\cap \cg{g}{N'}$,
   makes the set of finite direct sums of condensable algebras into a commutative monoid, which is the same as the commutative monoid $M^d_{G,G}$ of $d$ spacetime dimensional mixed state phases with $G$ symmetry.
\end{proposal}
\begin{example}
    [The idempotent $e_S$] Let $S\lhd G$, and take $\A(G,S,(d-2)\vc_S)$, where $(d-2)\vc_S$ is regarded as a $G$-crossed braided fusion $(d-2)$-category supported on $S$, with $G$ acting by conjugation. Then we have $\A(G,S, (d-2)\vc_S)\ast \A(G,S, (d-2)\vc_S)=\A(G,S, (d-2)\vc_S)$, hence this is identified with the idempotent $e_S$.
\end{example}
\begin{example}
    [Activation map]
    We have
    \begin{equation}
     \begin{aligned}
     \mathrm{Act}_S(\A(H,N, \e{B}))&= e_S\ast \A(H,N, \e{B})\\
     &=\A\big(H,N\cap S, \e{B}|_{H\cap S}\big)\,.
     \end{aligned}
    \end{equation}
\end{example}
\begin{corollary}
       Mixed $G$-SETs in $d$ spacetime dimensions under the weakly symmetric locally reversible quantum channel equivalence relation are classified by pairs $(H,\e{C})$, where $H\leq G$ is a subgroup up to conjugation and $\e{C}$ is a braided fusion $(d-2)$-category with a braided $H$-action. \qed
\end{corollary}

\section{Conclusions and Outlook}
\label{sec:Conclusions}

We have proposed that mixed-state topological phases with symmetry $\cC$ in any dimension are classified by condensable algebras $\cA$ in the SymTFT $\cZ(\cC)$.  
This data defines a so-called mixed club sandwich, where the physical boundary is given by the maximally decohered boundary condition. 

An important observation is that condensable algebras not only classify topological mixed phases, but also the so-called topological skeletons of gapless phases, resulting in a one-to-one correspondence detailed in \Cref{ProposalIntro}. The characterization through condensable algebras facilitates many interesting organizational structures for mixed topological phases. E.g. the pre-order on condensable algebras induces a 
channel pre-order of mixed phases under strongly-symmetric quantum channels. The classification of mixed phases based on weakly symmetric quantum channels for group symmetries is also derived as a consequence of our classification under strongly symmetric ones.

We apply this general proposal in 1+1d and 2+1d, where we recover known results on mixed phases with categorical symmetries as well as mixed TOs, and generalize the classification to mixed SETs, with any non-invertible symmetry in 2+1d. 

There are many interesting open questions. We now briefly mention some obvious ones: 

\paragraf{Definition of Mixed Phases.} We have not adopted a microscopic definition of a mixed-state phase. 
Two-way connectivity is too coarse, as it identifies the $e$-decohered toric code with the trivial phase. Whether local reversibility gives a suitable equivalence relation remains to be shown. In this paper we make an alternative proposal that seems to be consistent with the physical intuition, and it would be important to understand its microscopic implementation.

\paragraf{Higher Dimensions.} The theory of condensable algebras in fusion higher categories is not yet fully rigorous beyond 2+1d. 
We expect that for group-theoretical symmetries, i.e. symmetries that are gauge-related to finite group 0-form symmetries, the analysis will be similar to the one we have provided in 2+1d. However it is known that in higher dimensions in particular 3+1d  and 5+1d  there are non-group-theoretical symmetries, for which the classification will require more in depth analysis  see for some relevant work along these lines realizing these symmetries in the SymTFT \cite{Kaidi:2022cpf, Bhardwaj:2024xcx, Kobayashi:2026lgd, Lawrie:2023tdz, Apruzzi:2024cty}.

\paragraf{Weakly Symmetric Channels for Non-Invertible Symmetries.} 
For non-invertible symmetries the system-bath interpretation of a weakly symmetric channel does not apply, since the diagonal action on system and bath does not close under fusion. A definition of weakly symmetric channels in this case, and the corresponding classification is an important open question. 

\paragraf{Gapless Phases and Lattice Models.} 
On the gapless side, algebra morphisms give necessary conditions for renormalization group flows between topological skeletons, and the relation between a gapless state and the mixed state obtained by putting the physical boundary at finite temperature. 
Including emergent, often continuous, symmetries requires going beyond fusion higher-categories, for which there are SymTFTs. 
Finally, every mixed phase in our classification admits a lattice realization, which is the 3+1d Walker-Wang model for $\cZ(\cC)$. Realizing the interface with the reduced TO $\cZ(\cC)/\cA$ and the maximally decohered boundary on the lattice would provide a 
complementary check of our proposal.

\begin{acknowledgments}
We thank Meng Cheng, Xiang Li, Marvin Qi, Linqian Wu, Carolyn Zhang for helpful discussions.
We thank Nick Jones and Abhishodh Prakash for organizing the workshop ``Topological Families'', where this collaboration started. 
The work of SSN, AW and RW  is supported by the UKRI Frontier Research Grant, underwriting the ERC Advanced Grant ``Generalized Symmetries in Quantum Field Theory and Quantum Gravity”.
Research at Perimeter Institute is supported in part by the Government of Canada through the Department of Innovation, Science and Economic Development and by the Province of Ontario through the Ministry of Colleges, Universities and Research Excellence. This work was supported in part by the Natural Sciences and Engineering Research Council (NSERC) of Canada, grant numbers RGPIN-2023-03467 and RGPIN-2020-04688.

\paragraf{Use of AI.} We acknowledge use of Claude Code (Fable 5.2, Opus 5.5) and ChatGPT Astra 6.2 and 6.1 Sol, for improvement of arguments and writing assistance, and help with drawing figures. 
The authors verified all AI-assisted output, and take full responsibility for all results in the manuscript. 

\end{acknowledgments}

\appendix 

\section{Maximally Decohered State on the Anyon Chain}\label{app_anyon_chain}

In this appendix we make the lattice realization of the maximally decohered boundary $\fL_{\text{md}}$ of \Cref{sec_mixed_boundary} explicit in 1+1d, where the symmetry is a fusion 1-category $\C$ and the SymTFT is $\cZ(\C)$. We show that, after introducing a UV cutoff, the sandwich
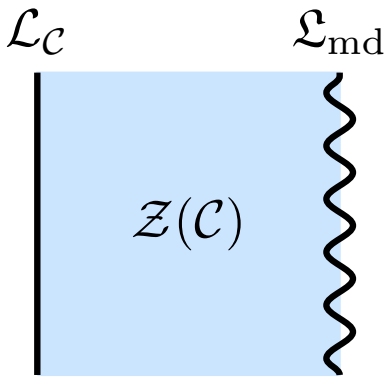
\be
\begin{split}
\begin{tikzpicture}
\begin{scope}[shift={(0,0)}]
\draw [SymTFTColores, fill= SymTFTColores, opacity = 0.2]
(0,0) -- (0,2) -- (2,2) -- (2,0) -- (0,0) ;
\draw [very thick] (0,0) -- (0,2) ;
\draw [very thick, snake it] (2,0) -- (2,2) ;
\node at  (1,1)  {$\cZ(\cC)$} ;
\node[above] at (0,2) {$\cL_{\cC}$};
\node[above] at (2,2) {$\fL_{\text{md}}$};
\end{scope}
\end{tikzpicture}
\end{split}
\ee
compactifies to the maximally mixed state of an anyon chain with faithful $\C$-action. This is the 1+1d instance of the defining relation $\C\boxtimes_{\cZ(\C)}\fL_{\text{md}}\simeq\ut_{\cc{H}^{d-1}}$ of \Cref{sec_mixed_boundary}. We then explain in which sense this ``maximally mixed state'' makes sense in the thermodynamic limit: it is the unique tracial state on the algebra of local operators of the anyon chain, and the weakly symmetric and the SWSSB versions of the construction give the same state.

\paragraf{Anyon chain from the defect ensemble.}
Following \Cref{eq_defect_ensumble}, we start with the canonical $\C$-boundary on the right, and insert a configuration of $\C$-defects $a_1,\dots,a_L\in\Irr(\C)$ at the sites of a lattice with spacing set by the UV cutoff:
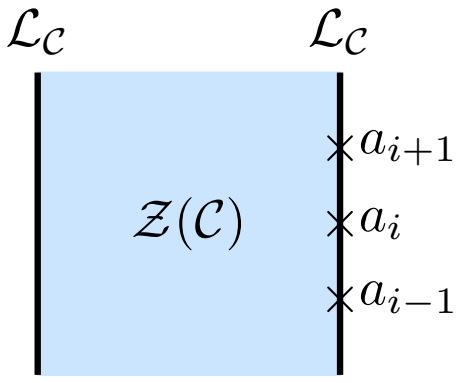
\be
\begin{split}
\begin{tikzpicture}
\begin{scope}[shift={(0,0)}]
\draw [SymTFTColores, fill= SymTFTColores, opacity = 0.2]
(0,0) -- (0,2) -- (2,2) -- (2,0) -- (0,0) ;
\draw [very thick] (0,0) -- (0,2) ;
\draw [very thick] (2,0) -- (2,2) ;
\node at  (1,1)  {$\cZ(\cC)$} ;
\node[above] at (0,2) {$\cL_{\cC}$};
\node[above] at (2,2) {$\cL_\C$};
\node at (2,0.5) {$\times$};
\node at (2,1) {$\times$};
\node at (2,1.5) {$\times$};
\node[right] at (2,0.5){$a_{i-1}$};
\node[right] at (2,1){$a_i$};
\node[right] at (2,1.5){$a_{i+1}$};
\end{scope}
\end{tikzpicture}
\end{split}
\ee
Without the defects, the interval compactification is the 2d TFT with $\C$-symmetry given by the regular $\C$-module, i.e.\ the fully $\C$-SSB phase. Its underlying TFT is the multi-fusion category $\End(\C)$, whose unit decomposes as $\ut=\bigoplus_{x\in\Irr(\C)}\ut_x$ over the vacua labeled by the simple objects of $\C$, and the defects on the right boundary act through the tensor functor
\begin{equation}
    T: \C\to \End(\C),\quad T(a)=-\otimes a.
\end{equation}
A fusion history of the defect configuration on a circle is a morphism in $\Hom_{\End(\C)}(\ut, T(a_1)\cdots T(a_L))$, so the boundary Hilbert space spanned by all defect configurations and fusion histories is
\begin{equation}\label{eq_anyon_chain_H}
\begin{aligned}
    \cc{H}_L&=\bigoplus_{\{a_i\in \Irr(\C)\}}    \Hom_{\End(\C)}\big(\ut, T(a_1)\cdots T(a_L)\big)\\
    &\cong \bigoplus_{\{a_i\},\{x_i\}}\ \bigotimes_{i=1}^L \Hom_\C(x_i, x_{i-1}\otimes a_i)\,,
\end{aligned}
\end{equation}
with periodic identification $x_L=x_0$. A basis vector is thus a closed path of vacuum labels $x_i\in\Irr(\C)$ on the links, with a defect $a_i$ and a fusion vertex $x_{i-1}\otimes a_i\to x_i$ on each site. This is precisely the state space of an anyon chain with input fusion category $\C$ \cite{Feiguin:2006ydp, Aasen:2020jwb}. The symmetry operators $D_b$, $b\in\C$, of the left boundary $\cL_\C$ act by fusing $b$ into all vacuum labels $x_i$, with matrix elements given by the $F$-symbols of $\C$, and this action is faithful.

By definition, the maximally decohered boundary is the incoherent sum \Cref{eq_defect_ensumble} over a basis of this space. Hence the sandwich compactifies to the maximally mixed state
\begin{equation}
    \cL_\C\boxtimes_{\cZ(\C)}\fL_{\text{md}}=\frac{\ut_{\cc{H}_L}}{\dim\cc{H}_L}\,,
\end{equation}
which commutes with all $D_b$ and is therefore weakly $\C$-symmetric in the sense of \Cref{eq_state_wk}. As a mixed phase it is the weakly $\C$-symmetric trivial phase, corresponding to the trivial condensable algebra $\A=\ut\in\cZ(\C)$. This illustrates a general principle: in the SymTFT construction for mixed phases, the maximally decohered physical boundary alone always describes the weakly symmetric trivial phase, or equivalently the fully SWSSB phase.

\paragraf{Strongly symmetric version.}
In the strong symmetry interpretation, we instead take the maximally mixed state $\ut_0$ on the charge-neutral sector $\cc{H}_{L,0}\subset\cc{H}_L$ of \Cref{sec_mixed_boundary}. The projector onto $\cc{H}_{L,0}$ is
\begin{equation}
    E=\frac{1}{\dim(\C)}\sum_{a\in \Irr(\C)} d_a D_a\,,\qquad \dim(\C)=\sum_{a\in\Irr(\C)}d_a^2\,,
\end{equation}
where $d_a$ is the quantum dimension of $a$. It satisfies $E^2=E$ and
\begin{equation}
    D_aE=ED_a=d_aE,
\end{equation}
so $\ut_0=E/\Tr(E)$ is strongly $\C$-symmetric and undergoes $\C$-SWSSB. In terms of the defect ensemble, $\ut_0$ is obtained by restricting the sum in \Cref{eq_defect_ensumble} to the charge-neutral configurations. In finite volume $\ut_0$ and $\ut_{\cc{H}_L}/\dim\cc{H}_L$ are different states, but they differ only by the global operators $D_a$. We now make precise the sense in which they agree in the thermodynamic limit.

\paragraf{The maximally mixed state in the thermodynamic limit.}
In infinite volume there is no Hilbert space with a normalizable identity operator, and following \Cref{sec_SWSSB} a state is instead specified by the expectation values of local operators, i.e.\ it is a positive normalized linear functional on the algebra of local operators. For the anyon chain this algebra is defined as follows. For an interval $I=\{i,\dots,j\}$ of sites, let $P_I(x,y)$ be the space of open paths on $I$ from the vacuum label $x_{i-1}=x$ to $x_j=y$, defined as in \Cref{eq_anyon_chain_H}. The operators supported on $I$ are those acting on the labels and fusion vertices inside $I$, conditioned on the labels at the ends of $I$:
\begin{equation}
    \cc{A}_I=\bigoplus_{x,y\in\Irr(\C)}\End\big(P_I(x,y)\big)\,.
\end{equation}
This includes both $\C$-symmetric operators and charged ones, such as the projectors onto a given vacuum label $x_k$. For $I\subset J$ there is a unital inclusion $\cc{A}_I\hookrightarrow\cc{A}_J$, and for a ring of length $L>|I|$ the algebra $\cc{A}_I$ acts on $\cc{H}_L$. The quasi-local algebra $\cc{A}$ is the norm closure of $\bigcup_I\cc{A}_I$. It is an approximately finite-dimensional (AF) $C^*$-algebra, whose inclusions are governed by the one-site matrix
\begin{equation}
    M_{xy}=\dim P_{\{i\}}(x,y)=\sum_{a\in\Irr(\C)}N_{xa}^y\,,
\end{equation}
that is, the fusion matrix of $R=\bigoplus_{a\in\Irr(\C)}a$. All entries of $M$ are positive, and its Perron-Frobenius eigenvector is $(d_x)_{x\in\Irr(\C)}$ with eigenvalue $d_R=\sum_a d_a$.

We define the \textbf{maximally mixed state} in infinite volume to be a \textbf{tracial state} on $\cc{A}$, that is, a state $\tau$ satisfying
\begin{equation}
    \tau(\cc{O}\cc{O}')=\tau(\cc{O}'\cc{O})\,,\qquad \forall\, \cc{O},\cc{O}'\in\cc{A}\,.
\end{equation}
Physically, tracial states are precisely the KMS states at infinite temperature, $\beta=0$, for any local Hamiltonian. For the anyon chain the tracial state exists and is unique. Indeed, a tracial state restricted to $\cc{A}_I$ is determined by one weight $w_I(x,y)$ per block $\End(P_I(x,y))$, and compatibility with the inclusion $\cc{A}_I\hookrightarrow\cc{A}_{I'}$, where $I'$ extends $I$ by one site on each side, requires $w_I(x,y)=\sum_{x',y'}M_{x'x}M_{yy'}w_{I'}(x',y')$. Since $M$ has positive entries, the Perron-Frobenius theorem implies that the unique positive normalized solution is \cite{Effros:1981}
\begin{equation}\label{eq_tracial_state}
    \tau(\cc{O})=\sum_{x,y\in\Irr(\C)}\frac{d_xd_y}{\dim(\C)\, d_R^{|I|}}\,\Tr_{P_I(x,y)}(\cc{O})
\end{equation}
for $\cc{O}\in\cc{A}_I$.
For example, the probability that a given link carries the vacuum label $x$ is $d_x^2/\dim(\C)$.

The finite-volume maximally mixed states converge to $\tau$. For $\cc{O}\in\cc{A}_I$ on a ring of length $L$, the complement of $I$ contributes $(M^{L-|I|})_{yx}$ paths for each pair of end labels, so
\begin{equation}
    \begin{aligned}
    \frac{\Tr_{\cc{H}_L}(\cc{O})}{\dim\cc{H}_L}&=\sum_{x,y}\frac{(M^{L-|I|})_{yx}}{\Tr(M^L)}\Tr_{P_I(x,y)}(\cc{O})\\
    &\xrightarrow{L\to\infty}\ \tau(\cc{O})\,,
    \end{aligned}
\end{equation}
since $M^n/d_R^n$ converges to the projector onto the Perron-Frobenius eigenvector. The charge-neutral states $\ut_0$ converge to the same tracial state, $\Tr(E\cc{O})/\Tr(E)\to\tau(\cc{O})$. For $\C=\vc_G$ this is immediate, since $D_g$ shifts every vacuum label, $x_k\mapsto gx_k$, so that $\Tr_{\cc{H}_L}(D_g\cc{O})=0$ for $g\neq 1$ as soon as $L>|I|$; for non-invertible $\C$ it can be checked directly, e.g.\ for the Fibonacci category. This is the precise version of the statement in \Cref{sec_SWSSB} that the weakly symmetric state and the SWSSB state are locally indistinguishable: in infinite volume they are literally the same state $\tau$ on $\cc{A}$.

Several properties of the mixed phase are manifest from this description. First, for an invertible symmetry, conjugation by $D_g$ preserves locality and defines an automorphism $\alpha_g$ of $\cc{A}$. Since $\tau\circ\alpha_g$ is again tracial, uniqueness gives $\tau\circ\alpha_g=\tau$, so $\tau$ is weakly symmetric in infinite volume. Second, since $\tau$ is the unique tracial state on a simple AF algebra, it is a factor state, whose GNS representation generates the hyperfinite $\mathrm{II}_1$ factor. In particular $\tau$ has no long-range order: although the underlying TFT $\End(\C)$ of the sandwich without defects is fully SSB, the vacuum labels $x_i$ are completely randomized by the decohered defects, consistent with $\tau$ describing the weakly symmetric trivial phase with a unique vacuum.
\section{Comparing Notions of Topological Skeleton}\label{app: skeleton}
Here we compare the notion of topological skeleton used in this paper with that used in \cite{Kong:2020iek,Kong:2021ups,Kong:2022hjj}. Physically, the difference lies in whether we choose to capture the emergent (non-emanant) symmetries of a gapless phase.

To see the difference clearly, let us restrict to 1+1d gapless phases described by rational conformal field theories (RCFT). Then in the framework of \cite{Kong:2020iek,Kong:2021ups,Kong:2022hjj}, such a phase with fusion category symmetry $\C$ is characterized by the triple $(\cc{V}, \cc{P}, \phi)$:
\begin{itemize}
    \item $\cc{V}$ is a  unitary rational full field algebra (a full VOA). 
    \item $\cc{P}$ is a fusion category enriched in $\cZ(\C)$, i.e., a 1+1d domain wall whose left hand side is $\cZ(\C)$. The right hand side is then $\cZ(\cD)$ satisfying $\cZ(\cc{P})\simeq \cZ(\C)\boxtimes \overline{\cZ(\D)}$. 
    \item $\phi$ is a braided equivalence: $\Rep(\cc{V})\simeq \cZ(\cc{D})$. 
\end{itemize}
Then the data $(\cc{V}, \phi)$ is called the \textbf{local quantum symmetry} of the gapless phase, while the data $\cc{P}$ is called the \textbf{topological skeleton} of the phase. The data $(\cc{V}, \cc{P}, \phi)$ can be organized into a "club-sandwich" as the following:

% Preamble: \usetikzlibrary{decorations.pathmorphing}
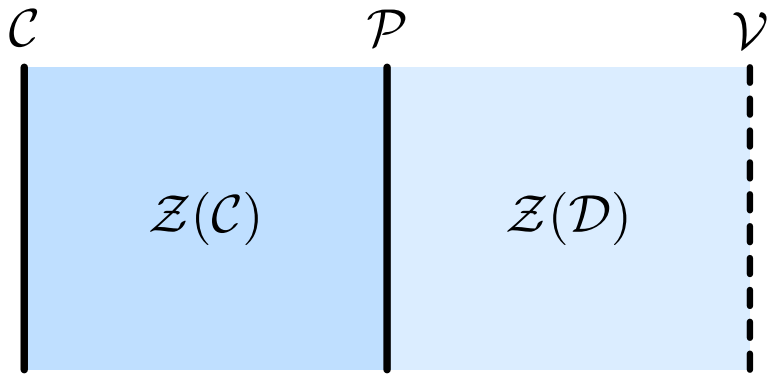
\begin{equation}
\begin{tikzpicture}[line cap=round, line join=round, edge/.style={thin},
                    bdy/.style={line width=1.4pt},
                    gapless/.style={line width=1.4pt,
                      decorate, decoration={snake, amplitude=0.6mm, segment length=2.4mm}},
                    baseline={(0,1)}]
  % SymTFT Z(C) slab, between the symmetry boundary and the interface.
  \fill[SymTFTColores!25] (0,0) rectangle (2.4,2);
  \node at (1.2,1) {$\cZ(\C)$};

  % Z(D) slab, between the interface and the physical boundary.
  \fill[SymTFTColores!14] (2.4,0) rectangle (4.8,2);
  \node at (3.6,1) {$\cZ(\cc{D})$};

  % Left topological boundary: the symmetry C.
  \draw[bdy] (0,0) -- (0,2) node[above] {$\C$};

  % Interface between Z(C) and Z(D), enriched fusion category P.
  \draw[bdy] (2.4,0) -- (2.4,2) node[above] {$\cc{P}$};

  % Right-most gapless boundary, supporting the local algebra V.
  \draw[dashed, very thick] (4.8,0) -- (4.8,2);
  \node[above] at (4.8,2) {$\cc{V}$};
\end{tikzpicture}
\end{equation}

Here the right most boundary supports the VOA $\cc{V}$, and the interface supports the fusion category $\cc{P}$. Compared to the standard club-sandwich construction for gapless phases, we see that the  difference is that in the standard club-sandwich construction we restrict to interfaces obtained by condensable algebras in $\cZ(\C)$. In fact any interface $\cc{I}$ between two topological orders can be decomposed as a composition of two: $\cc{I}=\cc{I}_l\boxtimes_{\cZ(\C)/\A} \cc{I}_r$, where $\cc{I}_l$ is a condensation interface from left to right, while $\cc{I}_r$ is a condensation interface from right to left. Fusing an interface with the left $\C$-boundary defines a tensor functor out of $\C$. Hence the tensor functor defined by a general interface $\cc{I}$: 
\begin{equation}
    \cc{F}: \C\to \cD
\end{equation}
decomposes into a composition, defined by $\cc{I}_l$, $\cc{I}_r$ respectively: 
\begin{equation}
    \cc{F}: \ \C\xto{\cc{F}_l} \C_l\xto{\cc{F}_r} \text{Im} (\cF_l) \subset \, \D
\end{equation}
The first functor, corresponding to a condensable algebra in $\cZ(\C)$, is surjective (dominant), while the second functor $\cc{F}_r$ is ``injective'' \cite{Antinucci:2025fjp}. Therefore the decomposition of the interface into two condensation interfaces corresponds exactly to decomposition of a general tensor functor $\cc{F}$ into a surjection followed by an injection. 

Then the difference between our notion of topological skeleton and that in \cite{Kong:2020iek, Kong:2021ups, Kong:2022hjj} can be summarized as follows: In our treatment, we keep only the first condensation interface $\cc{I}_l$, or equivalently, only the surjective functor $\cc{F}_l$. In the treatment in \cite{Kong:2020iek, Kong:2021ups, Kong:2022hjj}, they consider an arbitrary tensor functor  $\cc{F}$, or equivalently, an arbitrary interface between the SymTFT $\cZ(\C)$ and some other topological order $\cZ(\D)$. 

The image of the first surjective functor $\cc{F}_l$ should be regarded as the \textbf{emanant symmetry}  \cite{Cheng:2022sgb} of the gapless phase, while the objects in $\cc{D}$ that are not in $\C_l$ should be regarded as \textbf{emergent symmetries}. See also the discussion at the end of \Cref{sec: GTP}.
\begin{example}
    Consider the 1+1d Ising CFT regarded as a $\bZ_4$-symmetric gapless phase, where the subgroup $\bZ_2\subset \bZ_4$ acts trivailly on the CFT. The full UV-to-IR functor should then be 
    \begin{equation}
        \cc{F}:\quad  \vc_{\bZ_4}\xto{\cc{F}_l} \vc_{\bZ_2}\xto{\cc{F}_r}\text{Im} (\cF_l) \subset \, 
        \text{Ising} \,.
    \end{equation}
    The first functor is what is captured by a condensable algebra in the SymTFT ($\cZ(\vc_{\bZ_4}$), namely the $m^2$-condensation. The second functor is an inclusion, and corresponds to the condensable algebra $1+\psi \overline{\psi}$ in the double Ising $\cZ(\text{Ising})$. Then viewed as a $\bZ_4$-symmetric gapless phase, the non-invertible KW duality symmetry $D\in \text{Ising}$ is an emergent symmetry.
\end{example} 
While the full tensor functor $\cc{F}$ is a more complete characterization of the gapless phase, we do not consider this notion of topological skeleton for the following reasons. Firstly it is usually difficult to determine the full emergent symmetries of a gapless phase. Restricting to only the emanant symmetries of the gapless phase is a more practical approach, as it allows us to obtain a more manageable classification of topological skeleton (i.e., in terms of condensable algebras).  Another reason is that the full emergent symmetry of a gapless phase often involves continuous symmetry, which is difficult to incorporate in the categorical framework. For instance, the $\bZ_4$-igSPT model \cite{Wen:2023otf} is described by the $e^2m^2$ condensation in the SymTFT $\cZ(\vc_{\bZ_4})$, and corresponds to the surjective functor 
\begin{equation}
    \cc{F}_l: \vc_{\bZ_4}\to \vc_{\bZ_2}^\omega,
\end{equation}
where $\omega$ is a nontrivial twist. This means the emanant symmetry of the  $\bZ_4$-igSPT is an anomalous $\bZ_2$ symmetry. However, the full emergent symmetry of the model is the symmetry of a compact boson, which is at least $U(1)\times U(1)$ with a mixed anomaly. At special radius the symmetry of the compact boson can further enlarge to $SU(2)$. 

In higher dimensions, we expect the situation to be similar: our notion of topological skeleton captures the UV symmetry and the emenant symmetry of a gapless phase, while the notion used in \cite{Kong:2020iek,Kong:2021ups,Kong:2022hjj} includes also the emergent symmetries. Emergent symmetries in higher dimensions are almost always continuous, hence to properly incorporate them one needs to go beyond the fusion higher category framework.

\section{Purification and Full Center}
\label{app:fullcenter}

In this Appendix, we discuss the relation to the mixed-state Lagrangian algebras for 1+1d phases of the SymTFT for Choi states \cite{Schafer-Nameki:2025fiy} and prove the general result about purification in general dimensions
\Cref{eq_folding_full_center}
\be 
\cL_\cA = Z_{\text{full}} (\cA) 
\ee 

%are in one-to-one correspondence to the condensable algebra based classification of the Symmetry Taco \cite{Qi:2025tal} and the current paper. We then provide proofs regarding the mathematical notion of full center of an algebra in general dimensions. 

\paragraf{Equivalence of SymTFT for Choi States and SymTaco for 1+1d Mixed Phases.}
Given a condensable algebra $\cA$ in $\cZ (\cC)$ we can construct a Lagrangian algebra $\cL_\cA$ in $\cZ (\cC) \boxtimes \overline{\cZ(\cC)}$ as follows \cite{Qi:2025tal}. Condensing $\mathcal{A}$ produces the reduced SymTFT $\mathcal{Z}(\cC')=\cZ(\cC)/\cA$, separated from $\mathcal{Z}(\cC)$ by the topological interface $\mathcal{I}_{\mathcal{A}}$ of the club sandwich \cite{Bhardwaj:2023bbf}, which specifies how anyons $x\in \cZ(\cC')$ are mapped to anyons $a\in \cZ(\cC)$:
\be
x \ \longmapsto\ \bigoplus_{a\in\cZ(\cC)} W_{a,x}\, a\,.
\label{eq:branching}
\ee
Here the tunneling matrix $W$ has rows labelled by the anyons $a\in\cZ(\cC)$ and columns labelled by the anyons $x\in\cZ(\cC')$. Every column of $W$ is nonzero, since every anyon of the reduced SymTFT is mapped across the interface. We have
\be \label{eq:1toA}
1  \ \longmapsto\ \cA= \bigoplus_{a\in\cZ(\cC)} W_{a,1}\, a \,,
\ee
since the algebra $\cA$ is condensed and thus is the image of the identity across the interface and 
\be \label{eq:1coeff1}
W_{1,x}=\delta_{1,x}\,,
\ee
since the identity of $\cZ(\cC)$ only appears in the image $\cA$ of the identity of $\cZ(\cC')$, and $\cA$ contains the identity once (it is a {connected} \'etale algebra).
Folding the $\mathcal{A}$-condensed region defines the Lagrangian algebra \cite{Qi:2025tal}
\be\ba\label{eq:fold}
\mathcal{L}_{\mathcal{A}}&=\bigoplus_{a_L,b_R} n^{\mathcal{A}}_{a_L,b_R}\,a_Lb_R\,,
\cr
n^{\mathcal{A}}_{a_L,b_R}&=\sum_{x\in\cZ(\cC')} W_{a,x}\,W_{\ol{b},x}=(WW^T)_{a,\ol{b}}\,.
\ea\ee
Using properties \Cref{eq:1toA}-\Cref{eq:1coeff1}, $\cA$ is recovered by restricting $\cL_\cA$ to the $L$ factor
\be \label{eq:AfromL}
\cA = \bigoplus_{a} n_{a_L,1_R}\,a\ \subset\ \cZ(\cC)\,,
\ee
with unit and multiplication inherited from $\mathcal{L}$. 
Furthermore we want to show that, starting from any mixed state Lagrangian algebra $\cL$, restricting to the $L$ factor to determine $\cA$ \Cref{eq:AfromL}, then using the obtained $\cA$ in the SymTaco construction to produce $\cL_\cA$ \Cref{eq:fold}, one has $\cL_{\cA} = \cL$. 

The following is \cite[Theorem 3.6 and Proposition 3.7]{davydov2011structurewittgroupbraided} applied to the non-degenerate braided fusion category $\cZ(\cC)$, for which $\cZ(\cZ(\cC))\cong\cZ (\cC) \boxtimes \overline{\cZ(\cC)}$.

\begin{proposition}[{\cite[Theorem 3.6]{davydov2011structurewittgroupbraided}}]
\label{prop:davydov}
Let $\cA_L\in \cZ (\cC)$ and $\cA_R\in\overline{\cZ(\cC)}$ be two condensable (i.e. connected \'etale) algebras and let $\phi: \cZ (\cC)/\cA_L \xrightarrow{\sim} {\cZ (\cC)/\ol{\cA_R}}$ be a braided equivalence. Then 
\be \label{eq:L_triple}
\cL(\cA_L, \cA_R, \phi) = \bigoplus_{x\in \cZ(\cC)/\cA_L} x_L\, \ol{\phi(x)}_R\,,
\ee
is a connected \'etale algebra over $\cA_L\boxtimes \cA_R$ in $\cZ (\cC) \boxtimes \overline{\cZ(\cC)}$. The algebras $\cL(\cA_L, \cA_R, \phi)$ are pairwise non-isomorphic and any Lagrangian algebra $\cL$ of $\cZ (\cC) \boxtimes \overline{\cZ(\cC)}$ is isomorphic to one of them, with equal Frobenius-Perron dimensions $\dim\cA_L=\dim\cA_R$ and 
\be \label{eq:canonical_triple}
\cA_L = \cL \cap (\cZ(\cC) \boxtimes 1) \,,\qquad \cA_{R} = \cL \cap (1 \boxtimes \overline{\cZ (\cC)}) \,.
\ee
In particular, if $\cA_R=\cA_L$ in $\overline{\cZ(\cC)}$, then $\phi$ is a braided automorphism of $\cZ(\cC)/\cA_L$.\qed 
\end{proposition}

\begin{theorem}[SymTFT for Choi states - Symmetry Taco Equivalence]
\label{thm:TacoEquiv}
Mixed state Lagrangian algebras $\cL$ are in 1-1 correspondence with the algebras $\cL(\cA_L, \cA_R, \phi)$ \Cref{eq:L_triple} with $\phi= \id$ and $\cA_{R}= \cA_{L}$. In particular this determines a condensable algebra $\cA=\cA_L$ which is the algebra that determines the SymTaco construction. 
\end{theorem}
\begin{proof}
$\Leftarrow$: Given a condensable algebra $\cA$ we can indeed construct $\cL = \cL_\cA$ as defined in \Cref{eq:fold}. It automatically satisfies the SWAP$^*$ and positivity conditions, since by \Cref{eq:fold} its matrix of coefficients \Cref{eq:positivity} is
\be
M_{a,b}=n^{\cA}_{a_L,\ol{b}_R}=\sum_{x\in\cZ(\cC')} W_{a,x}\,W_{b,x}=(WW^T)_{a,b}\,,
\ee
which is symmetric, i.e. \Cref{eq:swap-star} holds, and positive semidefinite (as it is a Gram matrix), i.e. \Cref{eq:positivity} holds. 

As a Lagrangian algebra of the reduced SymTFT, $\cL_\cA$ is
\be
\cL^{\diag}=\bigoplus_{x\in\cZ(\cC')} x_L\, \ol{x}_R\,,
\ee
see \Cref{FoldedPure}, whose matrix of coefficients \Cref{eq:positivity} is the identity, so that the conditions hold there as well.

$\Rightarrow$: To show the other direction, we start with a mixed state Lagrangian algebra. By Proposition \ref{prop:davydov} we know that $\cL$ is isomorphic to $\cL(\cA_L, \cA_R, \phi)$ \Cref{eq:L_triple}, with $\cA_L$ and $\cA_R$ given by \Cref{eq:canonical_triple}.
SWAP$^*$ invariance \Cref{eq:swap-star} sends $\cA_L$ to $\cA_R$, so that $\cA_R = \cA_L=:\cA$ and $\phi$ is a braided automorphism of $\cZ(\cC')$.

Condensing $\cA_L\boxtimes\cA_R$ produces the reduced SymTFT $\cZ(\cC')\boxtimes\overline{\cZ(\cC')}$, and, by \Cref{prop:davydov}, $\cL$ is an algebra over $\cA_L\boxtimes\cA_R$, i.e. it defines the Lagrangian algebra
\be\label{eq:L_reduced}
\cL=\bigoplus_{x\in\cZ(\cC')} x_L\, \ol{\phi(x)}_R \,,\qquad n'_{x_L,y_R}=\delta_{\ol{y},\phi(x)}\,,
\ee
of the reduced SymTFT, where $n'_{x_L,y_R}$ are its coefficients. Here, as in \Cref{eq:fold}, $\cA_R$ is the algebra $\cA$ in $\overline{\cZ(\cC)}$ and the anyons $x_R$ of $\overline{\cZ(\cC')}$ carry the same labels $x$ as the anyons $x_L$ of $\cZ(\cC')$, so that $\cL_\cA$ of \Cref{eq:fold} is $\cL^{\diag}=\bigoplus_{x} x_L\, \ol{x}_R$. 

The matrix of coefficients \Cref{eq:positivity} of $\cL$ in the reduced SymTFT is the permutation matrix that represents $\phi$:
\be\label{eq:Phi}
\Phi_{x,y}:=n'_{x_L,\ol{y}_R}=\delta_{y,\phi(x)}\,.
\ee
For $\cL_\cA$, $\phi=\id$ and $\Phi=I$.
Denote the matrix of coefficients of $\cL$ in $\cZ (\cC) \boxtimes \overline{\cZ(\cC)}$ by $M= (n_{a_L, \ol{b}_R})$ as in \Cref{eq:positivity}, then the mixed state Lagrangian algebra conditions imply it is positive semidefinite and symmetric, and we have 
\be
M=W\Phi W^T \,,
\ee
where $W$ is the matrix associated to $\cA$ \Cref{eq:branching}. 

We require the positivity condition \Cref{eq:positivity} also for the coefficients $n'_{x_L,y_R}$ in \Cref{eq:L_reduced}. Its $2\times 2$ condition for anyons $x,y$ gives
\be\label{eq:Phi_CS}
\Phi_{x,y}^2\leq \Phi_{x,x}\,\Phi_{y,y}\,.
\ee
By \Cref{eq:Phi}, each row $x$ of $\Phi$ has a single non-zero entry $\Phi_{x,\phi(x)}=1$. If $\phi(x)\neq x$ for some $x$, then \Cref{eq:Phi_CS} for $y=\phi(x)$ gives $1\leq \Phi_{x,x}\Phi_{y,y}=0$, a contradiction. Hence $\phi(x)=x$ for all $x\in\cZ(\cC')$, i.e.
\be
\phi=\id\,,\qquad \Phi=I\,.
\ee
Therefore $\cL\cong\cL(\cA,\cA,\id)=\cL_\cA$ of \Cref{eq:fold}, i.e. every mixed state Lagrangian algebra is obtained by folding the SymTaco with the condensable algebra $\cA=\cA_L$ of \Cref{eq:AfromL}.
\end{proof}

In summary, in 1+1d the SymTFT for Choi states and the SymTaco give the same description of mixed phases with strong $\cC$ symmetry. 
The SymTFT for Choi states \cite{Schafer-Nameki:2025fiy} describes them by Lagrangian algebras $\cL$ of $\cZ (\cC) \boxtimes \overline{\cZ(\cC)}$ that satisfy the SWAP$^*$ \Cref{eq:swap-star} and positivity \Cref{eq:positivity} conditions, both in $\cZ (\cC) \boxtimes \overline{\cZ(\cC)}$ and in the reduced SymTFT. The SymTaco \cite{Qi:2025tal} describes them by condensable algebras $\cA$ of $\cZ(\cC)$, and folding the $\cA$-condensed region gives the Lagrangian algebra $\cL_\cA$ \Cref{eq:fold}. Theorem \ref{thm:TacoEquiv} shows that the two are in 1-1 correspondence. Hence our proposal in \Cref{sec:Proposal} of classifying mixed phases by condensable algebras $\cA$ of $\cZ(\cC)$, agrees with the known previous works in 1+1d. 

\paragraf{Relation to Full Center in General Dimensions.} 
Here we prove \Cref{eq_folding_full_center}
\be 
\cL_\cA = Z_{\text{full}} (\cA) 
\ee 
in general dimension. 
The physical intuition is as follows. An algebra $\cA$ in a fusion $d$-category $\C$ describes a generalized gauging of $\C$, whose result is the Morita equivalent fusion $d$-category $\Bimod_\C(\cA)$. Morita equivalent fusion $d$-categories arise as different gapped boundaries of the same topological order $\cZ(\C)$, and hence correspond to different Lagrangian algebras in $\cZ(\C)$. The full center is the resulting map from algebras in $\C$ to Lagrangian algebras in $\cZ(\C)$.

\paragraf{Status of rigor.}
We use fusion $d$-categories in the sense of \cite{Johnson-Freyd:2020usu}, built on the condensation completion of \cite{Gaiotto:2019xmp}. For general $d$, neither these nor the tools we need have been developed with full rigor. These tools are module $d$-categories and their relative tensor products, higher Morita theory, Drinfeld centers, and the condensation of $E_2$-algebras. In particular, the foundations of condensations in higher categories \cite{Gaiotto:2019xmp}, on which the higher condensation theory of \cite{Kong:2024ykr} is built, are not yet fully rigorous, and several results of \cite{Kong:2024ykr} are stated at a physical level of rigor (see \cite[Remark~1.2.8]{Kong:2024ykr}). The results of this appendix are therefore conditional on the framework of \cite{Gaiotto:2019xmp,Johnson-Freyd:2020usu,Kong:2024ykr,kong2015boundary}, in the form of the assumptions (S1)--(S4) below. These are theorems for $d=1$, and largely theorems for $d=2$. 

\paragraf{Conventions.}
Let $\C$ be a fusion $d$-category and $\cA\in\C$ a separable algebra. We write $\Mod_\C(\cA)$ for the left $\C$-module of right $\cA$-modules, and $\Bimod_\C(\cA)$ for the fusion $d$-category of $\cA$-bimodules, with unit $\cA$. Further, $\C^{\mathrm{op}}$ denotes the monoidal opposite and $\overline{\B}$ the reversed braiding. A braided fusion $d$-category $\B$ is non-degenerate if the canonical functor $\B\boxtimes\overline{\B}\to\cZ(\B)$ is an equivalence (for $d=1$, see \cite[Sec.~2.3]{davydov2013witt}). For a condensable algebra $\cA\in\B$, $\B_\cA:=\Mod_\B(\cA)$ is monoidal under $\otimes_\cA$, using the braiding, and $\B/\cA\subseteq\B_\cA$ denotes the local modules.

\paragraf{Assumptions.}
\begin{enumerate}[label=\textbf{(S\arabic*)},leftmargin=*]
\item \emph{Morita theory.} Let $\cM$ be an indecomposable separable left $\C$-module. Then:
  \begin{itemize}
  \item $\C^*_\cM:=\mathrm{Fun}_\C(\cM,\cM)$, acting on $\cM$ from the right, is fusion.
  \item $(\C^*_\cM)^*_\cM\simeq\C$, and there is a canonical braided equivalence $\cZ(\C)\simeq\cZ(\C^*_\cM)$.
  \item $\C^*_{\Mod_\C(\cA)}\simeq\Bimod_\C(\cA)$.
  \end{itemize}
  Physically, $\cM$ is a gapped boundary of $\cZ(\C)$ with boundary defects $\C^*_\cM$. Its bulk-to-boundary functor is $\varphi_\cM:\cZ(\C)\simeq\cZ(\C^*_\cM)\to\C^*_\cM$. For $d=1$, see \cite[Ch.~7]{EGNO}. For $d=2$, see \cite{decoppet2022morita} and \cite[Thm.~1.4.1, Prop.~2.3.1, Thm.~2.3.2]{decoppet2022drinfeld}. For general $d$, see \cite[Thm$^{\rm ph}$~2.4.10, Cor.~2.4.13]{Kong:2024ykr}.
\item \emph{Lagrangian algebras.} $L_\cM:=\varphi_\cM^R(\one)$ is a Lagrangian algebra in $\cZ(\C)$, with $\Mod_{\cZ(\C)}(L_\cM)\simeq\C^*_\cM$ as fusion $d$-categories over $\cZ(\C)$. This gives a bijection between gapped boundaries and Lagrangian algebras: see \cite[Prop.~4.8]{davydov2013witt} for $d=1$, and \cite[Thm$^{\rm ph}$~1.2.7]{Kong:2024ykr} in general.
\item \emph{Gluing.} Gapped interfaces between $\cZ(\C)$ and $\cZ(\D)$ are given by separable $(\C,\D)$-bimodules $\cM$, with interface defects $\mathrm{Fun}_{\C|\D}(\cM,\cM)$. Fusing interfaces corresponds to $\boxtimes_\D$, i.e.\ the center functor is monoidal:
  \be
  \begin{split}
  &\mathrm{Fun}_{\C|\D}(\cM,\cM)\boxtimes_{\cZ(\D)}\mathrm{Fun}_{\D|\cE}(\cN,\cN)\\
  &\qquad\simeq\mathrm{Fun}_{\C|\cE}(\cM\boxtimes_\D\cN,\cM\boxtimes_\D\cN).
  \end{split}
  \ee
  For $d=1$, see \cite[Thm.~3.1.7]{kong2015center}. In general, see \cite[Thm.~2.4.4]{Kong:2024ykr} and \cite{kong2015boundary}.
\item \emph{Condensation.} Let $\B$ be non-degenerate and $\cA\in\B$ condensable. Then:
  \begin{itemize}
  \item $\B/\cA$ is non-degenerate, and $\B\boxtimes\overline{\B/\cA}\simeq\cZ(\B_\cA)$ as braided categories, with forgetful functor $b\boxtimes x\mapsto(b\otimes\cA)\otimes_\cA x$.
  \item The interface $\cI_\cA$ generated by $\cA$ is the wall between $\B$ and $\B/\cA$ with defects $\B_\cA$ and this central structure.
  \item Condensing $\cA\in\overline{\B}$ gives $\overline{\B}_\cA\simeq(\B_\cA)^{\mathrm{op}}$ and $\overline{\B}/\cA=\overline{\B/\cA}$, i.e.\ it produces the orientation reversal $\overline{\cI_\cA}$.
  \end{itemize}
  For $d=1$, see \cite[Cor.~3.30]{davydov2013witt} and \cite{Kong:2013aya}. For the last point, the braiding $c_{M,N}$ descends to isomorphisms $M\otimes_\cA N\cong N\otimes_\cA^{\overline{\B}} M$. In general, see \cite[Thm$^{\rm ph}$~1.2.4, Thm$^{\rm ph}$~3.1.4, Rem.~3.3.10]{Kong:2024ykr}.
\end{enumerate}

\paragraf{Full center.}
The boundary of $\cZ(\C)$ labeled by the $\C$-module category $\Mod_\C(\A)$ carries the boundary defects $\Bimod_\C(\cA)$:
\be
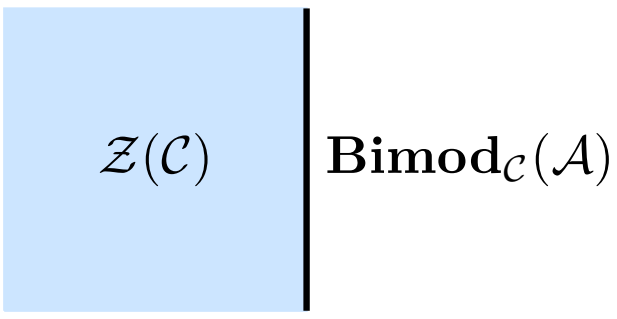
\label{eq_fullcenter_bdry}
\begin{split}
\begin{tikzpicture}
\draw [SymTFTColores, fill= SymTFTColores, opacity = 0.2]
(0,0) -- (0,2) -- (2,2) -- (2,0) -- (0,0) ;
\draw [very thick] (2,0) -- (2,2) ;
\node at (1,1) {$\cZ(\C)$} ;
\node[right] at (2,1) {$\Bimod_\C(\cA)$};
\end{tikzpicture}
\end{split}
\ee

\begin{definition}\label{def:fullcenter}
Let $\C$ be a fusion $d$-category, and let $\cA\in\C$ be a separable algebra such that $\Mod_\C(\cA)$ is indecomposable. Let
\be
\varphi_\cA:\ \cZ(\C)\simeq\cZ(\Bimod_\C(\cA))\to\Bimod_\C(\cA)
\ee
be the bulk-to-boundary functor of \Cref{eq_fullcenter_bdry}, $\varphi_\cA(z)=z\otimes\cA$, with the left $\cA$-action on $z\otimes\cA$ given by the half-braiding. The \textbf{full center} of $\cA$ is
\be
Z_{\mathrm{full}}(\cA):=\varphi_\cA^R(\cA)\in\cZ(\C),
\ee
where $\varphi_\cA^R$ is the right adjoint of $\varphi_\cA$.
\end{definition}

This agrees with the rigorous definitions for $d=1,2$. For $d=1$, Davydov \cite{davydov2010centrealgebra} defines $Z_{\mathrm{full}}(\cA)$ as the terminal pair $(Z\in\cZ(\C),\,\zeta:Z\to\cA)$ satisfying a centrality condition. By adjunction,
\be
\begin{split}
&\Hom_{\cZ(\C)}\big((X,\beta),\varphi^R_\cA(\cA)\big)\\
&\quad\cong\Hom_{\Bimod_\C(\cA)}(X\otimes\cA,\cA)\\
&\quad\cong\{f:X\to\cA\ |\ m(f\otimes1)=m(1\otimes f)\beta_\cA\},
\end{split}
\ee
which is exactly Davydov's condition, so the two definitions agree by the Yoneda lemma. For $d=2$, Xu defines the full center as the terminal commuting half-braiding \cite[Def.~6.11]{xu2026centers}, and shows that it equals $\varphi^R_\cA(\cA)$ \cite[Thm.~6.12]{xu2026centers}.

By (S2), $Z_{\mathrm{full}}(\cA)$ is the Lagrangian algebra of the boundary $\Mod_\C(\cA)$, and in particular
\be
\Mod_{\cZ(\C)}(Z_{\mathrm{full}}(\cA))\simeq\Bimod_\C(\cA).
\ee
Since $\varphi_\cA$ depends only on the $\C$-module $\Mod_\C(\cA)$, $Z_{\mathrm{full}}(\cA)$ is Morita invariant: Morita equivalent algebras have isomorphic full centers (see \cite[Cor.~6.3]{davydov2010centrealgebra} for $d=1$ and \cite[Cor.~6.13]{xu2026centers} for $d=2$).

\paragraf{Folding and the full center.}
For non-degenerate $\B$, the canonical boundary of $\cZ(\B)\simeq\B\boxtimes\overline{\B}$ is the regular $\B$-module $\B$. This is the fold of the trivial wall of $\B$.

\begin{proposition}\label{prop:fullcenter}
Let $\B$ be a non-degenerate braided fusion $d$-category, and let $\cA\in\B$ be a condensable algebra. Let $\cD$ be the canonical boundary of $\B/\cA\boxtimes\overline{\B/\cA}=\cZ(\B/\cA)$. Then the gapped boundary
\be\label{eq_folded_boundary}
(\cI_\cA\boxtimes\overline{\cI_\cA})\boxtimes_{\cZ(\B/\cA)}\cD
\ee
of $\B\boxtimes\overline{\B}=\cZ(\B)$ is the boundary $\Mod_\B(\cA)$, with boundary defects $\Bimod_\B(\cA)$. Its Lagrangian algebra is $Z_{\mathrm{full}}(\cA)$, where $\cA$ is regarded as an algebra in the fusion $d$-category underlying $\B$. Pictorially:
\be\label{eq_fullcenter_fold}
\begin{split}
\begin{tikzpicture}
\begin{scope}[shift={(0,0)}]
\draw [SymTFTColores, fill= SymTFTColores, opacity = 0.2]
(0,0) -- (0,2) -- (1.8,2) -- (1.8,0) -- (0,0) ;
\draw [very thick] (1.8,0) -- (1.8,2) ;
\node at (0.9,1) {$\B\boxtimes\overline{\B}$} ;
\node[above] at (1.8,2) {$\cI_\cA\boxtimes\overline{\cI_\cA}$};
\end{scope}
\begin{scope}[shift={(1.8,0)}]
\draw [SymTFTColores, fill= SymTFTColores, opacity = 0.1]
(0,0) -- (0,2) -- (1.8,2) -- (1.8,0) -- (0,0) ;
\draw [very thick] (1.8,0) -- (1.8,2) ;
\node at (0.9,1) {$\cZ(\B/\cA)$} ;
\node[above] at (1.8,2) {$\cD$};
\end{scope}
\node at (4.15,1) {$=$};
\begin{scope}[shift={(4.5,0)}]
\draw [SymTFTColores, fill= SymTFTColores, opacity = 0.2]
(0,0) -- (0,2) -- (1.8,2) -- (1.8,0) -- (0,0) ;
\draw [very thick] (1.8,0) -- (1.8,2) ;
\node at (0.9,1) {$\cZ(\B)$} ;
\node[above] at (1.8,2) {$Z_{\mathrm{full}}(\cA)$};
\end{scope}
\end{tikzpicture}
\end{split}
\ee
Unfolded, \Cref{eq_folded_boundary} is the wall $\cI_\cA\boxtimes_{\B/\cA}\overline{\cI_\cA}$ of $\B$, obtained by condensing $\cA$ on a slab:
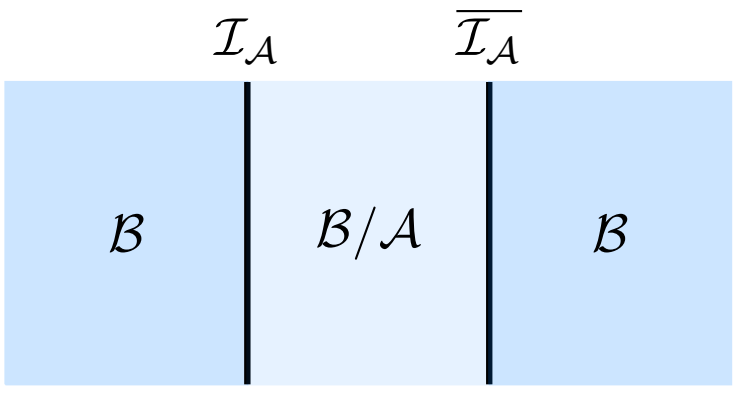
\be
\begin{split}
\begin{tikzpicture}
\begin{scope}[shift={(0,0)}]
\draw [SymTFTColores, fill= SymTFTColores, opacity = 0.2]
(0,0) -- (0,2) -- (1.6,2) -- (1.6,0) -- (0,0) ;
\draw [very thick] (1.6,0) -- (1.6,2) ;
\node at (0.8,1) {$\B$} ;
\node[above] at (1.6,2) {$\cI_\cA$};
\end{scope}
\begin{scope}[shift={(1.6,0)}]
\draw [SymTFTColores, fill= SymTFTColores, opacity = 0.1]
(0,0) -- (0,2) -- (1.6,2) -- (1.6,0) -- (0,0) ;
\draw [very thick] (1.6,0) -- (1.6,2) ;
\node at (0.8,1) {$\B/\cA$} ;
\node[above] at (1.6,2) {$\overline{\cI_\cA}$};
\end{scope}
\begin{scope}[shift={(3.2,0)}]
\draw [SymTFTColores, fill= SymTFTColores, opacity = 0.2]
(0,0) -- (0,2) -- (1.6,2) -- (1.6,0) -- (0,0) ;
\node at (0.8,1) {$\B$} ;
\end{scope}
\end{tikzpicture}
\end{split}
\ee
\end{proposition}

\begin{proof}
Write $P:=\B_\cA$. Since $\B$ and $\B/\cA$ are non-degenerate, both bulks in \Cref{eq_fullcenter_fold} are Drinfeld centers: $\cZ(\B)\simeq\B\boxtimes\overline{\B}$ and $\cZ(\B/\cA)\simeq\B/\cA\boxtimes\overline{\B/\cA}$. Hence (S1)--(S3) apply with $\C=\B$ and $\D=\B/\cA$, and $\cD$ is the regular $\B/\cA$-module.

\emph{The interface.} We claim $\cI_\cA\boxtimes\overline{\cI_\cA}$ is the $(\B,\B/\cA)$-bimodule $P$, where $\B$ acts by $b\triangleright m=(b\otimes\cA)\otimes_\cA m$ and $\B/\cA$ acts by $m\triangleleft x=m\otimes_\cA x$. By (S4), this action of $\B\boxtimes(\B/\cA)^{\mathrm{op}}\simeq\B\boxtimes\overline{\B/\cA}$ is the action of $\cZ(P)$ through the forgetful functor. Applying the double dual of (S1) to $P$ as a $P\boxtimes P^{\mathrm{op}}$-module, whose dual is $\cZ(P)$, gives
\be
\mathrm{Fun}_{\B|\B/\cA}(P,P)\simeq\mathrm{Fun}_{\cZ(P)}(P,P)\simeq P\boxtimes P^{\mathrm{op}} .
\ee
The induced central functor is
\be
\begin{split}
\cZ(\B)\boxtimes\overline{\cZ(\B/\cA)}&\simeq\big(\B\boxtimes\overline{\B/\cA}\big)\boxtimes\big(\overline{\B}\boxtimes\B/\cA\big)\\
&\simeq\cZ(P\boxtimes P^{\mathrm{op}})\to P\boxtimes P^{\mathrm{op}} .
\end{split}
\ee
By (S4), this is exactly the folded interface $\cI_\cA\boxtimes\overline{\cI_\cA}$, with defects $\B_\cA\boxtimes\overline{\B}_\cA\simeq P\boxtimes P^{\mathrm{op}}$.

\emph{Gluing.} By (S3), \Cref{eq_folded_boundary} is the boundary of $\cZ(\B)$ given by the $\B$-module
\be
P\boxtimes_{\B/\cA}\B/\cA\simeq P=\Mod_\B(\cA).
\ee
By (S1), its boundary defects are $\mathrm{Fun}_\B(\Mod_\B(\cA),\Mod_\B(\cA))\simeq\Bimod_\B(\cA)$, with bulk-to-boundary functor $\varphi_\cA$. By (S2) and \Cref{def:fullcenter}, its Lagrangian algebra is $\varphi_\cA^R(\cA)=Z_{\mathrm{full}}(\cA)$.
\end{proof}

Applying \Cref{prop:fullcenter} to $\B=\cZ(\C)$, whose fold is \Cref{FoldedPure}, gives $\cL_\cA=Z_{\mathrm{full}}(\cA)$, which is \Cref{eq_folding_full_center}.

\section{Two-Way Connectivity} \label{app:TwoWay}

In this appendix, we discuss a complete characterization of two-way connectivity for $G$-enriched mixed topological orders in (2+1)d. The upshot is that there is a complete invariant under two-way connectivity, the $G$-core, $\mathrm{core}_G(\cD,\iota)$, which can be explicitly computed from the data of the condensable algebra $A(\cD, \iota)$ of \Cref{eq_condensable_algebra_Z2VecG_equiv}. Of course, mixed topological orders (without symmetry enrichment) are recovered  by taking $G = 1$, in which case we simply write $\mathrm{core}(\cD)$. 

We start by introducing the complete invariant under two-way connectivity. 

\begin{definition}\label{def:core}
    Let $\cD$ be a braided fusion category and $\iota: \Rep(G) \to \cD$ a braided tensor functor. A \textbf{$G$-core} of the pair $(\cD, \iota)$ is a pair $(\cS, \iota)$, where $\cS \subseteq \cD$ is a fusion subcategory such that
    \begin{enumerate}[label=(\alph*)]
        \item There exists a braided tensor functor $r : \cD \to \cS$, such that its restriction satisfies $r|_{\cS} \simeq \id_{\cS} $.\label{app_core_prop_1}
        \item $\im \iota \subset \cS$, so that $\iota: \Rep(G) \to \cS$.\label{app_core_prop_2}
        \item No proper fusion subcategory of $\cS$ satisfies \ref{app_core_prop_1} and \ref{app_core_prop_2}.\label{app_core_prop_3}
    \end{enumerate}
\end{definition}
A $G$-core always exists, since $\cD$ itself satisfies Properties~\ref{app_core_prop_1} and~\ref{app_core_prop_2} and has finitely many fusion subcategories. The following result establishes the $G$-core as a complete invariant under two-way connectivity. 

\begin{proposition}\label{app_prop_core}
    Let $(\cS_1,\iota_1)$, $(\cS_2,\iota_2)$ be $G$-cores of $(\cD_1, \iota_1)$ and $(\cD_2,\iota_2)$. There are $G$-symmetric braided tensor functors $\cD_1 \to \cD_2$ and $\cD_2 \to \cD_1$ if and only if there is a braided equivalence $s : \cS_1 \to \cS_2$, with $s\circ \iota_1 \simeq \iota_2$. In particular, any two $G$-cores of $(\cD, \iota)$ are equivalent.
\end{proposition}
\begin{proof}
    ($\Leftarrow$) Given $G$-cores $(\cS_1,\iota_1)$ of $(\cD_1, \iota_1)$ and $(\cS_2,\iota_2)$ of $(\cD_2,\iota_2)$ with functors $r_1$, $r_2$ as in Property~\ref{app_core_prop_1}, and a braided equivalence, $s: \cS_1 \to \cS_2$ with $s\circ \iota_1 \simeq \iota_2$, we construct braided tensor functors by composing $f = s\circ r_1 : \cD_1 \to \cD_2$ and $g = s^{-1} \circ r_2: \cD_2 \to \cD_1$, which are $G$-symmetric since $r_i \circ \iota_i \simeq \iota_i $.  
    
    ($\Rightarrow$) Let $f : \cD_1 \to \cD_2$ and  $g : \cD_2 \to \cD_1$ be $G$-symmetric braided tensor functors, and set $\tau = g \circ f : \cD_1 \to \cD_1$. The chain, $\cD_1 \supseteq \tau(\cD_1) \supseteq \tau^2(\cD_1) \supseteq \cdots$ must stabilize, say at order $k$, because $\cD_1$ has finitely many fusion subcategories. Then, define 
    \begin{equation}
        \cS = \tau^k(\cD_1)= \tau^{k+1}(\cD_1). 
    \end{equation}
    We claim that $\cS \subseteq \cD_1$ satisfies Properties \ref{app_core_prop_1} and \ref{app_core_prop_2} in $\cD_1$ and so does its image $f(\cS) \simeq \cS$ in $\cD_2$.

    First, restricting $\tau$ to $\cS$ yields a surjective braided tensor functor, $\tau(\cS) = \cS$, of a fusion category onto itself, hence a braided autoequivalence~\cite{EGNO}. Denote by $\widetilde\tau: \cS \to \cS$ the quasi-inverse of $\tau|_\cS$, so that $\tau|_\cS \circ \widetilde\tau \simeq \widetilde\tau \circ \tau|_\cS \simeq \id_\cS $. We then define the braided tensor functors
    \begin{equation}
        r_1 = \tau^k :\cD_1\to \cS , \qquad s_1 = \widetilde\tau^k :\cS\to \cD_1. 
    \end{equation}
    Then, we have $r_1 \circ s_1 = \tau^k\circ \widetilde\tau^k \simeq \id_\cS$, so $s_1 \circ r_1: \cD_1 \to \cS$ restricts to the identity on $\cS$. Now, define 
    \begin{equation}
        r_2 = \widetilde \tau^{k+1}\circ \tau^k \circ g:\cD_2\to \cS , \qquad s_2 = f|_\cS :\cS\to \cD_2. 
    \end{equation}
    Note that $r_2$ is well-defined since the image of $\tau^k \circ g$ is contained in $\cS$. Then, we have $r_2 \circ s_2 = \widetilde \tau^{k+1}\circ \tau^k \circ g \circ f|_\cS = \widetilde \tau^{k+1}\circ \tau^{k+1}|_\cS \simeq \id_\cS $, so $s_2$ embeds $\cS$ into $\cD_2$ and $s_2 \circ r_2 : \cD_2 \to f(\cS)$ restricts to the identity on $f(\cS)$. Moreover, $\tau \circ \iota_1 = g \circ f \circ \iota_1 \simeq g \circ\iota_2 \simeq \iota_1$ and $f \circ \iota_1 \simeq \iota_2$ imply that $\mathrm{Im}(\iota_1) \subset \tau^k(\cD_1) =  \cS$, that  $\mathrm{Im}(\iota_2) \subset f(\cS)$, and that $s_2 \circ\iota_1 \simeq \iota_2$. 

    Lastly, let $\cS_i$ be the $G$-cores of $\cD_i$, and let $\widetilde r_i : \cD_i \to \cS_i$ be as in property~\ref{app_core_prop_1}. Then, construct the $G$-symmetric braided tensor functors $\widetilde{f} = \widetilde{r}_2 \circ f|_{\cS_1}: \cS_1 \to \cS_2$ and $\widetilde{g} = \widetilde{r}_1 \circ g|_{\cS_2}: \cS_2 \to \cS_1$. By the previous argument, we can construct fusion subcategories of $\cS_1$ and $\cS_2$ related by a braided equivalence $\widetilde s$ with $\widetilde s \circ\iota_1 \simeq \iota_2$, and satisfying Properties~\ref{app_core_prop_1} and~\ref{app_core_prop_2}. By Property~\ref{app_core_prop_3}, they must be (up to braided equivalence) $\cS_1$ and $\cS_2$ themselves, which establishes the claim.
\end{proof}

Therefore, all the information of the two-way connectivity class is contained in the pair ($\cS$,$\iota$) and since the $G$-core is unique (up to braided equivalence compatible with the enrichment $\iota$), we denote it by ${\rm core}_G(\cD, \iota)$. 

\paragraf{Explicit characterization.} Let us now provide an explicit characterization of ${\rm core}_G(\cD, \iota)$. Recall that the M\"uger center of $\cD$ is super-Tannakian~\cite{Deligne:2002cat}, $\cZ_2(\cD) \simeq \Rep(K,z)$, and that de-equivariantizing $\cD$ by $\Rep(K_b)$, with $K_b = K/\langle z \rangle$, yields a (super-)modular category $\cC$ with an action $\rho$ of $K_b$ such that $\cD \simeq \cC^{K_b}$~\cite{Drinfeld:2009nez}.  

The key result is the following characterization.

\begin{proposition}\label{prop:G-core}
    Let $\cS \subseteq\cD \simeq \C^{K_b}$ be a fusion subcategory satisfying conditions~\ref{app_core_prop_1} and~\ref{app_core_prop_2} in Definition~\ref{def:core}, with $\cC$ (super-)modular. Then, there exists $\bar N_0 \trianglelefteq K_b$ and $\bar K_0 \leq K_b$ such that 
    \be\label{eq:core-G-characterization}
    \ba
        K_b \simeq \bar N_0 \rtimes \bar K_0, \qquad \rho &\simeq \rho_0 \circ \pi, \\
        \cS \simeq \cC^{\bar K_0}, \qquad \iota &\simeq \pi^* \circ \iota_0
    \ea
    \ee
    where $\pi: K_b \to \bar K_0$ is the projection, $\cC^{\bar K_0}$ is equivariantized with respect to $\rho_0 =\rho|_{\bar K_0}: \bar K_0 \to {\rm Aut}^{\rm br}(\cC)$, $\pi^*:\cC^{\bar K_0} \to \cC^{\bar K_b}$ is the pull-back along $\pi$ and $\iota_0: \Rep(G) \to \cC^{\bar K_0}$ is a braided tensor functor. Moreover, $K\cong N_0\rtimes K_0$ with $z\in K_0$ and $\cZ_2(\cS)\cong\Rep(K_0,z)$.

    In particular, 
    \begin{equation}
        \mathrm{core}_G(\cD ,\iota) = (\cC^{\bar K_0}, \iota_0)
    \end{equation}
    where $\bar K_0$ has minimal order such that~\Cref{eq:core-G-characterization} holds.
\end{proposition}
\begin{proof}
Let $r:\cD\to\cS$ be as in Definition~\ref{def:core}. Denoting by $\cE'$ the centralizer of a fusion subcategory $\cE$ in $\cD$, we have $ \cS'=\cZ_2(\cD)$. Indeed, if $X \in \cS'$ then $r(X) \in r(\cS)'\cap\cS=\cZ_2(\cS)$, so $r(X)$ has trivial double braiding with $r(Y)$ for every $Y\in\cD$, and therefore, so does $X$ with $Y$ (the other inclusion $\cZ_2(\cD) \subseteq\cS'$ is trivial). By the double-centralizer theorem~\cite{Drinfeld:2009nez},
\begin{equation}\label{eq:proof_2wc_B}
  \cD= \cZ_2(\cD)'= \cS'' = \cS\vee\cZ_2(\cD),
\end{equation}
where $\cE_1 \vee \cE_2$ denotes the fusion subcategory generated by $\cE_1, \cE_2$.

Since $\cZ_2(\cS)=\cS\cap\cS'=\cS \cap \cZ_2(\cD)$ and the fusion subcategories of $\Rep(K, z)$ are the $\Rep(K/N_0, zN_0)$ with $N_0\trianglelefteq K$, we can write
\be\label{eq:proof_2wc_Z2S}
    \cZ_{2}(\cS)=\Rep(K/N_0, \bar z),\qquad \bar z = z N_0 .
\ee
The restriction of $r$ to $\cZ_2(\cD)$ is a braided tensor functor $\Rep(K,z)\to \Rep(K/N_0,\bar z)$ (the image of a transparent object is transparent under the image of $r$, which is all of $\cS$), hence it is a pullback $\varphi^*$ along a homomorphism $\varphi : K/N_0 \to K $ with $\varphi (\bar z) =  z$~\cite{Deligne:2002cat}. Further restricting to $\cZ_2(\cS)$, we get $r|_{\cZ_2(\cS)} \simeq \varphi^* \circ q^*\simeq(q \circ \varphi)^* \simeq \id$, where $q : K \to K/N_0$ is the projection, and we may take $ q\circ \varphi = \id$. Then, setting $K_0=\varphi(K/N_0)$, we find $K = N_0\rtimes K_0$, with $z=\varphi(\bar z) \in K_0$ and $\cZ_2(\cS)\cong\Rep(K_0,z)$. In particular, $N_0\cap\langle z\rangle=1$, so quotienting by $\langle z\rangle$ gives $K_b=\bar N_0\rtimes\bar K_0$ with $\bar N_0 \cong N_0$ and $\bar K_0 = K_0/\langle z\rangle$. 

Now, since $N_0 \cap \langle z \rangle=1$, we can write $\cZ_2(\cS) \vee \Rep(K_b)=\cZ_2(\cD)$, because (as fusion categories) $\Rep(K/N_1) \vee \Rep(K/N_2) = \Rep(K/(N_1 \cap N_2)$. Hence, by~\Cref{eq:proof_2wc_B}
\be\label{eq:proof_2wc_B_S}
    \cD = \cS\vee\Rep(K_b), 
\ee
Additionally, since $\cS\cap\Rep(K_b)\subseteq\cS\cap\cZ_2(\cD)=\cZ_2(\cS)$, we have $\cS\cap\Rep(K_b)=\Rep(K_b/\bar N_0)$, where we used that  $\Rep(K/N_1)\cap\Rep(K/N_2)=\Rep(K/N_1N_2)$.

Let us now de-equivariantize $\cD$ by $\Rep(K_b)$ to obtain the (super-)modular $\cC$ and consider~\Cref{eq:proof_2wc_B_S}. By \cite[Corollary~4.36]{Drinfeld:2009nez}, we have % applied to $\cD = \cD$, $\cD_1=\cS$ and $\cE=\Rep(K_b)$, we have
\be
    \cS_{\bar K_0} \simeq (\cS \vee \Rep(K_b) )_{K_b} = \cD_{K_b} \simeq \cC, 
\ee
which is braided because $\cE = \Rep(K_b)\subseteq\cZ_2(\cD)$ centralizes $\cS$~\cite[Corollary~4.36]{Drinfeld:2009nez}. Here, $K_b$ acts on $\cC$ by $\rho$ and on $\cS_{\bar K_0}$ by its $\bar K_0$-action composed with the projection $\pi : K_b \to \bar K_0$. Hence, $\rho\simeq \rho_0 \circ \pi$. Finally, equivariantizing by $\bar K_0$~\cite{Drinfeld:2009nez},
\be
  \cS\simeq(\cS_{\bar K_0})^{\bar K_0} \simeq\C^{\bar K_0}.
\ee
Under these equivalences, the inclusion $\cS \hookrightarrow \cD$ becomes $\pi^*$, so that Property~\ref{app_core_prop_2} gives $\iota \simeq \pi^* \circ \iota_0$.

Conversely, whenever $K_b \simeq \bar N_0 \rtimes \bar K_0$ and $\rho \simeq \rho_0 \circ \pi$, the image of $\pi^*$ satisfies Property~\ref{app_core_prop_1} with $r$ given by the pullback of the inclusion $\bar K_0 \hookrightarrow K_0$. 

Lastly, since $\dim(\cC^{\bar K_0}) = |\bar K_0| \dim(\cC)$, Property~\ref{app_core_prop_3} amounts to taking $\bar K_0$ with minimal order. 

\end{proof}

\bibliographystyle{ytphys}
\bibliography{refs}
\end{document}